\pdfoutput=1
\documentclass[12pt]{article}
\usepackage[margin=1in]{geometry}
\usepackage{setspace}
\usepackage{amsmath,amssymb,amsthm}
\usepackage{enumerate,booktabs,bm}
\usepackage{tikz,pgfplots}
\pgfplotsset{compat=1.18}
\pgfplotsset{panel caption below/.style={
 xlabel style={name=panel xlabel,text depth=.8ex},
 title style={at={(panel xlabel.south)},anchor=north,yshift=-3pt}}}
\usepackage[authoryear,longnamesfirst,round]{natbib}
\setcitestyle{authoryear,open={(},close={)},aysep={},citesep={;}}
\shortcites{cazzanigaetal2024}
\usepackage{xurl}
\usepackage[colorlinks=true,allcolors=blue]{hyperref}
\usepackage[capitalize,noabbrev,nameinlink]{cleveref}

\newcommand{\fignote}[1]{\par\vspace{0.6ex}\parbox{\textwidth}{\footnotesize\setstretch{1.1}\textit{Note:} #1}}

\newtheorem{theorem}{Theorem}
\newtheorem{proposition}{Proposition}
\newtheorem{lemma}{Lemma}
\newtheorem{corollary}{Corollary}
\theoremstyle{definition}
\newtheorem{definition}{Definition}
\newtheorem{assumption}{Assumption}
\newtheorem{example}{Example}
\newtheorem{remark}{Remark}
\makeatletter
\renewenvironment{proof}[1][\proofname]{\par
  \pushQED{\qed}%
  \normalfont \topsep6\p@\@plus6\p@\relax
  \trivlist
  \item[\hskip\labelsep\bfseries #1\@addpunct{.}]\ignorespaces
}{%
  \popQED\endtrivlist\@endpefalse
}
\makeatother
\crefname{assumption}{Assumption}{Assumptions}
\crefname{appendix}{Appendix}{Appendices}
\crefname{onlineappendix}{Online Appendix}{Online Appendices}

\newcommand{\dd}{{\mathrm d}}

\newcommand{\RR}{\mathbb{R}}
\newcommand{\Rplus}{\RR_{+}^{n}}
\newcommand{\Rpp}{\RR_{++}^{n}}
\newcommand{\inputs}{\bm{x}}
\newcommand{\prices}{\bm{w}}
\newcommand{\supply}{\bm{x}}
\newcommand{\invsupply}{\bm{W}}
\newcommand{\xstar}[1]{\bm{x}_{#1}^{*}}
\newcommand{\increments}{\bm{m}}
\newcommand{\TS}{\mathrm{TS}}
\newcommand{\Ss}{\mathrm{SS}}
\newcommand{\term}[1]{\textit{\textbf{#1}}}

\newcommand{\ftype}{\theta}
\newcommand{\tech}{t}
\newcommand{\alloc}{q}
\newcommand{\wage}{W}
\newcommand{\wager}{w}
\newcommand{\payment}{p}
\newcommand{\util}{u}

\newcommand{\indicator}{\mathbf{1}}

\newcommand{\elas}{\varepsilon}
\newcommand{\Rev}{R}
\newcommand{\pareto}{\omega}

\title{Artificial Scarcity}
\author{Yingkai Li\thanks{Department of Economics, National University of Singapore.
Email: \texttt{yk.li@nus.edu.sg}} 
\and Kai Hao Yang\thanks{School of Management, Yale University. Email: \texttt{kaihao.yang@yale.edu}}}
\date{}

\begin{document}
\maketitle

\begin{abstract}
A monopolist sells access to a production technology to firms with different productivity levels. Firms purchase other inputs in competitive markets, and thus access to the technology affects input prices. We characterize an optimal selling mechanism: with $n$ inputs, a mixture of at most $n+1$ posted prices maximizes revenue. This mechanism creates artificial scarcity. In addition to monopolistic exclusion, the seller rations firms that are willing to pay its price. When the input is labor, artificial scarcity attenuates the effects of the technology on the labor market: relative to a competitive market for the technology, the wage is marked up if the technology substitutes for labor and marked down if it complements labor. Moreover, the seller's market power can reverse the effects of a minimum wage, of an improvement of the technology, and of the entry of firms.

\bigskip
\noindent\textbf{Keywords:} Scarcity, technology, rationing, mechanism design, complementarity, substitutability, market power.

\medskip
\noindent\textbf{JEL classification:} D42, D45, D82, J23, O33.
\end{abstract}
\newpage

\section{Introduction}
\label{sec:introduction}

\paragraph{Motivation}
Recent developments in technologies such as artificial intelligence (AI) have drastically changed \emph{how} firms produce: a firm may use AI to increase the productivity of its engineers, or to perform tasks that would otherwise require engineers. Whether AI raises the productivity of workers or replaces them is at the center of current policy debates on how to respond to the unemployment and the large-scale changes in the labor market that powerful AI may bring.\footnote{For example, in payroll data that cover millions of U.S.\ workers through June 2026, \citet{brynjolfssonchandarchen2026} find ``no evidence of widespread, economy-wide job displacement.'' They also find that the ``employment of young workers (ages 22--25) in AI-exposed occupations now stands 19\% below where it would be had it kept pace with that of their less-exposed peers,'' and that the ``[d]eclines are concentrated in occupations where AI usage primarily substitutes for human tasks.'' In the United States, ``[m]embers of Congress have recently introduced a series of bills to safeguard the nation's workforce against potential AI-related disruptions'' \citep{cunningham2026}. These bills include longer unemployment benefits, retraining programs, and taxes on AI companies.} In either case, a firm's willingness to pay for AI is closely connected to the prices of the production inputs. For example, if workers and AI are complements, firms would be willing to pay less for AI when wages increase. In contrast, if workers and AI are substitutes, firms would be willing to pay more for AI when wages increase.\footnote{Whether workers and AI are complements or substitutes differs across occupations. For example, \citet{korinekjonessachercottermccrory2026} divide U.S.\ workers into those in ``cognitive occupations (management, professional, sales, and office jobs), whose work may be directly affected by AI,'' and those in ``all other occupations, which are not directly exposed (construction workers or electricians, for example).'' In their extreme scenario, the wage in cognitive occupations in 2030 is 11.5\% below its path without AI, and the wage in all other occupations is 34\% above it. \citet{cazzanigaetal2024} classify occupations by their exposure to AI and by the potential of AI to complement workers. In their classification, AI can complement surgeons, lawyers, and judges, whereas it is more likely to replace the tasks of telemarketers. In the average advanced economy, occupations of the first kind account for 27\% of employment and occupations of the second kind account for 33\%.} At the same time, sellers of production technologies often have large and growing market power.\footnote{For example, among the sellers of large language models, the three largest received an estimated 95\% of U.S.\ enterprise spending on LLM APIs in 2026, up from 88\% in 2025 \citep{menlo2026}. Likewise, the competition authority of the United Kingdom concluded in 2025 that Microsoft ``has significant market power in relation to several software products,'' and that the two largest providers of cloud computing, Microsoft and Amazon Web Services, each ``hold significant unilateral market power in the cloud services markets'' and ``earn returns above the cost of their capital over a sustained period'' \citep{cma2025}.} With market power, technology sellers are able to charge markups, or even to engage in second-degree price discrimination. As a result, the adoption of the technology differs across firms and could be distorted. The allocation of the technology across firms in turn affects firms' demand for their other production inputs, and hence the prices of these inputs.

In this paper, we study how a monopolistic technology seller maximizes revenue from selling firms access to a production technology, and how the seller's market power affects outcomes in other input markets. Firms differ in their intrinsic productivity, and they produce the same output using the same set of inputs (e.g., labor). The input markets are competitive, each with a given supply curve, and the input prices are determined by market clearing. Although the seller does not control the prices in the competitive input markets directly, it can influence firms' input demands by allocating the technology differently, and hence the market-clearing input prices, which in turn affect each firm's willingness to pay for the technology. 

\paragraph{Artificial Scarcity}
Our main results characterize an optimal mechanism for the technology seller. In this mechanism, the seller sells the technology using a randomized posted price with at most $n+1$ prices, where $n$ is the number of inputs of production. This mechanism exhibits a feature that we call \textbf{\textit{artificial scarcity}}, where the seller uses its market power to restrict access to the technology, even though it would be efficient to deploy the technology more widely. Such artificial scarcity takes two forms, \textbf{\textit{exclusion}} and \textbf{\textit{rationing}}, and the two forms arise for different reasons.

Exclusion is the familiar distortion of monopoly pricing. When firms differ in their willingness to pay for the technology, the seller would typically charge a markup and set prices above marginal cost in order to extract more from those with higher willingness to pay. The seller thus gives up its sales to some low-value firms, but it still serves every firm that is willing to pay its price. This distortion would arise even if input prices were fixed (i.e., if the supply of every input were perfectly elastic).

Rationing, on the other hand, means that the seller does not give some firms that are willing to pay its price full access to the technology. If the supply of every input were perfectly elastic so that input prices are fixed, rationing would never be profitable, since turning away a firm that is willing to pay the price would only lose a sale. Rationing can be profitable because the allocation of the technology changes input prices through firms' demands in the input markets, and input prices in turn affect every firm's willingness to pay. When more firms have access to the technology, its complements would become more expensive and its substitutes would become cheaper, and in both cases firms would be willing to pay less for the technology. Granting access to the technology therefore costs the seller \emph{indirectly} through the competitive input markets, even if providing the technology is costless. Unlike exclusion, rationing is not driven by differences among firms. Even when all firms are identical, and are thus willing to pay the same price at given input prices, the seller may serve only some of them. In particular, rationing cannot be achieved by a single posted price, and randomization must be involved, as a posted price would serve every firm that is willing to pay it.

Under an optimal mechanism, both forms of artificial scarcity are typically present. Indeed, the monopoly distortion on the \emph{extensive} margin creates exclusion, just as in \citet{myerson1981}. At the same time, the seller also distorts on the \emph{intensive} margin as in \citet{mussarosen1978}, even though firms only have unit demand and there is no cost of providing the technology. In fact, the seller may create artificial scarcity even when neither the differences among firms nor the response of input prices alone would lead it to do so. 

\paragraph{Economic Implications}
The seller's market power has several implications for the rest of the economy, particularly through artificial scarcity. First, the seller's market power attenuates the effects of the technology on the labor market. A common view is that a technology that substitutes for labor lowers wages and employment, and that a technology that complements labor raises them \citep[see, for example,][]{zeira1998,acemoglurestrepo2018,acemoglurestrepo2019}. This view describes a competitive market for the technology, in which every firm would have access to the technology. We show that, with market power, the technology would move wages and employment in the same direction as in a competitive market, but by less in general, since artificial scarcity restricts access to the technology. In other words, relative to a competitive market for the technology, artificial scarcity creates a \emph{markdown} on the wage of the workers whose labor the technology complements and a \emph{markup} on the wage of the workers whom the technology would replace, even though firms take wages as given and the seller does not hire any workers. 

Second, the markdown and the markup change the effects of a minimum wage. If the market for the technology were competitive, a minimum wage would have its familiar effects: a minimum wage below the market wage would change nothing, and a minimum wage above the market wage would typically increase unemployment. When the seller has market power, however, these effects can reverse. Suppose that the technology complements labor, so that the seller restricts access to the technology in order to keep the wage low, and the wage is marked down. We show that a minimum wage above the prevailing wage can then raise employment, since it removes the seller's reason to keep the wage low. This is reminiscent of the effect of a minimum wage under monopsony as in \citet{robinson1933} and \citet{stigler1946}. Suppose instead that the technology substitutes for labor, so that the seller restricts access to the technology in order to keep the wage high, and the wage is marked up. The opposite then holds: we show that a minimum wage below the prevailing wage can then lower the wage, employment, and worker surplus. Indeed, such a minimum wage limits how far the wage would decrease, and the seller would therefore allow the technology to replace more labor.

Third, the seller's market power can reverse the effects of an improvement of the technology. Consider an improvement that allows the technology to replace more workers at each firm, which we call an \emph{input-displacing} improvement.\footnote{This term, and the term \emph{input-reinstating} below, follow the displacement effect of automation and the reinstatement effect of new tasks in \citet{acemoglurestrepo2019}. Using U.S.\ data from 1940 to 2018, \citet{autorchinsalomonsseegmiller2024} find that ``automation is labor-displacing and augmentation is labor-reinstating,'' and they estimate that roughly 60\% of employment in 2018 was in job titles added since 1940.} If the market for the technology were competitive, the improvement would lower the wage and employment, and it would raise total surplus. With market power, however, the seller would also change the allocation of the technology in response. Indeed, for each worker that the technology replaces, the seller collects the wage that the firm saves, and this wage is lower when the technology replaces more workers in total. The seller also collects each firm's other benefits from the technology, and these benefits are smaller per worker replaced after the improvement, since each firm then replaces more workers. Replacing a worker thus pays the seller less, and the seller would let the technology replace fewer workers in total. In \cref{sec:improvement}, we identify conditions under which the effects of technology improvement can be reversed once the seller rations access to the technology: the seller serves fewer firms, the wage and employment increase, and the seller's revenue and total surplus decrease. The same reversal arises for an \emph{input-reinstating} improvement, which allows the technology to employ more workers in new tasks at each firm, except that the wage and employment then decrease.

Finally, the entry of firms can make artificial scarcity more severe. If the supply of every input were perfectly elastic, a larger number of low-value firms would make serving them more attractive to the seller, since the revenue from low-value firms would grow with their number, whereas the revenue that the seller gives up from high-value firms in order to serve them would not. We show that this conclusion can be reversed when input prices respond in their competitive markets. Suppose that the technology complements labor. Entrants would hire workers whether or not they have access to the technology, which raises the demand for labor and hence the wage, and in turn lowers what every firm is willing to pay for the technology. As a result, as low-value firms enter, the seller may serve fewer of them, and fewer firms in total.

\paragraph{Policy Implications}
Taken together, our results show that the effects of a production technology on the labor market depend on the market power of its seller. For competition policy, this means that policies that limit this market power also affect the labor market. Such policies are typically thought of as beneficial for the other participants in the market, and as harmful only for the seller. This is not necessarily the case for workers when the seller sells a production technology. For example, consider the current debate on open-weight models, which their developers make freely available for anyone to download and modify.\footnote{For example, the AI Action Plan of the U.S.\ government states that open-source and open-weight models ``have unique value for innovation because startups can use them flexibly without being dependent on a closed model provider,'' and that ``the Federal government should create a supportive environment for open models'' \citep{whitehouse2025}. In July 2026, when the U.S.\ government was reported to be considering restrictions on Chinese open-weight models, a group of technology companies that included Nvidia, Microsoft, and Meta called for ``avoiding premature restrictions on open models that stifle competition or drive innovation overseas'' \citep{bellan2026}.} An open-weight model that matches the seller's model gives every firm access to the technology, as in a competitive market, and artificial scarcity disappears. If the technology substitutes for labor, the firms that the seller would leave without the technology then replace their workers, which lowers the demand for labor, and hence the wage and employment. Open-weight models could therefore hurt the workers whom the technology replaces, whereas they would benefit the workers whose labor the technology complements. Moreover, these effects on workers can become larger as the technology improves.

For labor-market policy, a minimum wage can raise employment when the technology complements labor, but it can lower the wage and employment when the technology substitutes for labor. For innovation and entry policy, a better technology or a larger number of firms does not by itself reduce artificial scarcity, and it can make it more severe.

\paragraph{Outline}
The rest of the paper is organized as follows. \cref{sec:model} presents the model. \cref{sec:mechanism-scarcity} characterizes a revenue-maximizing mechanism and introduces artificial scarcity. \cref{sec:implications} studies the economic implications of the seller's market power through artificial scarcity: the effects of the technology (\cref{sec:market-power}), of a minimum wage (\cref{sec:minimum-wage}), of an improvement of the technology (\cref{sec:improvement}), and of the entry of firms (\cref{sec:entry}). \cref{sec:conclusion} concludes. Proofs are in the main appendix, and the online appendix verifies the examples and contains the extensions that the text mentions.

\paragraph{Related Literature}
This paper is related to several strands of literature. First, it is related to the literature on mechanism design in which the allocation changes prices in markets that the designer does not control. \citet{kang2023} studies the public provision of a good that is also supplied privately, where the price of a scarce input responds to the public allocation. The welfare-maximizing mechanism may ration, and it uses at most two prices. \citet{kangmuir2022} study contracts for upstream distribution services when the downstream price of a final good is endogenous, and their contract may restrict upstream quantities in order to raise that price. \citet{dworczak2020} studies mechanisms that affect an aftermarket through the information that they disclose. In our model, the prices are those of other production inputs. These prices affect firms' profits both with and without the technology, and the technology may complement some inputs and substitute for others.

Second, this paper is related to the literature on selling and contracting with externalities, since a firm's willingness to pay for the technology depends on which other firms have access to the technology. In \citet{jehielmoldovanustacchetti1996,jehielmoldovanustacchetti1999} and \citet{segal1999}, a seller or a principal faces finitely many agents whose payoffs depend on what the others receive \citep[see also][]{bernsteinwinter2012}. More recent papers study a large population of agents who contribute to an aggregate externality \citep{kang2020,paistrack2022,ostrizeksartori2023,akbarpourbudishdworczakkominers2024}. \citet{dworczakreuterkominerslee2025} study the sale of membership when an agent's value depends on who else is a member. They show that the optimal mechanism has finitely many tiers, which differ in price and in the level of access, and that the number of tiers increases with the complexity of the externalities. \citet{malladiskreta2024} study revenue-maximizing mechanisms with such externalities when the seller can also screen with ordeals. In the licensing literature that follows \citet{arrow1962}, licensees compete in a product market, and the licensor may limit their number \citep{katzshapiro1986,kamientauman1986}. In our model, firms interact only through the prices of the inputs that they buy in competitive markets. As a result, restricting access to the technology raises firms' willingness to pay whether the technology complements or substitutes for an input. Moreover, the effects of this restriction reach workers and other input suppliers, who are not parties to the contract.

Third, this paper is related to the literature on monopoly pricing and rationing. With a single good and fixed values, a posted price is optimal, and the seller gains nothing from randomizing \citep{myerson1981,rileyzeckhauser1983}. Randomization can become optimal when revenue is not concave in the quantity sold \citep{bulowroberts1989,loertschermuir2022}. Likewise, a monopsonist whose cost of hiring is not convex may pay dispersed wages and leave some workers involuntarily unemployed \citep{loertschermuir2022wage}. Randomization can also become optimal when buyers can withhold evidence about their values, since a buyer with evidence can then mimic a buyer without it \citep{vaidya2023}. It can also become optimal when a designer values redistribution \citep{dworczakkominersakbarpour2021,akbarpourdworczakkominers2024}. In our model, rationing has a different source. Serving a firm changes input prices, and hence what every other firm is willing to pay. As a result, the seller may ration firms even when they are identical, and it may ration the firms with the highest willingness to pay. In terms of methods, our bound on the number of posted prices is based on the extreme points of moment sets \citep{winkler1988}. Related extreme-point arguments give the number of membership tiers in \citet{dworczakreuterkominerslee2025} and the number of posteriors in constrained information design \citep{dovalskreta2024}.

In addition, this paper is related to the literature on market power in input markets. A monopsonist limits its own hiring in order to lower the wage, and a minimum wage can therefore raise employment \citep{robinson1933,stigler1946,manning2003,loertschermuir2022wage}. The seller in our model has a similar incentive, even though it does not hire any workers. When the technology complements labor, the seller limits employment by limiting access to the technology, and a minimum wage can raise employment. In the literature on input monopoly with variable proportions, an input monopolist gains from controlling the input mix of downstream firms \citep{vernongraham1971,warrenboulton1974}. In our model, the seller leaves firms' input choices undistorted conditional on access to the technology, and it influences input demands only through the allocation of the technology.

Moreover, this paper is related to the large literature on how automation and AI change labor demand, growth, and the distribution of income \citep{zeira1998,aghionjonesjones2017,acemoglurestrepo2018,acemoglurestrepo2019,korinekstiglitz2019,acemoglu2025}. In most of this literature, a firm uses a technology whenever doing so is profitable at the prevailing factor prices. In contrast, we take the technology as given and study how a seller with market power decides which firms may use it. Several recent papers consider market power in the market for AI models. \citet{korinekvipra2025} describe the economies of scale and scope that may concentrate this market. \citet{atheyscottmorton2025} study a monopolist whose fees are such that every firm adopts AI, so that its market power lowers real wages through higher consumer prices and through fees that leave the country. \citet{jacksonkanik2026} study a monopolist that produces AI with labor, and they find that, relative to competition, the wage of substitutable workers decreases by less and the wage of complementary workers increases by less. In these papers, the seller only posts a price, whereas our seller may also ration access to the technology. In the meantime, we do not consider general equilibrium effects through the output market, and our comparisons of wages hold consumer prices fixed.

Finally, a recent literature studies how a seller with market power sells the technologies that motivate this paper. \citet{bergemanndeb2025} and \citet{bergemannwang2025} study a monopolist that sells cloud computing services to a buyer who is privately informed about its future demand, and both extend the sequential screening model of \citet{courtyli2000}. \citet{bergemannbonattismolin2026} study a provider of large language models that sells menus of token budgets to users who differ in their valuations across tasks. In these papers, the seller's preferred contract is a committed spend contract or a two-part tariff, and its form reflects the buyer's private information about its own demand. What a buyer is willing to pay does not depend on what other buyers receive. In our model, what a firm is willing to pay depends on which other firms have access to the technology, since the technology changes input prices.

\section{Model}
\label{sec:model}
A seller sells access to a production technology. Its customers are firms that face perfectly elastic demand for their output, at a price normalized to one, and buy inputs in competitive markets.\footnote{We therefore do not consider general equilibrium effects through the output market. In particular, the prices that consumers pay for firms' output are fixed, whereas market power in the market for the technology may also raise these prices \citep{atheyscottmorton2025}.} Each firm takes input prices as given. The seller anticipates how the access to the technology that it grants changes the input prices, and its customers' willingness to pay given the input prices. 

\paragraph{Firms and Production}
The seller faces a mass of firms, which we normalize to one.\footnote{\label{fn:unit-mass}This normalization is without loss. Indeed, when the mass of firms and the supply of every input are divided by the mass of firms, the economy has a unit mass of firms, and it has the same feasible mechanisms and the same monopoly optima. Only \cref{sec:entry}, which studies the entry of firms, keeps the mass of firms explicit.}
Each firm has a type $\theta\in\Theta$, where $\Theta\subset\RR$ is compact, and types are distributed according to $F$, whose support is $\Theta$. We suppose that either $\Theta$ is finite, or $\Theta$ is an interval and $F$ has a continuous and positive density $f$. A firm either has access to the technology ($t=1$) or does not ($t=0$). A firm of type $\theta$ with access status $t$ produces output $\Psi_t(\theta,\inputs) \geq 0$ from a bundle $\inputs \in \Rplus$ of $n\geq 1$ inputs. We call firms \term{identical} when $\Theta$ consists of a single type. We maintain the following regularity condition throughout.

\begin{assumption}[Production]\label{ass:production}
For each $t\in\{0,1\}$, the production function
$\Psi_t:\Theta\times\Rplus\to\RR_+$ is continuous,
concave and nondecreasing in $\inputs$, with $\Psi_1 \geq \Psi_0$ pointwise, and satisfies
\[
\lim_{b\to\infty}\sup_{\substack{\theta,t\\\|\inputs\|_1\ge b}}
\frac{\Psi_t(\theta,\inputs)}{\|\inputs\|_1}=0.
\]
Moreover, for every $\theta\in\Theta$ and every strictly positive vector of input prices $\prices\in\Rpp$, the function $\inputs\mapsto\Psi_t(\theta,\inputs)-\prices\cdot\inputs$ has a unique maximizer on $\Rplus$.
\end{assumption}
The limit condition requires output to grow more slowly than input use, uniformly across firms, so that firms' input choices are bounded.

Except for the technology market, all other input markets are competitive. Each input market $j \in \{1,\ldots,n\}$ has a continuously differentiable \term{inverse supply curve} $W_j:\RR_+ \to \RR_{++}$, which specifies the price $W_j(x_j)$ at which the quantity $x_j \geq 0$ of input $j$ is supplied in that market. Either $W_j$ is constant, in which case we say that the supply of input $j$ is \term{perfectly elastic} at this price, or $W_j'(x_j)>0$ for all $x_j\ge0$, in which case we denote by $S_j:=W_j^{-1}$ the supply of input $j$. For a vector $\inputs=(x_j)_{j=1}^n \in \Rplus$ of quantities of the $n$ inputs, denote by $\invsupply(\inputs)=(W_j(x_j))_{j=1}^n \in \Rpp$ the input prices at which these quantities are supplied.

\paragraph{The Value of Technology Access}
A firm's value of technology access is determined by the additional profit it can make given access. Specifically,  given access status $t\in\{0,1\}$ and a strictly positive input-price vector $\prices \in \Rpp$, a type-$\theta$ firm chooses inputs $\inputs \in \Rplus$ to maximize profit:
\[
u_t(\theta,\prices)=\max_{\inputs\in \mathbb{R}_+^n}\{\Psi_t(\theta,\inputs)-\prices\cdot\inputs\}.
\]
Denote by $\xstar{t}(\theta,\prices)$ the optimal input choice by type $\theta$ at price vector $\prices$. Define the \term{value of technology access} as
\[
v(\theta,\prices):=u_1(\theta,\prices)-u_0(\theta,\prices).
\]
Namely, the value of technology access for type $\theta$ at price $\prices$ is the difference in optimal profits with and without access to the technology. We suppose throughout that $v(\theta,\prices)$ is strictly increasing in $\theta$ for all $\prices\in\Rpp$.\footnote{This is the case whenever $\Psi_1(\theta',\inputs)-\Psi_1(\theta,\inputs)>\Psi_0(\theta',\inputs')-\Psi_0(\theta,\inputs')$ for all types $\theta<\theta'$ and all input bundles $\inputs$ and $\inputs'$, that is, whenever a higher type raises output by more with access to the technology than without, whatever the inputs. In particular, it is the case when $\Psi_0$ does not depend on $\theta$ and $\Psi_1$ is strictly increasing in $\theta$, and when $\Psi_t(\theta,\inputs)=a_t(\theta)+\psi_t(\inputs)$ with $a_1-a_0$ strictly increasing.} In other words, firms with higher types have higher values of technology access, whatever the input prices. When $\Theta$ is an interval, we also suppose that $v(\theta,\prices)$ is continuously differentiable in $\theta$ for all $\prices\in\Rpp$.\footnote{For example, this is the case when, for each $t\in\{0,1\}$, $\Psi_t$ is differentiable in $\theta$ and $\partial\Psi_t/\partial\theta$ is continuous in $(\theta,\inputs)$. Indeed, by the envelope theorem, $\partial u_t(\theta,\prices)/\partial\theta$ then equals $\partial\Psi_t(\theta,\inputs)/\partial\theta$ at the firm's input choice $\inputs=\xstar{t}(\theta,\prices)$, and this input choice is continuous in $\theta$.}

\paragraph{Virtual Values}
We describe the seller's choice in terms of the virtual values of firms. We denote by $\varphi(\theta,\prices)$ the \term{virtual value} of type $\theta$ at the input prices $\prices$, and by $\bar\varphi(\theta,\prices)$ its \term{ironed virtual value} \citep{myerson1981}. When $\Theta$ is an interval, the virtual value is
\[
\varphi(\theta,\prices)=v(\theta,\prices)-\frac{1-F(\theta)}{f(\theta)}\,\frac{\partial v(\theta,\prices)}{\partial\theta}.
\]
When $\Theta$ is finite, we write $\Theta=\{\theta_1,\dots,\theta_K\}$ with $\theta_1<\dots<\theta_K$ and denote by $f_k$ the share of firms of type $\theta_k$. The virtual value is then
\[
\varphi(\theta_k,\prices)=v(\theta_k,\prices)-\frac{1-F(\theta_k)}{f_k}\,\bigl[v(\theta_{k+1},\prices)-v(\theta_k,\prices)\bigr]
\]
for all $k\in\{1,\dots,K\}$, where the second term is zero when $k=K$ \citep[see, for example,][]{bergemannpesendorfer2007}.
The ironed virtual value is nondecreasing in $\theta$ and agrees almost everywhere with $\varphi(\theta,\prices)$ when the latter is nondecreasing in $\theta$, as it always is with two types. When firms are identical, both equal the value of technology access. We denote by $\theta^{\rm e}(\prices)$ the infimum of the types $\theta$ such that $\bar\varphi(\theta,\prices)\ge0$.

\paragraph{Mechanism and Seller's Problem}
A mechanism consists of a set of messages, an \term{access rule} that assigns a probability of access to the technology for each reported message, and a \term{transfer rule} that specifies the transfer a firm pays for each reported message. Each firm chooses a message to report. Access is granted and transfers are paid according to the reports. Firms then make their production choices, taking the prices of the other inputs as given. Consequently, a mechanism induces specific input demands at each given input price. The equilibrium input prices are then determined by market clearing. 

By the revelation principle, it is without loss of generality to restrict attention to direct mechanisms in which firms report their types truthfully. A direct mechanism is a tuple $(q,p,\prices)$, where $q:\Theta\to [0,1]$ is the access rule that assigns to each reported type the probability of granting access to the technology, $p:\Theta \to \RR$ is the transfer rule, and $\prices \in \Rpp$ is the vector of designated input prices.  Given a mechanism $(q,p,\prices)$, each firm reports a type $\theta'$ and receives the technology with probability $q(\theta') \in [0,1]$ and pays $p(\theta') \in \RR$, and then chooses $\inputs \in \Rplus$ to maximize profit given the realized technology access and the designated input prices $\prices$. The \term{aggregate input demand} under a mechanism $(q,p,\prices)$ is then
\[
\bm{D}(q,\prices):=\int_\Theta [(1-q(\theta))\xstar{0}(\theta,\prices)+q(\theta)\xstar{1}(\theta,\prices)]F(\dd\theta).
\]

We say that a mechanism $(q,p,\prices)$ is \term{incentive compatible} if 
\[
q(\theta)v(\theta,\prices)-p(\theta) \ge q(\theta')v(\theta,\prices)-p(\theta')
\tag{IC}\label{eq:IC}
\]
for all $\theta,\theta'$; is \term{individually rational} if 
\[
q(\theta)v(\theta,\prices)-p(\theta) \geq 0\tag{IR}\label{eq:IR}
\]
for all $\theta$; and satisfies \term{market clearing} if 
\[
\prices=\invsupply(\bm{D}(q,\prices)). \tag{MC}\label{eq:market-clearing}
\]
Namely, the designated input prices $\prices$ are the prices at which the quantities that firms demand under the mechanism are supplied. Together, a mechanism is \term{feasible} if it is incentive compatible, individually rational, and satisfies market clearing.

\begin{lemma}[Market-clearing input prices]\label{lem:input-prices}
For every access rule $q$, there is a unique vector of input prices $\prices\in\Rpp$ such that $\prices=\invsupply(\bm{D}(q,\prices))$.
\end{lemma}

The proof of \cref{lem:input-prices} is in \cref{app:proof-input-prices}. We denote this vector by $\prices(q)$. A mechanism $(q,p,\prices)$ therefore satisfies market clearing if and only if $\prices=\prices(q)$. In particular, a feasible mechanism exists, since the mechanism $(q,p,\prices(q))$ with $q\equiv0$ and $p\equiv0$ is feasible. 

The seller chooses a feasible mechanism $(q,p,\prices)$ to maximize revenue:
\begin{equation*}
\max_{q,p,\prices}\int_\Theta p(\theta)F(\dd\theta)
\quad\text{subject to \eqref{eq:IC}, \eqref{eq:IR}, and \eqref{eq:market-clearing}.}
\end{equation*}

We maintain two more conditions throughout. First, for every access rule $q$ under which a positive share of firms has access to the technology, aggregate input demand $\bm D(q,\cdot)$ is differentiable at the market-clearing input prices $\prices(q)$. Second, some feasible mechanism has positive revenue.\footnote{For example, the first condition holds when each $\Psi_t(\theta,\cdot)$ is twice continuously differentiable on $\Rpp$ with a negative definite Hessian that is jointly continuous in $(\theta,\inputs)$, and $\|\nabla_{\inputs}\Psi_t(\theta,\inputs)\|\to\infty$ as $\inputs$ approaches the boundary of $\Rplus$. Every firm then uses every input at all input prices, and its input demands are continuously differentiable by the implicit function theorem. By compactness the inverse Hessians at the chosen bundles are locally bounded uniformly over types, and hence we can differentiate under the integral. The second condition holds when $\Psi_1>\Psi_0$, since every firm's value of technology access is then positive.}

\paragraph{Surplus}
Interpreting the inverse supply curve as the marginal costs of suppliers of the input market, we define the total cost of supplying $x_j \geq 0$ units of inputs in input market $j$ as
\[
C_j(x_j):=\int_0^{x_j}W_j(z)\,\dd z.
\]
Denote by $C(\inputs):=\sum_{j=1}^n C_j(x_j)$ the aggregated cost across all input markets at input quantities $\inputs$. Under a feasible mechanism $(q,p,\prices)$, the \term{total surplus} is thus given by
\[
\TS(q,p,\prices):=\int_{\Theta} [(1-q(\theta))\Psi_0(\theta,\xstar{0}(\theta,\prices))+q(\theta)\Psi_1(\theta,\xstar{1}(\theta,\prices))]F(\dd\theta)-C(\bm{D}(q,\prices))\,.
\]
Meanwhile, the \term{supplier surplus} under a feasible mechanism $(q,p,\prices)$ of input $j$ is what its suppliers are paid less their cost, which is given by
\begin{equation*}
\Ss_j(q,p,\prices):=w_jD_j(q,\prices)-C_j(D_j(q,\prices)),
\end{equation*}
where $D_j(q,\prices)$ is the $j$-th coordinate of $\bm{D}(q,\prices)$. Denote by $\Ss(q,p,\prices):=\sum_j \Ss_j(q,p,\prices)$ the aggregate supplier surplus across all input markets. 

\section{Optimal Mechanism and Artificial Scarcity}
\label{sec:mechanism-scarcity}
In this section, we characterize an optimal mechanism for the seller, and we show how it can create artificial scarcity. We first show that an optimal mechanism is a mixture of posted prices (\cref{sec:mechanism}), and then we show that the optimal mechanism typically exhibits artificial scarcity, both in the form of exclusion and in the form of rationing (\cref{sec:scarcity}).

\subsection{The Optimal Mechanism}
\label{sec:mechanism}
A \emph{monopoly optimum} is a feasible mechanism $(\alloc^*,\payment^*,\prices^*)$ that maximizes the seller's revenue. A \emph{posted price} is a price $r\in[0,\infty]$. Given input prices $\prices\in\Rpp$, a firm buys access to the technology and pays $r$ if its value $v(\ftype,\prices)$ is at least $r$, and it does not buy otherwise. Thus, a posted price serves every firm that is willing to pay it. We refer to the posted price $r=\infty$ as \emph{no sale}: no firm buys, and transfers are zero.

A \emph{mixture} of the posted prices $r_1,\dots,r_J$, with weights $\lambda_1,\dots,\lambda_J>0$ that sum to one, assigns the price $r_k$ to each firm with probability $\lambda_k$, independently of the firm's type. Given input prices $\prices$, a firm buys access to the technology whenever it is assigned a price that does not exceed its value, and its access probability and expected transfer are therefore
\begin{equation}\label{eq:mixture}
\alloc(\ftype)=\sum_{k=1}^{J}\lambda_k\,\indicator\{v(\ftype,\prices)\ge r_k\},\qquad \payment(\ftype)=\sum_{k=1}^{J}\lambda_k\,r_k\,\indicator\{v(\ftype,\prices)\ge r_k\}.
\end{equation}
We say that a mechanism $(\alloc,\payment,\prices)$ \emph{is a mixture of posted prices} if it is feasible and its access rule $\alloc$ and its transfer rule $\payment$ take the form of \eqref{eq:mixture} at input prices $\prices$.

\begin{theorem}[Optimal mechanism]\label{thm:mechanism}
There exists a monopoly optimum $(\alloc^*,\payment^*,\prices^*)$ that is a mixture of at most $n+1$ posted prices.
\end{theorem}

The proof of \cref{thm:mechanism} is in \cref{app:proof-mechanism}. Below, we describe the intuition for the proof. Suppose first that the input prices are fixed, that is, the supply of every input is perfectly elastic. Then, the seller's problem is a standard linear screening problem as in \citet{myerson1981} and \citet{rileyzeckhauser1983}. As a result, randomization would not be profitable, and a single posted price is optimal. When the supply of inputs is not perfectly elastic, however, the seller can also influence the input prices through the allocation of the technology, which in turn affects firms' willingness to pay for access to the technology. The seller may therefore want to leave some firms that would pay its price without full access to the technology, so that the firms that are served are willing to pay more. To see why at most $n+1$ posted prices are needed, fix a monopoly optimum, and consider the problem of maximizing revenue among the mechanisms under which firms demand the same amount of each input as under this optimum. Since the input demands are unchanged, the input prices are unchanged as well. Thus, the monopoly optimum solves this problem, and every solution of this problem is a monopoly optimum. Moreover, this problem is the linear screening problem at fixed input prices with $n$ additional linear constraints, one for each input, and such a problem has a solution that puts positive weights on at most $n+1$ posted prices. The bound cannot be improved, since for every $n$, there is an economy in which no monopoly optimum is a mixture of fewer than $n+1$ posted prices (see \cref{prop:tight-bound}).

\begin{corollary}[One input]\label{cor:one-input}
When $n=1$, there exists a monopoly optimum that is a mixture of at most two posted prices.
\end{corollary}

When $n=1$, the optimal mechanism given by \cref{cor:one-input} is a mixture that puts weight $\lambda\in(0,1]$ on a price $r_1$ and weight $1-\lambda$ on a higher price $r_2\le\infty$. Write
$v=v(\theta,\prices^*)$ for a firm's value at the optimal input prices.
The access probability and expected transfer are
\begin{equation*}
(q^*(\theta),p^*(\theta))=
\begin{cases}
(0,0),&v<r_1,\\
(\lambda,\lambda r_1),&r_1\le v<r_2,\\
(1,\lambda r_1+(1-\lambda)r_2),&v\ge r_2.
\end{cases}
\end{equation*}
If $\lambda=1$, the mechanism is a single posted price. If $r_2=\infty$, the second price is no sale: every firm with a value of at least $r_1$ has access to the technology with the same probability $\lambda<1$ and pays $r_1$ when it does. If both prices are finite, the mixture is equivalent to a menu with two tiers: firms with values in $[r_1,r_2)$ choose a basic tier with uncertain access to the technology, and firms with values of at least $r_2$ choose a premium tier with certain access to the technology at a larger transfer. \cref{rem:menu} gives the corresponding menu for any number of posted prices.

The next example shows that randomization is generally necessary for optimality, even with one competitive input.

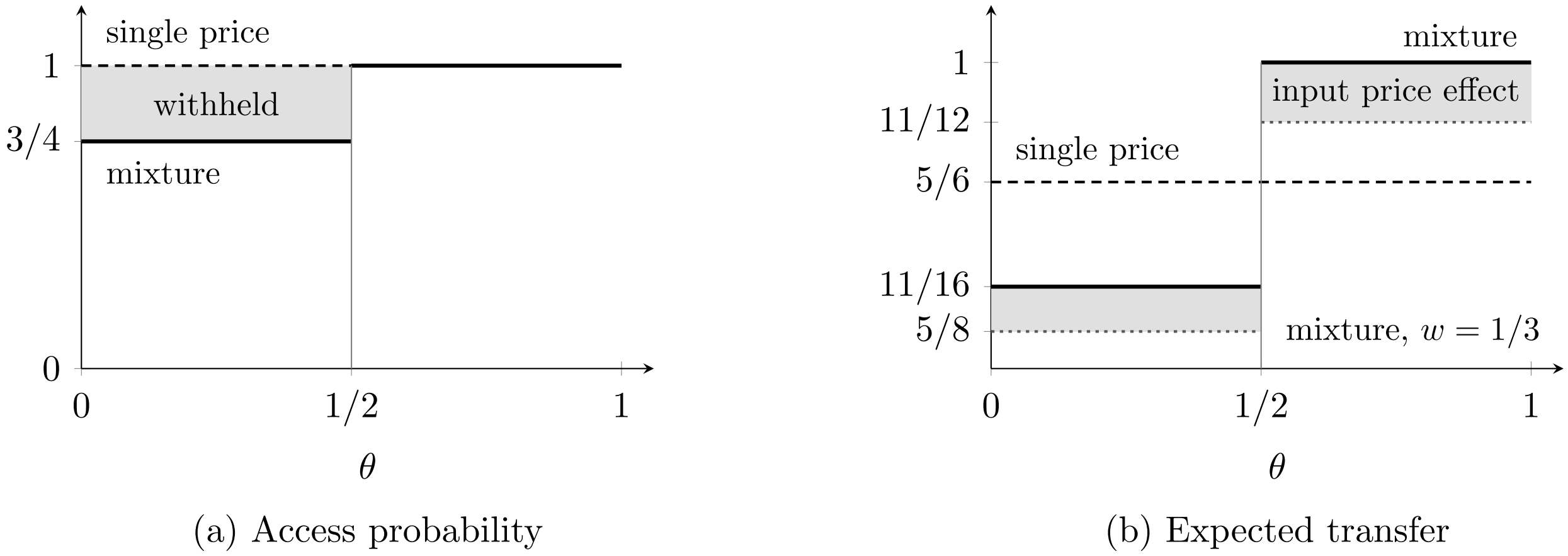
\begin{figure}[htbp]
\centering
\begin{tikzpicture}
\begin{axis}[
width=.46\textwidth,height=5.4cm,
xmin=0,xmax=1.06,ymin=0,ymax=1.2,
xlabel={$\theta$},panel caption below,title={\small\strut (a) Access probability},
xtick={0,.5,1},xticklabels={$0$,$1/2$,$1$},
ytick={0,.75,1},yticklabels={$0$,$3/4$,$1$},
axis lines=left,tick label style={font=\small},label style={font=\small},
xticklabel style={text height=1.6ex},
clip=false]
\fill[black!12] (axis cs:0,.75) rectangle (axis cs:.5,1);
\addplot[black,thick,densely dashed] coordinates {(0,1)(1,1)};
\addplot[black,very thick] coordinates {(0,.75)(.5,.75)};
\addplot[black,very thick] coordinates {(.5,1)(1,1)};
\addplot[gray,thin] coordinates {(.5,0)(.5,1)};
\node[font=\footnotesize,anchor=south west] at (axis cs:.02,1.01) {single price};
\node[font=\footnotesize,anchor=north west] at (axis cs:.02,.73) {mixture};
\node[font=\footnotesize] at (axis cs:.25,.875) {withheld};
\end{axis}
\end{tikzpicture}
\hfill
\begin{tikzpicture}
\begin{axis}[
width=.46\textwidth,height=5.4cm,
xmin=0,xmax=1.06,ymin=.5733,ymax=1.08,
xlabel={$\theta$},panel caption below,title={\small\strut (b) Expected transfer},
xtick={0,.5,1},xticklabels={$0$,$1/2$,$1$},
ytick={.625,.6875,.83333,.91667,1},
yticklabels={$5/8$,$11/16$,$5/6$,$11/12$,$1$},
axis lines=left,tick label style={font=\small},label style={font=\small},
xticklabel style={text height=1.6ex},
clip=false]
\fill[black!12] (axis cs:0,.625) rectangle (axis cs:.5,.6875);
\fill[black!12] (axis cs:.5,.91667) rectangle (axis cs:1,1);
\addplot[black,thick,densely dashed] coordinates {(0,.83333)(1,.83333)};
\addplot[black!65,thick,dash pattern=on 1pt off 1.6pt] coordinates {(0,.625)(.5,.625)};
\addplot[black!65,thick,dash pattern=on 1pt off 1.6pt] coordinates {(.5,.91667)(1,.91667)};
\addplot[black,very thick] coordinates {(0,.6875)(.5,.6875)};
\addplot[black,very thick] coordinates {(.5,1)(1,1)};
\addplot[gray,thin] coordinates {(.5,.5733)(.5,1)};
\node[font=\footnotesize,anchor=south west] at (axis cs:.02,.8367) {single price};
\node[font=\footnotesize,anchor=south east] at (axis cs:1,1.0033) {mixture};
\node[font=\footnotesize,anchor=west] at (axis cs:.52,.625) {mixture, $w=1/3$};
\node[font=\footnotesize] at (axis cs:.75,.9583) {input price effect};
\end{axis}
\end{tikzpicture}
\caption{Access to the technology and transfers in \cref{ex:tiers}.}
\label{fig:tiers}
\fignote{The dashed lines are the best single posted price, and the solid lines are the mixture. In panel (a), the shaded area is the access to the technology that the mixture withholds. In panel (b), the dotted lines are the expected transfers for the same access rule at the input price $1/3$, and the shaded areas are what the higher input price adds.}
\end{figure}

\begin{example}[Posted price is suboptimal]\label{ex:tiers}
Suppose that $n=1$, that $\theta$ is uniformly distributed on $[0,1]$, and that the inverse supply of the input is $W(x)=(1+4x)/5$. The production functions are
\[
\Psi_0(\theta,x)=
\begin{cases}
5x-2x^2,&0\le x\le5/4,\\
25/8,&x\ge5/4,
\end{cases}
\qquad\text{and}\qquad
\Psi_1(\theta,x)=\frac12+\frac43\theta^2+\Psi_0(\theta,x+1).
\]
At any input price $w\le1$, a firm without access to the technology uses $(5-w)/4$ units of the input and a firm with the technology uses one unit less, and hence the value of technology access is $v(\theta,w)=1/2+4\theta^2/3+w$. When a share $Q$ of firms has the technology, the equilibrium input price is $1-2Q/3$, and hence every firm's value of technology access decreases as more firms have the technology.

A single posted price under which a share $Q$ of firms buys earns $Q\,v(1-Q,1-2Q/3)$, which is increasing in $Q$. The best single posted price is therefore $5/6$, under which every firm buys, the input price is $1/3$, and revenue is $5/6$. Consider instead the mixture that assigns probability $3/4$ to the price $11/12$ and probability $1/4$ to the price $5/4$, which is the monopoly optimum (see \cref{app:tiers-example}). At the input price $5/12$, a firm's value of technology access is $11/12+4\theta^2/3$, and hence firms with $\theta\ge1/2$ buy at either price, whereas firms with $\theta<1/2$ buy only at the lower price. A share $7/8$ of firms then has the technology, the input price is indeed $5/12$, and the seller's revenue is $27/32>5/6$.

The mixture leaves $1/8$ of the firms without the technology, even though each of them would pay the lower price. These firms use more of the input, which raises the input price from $1/3$ to $5/12$ and every firm's value of technology access by $1/12$. At the input price $1/3$, the same access rule would earn only $37/48<5/6$. The mixture is thus profitable precisely because it raises the input price. \cref{fig:tiers} plots each firm's access probability and expected transfer under the two mechanisms.
\end{example}

\subsection{Artificial Scarcity}
\label{sec:scarcity}
In this section, we introduce the two forms of \textbf{\textit{artificial scarcity}}: \emph{exclusion} and \emph{rationing}, and then explore their implications. Specifically, \emph{exclusion} arises when firms are heterogeneous and when the seller charges a markup, just as in standard monopoly pricing. On top of that, \emph{rationing} arises when input supplies are not perfectly elastic, so that the technology changes input prices and thus what every firm is willing to pay. As a result, the seller may not give some firms that are willing to pay its price full access to the technology. 

\subsubsection{Efficient Benchmark}
\label{sec:benchmark}
We begin by establishing the efficient benchmark. By \cref{lem:input-prices}, a mechanism that satisfies \eqref{eq:market-clearing} and has the access rule $q$ has the input prices $\prices(q)$. Total surplus under such a mechanism therefore depends only on its access rule, and we denote it by $\TS(q):=\TS(q,p,\prices(q))$. We refer to the access rule $q\equiv1$ as \emph{universal access}, and we say that a vector of input prices is \emph{attainable} if it equals $\prices(q)$ for some access rule $q$.

\begin{proposition}[Efficient benchmark]\label{prop:benchmark}
Universal access maximizes total surplus. If $q_1\le q_2$ almost everywhere, then $\TS(q_1)\le\TS(q_2)$, with strict inequality if and only if a positive mass of firms has $q_2(\theta)>q_1(\theta)$ and $v(\theta,\prices(q_1))>0$.
\end{proposition}

\cref{prop:benchmark} shows that universal access is efficient, and more generally that wider access to the technology weakly raises total surplus. Indeed, the technology costs nothing to provide, it expands the production possibilities of the firm that receives it, and the payments for inputs are transfers between firms and input suppliers. Moreover, whenever some firms with a positive value of technology access do not have full access, total surplus is strictly lower than under universal access. This is why we refer to such an outcome as \emph{artificial scarcity}.

\subsubsection{Exclusion and Rationing}
\label{sec:rationing}
Next, we explore which firms the seller serves under the optimal mechanism. Serving a firm has two types of costs for the seller. The first is the information rent that serving the firm leaves to the firms with higher values, as in standard monopoly pricing. This is the motive for exclusion. The second is the indirect effect on willingness to pay through the input markets, which is the motive for rationing. 

Rationing depends on how the technology changes firms' input demands. Let $\increments(\theta,\prices):=\xstar{1}(\theta,\prices)-\xstar{0}(\theta,\prices)$ denote the change in a firm's input demands that the technology brings, and let $m_j$ denote its $j$-th coordinate. We say that the technology \emph{complements} input $j$ if $m_j(\theta,\prices)\ge0$ for every $\theta$ and every attainable $\prices$, and that the technology \emph{substitutes for} input $j$ if $m_j(\theta,\prices)\le0$ for every $\theta$ and every attainable $\prices$.\footnote{\label{fn:output-gain}These comparisons concern optimal input choices, which a productive technology alone does not determine. With one input, or when production is additively separable across inputs, the technology complements input $j$ if the output gain $\Psi_1(\theta,\inputs)-\Psi_0(\theta,\inputs)$ is weakly increasing in $x_j$ and substitutes for it if the gain is weakly decreasing in $x_j$ (see \cref{lem:signed-demand}).} We say that it does so \emph{strictly} if, in addition, $m_j(\theta,\prices)\ne0$ for every $\theta$ and every $\prices$ in an open set that contains the attainable price vectors.\footnote{For example, suppose that $n=1$, or that production is additively separable across inputs. Then the technology strictly complements input $j$ if the marginal product of input $j$ is strictly higher with access to the technology than without at every quantity and is unbounded at zero with the technology. It strictly substitutes for input $j$ if this marginal product is strictly lower with the technology than without at every quantity and is unbounded at zero without the technology. The first case includes a technology that makes an input productive that is not productive without it, and the second a technology that does the work of some units of input $j$, as in \cref{sec:improvement}.}

\cref{prop:two-costs} below describes which firms are served under the optimal mechanism given by \cref{thm:mechanism}, as well as how the two motives of exclusion and rationing interact. To state the result, we first define the seller's shadow prices of the inputs. For any nondecreasing access rule $q$ and any input prices $\prices$, let $R(q,\prices)$ denote the highest revenue of a mechanism with the access rule $q$ and the input prices $\prices$ that satisfies \eqref{eq:IC} and \eqref{eq:IR} (see \cref{lem:access-revenue}). If a positive share of firms has access to the technology under $q$, let
\[
\bm M(q):=\Bigl[\bm I-\invsupply'(\bm D)\,\frac{\partial\bm D}{\partial\prices}\Bigr]^{-1}\invsupply'(\bm D)
\qquad\text{and}\qquad
\bm\lambda(q):=-\bm M(q)\,\nabla_{\prices}R,
\]
where $\bm D$, $\partial\bm D/\partial\prices$ and $\nabla_{\prices}R$ are evaluated at the access rule $q$ and the market-clearing input prices $\prices(q)$, and $\invsupply'(\inputs)$ denotes the diagonal matrix whose $j$-th diagonal entry is $W_j'(x_j)$.\footnote{The derivative of $\bm D$ exists by \cref{sec:model} and that of $R$ by \cref{lem:access-revenue}. Every monopoly optimum serves a positive share since it earns positive revenue.} The matrix $\bm M(q)$ is the amount by which the market-clearing input prices move per unit of additional input demand. Hence, the $j$-th coordinate of $\bm\lambda(q)$ is the revenue that the seller loses per unit of demand for input $j$ that the technology adds. We refer to $\bm\lambda(q)$ as the seller's \emph{shadow prices} of the inputs, and to $\bm\lambda(q)\cdot\increments(\theta,\prices(q))$ as the \emph{shadow cost} of serving a firm of type $\theta$. The shadow prices are zero when the supply of every input is perfectly elastic. When $n=1$ and the supply of the input is not perfectly elastic, the shadow price is $\lambda(q)=-[\partial R(q,w)/\partial w]/[S'(w)-\partial D(q,w)/\partial w]$ at the input price $w=w(q)$. Hence, for a given access rule and a given market-clearing input price, the shadow price is further from zero, and the shadow cost of serving every firm is larger in absolute value, when the supply of the input is less elastic at this input price.

For any $\bm\lambda\in\RR^n$, we define the \term{input-adjusted virtual value} of type $\theta$ at the input prices $\prices$ as
\[
\varphi_{\bm\lambda}(\theta,\prices):=\varphi(\theta,\prices)-\bm\lambda\cdot\increments(\theta,\prices),
\]
and we denote by $\bar\varphi_{\bm\lambda}(\theta,\prices)$ the \term{ironed input-adjusted virtual value}. It is constant on each interval of types over which the input-adjusted virtual value is ironed, and we say that the ironing \emph{binds} between two types if both of them belong to one such interval.

\begin{theorem}[Exclusion and rationing]\label{prop:two-costs}
Let $(q,p,\prices)$ be a monopoly optimum, and let $\bm\lambda:=\bm\lambda(q)$. Then, for $F$-almost every $\theta$,
\[
q(\theta)=1\ \text{ if }\ \bar\varphi_{\bm\lambda}(\theta,\prices)>0,
\qquad\text{and}\qquad
q(\theta)=0\ \text{ if }\ \bar\varphi_{\bm\lambda}(\theta,\prices)<0.
\]
Moreover, $q(\theta)=q(\theta')$ for all types $\theta<\theta'$ between which the ironing binds.
\end{theorem}

The proof of \cref{prop:two-costs} is in \cref{app:proof-two-costs}. According to \cref{prop:two-costs}, the seller serves the firms whose ironed input-adjusted virtual value is positive, and it does not serve the firms whose ironed input-adjusted virtual value is negative. In other words, the seller compares a firm's value of technology access with the sum of two costs. The first is the information rent that serving the firm leaves to the firms with higher values, which is the second term of the virtual value. The second is the shadow cost of serving the firm, which is the revenue that the seller loses when the firm's input demands move input prices. Formally, at the given input prices, $\bm\lambda$ is a vector of multipliers on the input quantity constraints implied by \eqref{eq:market-clearing}, and the optimal access rule also solves a standard screening problem in which serving a firm of type $\theta$ costs the seller $\bm\lambda\cdot\increments(\theta,\prices)$. The input-adjusted virtual value is the virtual value net of this cost (see \cref{lem:price-adjusted}).

\begin{figure}[htbp]
\centering
\begin{tikzpicture}[
declare function={
 herm(\t)=(2*\t^3-3*\t^2+1)*(-.28)+(\t^3-2*\t^2+\t)*.12*3.77+(\t^3-\t^2)*.12*3.71;
}]
\begin{axis}[
width=.50\textwidth,height=4.8cm,
xmin=0,xmax=1.04,ymin=-.52,ymax=.52,
xtick={.38,.6,.82},xticklabels={$\theta_1$,$\theta_2$,$\theta_3$},
ytick={0},yticklabels={$0$},
xlabel={Type $\theta$},
axis lines=left,tick label style={font=\small},label style={font=\small},
panel caption below,title={\small\strut (a) Input-adjusted virtual value},
clip=false]
\addplot[draw=none,fill=gray!25,domain=.38:.82,samples=121] {.13*sin(deg(2*pi*(x-.38)/.22))} \closedcycle;
\addplot[draw=none,fill=gray!25] coordinates {(.06,-.28)(.26,-.28)} -- plot[domain=.26:.06,samples=81] (axis cs:\x,{-.28+.12*sin(deg(2*pi*(\x-.06)/.2))}) -- cycle;
\addplot[gray,thin] coordinates {(0,0)(1,0)};
\addplot[gray,densely dashed] coordinates {(.38,-.52)(.38,0)};
\addplot[gray,densely dashed] coordinates {(.6,-.52)(.6,0)};
\addplot[gray,densely dashed] coordinates {(.82,-.52)(.82,0)};
\addplot[black,thin,domain=.06:.26,samples=81] {-.28+.12*sin(deg(2*pi*(x-.06)/.2))};
\addplot[black,thin,domain=.38:.82,samples=121] {.13*sin(deg(2*pi*(x-.38)/.22))};
\addplot[black,very thick,domain=0:.06,samples=21] {-.28-.144*sin(deg(pi/2*(.06-x)/.06))};
\addplot[black,very thick] coordinates {(.06,-.28)(.26,-.28)};
\addplot[black,very thick,domain=.26:.38,samples=41] {herm((x-.26)/.12)};
\addplot[black,very thick] coordinates {(.38,0)(.82,0)};
\addplot[black,very thick,domain=.82:1,samples=41] {.425*sin(deg(pi/2*(x-.82)/.18))};
\node[font=\small,anchor=south] at (axis cs:.435,.135) {$\varphi_{\bm\lambda}$};
\node[font=\small,anchor=north west] at (axis cs:.94,.30) {$\bar\varphi_{\bm\lambda}$};
\end{axis}
\end{tikzpicture}%
\hfill
\begin{tikzpicture}
\begin{axis}[
width=.44\textwidth,height=4.8cm,
xmin=0,xmax=1.04,ymin=0,ymax=1.2,
xtick={.38,.6,.82},xticklabels={$\theta_1$,$\theta_2$,$\theta_3$},
ytick={0,.3333,.6667,1},yticklabels={$0$,$q_1$,$q_2$,$1$},
xlabel={Type $\theta$},
axis lines=left,tick label style={font=\small},label style={font=\small},
panel caption below,title={\small\strut (b) Access rule},
clip=false]
\addplot[gray,densely dashed] coordinates {(0,.3333)(.38,.3333)};
\addplot[gray,densely dashed] coordinates {(0,.6667)(.6,.6667)};
\addplot[gray,densely dashed] coordinates {(0,1)(.82,1)};
\addplot[gray,densely dashed] coordinates {(.38,0)(.38,.3333)};
\addplot[gray,densely dashed] coordinates {(.6,0)(.6,.6667)};
\addplot[gray,densely dashed] coordinates {(.82,0)(.82,1)};
\addplot[black,very thick] coordinates {(0,0)(.38,0)};
\addplot[black,very thick] coordinates {(.38,.3333)(.6,.3333)};
\addplot[black,very thick] coordinates {(.6,.6667)(.82,.6667)};
\addplot[black,very thick] coordinates {(.82,1)(1,1)};
\end{axis}
\end{tikzpicture}
\caption{An illustration of \cref{prop:two-costs} with two groups of rationed firms.}
\label{fig:ironing}
\fignote{Types are uniformly distributed. In panel (a), the thin line is the input-adjusted virtual value, and the thick line is its ironed version. The input-adjusted virtual value is ironed over three intervals. The ironed value is negative on the first interval, and it is zero on the intervals $(\theta_1,\theta_2)$ and $(\theta_2,\theta_3)$. In panel (b), the firms with types in $(\theta_1,\theta_2)$ and in $(\theta_2,\theta_3)$ have access to the technology with the probabilities $q_1$ and $q_2$. This access rule is a mixture of three posted prices, whose lowest types served are $\theta_1$, $\theta_2$ and $\theta_3$.}
\end{figure}
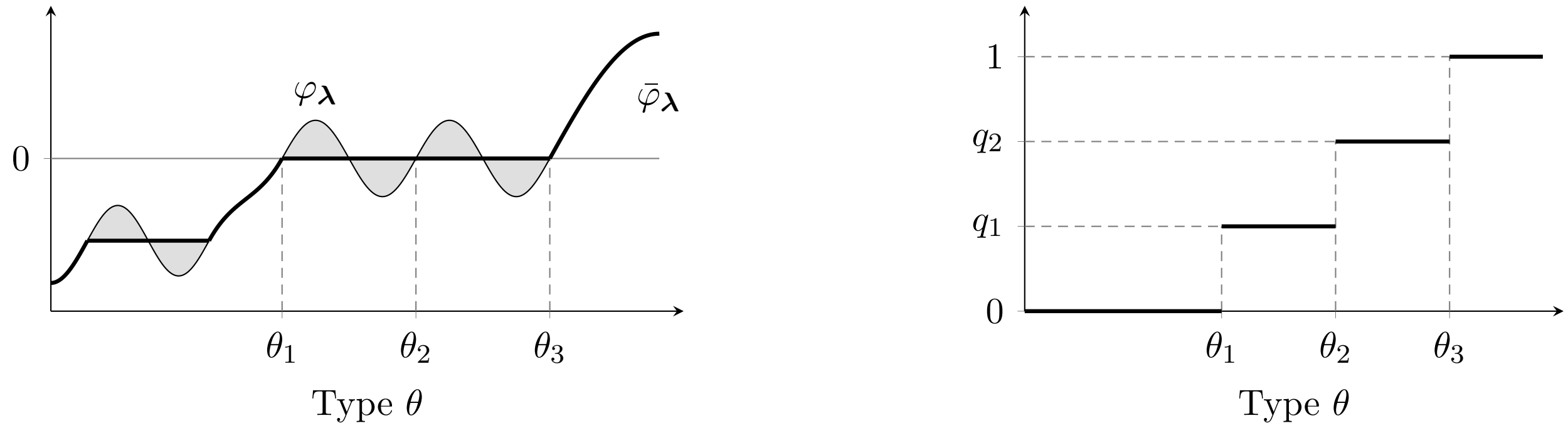

\cref{prop:two-costs} also shows where the seller randomizes. Almost every firm with an access probability strictly between zero and one has zero ironed input-adjusted virtual value. Since the ironed input-adjusted virtual value is nondecreasing in the type, the firms for which it is zero have higher types than the firms for which it is negative and lower types than the firms for which it is positive. The seller need not give the same access probability to all of these firms. As in \citet{myerson1981}, it gives the same access probability to any two types between which the ironing binds. Two types between which the ironing does not bind can have different access probabilities, even if both have a zero ironed input-adjusted virtual value. The firms with a zero ironed input-adjusted virtual value can therefore form several groups, each with its own access probability. \cref{fig:ironing} illustrates this with two groups.

\cref{prop:two-costs} describes how the two costs of serving a firm jointly determine which firms have access to the technology. To see what each of them does by itself, we next consider two cases, in each of which only one of them is present. We then return to the case in which both are present.

\paragraph{Exclusion}
Suppose first that the supply of every input is perfectly elastic, so that input prices do not depend on the access rule. The seller's shadow prices of the inputs are then zero, and the seller serves the firms whose ironed virtual value is positive and excludes the firms whose ironed virtual value is negative (see \cref{prop:exclusion-alone}). This is the standard result on monopoly pricing \citep{myerson1981,rileyzeckhauser1983}. Since the ironed virtual value is nondecreasing in the type, the seller excludes the firms with types below $\theta^{\rm e}(\prices)$, and it is optimal for the seller to post the price $v(\theta^{\rm e}(\prices),\prices)$, which is the value of technology access of the lowest type that this price serves (see \cref{lem:ironed-price}). We refer to any optimal mechanism in this case as an \emph{elastic-supply optimum}. When we need to select one, we use the mechanism just described, which posts the lowest optimal price.

Exclusion has three features. First, it requires private information. Indeed, if firms were identical or if the seller could observe each firm's type, the seller could charge each firm its value of technology access and serve every firm. Second, it need not involve randomization, since a single posted price above zero would create exclusion. Third, it only affects the firms with the lowest values, and the firms with the highest values have access to the technology with certainty, since the information rent is zero for these firms. As we show below, rationing differs from exclusion in all three respects.

\paragraph{Rationing}
We next describe rationing in isolation. To this end, suppose that firms are identical, so that no firm earns an information rent. The virtual value of every firm is then its value of technology access, and by \cref{prop:two-costs}, the seller compares a firm's value of technology access only with the shadow cost of serving the firm. Since firms are identical, the value of technology access $v(\theta,\prices)$ does not depend on $\theta$, and input prices depend on the access rule $q$ only through the share of firms with access to the technology $Q:=\int_\Theta q(\theta)F(\dd\theta)$. We denote by $\hat v(Q):=v(\theta,\prices(q))$ the value of technology access under an access rule $q$ with share $Q$. The seller collects $\hat v(Q)$ from each firm that it serves, and its revenue is therefore $R(Q):=Q\hat v(Q)$. By \cref{lem:surplus-bounds}, $\hat v$ is nonincreasing, and thus can be interpreted as the inverse demand of technology access.\footnote{Note, however, that this inverse demand does not reflect any difference among firms. Rather, it reflects the effect of the degree of rationing on firms' willingness to pay through the input markets.} 

Serving one more firm lowers the value of technology access by $-\hat v'(Q)$, and the seller loses this amount on each firm that it serves. Hence, the shadow cost of serving a firm is $-Q\hat v'(Q)$ (see \cref{lem:identical-shadow-cost}).\footnote{The same lemma shows that $\hat v$ is differentiable on $(0,1)$ and that it has a left derivative at one, which we denote by $\hat v'(1)$.} The input-adjusted virtual value of every firm is therefore
\[
\hat v(Q)+Q\hat v'(Q)=R'(Q),
\]
which is the marginal revenue of a monopolist that faces the inverse demand curve $\hat v$ and has no cost of production.

\begin{corollary}[Rationing with identical firms]\label{prop:rationing}
If $\hat v(1)+\hat v'(1)<0$, then every monopoly optimum leaves a positive share of firms without access to the technology.
\end{corollary}

\cref{prop:rationing} shows that the seller may ration even when firms are identical, in which case there is no private information and no firm earns an information rent. Indeed, the condition $\hat v(1)+\hat v'(1)<0$ means that the input-adjusted virtual value of every firm is negative under universal access, and thus, by \cref{prop:two-costs}, universal access is not optimal. Instead, a monopoly optimum would feature rationing so that $Q \in (0,1)$ solves $R'(Q)=0$. 

In essence, \cref{prop:rationing} highlights the intuition behind rationing. Indeed, firms' values of technology access would decrease as more firms are served, regardless of whether the technology complements or substitutes for the inputs. If the technology complements an input, serving more firms would raise the demand for this input and hence its price, and firms would value the technology less when its complement is more expensive. If the technology substitutes for an input, serving more firms would lower the demand for this input and hence its price, and firms would value the technology less when its substitute is cheaper. Rationing is thus more profitable when the supply of the inputs is less elastic, since input prices would then respond more to the number of firms that the seller serves.

The next two examples illustrate \cref{prop:rationing}, first for a technology that substitutes for the input, and then for a technology that complements the input.

\begin{example}[Technology as a substitute]\label{ex:automation}
Suppose that $n=1$, that firms are identical, and that $W$ and $\Psi_0$ are those of \cref{ex:tiers}. The production function with the technology is $\Psi_1(x)=\Psi_0(x+1)$. As in \cref{ex:tiers}, a firm with the technology uses one unit less of the input, and the input price is $1-2Q/3$ when a share $Q$ of firms has the technology. The value of technology access is therefore the input price, and the seller's revenue from serving a share $Q$ of firms is $R(Q)=Q(1-2Q/3)$, which is maximized at $Q=3/4$. The seller thus rations one quarter of the firms. Relative to serving every firm, rationing raises the input price and the price of the technology from $1/3$ to $1/2$, and it raises revenue from $1/3$ to $3/8$.
\end{example}

\begin{example}[Technology as a complement]\label{ex:complement}
Suppose that $n=1$, that firms are identical, and that the supply of the input at the input price $w$ is $S(w)=1/2-1/(32w)$. The production functions are $\Psi_0(x)=0$ and
\[
\Psi_1(x)=
\begin{cases}
x-x^2/2,&0\le x\le1,\\
1/2,&x\ge1.
\end{cases}
\]
At any input price $w<1$, a firm with access to the technology uses $1-w$ units of the input and earns $(1-w)^2/2$, which is the value of technology access. The input market clears at the input price $w$ when a share $S(w)/(1-w)$ of firms has the technology, and the seller's revenue is then $S(w)(1-w)/2$, which is maximized at $w=1/4$. The seller thus rations one half of the firms. Relative to serving every firm, rationing lowers the input price from about $0.556$ to $1/4$, and it raises the price of the technology from about $0.098$ to $9/32$ and revenue from about $0.098$ to $9/64$.
\end{example}

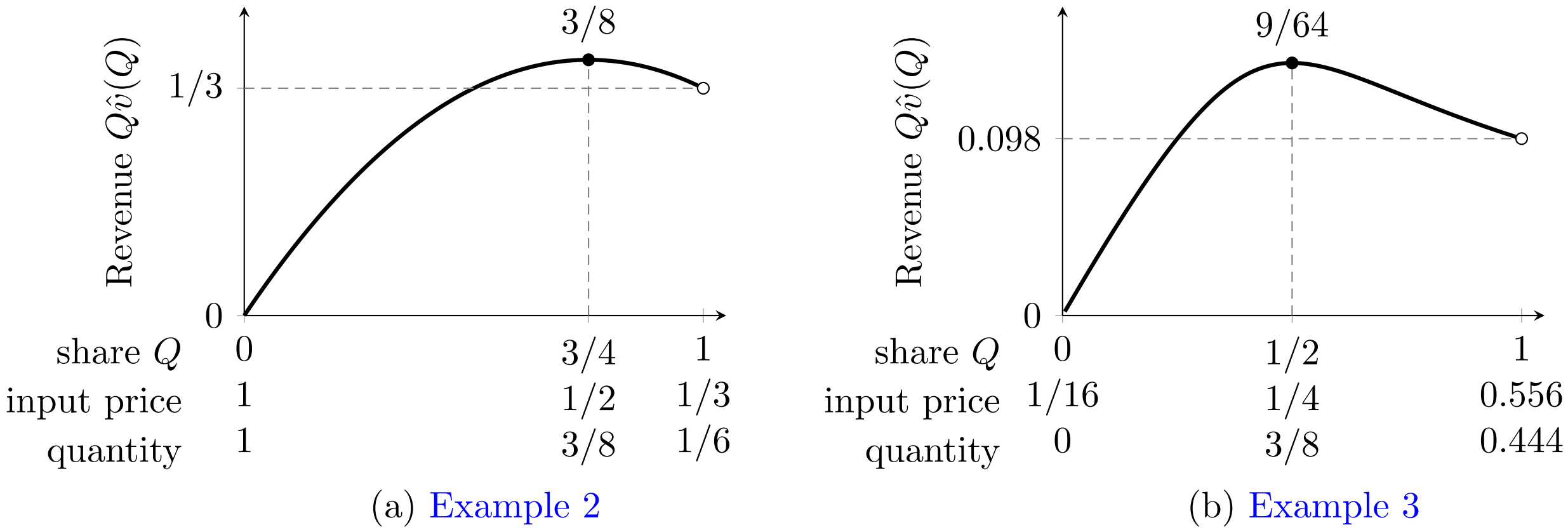
\begin{figure}[htbp]
\centering
\begin{tikzpicture}
\begin{axis}[
width=.40\textwidth,height=4.8cm,
xmin=0,xmax=1.05,ymin=0,ymax=.453,
ylabel={Revenue $Q\hat v(Q)$},
xtick={0,.75,1},
xticklabels={{$0$\\$1$\\$1$},{$3/4$\\$1/2$\\$3/8$},{$1$\\$1/3$\\$1/6$}},
xticklabel style={align=center,font=\small},
ytick={0,.33333},yticklabels={$0$,$1/3$},
axis lines=left,tick label style={font=\small},label style={font=\small},
title={\small\strut (a) \cref{ex:automation}},title style={at={(0.5,-0.57)},anchor=north},
clip=false]
\addplot[black,very thick,domain=0:1,samples=80] {x*(1-2*x/3)};
\addplot[gray,densely dashed] coordinates {(.75,0)(.75,.375)};
\addplot[gray,densely dashed] coordinates {(0,.33333)(1,.33333)};
\addplot[only marks,mark=*,mark size=1.7pt] coordinates {(.75,.375)};
\addplot[only marks,mark=*,mark size=1.7pt,mark options={fill=white}] coordinates {(1,.33333)};
\node[font=\small,anchor=south] at (axis cs:.75,.38) {$3/8$};
\node[font=\small,anchor=east] at (axis description cs:-.1,-.125) {share $Q$};
\node[font=\small,anchor=east] at (axis description cs:-.1,-.285) {input price};
\node[font=\small,anchor=east] at (axis description cs:-.1,-.445) {quantity};
\end{axis}
\end{tikzpicture}%
\hfill
\begin{tikzpicture}
\begin{axis}[
width=.40\textwidth,height=4.8cm,
xmin=0,xmax=1.05,ymin=0,ymax=.172,
ylabel={Revenue $Q\hat v(Q)$},
xtick={0,.5,1},
xticklabels={{$0$\\$1/16$\\$0$},{$1/2$\\$1/4$\\$3/8$},{$1$\\$0.556$\\$0.444$}},
xticklabel style={align=center,font=\small},
ytick={0,.0985},yticklabels={$0$,$0.098$},
axis lines=left,tick label style={font=\small},label style={font=\small},
title={\small\strut (b) \cref{ex:complement}},title style={at={(0.5,-0.57)},anchor=north},
clip=false]
\addplot[black,very thick,domain=0.005:1,samples=120]
 {x*(1-(-(0.5-x)+sqrt((0.5-x)^2+0.125*x))/(2*x))^2/2};
\addplot[gray,densely dashed] coordinates {(.5,0)(.5,.140625)};
\addplot[gray,densely dashed] coordinates {(0,.0985)(1,.0985)};
\addplot[only marks,mark=*,mark size=1.7pt] coordinates {(.5,.140625)};
\addplot[only marks,mark=*,mark size=1.7pt,mark options={fill=white}] coordinates {(1,.0985)};
\node[font=\small,anchor=south] at (axis cs:.5,.1425) {$9/64$};
\node[font=\small,anchor=east] at (axis description cs:-.1,-.125) {share $Q$};
\node[font=\small,anchor=east] at (axis description cs:-.1,-.285) {input price};
\node[font=\small,anchor=east] at (axis description cs:-.1,-.445) {quantity};
\end{axis}
\end{tikzpicture}
\caption{Revenue against the share of firms with access to the technology in \cref{ex:automation} and \cref{ex:complement}.}
\label{fig:scarcity-revenue}
\fignote{The filled dots mark the monopoly optimum, and the open dots mark universal access. The second and third rows of labels under each horizontal axis give the input price and the equilibrium quantity of the input at each share of firms with the technology.}
\end{figure}

\cref{fig:scarcity-revenue} plots the seller's revenue against the share of firms with access to the technology in the two examples, and \cref{app:ex-automation,app:ex-complement} verify the calculations. In both examples, firms are identical and every firm has the technology with a probability below one. Rationing thus differs from exclusion in all three respects: it does not require private information, it involves randomization, and it affects the firms with the highest values. Hence, rationing is not the standard monopoly distortion. That distortion is driven by differences in willingness to pay among buyers, and it disappears when buyers are identical. Rationing stems from the response of input prices, and it disappears when the supply of every input is perfectly elastic. In particular, a seller that only posts a price can exclude but cannot ration, since a posted price serves every firm that is willing to pay it (see the discussion of the related literature in \cref{sec:introduction}).

\paragraph{Exclusion and Rationing Combined}
Suppose now that firms are heterogeneous, that types are private, and that the supply of inputs is not perfectly elastic. The seller then has a motive to exclude and a motive to ration, and two effects arise only when both motives are present. First, by \cref{prop:two-costs}, the seller compares a firm's value of technology access with the sum of the information rent and the shadow cost of serving the firm. It may therefore withhold the technology from a firm although the firm's value of technology access exceeds each of the two separately. \cref{ex:tiers} shows that this can be the case for every firm that the seller rations. There, the seller would serve every firm if the supply of the input were perfectly elastic at the input price under universal access, and it would also serve every firm if all firms had the lowest value of technology access. Nonetheless, it rations the firms with types below $1/2$, and it earns $27/32$ instead of $5/6$ (see \cref{app:common-demand}). Second, the input-adjusted virtual value need not be nondecreasing in the type even when the virtual value is, since firms with higher values may change their input demands by more. The seller then gives the same access probability to firms with different values (\cref{prop:two-costs}).

\section{Economic Implications of Artificial Scarcity}
\label{sec:implications}
In this section, we explore the implications of the seller's market power for the rest of the economy. The seller's market power affects the economy through artificial scarcity. Indeed, artificial scarcity determines which firms produce with the technology, which in turn determines firms' demands for other inputs, the prices of these inputs, and the division of surplus among the seller, firms, and input suppliers. We first compare the effects of the technology in a competitive market for the technology and when the seller has market power (\cref{sec:market-power}). We then show how the seller's market power changes the effects of a price floor on an input (\cref{sec:minimum-wage}), of an improvement of the technology (\cref{sec:improvement}), and of the entry of firms (\cref{sec:entry}). 

\subsection{Markups and Markdowns}
\label{sec:market-power}
In what follows, we explore how the seller's market power changes the effects of the technology on input markets and output. A common view is that a technology that substitutes for labor lowers wages and employment, whereas a technology that complements labor raises them \citep[see, for example,][]{zeira1998,acemoglurestrepo2018,acemoglurestrepo2019}. This view implicitly assumes a competitive market for access to the technology. In our framework, since the technology costs nothing to provide, its price in a competitive market would be zero, and every firm would have the technology.\footnote{A firm whose value of technology access is zero chooses the same inputs and produces the same output with the technology as without it, since its optimal input choice is unique (\cref{ass:production}). Whether such a firm takes access to the technology therefore changes neither input demands nor output.} When the technology seller has market power, however, artificial scarcity arises, and some firms are left without full access to the technology. We explore how artificial scarcity affects the economy by comparing the regimes with and without the seller's market power.

We compare three regimes: (i) the economy without the technology, in which no firm has access to the technology; (ii) a competitive market for the technology, which gives universal access; and (iii) a monopoly optimum. We use the superscripts $N$ and $U$ for the first two regimes and an asterisk for the third, so that $x_j^N$, $x_j^U$ and $x_j^*$ denote the equilibrium quantities of input $j$ in the three regimes. The difference between (ii) and (i) is the effect of the technology in a competitive market, and the difference between (iii) and (i) is its effect when the seller has market power. 

To state the results, we introduce a condition on input demands under which whether the technology complements or substitutes for each input can be categorized globally, independent of the input levels and input prices.

\begin{definition}[Complement--substitute classification]\label{def:input-groups}
Input demands admit a \textbf{\textit{com\-ple\-ment--sub\-sti\-tute classification}} if there exists a partition $J_c$ and $J_s$ of $\{1,\ldots,n\}$ such that, for every access rule $q$ and all $j,k\in\{1,\ldots,n\}$,
\begin{enumerate}[(i)]
\item $D_j(q,\prices)$ is nondecreasing in $w_k$ on $\Rpp$ if $j\ne k$ and either $j,k \in J_c$ or $j,k \in J_s$.
\item $D_j(q,\prices)$ is nonincreasing in $w_k$ on $\Rpp$ if $j \in J_c$ and $k \in J_s$, or $j \in J_s$ and $k \in J_c$.
\item $\chi_jm_j(\theta,\prices) \geq 0$ for all $\theta \in \Theta$ and for all $\prices \in \Rpp$, where $\chi_j=+1$ if $j \in J_c$ and $\chi_j=-1$ if $j \in J_s$.
\end{enumerate}
For such input demands, we say that input $j$ is a \textbf{\textit{complement}} of the technology if $j \in J_c$, and that it is a \textbf{\textit{substitute}} for the technology if $j \in J_s$.
\end{definition}
In other words, for input demands that admit a complement--substitute classification, the inputs can be partitioned into two groups: the inputs that technology complements and the inputs that technology substitutes for. Meanwhile, the inputs within each group are gross substitutes for each other, and the inputs across groups are gross complements.\footnote{In essence, this condition is a weak form of the condition of \citet{morishima1970}, which requires inputs to be gross substitutes within groups and gross complements across groups. This condition is satisfied, for example, when, for a partition $J_c$ and $J_s$ of $\{1,\ldots,n\}$ into nonempty sets,
\[
\Psi_0(\theta,\inputs)=X_c(\inputs_c)^{\gamma_c}X_s(\inputs_s)^{\gamma_s}
\qquad\text{and}\qquad
\Psi_1(\theta,\inputs)=h(\theta)+X_c(\inputs_c)^{\gamma_c}X_s(\inputs_s+\bm\alpha)^{\gamma_s},
\]
where $\inputs_c$ and $\inputs_s$ are the quantities of the inputs in $J_c$ and in $J_s$, $X_c(\inputs_c)=(\sum_{j\in J_c}x_j^\beta)^{1/\beta}$, $X_s(\inputs_s)=(\sum_{j\in J_s}x_j^\beta)^{1/\beta}$, $\bm\alpha=(\alpha_j)_{j\in J_s}$ with $\alpha_j>0$ for all $j\in J_s$, $h\ge0$, $\gamma_c,\gamma_s>0$, $\gamma_c+\gamma_s<1$, and $\max\{\gamma_c/(1-\gamma_s),\gamma_s/(1-\gamma_c)\}\le\beta<1$. In this case, the technology does the work of $\alpha_j$ units of each input $j\in J_s$, the technology complements the inputs in $J_c$ and substitutes for the inputs in $J_s$, the inputs in the same group are gross substitutes, and the inputs in different groups are gross complements. The condition is also satisfied when, for a partition $J_c$ and $J_s$ of $\{1,\ldots,n\}$, $\Psi_t(\theta,\inputs)=a_t(\theta)+\Gamma\bigl(\sum_{j\in J_c}\eta_j(x_j),\,t\alpha+\sum_{j\in J_s}\eta_j(x_j)\bigr)$ for each $t\in\{0,1\}$, where $\alpha>0$, each $\eta_j$ is differentiable, increasing and strictly concave, and $\Gamma$ is differentiable, increasing, concave and supermodular. The condition is also satisfied when $\Psi_t(\theta,\inputs)=a_t(\theta)+\sum_j\psi_{tj}(\theta,x_j)$ with each $\psi_{1j}-\psi_{0j}$ monotone in $x_j$, in the same direction for all $\theta$, in which case all cross-price effects are zero (see \cref{app:separable}).}

\paragraph{Input Suppliers}
We first compare the equilibrium quantity and the equilibrium price of each input, as well as the surplus of its suppliers.\footnote{Supplier surplus excludes income from the ownership of firms or of the seller.} Suppose that input demands admit a complement--substitute classification.

\begin{proposition}[Input market outcomes]
\label{prop:scarcity-suppliers}
At every monopoly optimum,
\begin{enumerate}[(i)]
\item $x_j^N\le x_j^*\le x_j^U$ if $j \in J_c$, and $x_j^U\le x_j^*\le x_j^N$ if $j \in J_s$;
\item $w_j^N\le w_j^*\le w_j^U$ if $j \in J_c$, and $w_j^U\le w_j^*\le w_j^N$ if $j \in J_s$;
\item $\Ss_j^N\le \Ss_j^*\le \Ss_j^U$ if $j \in J_c$, and $\Ss_j^U\le \Ss_j^*\le \Ss_j^N$ if $j \in J_s$.
\end{enumerate}
\end{proposition}

According to \cref{prop:scarcity-suppliers}, when the input demands admit a complement--substitute classification, the seller's market power attenuates technology's effect on the equilibrium quantity and equilibrium price of each input, as well as on the surplus of its suppliers, although the effects are in the same direction. In particular, relative to a competitive market for the technology, the price of every input that the technology complements is lower, and the price of every input that it substitutes for is higher. We refer to the former as a \emph{markdown} and to the latter as a \emph{markup}.\footnote{In the literature on monopsony, a markdown is the gap between a worker's marginal revenue product and the wage \citep[see, for example,][]{manning2003}. Here, firms take input prices as given, and a markdown is relative to the input price in a competitive market for the technology. When firms are identical, the seller is nonetheless in the position of a monopsonist that buys the input, or of a monopolist that sells a substitute for the input (see \cref{sec:improvement}).} For instance, if the inputs are different kinds of labor, such as cognitive and non-cognitive labor, the seller's market power thus benefits the workers for whom the technology substitutes and hurts the workers whose labor it complements. 

\cref{prop:scarcity-suppliers} is a direct consequence of artificial scarcity created by the seller's market power. Indeed, relative to the competitive market where every firm has access to the technology, artificial scarcity leaves some firms without the technology when the seller has market power. These firms use less of every input that the technology complements and more of every input that it substitutes for, which is the source of the markdown and of the markup.

The difference can be large. In \cref{ex:automation}, the technology lowers the equilibrium quantity of the input and the input price by 25\% less at the monopoly optimum than in a competitive market. In \cref{ex:complement}, it raises the equilibrium quantity of the input by about 16\% less and the input price by about 62\% less. In contrast, if the supply of every input were perfectly elastic, the seller would not ration, and its market power would change the equilibrium quantities of inputs only through exclusion, with no effect on input prices.

\paragraph{Output}
\label{sec:output-productivity}
We next compare outputs. Let $Y^N$, $Y^U$ and $Y^*$ denote aggregate output in the three regimes. Since wider access to the technology weakly raises total surplus (\cref{prop:benchmark}), which is output less the cost of the inputs used, the change in output under wider access to the technology is at least the change in the cost of the inputs used. That is,
\begin{equation}\label{eq:output-cost-bound}
Y^U-Y^*\;\ge\;\sum_j\bigl[C_j(x_j^U)-C_j(x_j^*)\bigr],
\end{equation}
and likewise for $Y^*-Y^N$. Suppose that input demands admit a complement--substitute classification. If the technology complements every input (i.e., if $J_s = \emptyset$), then $x_j^N\le x_j^*\le x_j^U$ for every input $j$ (\cref{prop:scarcity-suppliers}), and hence $Y^N\le Y^*\le Y^U$. In other words, the technology raises output, and by weakly less when the seller has market power.

If the technology substitutes for an input, however, firms use less of this input under wider access to the technology, and the right-hand side of \eqref{eq:output-cost-bound} can be negative. In fact, output can then be higher when the seller has market power than in a competitive market. \cref{prop:output-productivity} below gives a lower bound on $Y^*-Y^U$ when the supply of the input is elastic enough. To state the result, suppose that $n=1$, that the supply of the input is not perfectly elastic, and that the technology substitutes for the input. Let $w^N$, $w^U$ and $w^*$ denote the input price in the three regimes, and let
\[
X_0(w):=\int_\Theta x_0^*(\theta,w)\,F(\dd\theta)
\]
denote the quantity of the input that firms demand at the input price $w$ when no firm has access to the technology. Moreover, for a monopoly optimum with the access rule $q$, let
\[
V^*:=\int_\Theta q(\theta)\,v(\theta,w^*)\,F(\dd\theta)
\qquad\text{and}\qquad
V^U:=\int_\Theta v(\theta,w^U)\,F(\dd\theta)
\]
denote the total value of technology access of the firms that have the technology at this optimum and in a competitive market, respectively.

\begin{proposition}[Monopoly can increase output]
\label{prop:output-productivity}
If
\[
S(w)+wS'(w)\ge X_0(w)
\]
for all $w\in[w^U,w^N]$, then, at every monopoly optimum,
\[
Y^*-Y^U\ge V^*-V^U.
\]
In particular, $Y^*\ge Y^U$ whenever $V^*\ge V^U$.
\end{proposition}

The proof of \cref{prop:output-productivity} is in \cref{app:proof-output-productivity}. \cref{prop:output-productivity} implies that, if the supply of the input is elastic enough and if firms' total value of technology access is higher under monopoly than under a competitive market, output would be higher when the seller has market power than in a competitive market. To see the intuition, note that a firm with access to a technology that substitutes for the input could end up producing less output, since the cost saved by lowering the input can outweigh the loss in revenue from producing less output. In that case, more access to the technology would lower output, and thus a monopoly market would lead to higher output than a competitive market, due to artificial scarcity. This is possible especially when the supply of the input is elastic, since the input price would not increase much when some firms are rationed, thereby keeping the cost of input low enough for firms to produce more output. 

When firms are identical, $V^*$ is the seller's revenue and $V^U$ is the revenue that it would earn by serving every firm, and hence $V^*\ge V^U$, since the seller could have chosen to serve every firm. Under the condition of \cref{prop:output-productivity}, output is then weakly higher when the seller has market power than in a competitive market. The next example shows that this difference in output can be strict.

\begin{example}[Higher output under monopoly]
\label{ex:labor-saving-output}
Suppose that $n=1$, that firms are identical, and that $W$ and $\Psi_0$ are those of \cref{ex:tiers}. The production function with the technology is
\[
\Psi_1(x)=\max_{0\le y\le1/2}\Bigl\{\Psi_0(x+y)-\frac{2y+y^2}{5}\Bigr\}.
\]
In other words, the technology can replace up to half a unit of the input, at a cost in output. At any input price $w\in[3/5,3]$, a firm with the technology uses half a unit less of the input and produces $1/4$ less than a firm without the technology. The value of technology access is therefore $w/2-1/4$, and the input price is $1-Q/3$ when a share $Q$ of firms has the technology. The seller's revenue from serving a share $Q$ of firms is $Q(1/4-Q/6)$, which is maximized at $Q=3/4$, whereas every firm has the technology in a competitive market. Since the firms that the seller rations produce more than they would with the technology, output is about $2.87$ at the monopoly optimum, instead of about $2.82$ in a competitive market. Total surplus is nonetheless lower at the monopoly optimum, about $2.54$ instead of about $2.57$, since the additional units of the input cost more than the output that they add. \cref{app:labor-saving-output} verifies the calculations and the condition of \cref{prop:output-productivity}.
\end{example}

\subsection{Price Floors}
\label{sec:minimum-wage}
Next, we explore how the seller's market power changes the effects of a price floor on an input (e.g., a minimum wage). If the market for the technology were competitive, every firm would have access to the technology, and a price floor would have its familiar effects: a price floor below the market-clearing input price would have no effect, whereas a binding price floor would lower the equilibrium quantity of the input (e.g., raising unemployment). When the technology seller has market power, however, the input demand also depends on which and how many firms the seller serves, and a price floor would change the seller's incentive to create artificial scarcity. Indeed, under a price floor, the input price responds less to which firms the seller serves, and the seller has less reason to withhold the technology. When the technology is a complement to the input, the input price is marked down, and \cref{prop:floor-complements} below shows that a price floor above the prevailing input price can then \emph{raise} the equilibrium quantity of the input, as a minimum wage does under monopsony \citep{robinson1933,stigler1946}. Such a price floor makes the suppliers of the input better off, and it can also raise total surplus (\cref{prop:floor-welfare}). When the technology is a substitute for the input, the input price is instead marked up, and the opposite holds. \cref{prop:floor-substitutes} below shows that even a price floor below the prevailing input price can then \emph{lower} the equilibrium quantity of the input and the surplus of its suppliers. Nonetheless, it can still raise total surplus (\cref{prop:floor-substitutes-surplus}).

For ease of exposition, we assume throughout this section that $n=1$ and that the supply of the input is not perfectly elastic. When there is no confusion, we also drop the subscript $j=1$ in our notation since there is only one input. A \emph{price floor} is an input price $\underline w$ in the range of $W$ below which the input cannot be traded.\footnote{A price floor below $W(0)$ would never bind.} Under a price floor $\underline w$ and an access rule $q$, there are two cases. If $D(q,\underline w)\ge S(\underline w)$, the input market clears at the input price $w(q)\ge\underline w$, and there is no excess supply. If $D(q,\underline w)<S(\underline w)$, the input price is $\underline w$, firms buy the quantity of the input that they demand, and there is \emph{excess supply} $S(\underline w)-D(q,\underline w)$. In both cases, the input price is $\max\{\underline w,w(q)\}$. Accordingly, under a price floor, the seller chooses a mechanism $(q,p,w)$ that satisfies \eqref{eq:IC}, \eqref{eq:IR}, and $w=\max\{\underline w,w(q)\}$ in place of \eqref{eq:market-clearing}.

Throughout this section, we fix an interval $\mathcal W$ of input prices that contains the input prices $w^N$ and $w^U$ without the technology and under universal access, as well as every price floor that we consider, and we suppose that the technology strictly complements the input or strictly substitutes for the input on this interval. That is, either $m(\theta,w)>0$ for every $\theta\in\Theta$ and $w\in\mathcal W$, or $m(\theta,w)<0$ for every such $\theta$ and $w$. We refer to a monopoly optimum without a price floor as an \emph{unregulated optimum}. We denote by $R^*$ its revenue and by $w^*$ the highest input price of the unregulated optima, which we refer to as the \emph{unregulated input price}, so that the equilibrium quantity of the input is $S(w^*)$.\footnote{If there are several unregulated optima, we use one with input price $w^*$ as the benchmark. In comparisons of optimal mechanisms, equality of access and transfer rules is understood up to $F$-null sets.}

\paragraph{The Effects of a Price Floor}
A price floor has two effects. First, it rules out the mechanisms with an input price below the price floor. Second, when firms demand less of the input than is supplied at the price floor, the input price stays at the price floor instead of decreasing until the input market clears. In that case, there is excess supply, and the input price no longer responds to the input demand. The seller's shadow price of the input is then zero, and thus the seller has no motive to ration. In other words, it would be as if the seller faces a perfectly elastic supply (see \cref{sec:rationing}). As a result, every monopoly optimum under a price floor $\underline w$ either clears the input market at an input price of at least $\underline w$, or is the elastic-supply optimum at $\underline w$ with an excess supply (see \cref{lem:floor-two-outcomes}).

Recall that, at an input price $w$, the elastic-supply optimum posts the price $v(\theta^{\rm e}(w),w)$ and serves the firms with types of at least $\theta^{\rm e}(w)$, where $\theta^{\rm e}(w)$ is the smallest type at which the ironed virtual value at $w$ is nonnegative. We denote by $R^{\rm e}(w)$ the seller's revenue under this mechanism and by $x^{\rm e}(w)$ the input demand under its access rule. We suppose that, at every input price $w\in\mathcal W$, a unique posted price maximizes the seller's revenue when the supply of the input is perfectly elastic at this input price.\footnote{For example, this is the case when firms are identical, or when types have a log-concave density on an interval and $\Psi_t(\theta,x)=a_t(\theta)+\psi_t(x)$ with $a_1-a_0$ strictly increasing and concave. The logarithm of the revenue of a posted price is then strictly concave in the lowest type that buys. \cref{prop:floor-substitutes} holds without this assumption, for every elastic-supply optimum at the price floor.}

\subsubsection{Complements}
\label{sec:floor-complements}
The following proposition describes the monopoly optima under every price floor when the technology complements the input. Throughout this section, we suppose that this is the case and that $x^{\rm e}$ is nonincreasing on $\mathcal W$.\footnote{A sufficient condition is that firms with a higher value of technology access also have a weakly higher value of technology access per unit of the input, $v/|m|$, as when the technology changes every firm's input demand by the same amount (see \cref{lem:floor-slope}). For example, this condition holds when $\Psi_t(\theta,x)=b_t(\theta)+g(\theta)\,\psi_t(x/g(\theta))$ for each $t\in\{0,1\}$ and $[b_1-b_0]/g$ is nondecreasing in $\theta$.} Then there is a unique input price $w^T\in[w^*,w^U]$ such that $x^{\rm e}(w^T)=S(w^T)$, that is, a highest price floor under which the elastic-supply optimum leaves no excess supply, and $w^T>w^*$ if and only if the unregulated optimum is not the elastic-supply optimum at $w^*$ (see \cref{app:proof-floor-complements}).

\begin{proposition}[Price floors with complements]
\label{prop:floor-complements}
The monopoly optima under a price floor $\underline w$ are as follows.
\begin{enumerate}[(i)]
\item Under a price floor $\underline w\le w^*$, the monopoly optima are the unregulated optima with input prices of at least $\underline w$.
\item Under a price floor $\underline w\in(w^*,w^T]$, the input price is some $w\in[\underline w,w^T]$, the input market clears, and the equilibrium quantity of the input is $S(w)$.
\item Under a price floor $\underline w>w^T$, the input price is $\underline w$, the seller's mechanism is the elastic-supply optimum at $\underline w$, and the equilibrium quantity of the input is $x^{\rm e}(\underline w)<S(\underline w)$.
\end{enumerate}
Under a price floor $\underline w\in(w^*,w^T]$, relative to the unregulated optimum, the equilibrium quantity and supplier surplus are higher, the seller's revenue is lower, and a positive mass of firms gains access to the technology.
\end{proposition}

\cref{prop:floor-complements} implies that a price floor above the unregulated input price can raise the equilibrium quantity of the input, and that the suppliers of the input then gain at the expense of the seller. To see the intuition, recall that the seller withholds the technology in order to keep the input price low. A price floor above the unregulated input price takes this gain away, and the seller would therefore choose an access rule that raises input demand. This is possible as long as the price floor is at most $w^T$. A price floor above $w^T$ leaves excess supply, and the equilibrium quantity weakly decreases as such a price floor increases. As a result, the equilibrium quantity is the highest under the price floor $w^T$. Thus, although firms take the input price as given, the seller's market power lowers the input price as if the firms had market power in the input market. A price floor therefore has the effect that a minimum wage has under monopsony \citep{robinson1933,stigler1946}.

As \cref{prop:floor-complements} shows that the input suppliers benefit at the expense of the seller, a natural question is whether total surplus could increase under a price floor. To make this comparison, we suppose that the technology changes every firm's input demand by the same amount, that is, $m(\theta,w)$ does not depend on $\theta$ for all $w\in\mathcal W$, in which case $x^{\rm e}$ is nonincreasing. We also suppose that, for all $w\in\mathcal W$, the ironed virtual value $\bar\varphi(\theta,w)$ is strictly increasing in $\theta$ outside the intervals of types over which the virtual value is ironed.\footnote{\label{fn:strict-ironed}Formally, $\bar\varphi(\theta,w)<\bar\varphi(\theta',w)$ for all types $\theta<\theta'$ between which the ironing does not bind when the shadow price is zero (see \cref{sec:rationing}). For example, this is the case when firms are identical, when there are two types, and when $\Theta$ is an interval, $F$ has a continuous, positive and log-concave density, and $\Psi_t(\theta,x)=a_t(\theta)+\psi_t(x)$ for each $t\in\{0,1\}$ with $a_1-a_0$ continuously differentiable, strictly increasing and concave. In the last case, the virtual value is strictly increasing in $\theta$, and $m$ does not depend on $\theta$.} This condition ensures that, for each share of firms, a unique access rule serves this share with the highest revenue.

\begin{proposition}[Surplus with complements]
\label{prop:floor-welfare}
Under a price floor $\underline w\in(w^*,w^T]$, relative to the unregulated optimum,
\begin{enumerate}[(i)]
\item almost every firm has at least as much access to the technology;
\item total surplus is strictly higher.
\end{enumerate}
\end{proposition}

\cref{prop:floor-welfare} implies that, when the technology complements the input, a price floor that raises the input price and leaves no excess supply also raises total surplus. To see the intuition, recall that such a price floor rules out the low input price that the seller obtains by withholding access to the technology, and the seller therefore serves more firms. Since the technology changes every firm's input demand by the same amount, the seller ranks firms in the same way at every input price, and hence the firms that it serves under the price floor include the firms that it serves without the price floor. Since wider access to the technology raises total surplus (\cref{prop:benchmark}), total surplus is higher under the price floor. The price floor also changes the division of surplus. The suppliers of the input gain and the seller loses (\cref{prop:floor-complements}). Firms, in turn, pay a higher input price, but almost every firm keeps weakly more of its value of technology access, and what firms earn net of their transfers can therefore increase or decrease. It decreases when firms are identical and use the input without access to the technology, since firms then keep none of this value (see \cref{app:proof-floor-welfare}). It increases in \cref{ex:floor-differing} below under every price floor in $(w^*,w^T]$, since firms cannot produce without the technology in that example.

In \cref{ex:complement}, the input price stays at the floor of $1/2$ as the seller expands access from $1/2$ to $7/8$ of the firms (\cref{fig:floor}). The seller thus collects $1/8$ from each additional firm without reducing what the others pay. Serving more firms would raise the input price and lower revenue.
The increase in input demand from wider access more than offsets the decrease due to the higher input price. The equilibrium quantity thus rises from $3/8$ to $7/16$, supplier surplus from $0.050$ to $0.154$, and total surplus from $0.191$ to $0.263$.
Raising the price floor to $w^U$ leads the seller to serve every firm, which is efficient. The equilibrium quantity peaks at $w^U=w^T\approx0.556$. Higher floors leave excess supply, and at $5/8$ the quantity returns to $3/8$.

\pgfplotsset{flooraxis/.style={
 scale only axis,width=4.02cm,height=4.32cm,anchor=south west,
 axis lines=left,axis line style={black!80,-},tick align=outside,
 tick style={black!72},major tick length=2pt,clip=false,enlargelimits=false,
 tick label style={font=\footnotesize},xlabel style={font=\footnotesize},
 title style={font=\footnotesize},panel caption below,xticklabel style={text height=1.7ex,text depth=.45ex},
 no markers,domain=0:1,samples=125}}
\tikzset{floorlabel/.style={font=\footnotesize,inner sep=1.2pt},
 floorguide/.style={black!55,thin,densely dotted},
 floorpath/.style={black,very thick},
 flooralt/.style={black,thick,densely dashed},
 floorarrow/.style={black!75,semithick,->,>=stealth}}
\newcommand{\floorpoint}[3]{%
 \draw[black,semithick,fill=#3] (axis cs:#1,#2) circle (1.70pt);}
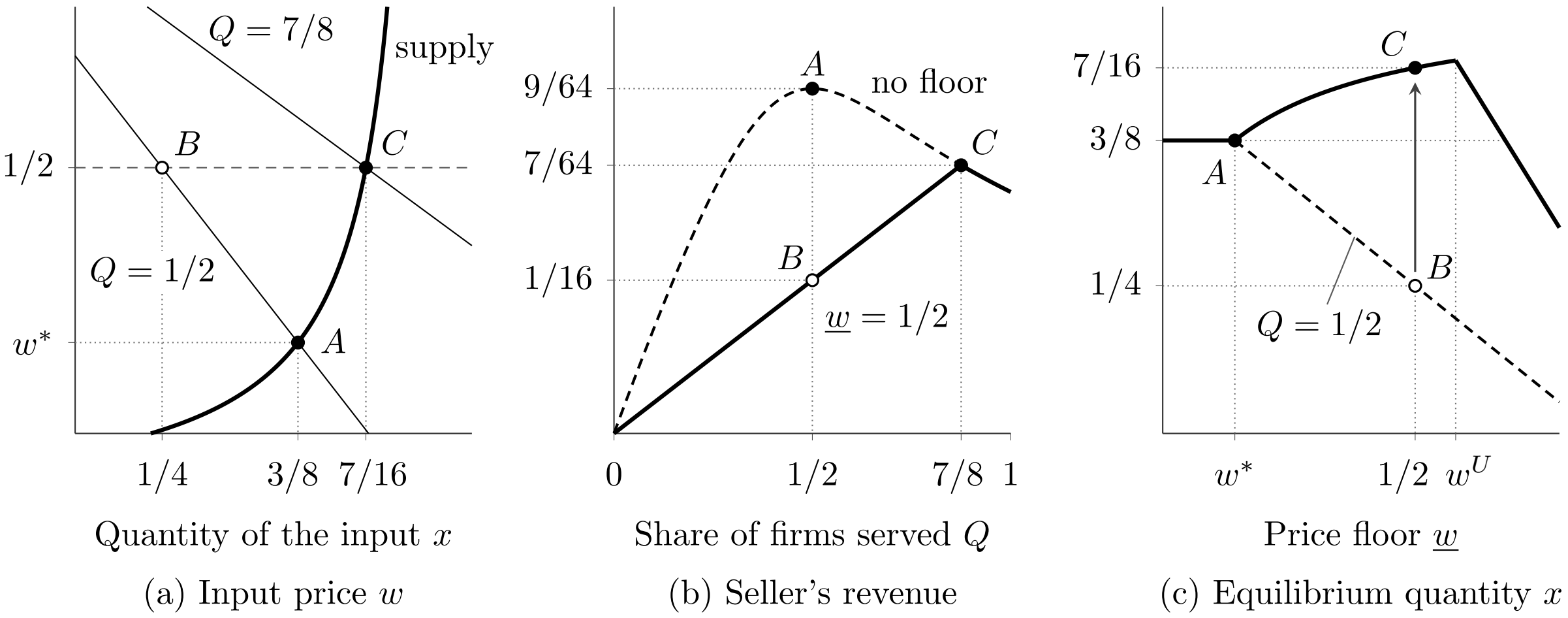
\begin{figure}[htbp]
\centering
\begin{tikzpicture}
\begin{axis}[flooraxis,xmin=.17,xmax=.535,ymin=.12,ymax=.73,
 title={(a) Input price $w$},xlabel={Quantity of the input $x$},
 xtick={.25,.375,.4375},xticklabels={$1/4$,$3/8\kern3pt$,$\kern4pt 7/16$},
 ytick={.25,.50},yticklabels={$w^*$,$1/2$}]
\draw[floorguide] (axis cs:.17,.25)--(axis cs:.375,.25)--(axis cs:.375,.12)
 (axis cs:.25,.50)--(axis cs:.25,.12) (axis cs:.4375,.50)--(axis cs:.4375,.12);
\draw[black!65,densely dashed] (axis cs:.17,.50)--(axis cs:.535,.50);
\addplot[floorpath,domain=.23958333:.45719178] {.03125/(.5-x)};
\addplot[black,thin] coordinates {(.17,.66)(.44,.12)};
\addplot[black,thin] coordinates {(.23625,.73)(.535,.38857143)};
\node[floorlabel,anchor=west] at (axis cs:.46,.67) {supply};
\node[floorlabel,anchor=west] at (axis cs:.288,.695) {$Q=7/8$};
\node[floorlabel,fill=white] at (axis cs:.241,.35) {$Q=1/2$};
\floorpoint{.375}{.25}{black}\floorpoint{.25}{.5}{white}\floorpoint{.4375}{.5}{black}
\node[floorlabel,anchor=west] at (axis cs:.391,.252) {$A$};
\node[floorlabel,anchor=south west] at (axis cs:.256,.511) {$B$};
\node[floorlabel,anchor=south west] at (axis cs:.447,.512) {$C$};
\end{axis}
\begin{axis}[flooraxis,at={(5.46cm,0)},xmin=0,xmax=1,ymin=0,ymax=.174,
 title={(b) Seller's revenue},xlabel={Share of firms served $Q$},
 xtick={0,.5,.875,1},xticklabels={$0$,$1/2$,$7/8\kern2pt$,$1$},
 ytick={.0625,.109375,.140625},yticklabels={$1/16$,$7/64$,$9/64$},
 declare function={wcomp(\q)=.0625/(sqrt((\q-.5)^2+\q/8)+.5-\q);}]
\draw[floorguide] (axis cs:0,.140625)--(axis cs:.5,.140625)--(axis cs:.5,0)
 (axis cs:0,.0625)--(axis cs:.5,.0625)
 (axis cs:0,.109375)--(axis cs:.875,.109375)--(axis cs:.875,0);
\addplot[flooralt,domain=0:.875,samples=141] {x*(1-wcomp(x))^2/2};
\addplot[floorpath] coordinates {(0,0)(.875,.109375)};
\addplot[floorpath,domain=.875:1,samples=31] {x*(1-wcomp(x))^2/2};
\node[floorlabel,anchor=south] at (axis cs:.795,.137) {no floor};
\node[floorlabel] at (axis cs:.688,.047) {$\underline w=1/2$};
\floorpoint{.5}{.140625}{black}\floorpoint{.5}{.0625}{white}\floorpoint{.875}{.109375}{black}
\node[floorlabel,anchor=south] at (axis cs:.5,.144) {$A$};
\node[floorlabel,anchor=south east] at (axis cs:.493,.065) {$B$};
\node[floorlabel,anchor=south west] at (axis cs:.888,.112) {$C$};
\end{axis}
\begin{axis}[flooraxis,at={(11.02cm,0)},xmin=.15,xmax=.70,ymin=.123,ymax=.49,
 title={(c) Equilibrium quantity $x$},xlabel={Price floor $\underline w$},
 xtick={.25,.5,.556186},xticklabels={$w^*$,$1/2\kern7pt$,$\kern8pt w^U$},
 ytick={.25,.375,.4375},yticklabels={$1/4$,$3/8$,$7/16$}]
\draw[floorguide] (axis cs:.15,.375)--(axis cs:.625,.375) (axis cs:.25,.375)--(axis cs:.25,.123)
 (axis cs:.15,.4375)--(axis cs:.50,.4375)
 (axis cs:.15,.25)--(axis cs:.50,.25)--(axis cs:.50,.123)
 (axis cs:.556186,.123)--(axis cs:.556186,.443814);
\addplot[flooralt] coordinates {(.25,.375)(.7,.15)};
\addplot[floorpath] coordinates {(.15,.375)(.25,.375)};
\addplot[floorpath,domain=.25:.556186] {.5-.03125/x};
\addplot[floorpath] coordinates {(.556186,.443814)(.7,.30)};
\draw[floorarrow] (axis cs:.50,.262)--(axis cs:.50,.425);
\floorpoint{.25}{.375}{black}\floorpoint{.50}{.25}{white}\floorpoint{.50}{.4375}{black}
\node[floorlabel,anchor=north east] at (axis cs:.246,.362) {$A$};
\node[floorlabel,anchor=south west] at (axis cs:.508,.252) {$B$};
\node[floorlabel,anchor=south east] at (axis cs:.496,.444) {$C$};
\draw[black!65,thin] (axis cs:.378,.234)--(axis cs:.416,.292);
\node[floorlabel] at (axis cs:.367,.215) {$Q=1/2$};
\end{axis}
\end{tikzpicture}
\caption{A price floor when the technology complements the input, in \cref{ex:complement}.}
\label{fig:floor}
\fignote{The filled dots mark the unregulated optimum ($A$, $w^*=1/4$) and the optimum under a price floor of $1/2$ ($C$). At $B$, the price floor is $1/2$ and the seller still serves half of the firms. In panel (a), the thick curve is supply and the thin lines are input demand. In panel (b), the revenue curves without the floor (dashed) and with it (solid) coincide for $Q\ge 7/8$. In panel (c), the solid curve gives the equilibrium quantity and the dashed line holds $Q$ at $1/2$. The quantity falls by $1/8$ along the dashed line from $A$ to $B$ and rises by $3/16$ along the vertical arrow from $B$ to $C$.}
\end{figure}

The next example shows that a price floor may not lead to universal access when firms' values of technology access differ.

\begin{example}[Heterogeneous values]
\label{ex:floor-differing}
Consider the economy of \cref{ex:complement}, except that $\theta$ is uniformly distributed on $[0,1]$ and a firm of type $\theta$ with access to the technology produces $\theta/4$ more at every quantity of the input. Each firm's input demand is unchanged, and the value of technology access is $(1-w)^2/2+\theta/4$. Without a price floor, the seller still serves one half of the firms at the input price $1/4$. The elastic-supply optimum at the input price $w$ serves a share $\min\{1,1/2+(1-w)^2\}$ of firms, and $w^T\approx0.457<w^U$. Under a price floor of $1/2$, the seller thus serves three quarters of the firms, the equilibrium quantity of the input is $3/8$, as without the price floor, and there is excess supply. Moreover, no price floor leads to universal access, since the elastic-supply optimum excludes some firms at every input price of at least $w^T$.
\end{example}

\subsubsection{Substitutes}
\label{sec:floor-substitutes}
Next, we discuss the effect of price floors when the technology substitutes for the input, which we suppose throughout this section. In this case, there is a unique input price $w^\dagger\in[w^U,w^*]$ such that $R^{\rm e}(w^\dagger)=R^*$, that is, at which the elastic-supply optimum earns as much as the unregulated optimum, and $w^\dagger<w^*$ if and only if the unregulated optimum is not the elastic-supply optimum at $w^*$ (see \cref{app:proof-floor-substitutes}). 

\begin{proposition}[Price floors with substitutes]
\label{prop:floor-substitutes}
The monopoly optima under a price floor $\underline w$ are as follows.
\begin{enumerate}[(i)]
\item Under a price floor $\underline w<w^\dagger$, any unregulated optimum remains optimal.
\item Under the price floor $\underline w=w^\dagger$, any unregulated optimum remains optimal, and the elastic-supply optimum at $\underline w$ is optimal as well.
\item Under a price floor $\underline w>w^\dagger$, the input price is $\underline w$, the seller's mechanism is the elastic-supply optimum at $\underline w$, and the equilibrium quantity of the input is $x^{\rm e}(\underline w)<S(\underline w)$.
\end{enumerate}
Under a price floor $\underline w\in(w^\dagger,w^*]$, relative to the unregulated optimum, the equilibrium quantity and supplier surplus are lower, the seller's revenue is higher, and a positive mass of firms gains access to the technology.
\end{proposition}

\cref{prop:floor-substitutes} shows that a price floor below the unregulated input price can lower the input price and the equilibrium quantity, and that it then leaves the excess supply $S(\underline w)-x^{\rm e}(\underline w)$. To see the intuition, recall that the seller withholds the technology in order to keep the input price high, since the input price would decrease if the technology replaced more of the input. A price floor limits how far the input price can decrease, and such displacement would thus cost the seller less. If the price floor is above $w^\dagger$, the technology would replace more of the input, and the input price would decrease to the price floor: this is the opposite of the effect of a minimum wage under monopsony. The input price is marked up, and a price floor lowers the equilibrium quantity although it is below the prevailing input price.

As \cref{prop:floor-substitutes} shows that the seller benefits at the expense of the input suppliers, a natural question is whether total surplus could increase under a price floor. To make this comparison, we suppose, as for \cref{prop:floor-welfare}, that the technology changes every firm's input demand by the same amount and that the ironed virtual value is strictly increasing in $\theta$ outside the intervals of types over which the virtual value is ironed. When a price floor leaves excess supply, total surplus also depends on which suppliers sell the input. We suppose that firms then buy the input from the suppliers with the lowest costs, so that the cost of supplying the quantity $x$ of the input is $C(x)$, as when the input market clears. For the comparison of total surplus in part (iii) of the next proposition, we also suppose that the technology does not lower any firm's output at the input price $w^*$, that is, $\Psi_1(\theta,x_1^*(\theta,w^*))\ge\Psi_0(\theta,x_0^*(\theta,w^*))$ for all $\theta$.\footnote{\label{fn:output-not-lower}This condition holds, for example, when the technology replaces some units of the input and adds a gain that needs no inputs, as in \cref{sec:improvement}. Total surplus is also strictly higher under the weaker condition that, at the input price $w^*$, the output that a firm gives up with access to the technology is worth less than the units of the input that the technology saves, valued at their marginal cost (see \eqref{eq:floor-surplus-bound} in \cref{app:proof-floor-substitutes-surplus}).}

\begin{proposition}[Surplus with substitutes]
\label{prop:floor-substitutes-surplus}
Under a price floor $\underline w\in(w^\dagger,w^*]$, relative to the unregulated optimum,
\begin{enumerate}[(i)]
\item almost every firm has at least as much access to the technology;
\item almost every firm earns weakly more net of its transfer;
\item total surplus is strictly higher.
\end{enumerate}
\end{proposition}

\cref{prop:floor-substitutes-surplus} implies that, when the technology substitutes for the input, a price floor between $w^\dagger$ and $w^*$ redistributes surplus from the suppliers of the input to the seller and to firms, and that it can also raise total surplus. Indeed, the suppliers of the input lose and the seller gains (\cref{prop:floor-substitutes}), whereas firms pay a lower input price, and almost every firm keeps weakly more of its value of technology access. To see the intuition for total surplus, note that the price floor leads the seller to serve more firms, and the firms that gain access to the technology produce at least as much with less of the input, which saves the cost of supplying it. Total surplus can be higher even when the technology lowers a firm's output, as in \cref{ex:labor-saving-output}.

\begin{figure}[htbp]
\centering
\begin{tikzpicture}
\begin{axis}[flooraxis,xmin=.53,xmax=.74,ymin=.625,ymax=.816,
 title={(a) Input price $w$},xlabel={Quantity of the input $x$},
 xtick={.575,.6875},xticklabels={$23/40$,$11/16$},
 ytick={.66666667,.7,.75},yticklabels={$w^U$,$7/10$,$w^*$}]
\draw[floorguide] (axis cs:.53,.75)--(axis cs:.6875,.75)--(axis cs:.6875,.625)
 (axis cs:.53,.6666667)--(axis cs:.58333333,.6666667)
 (axis cs:.575,.70)--(axis cs:.575,.625);
\addplot[floorpath] coordinates {(.53125,.625)(.74,.792)};
\addplot[black,thin] coordinates {(.671,.816)(.71875,.625)};
\addplot[black,thin] coordinates {(.546,.816)(.59375,.625)};
\draw[black!65,densely dashed] (axis cs:.53,.7)--(axis cs:.74,.7);
\draw[black,<->,>=stealth,semithick] (axis cs:.578,.7)--(axis cs:.625,.7);
\node[floorlabel,anchor=south east] at (axis cs:.747,.797) {supply};
\node[floorlabel,anchor=west] at (axis cs:.561,.773) {$Q=1$};
\draw[black!65,thin] (axis cs:.674,.64)--(axis cs:.715,.64);
\node[floorlabel,anchor=east] at (axis cs:.676,.64) {$Q=3/4$};
\floorpoint{.6875}{.75}{black}\floorpoint{.58333333}{.66666667}{white}\floorpoint{.575}{.7}{black}
\node[floorlabel,anchor=west] at (axis cs:.694,.746) {$A$};
\node[floorlabel,anchor=north west] at (axis cs:.586,.665) {$B$};
\node[floorlabel,anchor=south east] at (axis cs:.57,.703) {$C$};
\end{axis}
\begin{axis}[flooraxis,at={(5.46cm,0)},xmin=.5,xmax=1,ymin=.0795,ymax=.1025,
 title={(b) Seller's revenue},xlabel={Share of firms served $Q$},
 xtick={.5,.75,.9,1},xticklabels={$1/2$,$3/4$,$9/10$,$1$},
 ytick={.083333333,.09375,.1},yticklabels={$1/12$,$3/32$,$1/10$}]
\draw[floorguide] (axis cs:.5,.09375)--(axis cs:.75,.09375)--(axis cs:.75,.0795)
 (axis cs:.5,.1)--(axis cs:1,.1)
 (axis cs:.5,.083333333)--(axis cs:1,.083333333)--(axis cs:1,.0795)
 (axis cs:.90,.0795)--(axis cs:.90,.09);
\addplot[flooralt,domain=.90:1,samples=31] {x*(1/4-x/6)};
\addplot[floorpath,domain=.5:.90,samples=121] {x*(1/4-x/6)};
\addplot[floorpath] coordinates {(.90,.09)(1,.10)};
\draw[black!70,thin] (axis cs:.85,.0985)--(axis cs:.966,.0966);
\node[floorlabel,anchor=east] at (axis cs:.852,.0985) {$\underline w=7/10$};
\draw[black!70,thin] (axis cs:.869,.0868)--(axis cs:.955,.08674);
\node[floorlabel,anchor=east,fill=white] at (axis cs:.87,.0868) {no floor};
\floorpoint{.75}{.09375}{black}\floorpoint{1}{.083333333}{white}\floorpoint{1}{.1}{black}
\node[floorlabel,anchor=south] at (axis cs:.75,.0940) {$A$};
\node[floorlabel,anchor=north east] at (axis cs:.992,.0831) {$B$};
\node[floorlabel,anchor=south east] at (axis cs:.99,.10015) {$C$};
\end{axis}
\begin{axis}[flooraxis,at={(11.02cm,0)},xmin=.625,xmax=.75,ymin=.523,ymax=.715,
 title={(c) Equilibrium quantity $x$},xlabel={Price floor $\underline w$},
 xtick={.66666667,.6875,.7,.75},xticklabels={$w^U$,$w^\dagger\kern6pt$,$\kern10pt 7/10$,$w^*$},
 ytick={.575,.6875},yticklabels={$23/40$,$11/16$}]
\draw[floorguide] (axis cs:.625,.575)--(axis cs:.7,.575)--(axis cs:.7,.523)
 (axis cs:.6875,.523)--(axis cs:.6875,.6875)
 (axis cs:.66666667,.58333333)--(axis cs:.66666667,.523);
\addplot[flooralt] coordinates {(.625,.583333333)(.666666667,.583333333)(.6875,.578125)};
\addplot[floorpath] coordinates {(.625,.6875)(.6875,.6875)};
\addplot[floorpath] coordinates {(.6875,.578125)(.75,.5625)};
\draw[floorarrow] (axis cs:.66666667,.68)--(axis cs:.66666667,.591);
\floorpoint{.66666667}{.6875}{black}\floorpoint{.66666667}{.58333333}{white}\floorpoint{.7}{.575}{black}
\node[floorlabel,anchor=south west] at (axis cs:.667,.689) {$A$};
\node[floorlabel,anchor=north east] at (axis cs:.665,.576) {$B$};
\node[floorlabel,anchor=south west] at (axis cs:.703,.579) {$C$};
\floorpoint{.6875}{.6875}{black}\floorpoint{.6875}{.578125}{black}
\node[floorlabel,anchor=east] at (axis cs:.662,.61) {$Q=1$};
\end{axis}
\end{tikzpicture}
\caption{A price floor when the technology substitutes for the input, in \cref{ex:labor-saving-output}.}
\label{fig:floor-substitutes}
\fignote{The filled dots $A$ and $C$ mark the optima without a price floor and under a price floor of $7/10$, respectively. At $B$, every firm has access without a price floor. In panel (a), the horizontal arrow marks the excess supply of $1/20$ at $C$. In panel (b), the revenue curves without the floor (dashed) and with it (solid) coincide for $Q\le 9/10$. In panel (c), the solid lines give the equilibrium quantity and the dashed line holds $Q$ at one. The quantity falls by $5/48$ from $A$ to $B$ at $\underline w=w^U$ and by $1/120$ from $B$ to $C$ at $Q=1$. The two dots at $w^\dagger$ mark the equilibrium quantities $11/16$ and $37/64$.}
\end{figure}
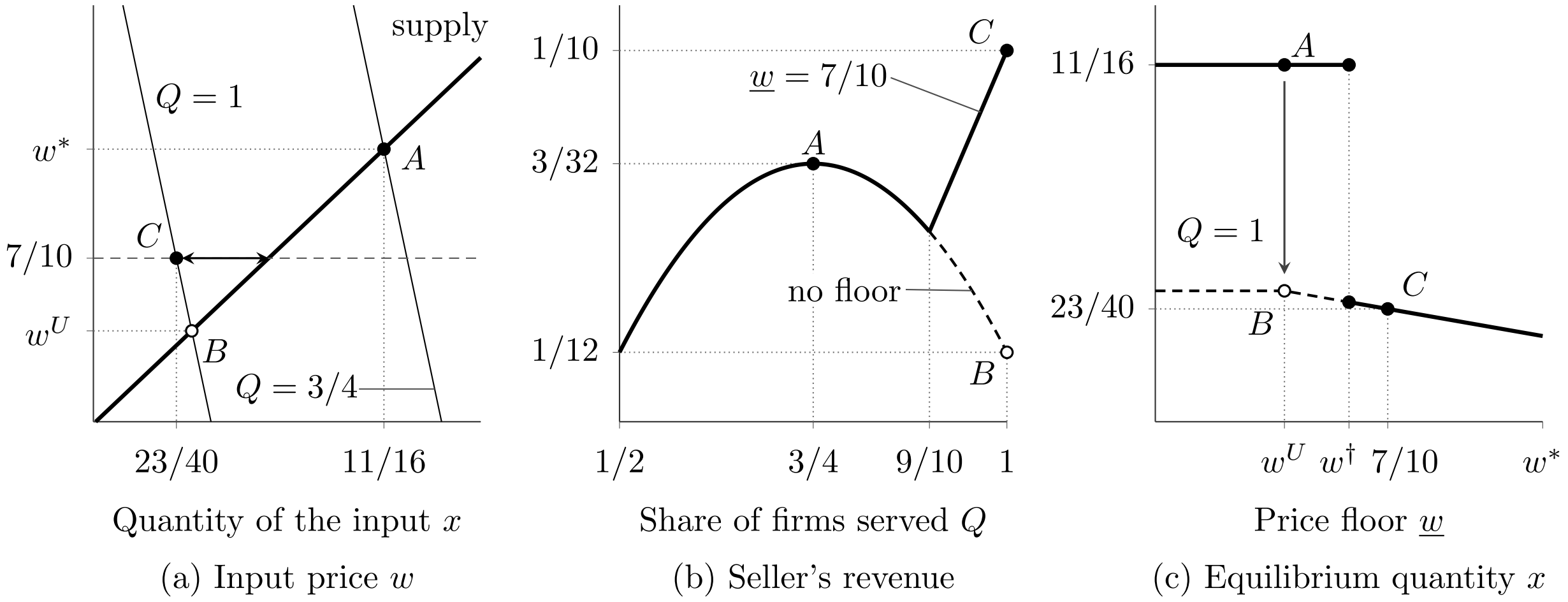

Without a price floor, the seller serves three quarters of the firms at $w^*=3/4$ (\cref{fig:floor-substitutes}). A price floor between $w^U=2/3$ and $w^*$ leaves the seller's revenue at this share unchanged. Under universal access, however, the floor limits the fall in the input price and thus makes the input savings from the technology more valuable. At $w^\dagger=11/16$, the seller earns $w^\dagger/2-1/4=3/32$ under universal access and is indifferent between the two shares. A price floor of $7/10$ raises revenue under universal access from $1/12$ to $1/10$, exceeding the $3/32$ the seller earns at the unregulated optimum. The seller therefore serves every firm. The input price falls from $3/4$ to $7/10$ and the equilibrium quantity from $11/16$ to $23/40$.

In this example, the technology lowers a firm's output by $1/4$, but it saves half a unit of the input, whose marginal cost exceeds $1/2$. Total surplus is about $2.54$ at the unregulated optimum and about $2.57$ under the price floor $7/10$, which is close to its value in a competitive market for the technology.

\begin{remark}[High price floors]\label{rem:floor-above}
Under a price floor above $w^*$, the seller's mechanism is also the elastic-supply optimum at the price floor, by part (iii) of \cref{prop:floor-substitutes}. Such a price floor raises the input price, and it raises the seller's revenue, since a higher input price raises every firm's value of technology access. In fact, the seller's revenue is strictly increasing in the price floor above $w^\dagger$ (see \cref{lem:given-wage-revenue}).
\end{remark}

\subsection{Technological Improvement}
\label{sec:improvement}
In this section, we show how rationing changes the effects of an improvement of the technology. We consider two kinds of improvement. The first allows a technology that substitutes for an input, such as an automation technology that substitutes for labor, to replace more of the input at each firm. The second allows a technology that complements an input, such as a technology that creates new tasks for labor, to employ more of the input at each firm. We call the first an \emph{input-displacing} improvement and the second an \emph{input-reinstating} improvement.\footnote{The two terms follow the displacement effect of automation and the reinstatement effect of new tasks in \citet{acemoglurestrepo2019}.} If the market for the technology were competitive, every firm would have access to the technology. An input-displacing improvement would then lower the input price and the equilibrium quantity of the input, an input-reinstating improvement would raise them, and both would raise total surplus. We show that artificial scarcity---in particular, rationing---reverses these effects. Once the seller rations access to the technology, an input-displacing improvement raises the input price and the equilibrium quantity (\cref{prop:progress}), an input-reinstating improvement lowers them (\cref{prop:progress-c}), and both lower total surplus. For both kinds of improvement, the seller's revenue is the highest at a level of the technology at which the seller still serves every firm (\cref{prop:progress-revenue}). To isolate the effect of rationing, we focus on the case of identical firms, so that the seller has no motive to exclude, and all artificial scarcity would be rationing. In \cref{app:improvement-differ}, we show that the results extend to the case of heterogeneous firms.

Throughout this section, suppose that $n=1$ and that the supply of the input is not perfectly elastic. Suppose also that firms are identical. A firm without access to the technology uses $x_0^*(w)$ units of the input at the input price $w$. When no firm has the technology, the input price is $w^N$ and the equilibrium quantity of the input is $x^N:=S(w^N)>0$.

\subsubsection{Input-Displacing Improvement}
\label{sec:improvement-substitutes}
We first consider input-displacing technology improvements. In the spirit of \citet{acemoglurestrepo2018,acemoglurestrepo2019}, consider a family of production functions parameterized by $\alpha\in(0,x^N]$, where $\Psi_0$ is the production function without access to the technology and
\[
\Psi_1(x;\alpha)=b+\Psi_0(x+\alpha),\qquad b>0,\quad 0<\alpha\le x^N.
\]
In other words, the technology replaces $\alpha$ units of the input, and it adds $b$ to output. We refer to $\alpha$ as the \emph{displacement level} of the technology, which an input-displacing improvement increases, and to $b$ as its \emph{fixed benefit}. At every attainable input price, a firm with access to the technology uses $\alpha$ fewer units of the input than a firm without the technology, and hence the value of technology access is $b+\alpha w$. Let
\[
E(w):=x_0^*(w)-S(w)
\]
denote the \emph{excess input demand without the technology}. We assume throughout this section that $E$ is log-concave on $[W(0),w^N)$, where it is positive. This condition holds when the marginal product of the input without access to the technology, $\Psi_0'$, is concave where it is positive and the inverse supply $W$ is concave, since $x_0^*$ is then concave and $S$ is convex in the input price on this interval, and in particular when both are linear, as in \cref{ex:automation}.

When a share $Q$ of firms has access to the technology, the technology replaces $\alpha Q$ units of the input in the economy, and the input market clears at the input price $w$ at which $E(w)=\alpha Q$. Since the seller collects $b+\alpha w$ from a share $E(w)/\alpha$ of firms, its revenue at the input price $w$ is
\[
\Bigl(\frac{b}{\alpha}+w\Bigr)E(w).
\]
Thus, the seller is in the position of a monopolist that sells $E(w)$ units of a substitute for the input at the price $w$, and that collects an additional $b/\alpha$ per unit. This monopolist cannot lower the input price below $w^U(\alpha)$, the input price under universal access, at which $E(w)=\alpha$. The log-concavity of $E$ is the usual regularity condition on demand in monopoly pricing.

At every displacement level, the share $Q$ of firms with access to the technology and the input price at a monopoly optimum are unique, and there exists a displacement level $\underline\alpha\in(0,x^N]$ such that the seller serves every firm if $\alpha\le\underline\alpha$ and rations the technology otherwise (see \cref{app:proof-progress}).

\begin{proposition}[An input-displacing improvement]
\label{prop:progress}
As the displacement level increases above $\underline\alpha$,
\begin{enumerate}[(i)]
\item the share $Q$ and the quantity $\alpha Q$ of the input that the technology replaces strictly decrease;
\item the input price, the equilibrium quantity of the input, and supplier surplus strictly increase;
\item total surplus strictly decreases.
\end{enumerate}
\end{proposition}

As long as the seller serves every firm, an input-displacing improvement has the same effects as in a competitive market for the technology. That is, as the displacement level increases below $\underline\alpha$, the input price and the equilibrium quantity strictly decrease, and total surplus strictly increases (see \cref{app:proof-progress}). According to \cref{prop:progress}, once the seller rations access to the technology, an improvement instead benefits the suppliers of the input, and it lowers total surplus. The equilibrium quantity of the input is therefore the lowest, and total surplus is the highest, at the displacement level $\underline\alpha$.

To see the intuition, note that, on each unit of the input that the technology replaces, the seller collects the input price $w$ that the firm saves and the fixed benefit per unit, $b/\alpha$. Letting the technology replace one more unit lowers the input price, and thus what the seller collects on every other unit. When the seller rations access to the technology, this loss equals what it collects on the additional unit, $b/\alpha+w$. A higher displacement level lowers the fixed benefit per unit and leaves this loss unchanged. The seller would therefore let the technology replace less of the input in total, which raises the input demand, and thus the input price and the equilibrium quantity.

The same comparison determines whether the seller rations. The seller rations at the displacement level $\alpha$ if and only if, when every firm has access to the technology, the last unit that the technology replaces lowers what the seller collects on the other units in total by more than the amount $b/\alpha+w$ that the seller collects on it, that is, if and only if
\[
-\frac{wE'(w)}{E(w)}<\frac{\alpha w}{b+\alpha w}
\]
at the input price $w=w^U(\alpha)$ (see \cref{app:progress-threshold}). In other words, the seller rations if and only if the elasticity of the excess input demand without the technology is below the share of the input costs that the technology saves, $\alpha w$, in the value of technology access. Since $E'(w)=x_0^{*\prime}(w)-S'(w)$, this elasticity is lower, and the condition is easier to satisfy, when the supply of the input is less elastic at the input price $w^U(\alpha)$.

To see why total surplus decreases, we decompose the change in total surplus in the spirit of \citet{hulten1978}. Suppose that the displacement level increases from $\alpha$ by $\Delta\alpha>0$. Let $Q$ and $w$ denote the share of firms with the technology and the input price before the improvement, and let $Q'$ denote the share of firms with the technology after the improvement. Moreover, let $\Delta Q$, $\Delta(\alpha Q)$, and $\Delta\TS$ denote the changes in the share of firms with the technology, in the quantity of the input that the technology replaces, and in total surplus, respectively. Then
\begin{equation}\label{eq:progress-decomposition}
\Delta\TS=\underbrace{Q'\,w\,\Delta\alpha}_{\text{firms that keep the technology}}+\underbrace{(\bar w-w)\,\Delta(\alpha Q)}_{\text{change in the input price}}+\underbrace{(b+\alpha w)\,\Delta Q}_{\text{firms that lose the technology}},
\end{equation}
where $\bar w$ is an input price between the input prices before and after the improvement (see \cref{app:proof-progress}).

The first two terms in \eqref{eq:progress-decomposition} are those of Hulten's theorem, and the third term is the effect of the change in which firms have access to the technology. The first term is the gain at the firms that keep the technology, each of which replaces $\Delta\alpha$ more units of the input at the input price $w$. According to Hulten's theorem, a gain of this kind is the entire first-order effect of an improvement on total surplus in a competitive economy, and \citet{acemoglu2025} uses a calculation of this kind to assess the aggregate gains from AI. The second term is the effect of the change in the input price, and thus of the changes in how much of the input each firm uses. As in Hulten's theorem, this term is of second order, since the input market is competitive, and hence the marginal product of the input at every firm equals the marginal cost of supplying it. Accordingly, the second term multiplies $\Delta(\alpha Q)$ by a part of the change in the input price. In contrast, the third term is of first order. Indeed, a firm that loses access to the technology loses $b+\alpha w>0$, its value of technology access before the improvement, whereas giving a firm access to the technology costs nothing. In a competitive market for the technology, every firm has access to it before and after the improvement, and thus the third term is zero. When the seller rations access to the technology, both $\alpha Q$ and $Q$ decrease and the input price increases by \cref{prop:progress}. Hence, the second term is negative, and the first and third terms sum to $w\,\Delta(\alpha Q)+b\,\Delta Q<0$. That is, the loss in the third term exceeds the gain in the first term, and total surplus decreases.

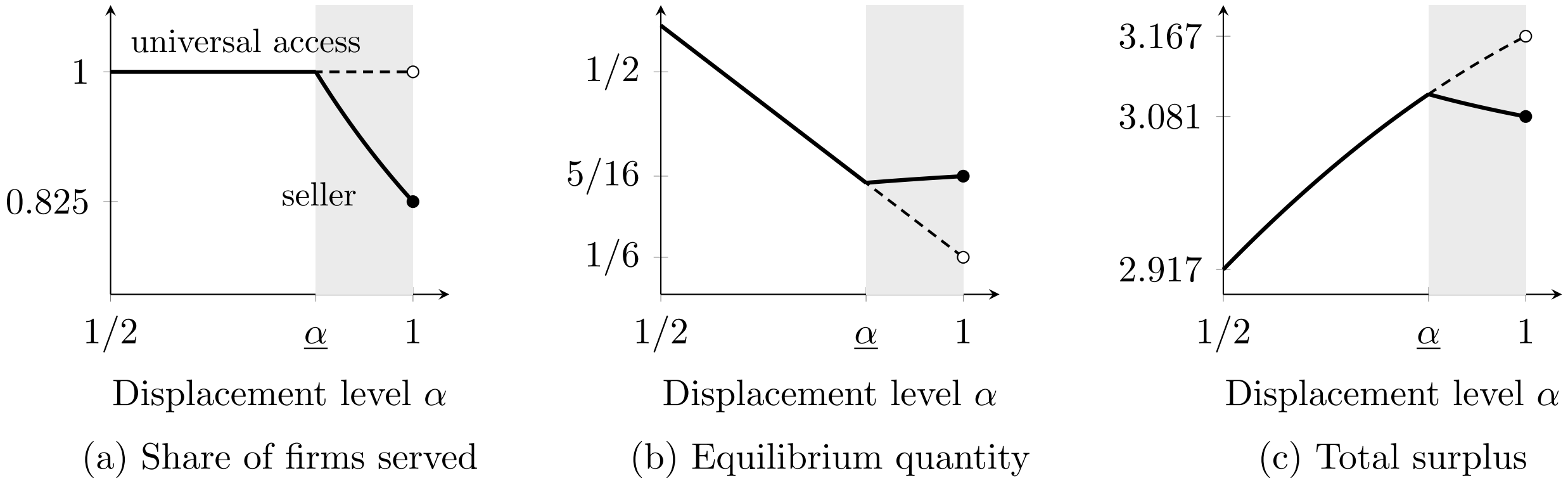
\begin{figure}[htbp]
\centering
\begin{tikzpicture}
\begin{axis}[
width=.31\textwidth,height=4.6cm,
xmin=.5,xmax=1.06,ymin=.7,ymax=1.09,
xlabel={Displacement level $\alpha$},panel caption below,title={\small\strut (a) Share of firms served},
xtick={.5,.839354,1},xticklabels={$1/2$,$\underline\alpha$,$1$},
ytick={.825,1},yticklabels={$0.825$,$1$},
axis lines=left,tick label style={font=\small},label style={font=\small},
xticklabel style={text height=1.6ex},
clip=false]
\path[fill=black!8] (axis cs:.839354,.7) rectangle (axis cs:1,1.09);
\addplot[black,thick,densely dashed,domain=.5:1] {1};
\addplot[black,very thick,domain=.5:.839354] {1};
\addplot[black,very thick,domain=.839354:1,samples=60] {.75/x+.075/(x*x)};
\addplot[only marks,mark=*,mark size=1.7pt] coordinates {(1,.825)};
\addplot[only marks,mark=*,mark size=1.7pt,mark options={fill=white}] coordinates {(1,1)};
\node[font=\footnotesize,anchor=south west] at (axis cs:.51,1.008) {universal access};
\node[font=\footnotesize,anchor=north east] at (axis cs:.93,.87) {seller};
\end{axis}
\end{tikzpicture}%
\hfill
\begin{tikzpicture}
\begin{axis}[
width=.31\textwidth,height=4.6cm,
xmin=.5,xmax=1.06,ymin=.1,ymax=.62,
xlabel={Displacement level $\alpha$},panel caption below,title={\small\strut (b) Equilibrium quantity},
xtick={.5,.839354,1},xticklabels={$1/2$,$\underline\alpha$,$1$},
ytick={.16667,.3125,.5},yticklabels={$1/6$,$5/16$,$1/2$},
axis lines=left,tick label style={font=\small},label style={font=\small},
xticklabel style={text height=1.6ex},
clip=false]
\path[fill=black!8] (axis cs:.839354,.1) rectangle (axis cs:1,.62);
\addplot[black,thick,densely dashed,domain=.5:1] {1-5*x/6};
\addplot[black,very thick,domain=.5:.839354] {1-5*x/6};
\addplot[black,very thick,domain=.839354:1,samples=60] {.375-.0625/x};
\addplot[only marks,mark=*,mark size=1.7pt] coordinates {(1,.3125)};
\addplot[only marks,mark=*,mark size=1.7pt,mark options={fill=white}] coordinates {(1,.16667)};
\end{axis}
\end{tikzpicture}%
\hfill
\begin{tikzpicture}
\begin{axis}[
width=.31\textwidth,height=4.6cm,
xmin=.5,xmax=1.06,ymin=2.89,ymax=3.2,
xlabel={Displacement level $\alpha$},panel caption below,title={\small\strut (c) Total surplus},
xtick={.5,.839354,1},xticklabels={$1/2$,$\underline\alpha$,$1$},
ytick={2.91667,3.080625,3.16667},yticklabels={$2.917$,$3.081$,$3.167$},
axis lines=left,tick label style={font=\small},label style={font=\small},
xticklabel style={text height=1.6ex},
clip=false]
\path[fill=black!8] (axis cs:.839354,2.89) rectangle (axis cs:1,3.2);
\addplot[black,thick,densely dashed,domain=.5:1,samples=60] {3.225-(1-2*x/3)^2/8-(1-5*x/6)/5-2*(1-5*x/6)^2/5};
\addplot[black,very thick,domain=.5:.839354,samples=40] {3.225-(1-2*x/3)^2/8-(1-5*x/6)/5-2*(1-5*x/6)^2/5};
\addplot[black,very thick,domain=.839354:1,samples=60]
 {3.125-(.5-.05/x)^2/8+(.75/x+.075/(x*x))/10-(.375-.0625/x)/5-2*(.375-.0625/x)^2/5};
\addplot[only marks,mark=*,mark size=1.7pt] coordinates {(1,3.080625)};
\addplot[only marks,mark=*,mark size=1.7pt,mark options={fill=white}] coordinates {(1,3.16667)};
\end{axis}
\end{tikzpicture}
\caption{The share of firms with access to the technology, the equilibrium quantity of the input, and total surplus at each displacement level, in the economy of \cref{ex:automation} with the fixed benefit $b=1/10$.}
\label{fig:progress}
\fignote{The solid lines are the monopoly optimum, and the dashed lines are universal access. The two coincide up to $\underline\alpha\approx0.84$, and the seller rations the technology in the shaded region.}
\end{figure}

To illustrate \cref{prop:progress}, consider the economy of \cref{ex:automation}, except that a firm with access to the technology produces $1/10+\Psi_0(x+\alpha)$ with $\alpha\le1$. Then $E(w)=3(1-w)/2$ and $\underline\alpha=(15+\sqrt{345})/40\approx0.84$. As the displacement level increases from $0.85$ to $1$, the share of firms with the technology decreases from $0.99$ to $0.825$. The input price increases from $0.441$ to $0.450$ and the equilibrium quantity of the input increases from $0.301$ to $0.313$, whereas total surplus decreases from $3.103$ to $3.081$. In \eqref{eq:progress-decomposition}, the first term is $0.055$, the second term is $-0.0001$, and the third term is $-0.077$. In a competitive market for the technology, the same improvement would lower the input price from $0.433$ to $0.333$ and the equilibrium quantity from $0.292$ to $0.167$, and it would raise total surplus from $3.109$ to $3.167$. In \eqref{eq:progress-decomposition}, the first term is then $0.065$, the second term is $-0.0075$, and the third term is zero, since every firm has access to the technology before and after the improvement. \cref{fig:progress} plots the share of firms with access to the technology, the equilibrium quantity of the input, and total surplus against the displacement level.

\subsubsection{Input-Reinstating Improvement}
\label{sec:improvement-complements}
We next consider input-reinstating technology improvements. Again in the spirit of \citet{acemoglurestrepo2018,acemoglurestrepo2019}, consider a family of production functions parameterized by $\alpha>0$, where
\[
\Psi_1(x;\alpha)=b+\max_{0\le y\le\min\{\alpha,x\}}\bigl\{\beta y+\Psi_0(x-y)\bigr\},\qquad b>0,\quad \beta>0.
\]
In other words, a firm with the technology can assign up to $\alpha$ units of the input to new tasks, each of which produces $\beta$, and the technology adds $b$ to output. We refer to $\alpha$ as the \emph{reinstatement level} of the technology, which an input-reinstating improvement increases, and to $b$ as its fixed benefit, as before.\footnote{At the input price $\beta$, a firm with access to the technology is indifferent among all $y\in[0,\alpha]$. Its input choice is unique at every input price, as \cref{ass:production} requires, if the new tasks produce $\beta y+\kappa y(\alpha-y)$ in place of $\beta y$, for a sufficiently small $\kappa>0$. This changes neither the input choice nor the output of a firm with the technology at any attainable input price.} Let
\[
E_c(w):=S(w)-x_0^*(w)
\]
denote the \emph{excess input supply without access to the technology}, which is zero at the input price $w^N$ and strictly increasing in the input price. We consider the reinstatement levels $\alpha\in(0,\bar\alpha]$, where $\bar\alpha<E_c(\beta)$, so that every attainable input price is below $\beta$. At every attainable input price, a firm with the technology then assigns $\alpha$ units of the input to the new tasks and uses $\alpha$ more units of the input than a firm without access to the technology, and hence the value of technology access is $b+\alpha(\beta-w)$. We assume that $E_c$ is log-concave on $(w^N,\beta]$, where it is positive. This is the counterpart of the condition on $E$ above. It holds when the marginal product of the input without access to the technology, $\Psi_0'$, is convex where it is positive and the inverse supply $W$ is convex, since $x_0^*$ is then convex and $S$ is concave in the input price on this interval, and in particular when both are linear.

When a share $Q$ of firms has access to the technology, the new tasks employ $\alpha Q$ units of the input in the economy, and the input market clears at the input price $w$ at which $E_c(w)=\alpha Q$. Since the seller collects $b+\alpha(\beta-w)$ from a share $E_c(w)/\alpha$ of firms, its revenue at the input price $w$ is
\[
\Bigl(\frac{b}{\alpha}+\beta-w\Bigr)E_c(w).
\]
Thus, the seller is in the position of a monopsonist that buys $E_c(w)$ units of the input at the price $w$, that values each unit at $\beta$, and that collects an additional $b/\alpha$ per unit. This monopsonist cannot raise the input price above $w^U(\alpha)$, the input price under universal access, at which $E_c(w)=\alpha$.

At every reinstatement level, the share $Q$ of firms with access to the technology and the input price at a monopoly optimum are unique, and there exists a reinstatement level $\underline\alpha\in(0,\bar\alpha]$ such that the seller serves every firm if $\alpha\le\underline\alpha$ and rations the technology otherwise (see \cref{app:proof-progress-c}).

\begin{proposition}[An input-reinstating improvement]
\label{prop:progress-c}
As the reinstatement level increases above $\underline\alpha$,
\begin{enumerate}[(i)]
\item the share $Q$ and the quantity $\alpha Q$ of the input that the new tasks employ strictly decrease;
\item the input price, the equilibrium quantity of the input, and supplier surplus strictly decrease;
\item total surplus strictly decreases.
\end{enumerate}
\end{proposition}

\cref{prop:progress,prop:progress-c} together show that rationing reverses the effects of an improvement, whether it is input-displacing or input-reinstating. In a competitive market for the technology, an input-reinstating improvement would raise the input price and the equilibrium quantity of the input, and it would raise total surplus. The same holds as long as the seller serves every firm. That is, as the reinstatement level increases below $\underline\alpha$, the input price and the equilibrium quantity strictly increase, and total surplus strictly increases (see \cref{app:proof-progress-c}). Once the seller rations access to the technology, the same improvement instead hurts the suppliers of the input, and it lowers total surplus. The equilibrium quantity of the input and total surplus are therefore the highest at the reinstatement level $\underline\alpha$.

To see the intuition, note that, on each unit of the input that the new tasks employ, the seller collects the amount $\beta-w$ that the firm earns on this unit and the fixed benefit per unit, $b/\alpha$. Letting the new tasks employ one more unit raises the input price, and thus lowers what the seller collects on every other unit. When the seller rations access to the technology, this loss equals what it collects on the additional unit, $b/\alpha+\beta-w$. A higher reinstatement level lowers the fixed benefit per unit and leaves this loss unchanged. The seller would therefore let the new tasks employ less of the input in total, which lowers the input demand, and thus the input price and the equilibrium quantity.

The same comparison determines whether the seller rations. The seller rations at the reinstatement level $\alpha$ if and only if, when every firm has access to the technology, the last unit that the new tasks employ lowers what the seller collects on the other units in total by more than the amount $b/\alpha+\beta-w$ that the seller collects on it, that is, if and only if
\[
\frac{wE_c'(w)}{E_c(w)}<\frac{\alpha w}{b+\alpha(\beta-w)}
\]
at the input price $w=w^U(\alpha)$ (see \cref{app:progress-threshold}). In other words, the seller rations if and only if the elasticity of the excess input supply without access to the technology is below the ratio of the input costs of the new tasks, $\alpha w$, to the value of technology access. Since $E_c'(w)=S'(w)-x_0^{*\prime}(w)$, this elasticity is lower, and the condition is easier to satisfy, when the supply of the input is less elastic at the input price $w^U(\alpha)$.

The same decomposition explains why total surplus decreases. With the notation of \eqref{eq:progress-decomposition}, when the reinstatement level increases from $\alpha$ by $\Delta\alpha>0$,
\begin{equation}\label{eq:progress-c-decomposition}
\Delta\TS=\underbrace{Q'(\beta-w)\,\Delta\alpha}_{\text{firms that keep the technology}}+\underbrace{(w-\bar w)\,\Delta(\alpha Q)}_{\text{change in the input price}}+\underbrace{\bigl[b+\alpha(\beta-w)\bigr]\Delta Q}_{\text{firms that lose the technology}},
\end{equation}
where $\alpha Q$ is the quantity of the input that the new tasks employ and $\bar w$ is an input price between the input prices before and after the improvement (see \cref{app:proof-progress-c}). Each firm that keeps the technology assigns $\Delta\alpha$ more units of the input to the new tasks, and each of these units produces $\beta$ and costs the input price $w$. Each firm that loses access to the technology loses its value of technology access before the improvement. As with an input-displacing improvement, the first two terms in \eqref{eq:progress-c-decomposition} are those of Hulten's theorem, the second term is of second order, and the third term is the first-order effect of the change in which firms have access to the technology. When the seller rations access to the technology, $\alpha Q$, $Q$, and the input price decrease by \cref{prop:progress-c}. Hence, the second term is negative, and the first and third terms sum to $(\beta-w)\,\Delta(\alpha Q)+b\,\Delta Q<0$, since $w<\beta$. Therefore, total surplus decreases.

\subsubsection{The Seller's Revenue}
\label{sec:improvement-revenue}
The next result describes how the seller's revenue changes with the displacement level or the reinstatement level, for each of the two kinds of improvement. In statements that cover both kinds of improvement, we refer to $\alpha$ as the \emph{level} of the technology.

\begin{proposition}[The seller's revenue]
\label{prop:progress-revenue}
For each of the two kinds of improvement, there exists a level $\alpha^R\in(0,\underline\alpha]$ such that the seller's revenue is strictly increasing in the level below $\alpha^R$ and strictly decreasing in the level above $\alpha^R$.
\end{proposition}

According to \cref{prop:progress-revenue}, the seller's revenue is single-peaked in the level, and it is the highest at a level at which the seller still serves every firm. An improvement beyond this level therefore lowers the seller's revenue, whether or not the seller rations access to the technology. To see the intuition, note that, when the seller serves every firm, it collects the fixed benefit $b$ from each firm, whatever the level, plus the revenue of a monopolist that sells $\alpha$ units of a substitute for the input, or the profit of a monopsonist that buys $\alpha$ units of the input. A higher level means a larger quantity for this monopolist or monopsonist. This part of the seller's revenue would thus increase with the level only up to the level $\alpha^R$ at which this quantity is the one that the monopolist or the monopsonist would choose, and it would decrease beyond this level. Moreover, since the seller also collects the fixed benefit from each firm that it serves, it wants to serve more firms than the monopolist or the monopsonist would, and hence it still serves every firm at the level $\alpha^R$. In \cref{ex:automation} with the fixed benefit $1/10$, the seller's revenue is the highest at the level $\alpha^R=3/4$, whereas $\underline\alpha\approx0.84$. Between these two levels, an improvement raises total surplus but lowers the seller's revenue.

Note that we take the improvement as given. By \cref{prop:progress-revenue}, the seller itself would not choose a level above $\alpha^R$, and hence it would not choose a level at which it rations access to the technology.

\begin{remark}[Heterogeneous firms]\label{rem:progress-differ}
\cref{prop:progress,prop:progress-c} extend to firms with heterogeneous fixed benefits, in which case the seller has a motive to exclude as well as a motive to ration (see \cref{prop:progress-differ}). As with identical firms, a higher level spreads the fixed benefit over more units of the input, which leads the seller to let the technology replace, or the new tasks employ, less of the input in total. When firms are heterogeneous, a given quantity $\alpha Q$ of the input that the technology replaces, or that the new tasks employ, also requires fewer firms at a higher level. The lowest type that the seller serves is then higher, and so is the virtual value of its fixed benefit, which makes serving it more attractive. This second effect arises from the motive for exclusion, and it works against the first. The first effect dominates, and the reversal continues to hold, when a one percent increase in the share of firms served lowers the virtual value of the fixed benefit of the lowest type served by less than one percent.
\end{remark}

\subsection{Entry}
\label{sec:entry}
In this section, we consider the consequences of the entry of low-value firms. Specifically, we compare the monopoly optimum before and after entry, and show that the seller may serve fewer low-value firms and fewer firms in total after entry.

Throughout this section, suppose that $n=1$, that the supply of the input is not perfectly elastic, and that firms' types are binary: $\Theta=\{\theta_L,\theta_H\}$, with $\theta_L<\theta_H$. Since entry changes the mass of firms, we do not normalize this mass to one in this section. Instead, the seller faces a mass $n_L$ of firms of type $\theta_L$ (low-value firms) and a mass $n_H$ of firms of type $\theta_H$ (high-value firms), and thus $F$ assigns probabilities $n_L/(n_L+n_H)$ and $n_H/(n_L+n_H)$ to $\theta_L$ and $\theta_H$, respectively. The entry of low-value firms raises $n_L$ to $n_L'>n_L$ and leaves $n_H$ unchanged.

We suppose that either $m(\theta_L,w)\ge m(\theta_H,w)>0$ or $m(\theta_L,w)\le m(\theta_H,w)<0$ at all input prices attainable before or after entry. That is, the technology either raises the input demand of both types or lowers the input demand of both types, and it changes the input demand of a low-value firm by weakly more. High-value firms then have a higher value of technology access and a weakly smaller shadow cost, and hence the seller gives them access to the technology first. For each mass $Q$ of firms with access to the technology after entry, consider the rule $q$ that gives high-value firms the technology first. Under $q$, the mass of high-value firms with the technology is $\min\{Q,n_H\}$. We also suppose that, under this rule, $Qv(\theta,w(q))$ is concave in $Q$ on $[0,n_L'+n_H]$ for both types after entry.\footnote{\label{fn:entry-concavity}For example, suppose that individual input demands are continuously differentiable and that $m(\theta,w)$ is nondecreasing in $w$ for both types. It then suffices that inverse supply and the input demands of both types, with and without the technology, be convex if the technology complements the input and concave if the technology substitutes for it. These conditions need only hold over the ranges attainable after entry (see \cref{app:proof-entry}).} This condition ensures that the seller's revenue after entry is concave in the mass of firms that it serves.

Let $(q^*,p^*,w^*)$ be a monopoly optimum before entry. To hold fixed the mass of each type with access to the technology after entry, consider the rule $\hat q$ given by
\[
n_L'\hat q(\theta_L)=n_Lq^*(\theta_L),\qquad \hat q(\theta_H)=q^*(\theta_H).
\]
When $q^*(\theta_L)>0$, the input-adjusted virtual value of a low-value firm under $\hat q$ after entry, $\varphi_{\lambda(\hat q)}(\theta_L,w(\hat q))$, is the seller's marginal revenue from serving low-value firms when the mass of each type with access to the technology is the same as before entry.

If the input supply were perfectly elastic, the entry of low-value firms would make serving them more attractive to the seller, just as in the standard screening model. Indeed, for any given positive probability of access to the technology for these firms, the seller would collect more from them and leave high-value firms the same information rent. When input prices respond to entry, however, \cref{prop:entry} below shows that the seller may serve fewer low-value firms and fewer firms in total.

\begin{proposition}[Entry of low-value firms]
\label{prop:entry}
The mass of low-value firms with access to the technology is less than $n_Lq^*(\theta_L)$ at every monopoly optimum after entry if and only if
\begin{equation}\label{eq:entry-condition}
q^*(\theta_L)>0\qquad\text{and}\qquad \varphi_{\lambda(\hat q)}(\theta_L,w(\hat q))<0.
\end{equation}
In this case, the total mass of firms with the technology also decreases.
\end{proposition}

To see the intuition, note that the entrants use the input as well, whereas the supply of the input is unchanged. Entry therefore raises the input demand at every input price, and hence the input price.\footnote{If $q^*(\theta_L)>0$ and low-value firms use no input without the technology at $w^*$, then under $\hat q$ the price is unchanged and the shadow cost weakly decreases. The seller then gives access to a strictly larger mass of low-value firms (see \cref{app:proof-entry}).} When the technology complements the input, a higher input price lowers the value of technology access of low-value firms, and the seller may no longer serve as many of them. When the technology substitutes for the input, the supply of the input can be less elastic at the higher quantity. Serving one more firm then lowers the input price, and hence every other firm's value of technology access, by more, and the seller may again serve fewer firms.

\begin{example}[Entry with complements]
\label{ex:entry-complements}
Suppose that $W(x)=1/4+x$ and that each firm uses one unit of the input without access to the technology and half a unit more with the technology. The value of technology access is $1-w/2$ for a low-value firm and $1/2$ more for a high-value firm. Let $n_H=1/4$ and let $n_L$ increase from $1/2$ to $3/4$. The seller serves all high-value firms before and after entry, and it lowers the mass of low-value firms with the technology from $1/4$ to $1/6$. The total mass of firms with the technology thus decreases from $1/2$ to $5/12$ even as the mass of firms increases from $3/4$ to $1$. Indeed, at the initial mass served, entry raises the input price by $1/4$, which lowers the value of technology access of a low-value firm by more than the seller saves in information rent.
\end{example}

\begin{example}[Entry with substitutes]
\label{ex:entry-substitutes}
Suppose that $W(x)=4/(15-x)$ for $x\le14$. Without access to the technology, a low-value firm uses one unit of the input and a high-value firm uses $4/5$ of a unit, and neither uses the input with the technology. The value of technology access is $w$ for a low-value firm and $1+4w/5$ for a high-value firm. Let $n_H=1$ and let $n_L$ increase from $11$ to $13$. The seller serves all high-value firms before and after entry, and it lowers the mass of low-value firms with the technology from $8$ to $6$. Indeed, at the initial mass served, entry raises the equilibrium quantity of the input from $3$ to $5$, where the inverse supply is steeper. Serving one more firm then lowers the input price by $W'(5)=1/25$ instead of $W'(3)=1/36$, and hence lowers every other firm's value of technology access by more.
\end{example}

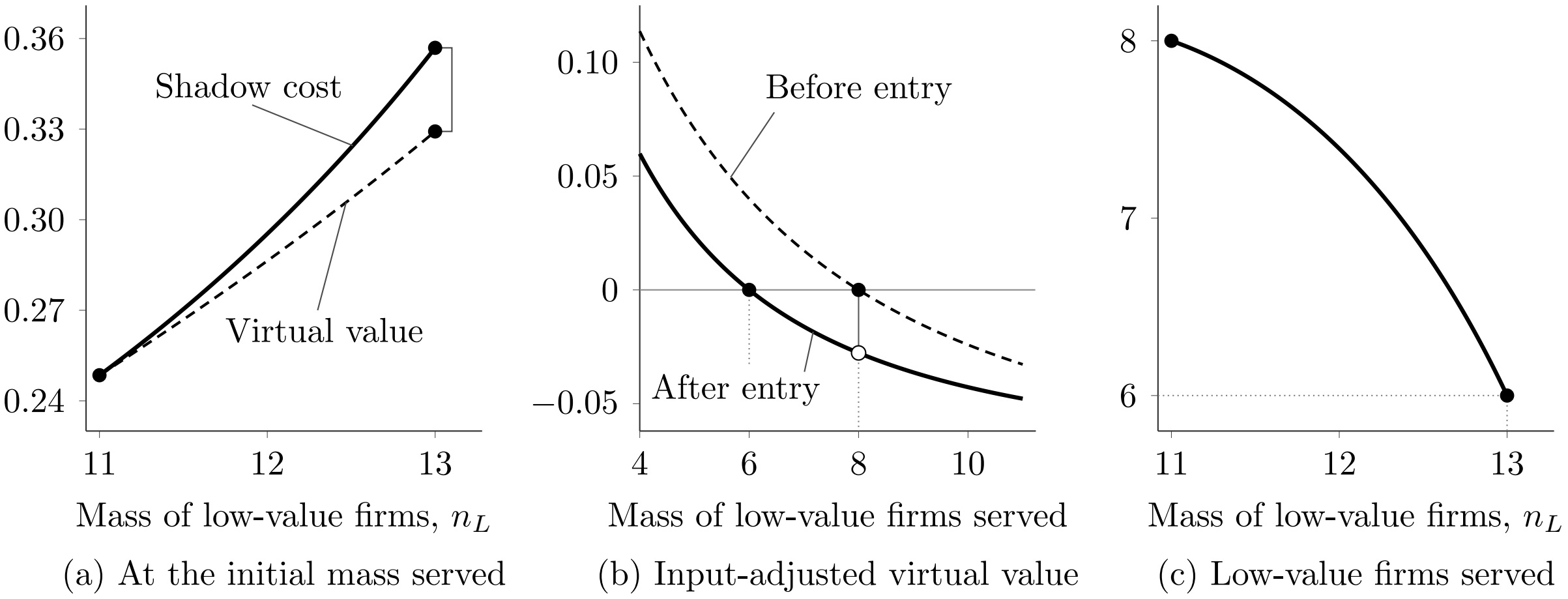
\begin{figure}[htbp]
\centering
\begin{tikzpicture}
\pgfplotsset{
entryplot/.style={
scale only axis,width=4.02cm,height=4.32cm,axis lines=left,axis line style={black!80,-},
tick style={black!72},tick align=outside,major tick length=2pt,
tick label style={font=\footnotesize},xlabel style={font=\footnotesize},
title style={font=\footnotesize},panel caption below,clip=false,enlargelimits=false,
samples=150,no markers,axis on top=false
}}
\begin{axis}[entryplot,
xmin=10.92,xmax=13.28,ymin=.230,ymax=.371,
xtick={11,12,13},
ytick={.24,.27,.30,.33,.36},yticklabels={$0.24$,$0.27$,$0.30$,$0.33$,$0.36$},
title={(a) At the initial mass served},
xlabel={Mass of low-value firms, $n_L$}]
\addplot[black,very thick,domain=11:13] {(44/5+8/(5*x))*4/(23-x)^2};
\addplot[black,thick,densely dashed,domain=11:13] {4/(23-x)-(1-4/(5*(23-x)))/x};
\draw[black!70,thin] (axis cs:11.91,.338)--(axis cs:12.51,.32453);
\node[anchor=south,inner sep=2pt,font=\footnotesize] at (axis cs:11.89,.338) {Shadow cost};
\draw[black!70,thin] (axis cs:12.30,.270)--(axis cs:12.47,.30577);
\node[anchor=north,inner sep=2pt,font=\footnotesize] at (axis cs:12.34,.270) {Virtual value};
\draw[black!70,thin] (axis cs:13,.356923)--(axis cs:13.10,.356923)--(axis cs:13.10,.329231)--(axis cs:13,.329231);
\addplot[only marks,mark=*,mark size=1.85pt,black] coordinates {(11,.24848485) (13,.32923077) (13,.35692308)};
\end{axis}
\begin{axis}[entryplot,at={(5.62cm,0)},anchor=south west,
xmin=4,xmax=11.24,ymin=-.062,ymax=.125,
xtick={4,6,8,10}, ytick={-.05,0,.05,.1},
yticklabels={$-0.05$,$0$,$0.05$,$0.10$},
title={(b) Input-adjusted virtual value},
xlabel={Mass of low-value firms served}]
\draw[black!45,thin] (axis cs:4,0)--(axis cs:11.23,0);
\draw[black!50,thin,densely dotted] (axis cs:6,0)--(axis cs:6,-.034);
\draw[black!65,thin] (axis cs:8,0)--(axis cs:8,-.0276923);
\draw[black!50,thin,densely dotted] (axis cs:8,-.0276923)--(axis cs:8,-.062);
\addplot[black,thick,densely dashed,domain=4:11] {(144/(4+x)^2-1)/11};
\addplot[black,very thick,domain=4:11] {(64/(2+x)^2-1)/13};
\node[font=\footnotesize,anchor=west,inner sep=1pt] at (axis cs:6.22,.088) {Before entry};
\draw[thin,black!70] (axis cs:6.46,.078)--(axis cs:5.66,.0494);
\node[font=\footnotesize,anchor=west,fill=white,inner sep=1pt] at (axis cs:4.13,-.044) {After entry};
\draw[thin,black!70] (axis cs:7.01,-.036)--(axis cs:7.17,-.018376);
\addplot[only marks,mark=*,mark size=1.85pt,black] coordinates {(8,0) (6,0)};
\addplot[only marks,mark=*,mark size=2.05pt,black,mark options={fill=white}] coordinates {(8,-.02769231)};
\end{axis}
\begin{axis}[entryplot,at={(10.88cm,0)},anchor=south west,
xmin=10.92,xmax=13.28,ymin=5.8,ymax=8.2,
xtick={11,12,13},ytick={6,7,8},
title={(c) Low-value firms served},
xlabel={Mass of low-value firms, $n_L$}]
\draw[black!50,thin,densely dotted] (axis cs:10.92,6)--(axis cs:13,6)--(axis cs:13,5.8);
\addplot[black,very thick,domain=11:13] {x-15+2*sqrt(3+x*(14-x))};
\addplot[only marks,mark=*,mark size=1.85pt,black] coordinates {(11,8) (13,6)};
\end{axis}
\end{tikzpicture}
\caption{Entry, access to the technology, and the input-adjusted virtual value in \cref{ex:entry-substitutes}.}
\label{fig:entry-adjusted}
\fignote{All high-value firms have the technology. Panel (a) holds the mass of low-value firms with the technology at $8$. In panel (b), the filled dots mark the two monopoly optima. The open dot gives the input-adjusted virtual value after entry at the initial mass with access to the technology. Its distance below zero equals the gap marked in panel (a). In panel (c), the mass of low-value firms with the technology decreases from $8$ to $6$ as $n_L$ increases from $11$ to $13$.}
\end{figure}

\cref{fig:entry-adjusted} illustrates \cref{ex:entry-substitutes}. \cref{app:entry} gives production functions and verifies the calculations for both examples.

\section{Conclusion}
\label{sec:conclusion}
In this paper, we study a monopolist that sells access to a production technology to firms that buy their other inputs in competitive markets. Since the allocation of the technology changes input prices, and input prices in turn change what firms are willing to pay, the seller's market power can lead to artificial scarcity. The seller may exclude firms, as in standard monopoly pricing, and may also ration firms that are willing to pay its price. Rationing can be optimal even when firms are identical, and it can affect the firms with the highest values. An optimal mechanism is a mixture of at most $n+1$ posted prices, where $n$ is the number of inputs.

Artificial scarcity is the channel through which the seller's market power affects the rest of the economy. When labor is the only input, or when cross-price effects reinforce the direct changes in input demands, the seller's market power attenuates the effects of the technology on input markets. It can thus benefit workers for whom the technology substitutes and hurt workers whose labor it complements. It changes the effects of a minimum wage, which can raise employment when the technology complements labor and can lower the wage and employment when the technology substitutes for labor. It can reverse the effects of an improvement of the technology: an input-displacing improvement can raise the wage and employment, an input-reinstating improvement can lower them, and both can lower total surplus. Lastly, it can lead the seller to serve fewer firms as more firms enter.

Our analysis has one seller, takes improvements of the technology as given, and holds firms' production functions without access to the technology and the supply of inputs fixed. Competition among sellers would change a firm's alternative to buying the technology. Endogenous innovation would make the return to improving the technology depend on the seller's mechanism. Investment in other inputs would make the supply of inputs respond to the allocation of the technology. We leave these extensions for future work.

\clearpage
\ifx\undefined\bysame
\newcommand{\bysame}{\hskip.3em \leavevmode\rule[.5ex]{3em}{.3pt}\hskip0.5em}
\fi

\clearpage
\appendix
\crefalias{section}{appendix}
\crefalias{subsection}{appendix}
\crefalias{subsubsection}{appendix}
\numberwithin{lemma}{section}
\numberwithin{proposition}{section}
\numberwithin{corollary}{section}
\numberwithin{assumption}{section}
\numberwithin{definition}{section}
\numberwithin{example}{section}
\numberwithin{remark}{section}
\renewcommand{\theHlemma}{\theHsection.\arabic{lemma}}
\renewcommand{\theHproposition}{\theHsection.\arabic{proposition}}
\renewcommand{\theHcorollary}{\theHsection.\arabic{corollary}}
\renewcommand{\theHassumption}{\theHsection.\arabic{assumption}}
\renewcommand{\theHdefinition}{\theHsection.\arabic{definition}}
\renewcommand{\theHexample}{\theHsection.\arabic{example}}
\renewcommand{\theHremark}{\theHsection.\arabic{remark}}

\section*{Appendix}
\phantomsection\label{app:main}

\section{Omitted Proofs}
\label{app:proofs}

\subsection{\texorpdfstring{Preliminary Lemmas}{Preliminary Lemmas}}
\label{app:preliminaries}
\label{app:input-choices}

Throughout the appendices, we say that a mechanism $(q,p,\prices)$ is IC if it satisfies \eqref{eq:IC} and IR if it satisfies \eqref{eq:IR}. For an access rule $q$ and a transfer rule $p$, such as those of a posted price or of a mixture of posted prices, we say that they are IC and IR at input prices $\prices$ if the mechanism $(q,p,\prices)$ is IC and IR. Throughout, truthful reporting selects among indifferent reports.

Fix any $\underline w>0$. By uniform sublinearity in \cref{ass:production}, outside a sufficiently large compact set,
\[
\Psi_{\tech}(\ftype,\inputs)-\underline w\|\inputs\|_1<0
\quad\text{uniformly in }\ftype,\tech,
\]
whereas choosing zero inputs yields $\Psi_{\tech}(\ftype,\bm0)\ge0$. Thus, whenever $w_j\ge\underline w$ for every $j$, all firms choose bundles in this compact set. Since such a bound holds in a neighborhood of every strictly positive price vector, demand is locally bounded on $\Rpp$. By uniqueness and the maximum theorem, individual demands and profits are jointly continuous in type and positive prices.

\begin{lemma}[Envelope identity]\label{lem:envelope}
Under
each access status, input demand satisfies the law of demand, and the
value of technology access satisfies the envelope identity $\nabla_{\prices}v=-\increments$.
With one competitive input, $v_w=-m$.
\end{lemma}

\begin{proof}
We first prove the law of demand. Consider any type and either access status. The input bundles chosen at two positive price vectors must each maximize the firm's profit at the corresponding prices. Adding these two optimality inequalities, we have
\[
(\prices'-\prices)\cdot
[\inputs_t^*(\prices')-\inputs_t^*(\prices)]\le0.
\]
We now prove the envelope identity. The firm's profit is convex in prices, since it is the pointwise supremum of a family of affine functions. Moreover, since demand is locally bounded and the maximizer is unique, the envelope theorem implies that $\nabla u_t=-\inputs_t^*$. Taking the difference between the two access statuses yields the envelope identity. With only one competitive input, this identity reads $v_w=-m$.
\end{proof}

For a convex function $\Sigma:\RR\to\RR$, its
subdifferential at $z\in\RR$ is
\[
\partial\Sigma(z)
:=\{a\in\RR:
\Sigma(y)\ge\Sigma(z)+a(y-z)\text{ for every }y\in\RR\}.
\]

\begin{lemma}[Global incentive compatibility]
\label{lem:global-ic}
Fix input prices $\prices\in\Rpp$ and write $v(\ftype)=v(\ftype,\prices)$. A mechanism $(\alloc,\payment,\prices)$ satisfies \eqref{eq:IC} and \eqref{eq:IR} if and
only if there exists a convex, nondecreasing, $1$-Lipschitz function
$\Sigma:\RR\to\RR$ such that, for every $\ftype\in\Theta$,
\begin{equation}
\Sigma(v(\ftype))\ge0,\qquad
\alloc(\ftype)\in\partial\Sigma(v(\ftype)),\qquad
\payment(\ftype)=\alloc(\ftype)v(\ftype)-\Sigma(v(\ftype)).
\label{eq:global-ic-convex}
\end{equation}
In particular, incentive compatibility implies
\[
[\alloc(\ftype)-\alloc(\hat\ftype)]
[v(\ftype)-v(\hat\ftype)]\ge0
\qquad\text{for every }\ftype,\hat\ftype.
\]
\end{lemma}

\begin{proof}
We first prove necessity. Consider any mechanism $(\alloc,\payment,\prices)$ that is IC and IR, and let the function
\[
\Sigma(z)=\sup_{\hat\ftype\in\Theta}
\{\alloc(\hat\ftype)z-\payment(\hat\ftype)\}
\]
be defined on the real line. By IC at any fixed type, transfers are bounded below. Since $0\le\alloc\le1$, $\Sigma$ is therefore finite everywhere. Moreover, $\Sigma$ is convex, as it is a pointwise supremum of affine functions. Since the slopes of these affine functions belong to $[0,1]$, this function is also nondecreasing and $1$-Lipschitz. By IC, the affine payoff from a truthful report supports $\Sigma$ at the firm's value. Thus, the subgradient condition and the transfer condition in \eqref{eq:global-ic-convex} hold. Lastly, the first inequality in \eqref{eq:global-ic-convex} follows from IR.

Conversely, suppose that these conditions hold. For any two reports, the subgradient inequality implies that
\begin{align*}
\alloc(\ftype)v(\ftype)-\payment(\ftype)
&=\Sigma(v(\ftype))\\
&\ge\Sigma(v(\hat\ftype))+
\alloc(\hat\ftype)[v(\ftype)-v(\hat\ftype)]\\
&=\alloc(\hat\ftype)v(\ftype)-\payment(\hat\ftype),
\end{align*}
which is the global IC inequality. Moreover, the nonnegativity of truthful surplus implies IR. Lastly, adding the two IC inequalities for a pair of types yields pairwise monotonicity. This completes the proof.
\end{proof}

\paragraph{Posted Prices and Their Mixtures}
\label{app:offers}
Fix any input prices $\prices\in\Rpp$, and write $v(\ftype)$ for $v(\ftype,\prices)$. By \cref{sec:model}, the function $v$ is strictly increasing. Moreover, $v$ is continuous as the difference of two continuous profit functions. Therefore, for any posted price $r$, the set $\{\ftype\in\Theta:v(\ftype)\ge r\}$ of the types that buy is either empty or equal to $\{\ftype\in\Theta:\ftype\ge c\}$, where $c$ is the lowest type that buys. In other words, the access rule of a posted price is a right-continuous step function of the type. Moreover, the posted price $v(c)$ serves the same firms as the posted price $r$, and $v(c)\ge r$.

A \emph{probability mixture} of posted prices at $\prices$ is a mechanism $(\alloc,\payment,\prices)$ for which there exists a probability measure $H$ on $[0,\infty]$ such that, for all $\ftype\in\Theta$,
\begin{equation}\label{eq:probability-mixture}
\alloc(\ftype)=H([0,v(\ftype)]),\qquad \payment(\ftype)=\int_{[0,v(\ftype)]}r\,\dd H(r).
\end{equation}
That is, each firm is assigned a posted price drawn from $H$, independently of its type. A mechanism that is a mixture of posted prices in the sense of \cref{sec:mechanism} is a feasible probability mixture in which $H$ has finite support. Every probability mixture is IC and IR, since every posted price is, and its access rule is nondecreasing and right-continuous, since $v$ is continuous. Moreover, by Tonelli's theorem, the revenue of a probability mixture is the average of the revenues of its posted prices, that is,
\begin{equation*}
\int_\Theta\payment(\ftype)F(\dd\ftype)=\int_{[0,\infty)}r\,F(\{\ftype\in\Theta:v(\ftype)\ge r\})\,\dd H(r).
\end{equation*}

\begin{lemma}[Mixtures of posted prices]\label{lem:decomposition}
Let $(q,p,\prices)$ be a mechanism that is IC and IR. There exists a probability mixture $(\tilde q,\tilde p,\prices)$ of posted prices at $\prices$ such that $\tilde q(\ftype)=q(\ftype)$ for $F$-almost every $\ftype$ and $\tilde p(\ftype)\ge p(\ftype)$ for every $\ftype$. In particular, this mixture has the same aggregate input demand at $\prices$ and weakly higher revenue. Moreover, if $(q,p,\prices)$ is a monopoly optimum, then $\tilde p(\ftype)=p(\ftype)$ for $F$-almost every $\ftype$, and the mixture is a monopoly optimum.
\end{lemma}

\begin{proof}
Let $v(\ftype)=v(\ftype,\prices)$, and let $\underline v:=\min_\Theta v$, which is nonnegative since $\Psi_1\ge\Psi_0$. Let $\Sigma$ be the convex function from \cref{lem:global-ic}, so that $q(\ftype)\in\partial\Sigma(v(\ftype))$ and $p(\ftype)=q(\ftype)v(\ftype)-\Sigma(v(\ftype))$ for all $\ftype\in\Theta$. Since $v$ is strictly increasing, $q$ is nondecreasing by \cref{lem:global-ic}. For any $t\in\RR$, let
\[
G(t):=\sup\{q(\ftype'):\ftype'\in\Theta,\ v(\ftype')\le t\},
\]
where the supremum of the empty set is zero. The function $G$ is nondecreasing and takes values in $[0,1]$. Moreover, since $q$ is nondecreasing, $G(v(\ftype))=q(\ftype)$ for all $\ftype\in\Theta$. For any $t\ge0$, let $G(t^+):=\lim_{s\downarrow t}G(s)$. Let $H$ be the probability measure on $[0,\infty]$ such that $H([0,t])=G(t^+)$ for all $t\ge0$, and let $(\tilde q,\tilde p,\prices)$ be the probability mixture of posted prices at $\prices$ that $H$ defines through \eqref{eq:probability-mixture}.

We first show that $\tilde q=q$ almost everywhere. For all $\ftype\in\Theta$, we have $\tilde q(\ftype)=G(v(\ftype)^+)\ge G(v(\ftype))=q(\ftype)$. If $\Theta$ is finite, then, for every $\ftype\in\Theta$, the function $G$ is constant on $[v(\ftype),v(\ftype)+\varepsilon)$ for some $\varepsilon>0$, and hence $\tilde q(\ftype)=q(\ftype)$. Suppose instead that $\Theta$ is an interval, in which case $F$ has a density and is therefore atomless. Since $G$ is nondecreasing, it is discontinuous at no more than countably many points, and since $v$ is strictly increasing, each of these points is the value of at most one type. Therefore, $\tilde q(\ftype)=q(\ftype)$ for all but countably many $\ftype$, and these types have mass zero.

We now compare the transfers. For any $z\in\RR$, let $\tilde\Sigma(z):=\int_0^zG(t)\,\dd t$ if $z\ge0$, and let $\tilde\Sigma(z):=0$ if $z<0$. Since $H([0,t])=G(t)$ for all but countably many $t\ge0$, Tonelli's theorem implies that, for all $z\ge0$,
\[
\int_{[0,z]}(z-r)\,\dd H(r)=\int_0^zH([0,t])\,\dd t=\tilde\Sigma(z),
\]
and hence, by \eqref{eq:probability-mixture}, $\tilde p(\ftype)=\tilde q(\ftype)v(\ftype)-\tilde\Sigma(v(\ftype))$ for all $\ftype\in\Theta$. Meanwhile, we claim that, for all $\ftype\in\Theta$,
\begin{equation}\label{eq:surplus-lower-bound}
\Sigma(v(\ftype))\ge\tilde\Sigma(v(\ftype)).
\end{equation}
Indeed, let $\Sigma'_+$ denote the right derivative of $\Sigma$. Consider any $t\ge\underline v$ and any $\ftype'\in\Theta$ such that $v(\ftype')\le t$. Since $q(\ftype')\in\partial\Sigma(v(\ftype'))$ and since the subdifferential of a convex function is nondecreasing, we have $\Sigma'_+(t)\ge q(\ftype')$. Therefore, $\Sigma'_+(t)\ge G(t)$ for all $t\ge\underline v$. Moreover, $G(t)=0$ for all $t<\underline v$, and $\Sigma(\underline v)\ge0$ by \eqref{eq:global-ic-convex}. Together, for all $\ftype\in\Theta$,
\[
\Sigma(v(\ftype))=\Sigma(\underline v)+\int_{\underline v}^{v(\ftype)}\Sigma'_+(t)\,\dd t\ge\int_{\underline v}^{v(\ftype)}G(t)\,\dd t=\tilde\Sigma(v(\ftype)),
\]
which proves the claim. As a result, since $\tilde q\ge q$ and $v\ge0$, for all $\ftype\in\Theta$,
\[
\tilde p(\ftype)-p(\ftype)=[\tilde q(\ftype)-q(\ftype)]v(\ftype)+\Sigma(v(\ftype))-\tilde\Sigma(v(\ftype))\ge0.
\]

Lastly, since $\tilde q=q$ almost everywhere, the two mechanisms have the same aggregate input demand at $\prices$, and since $\tilde p\ge p$, the revenue of the mixture is weakly higher. Suppose now that $(q,p,\prices)$ is a monopoly optimum. Then the mixture satisfies \eqref{eq:market-clearing}, and hence it is feasible. Since no feasible mechanism has higher revenue than a monopoly optimum, and since $\tilde p\ge p$, it must be that $\tilde p=p$ almost everywhere, and the mixture is a monopoly optimum. This completes the proof.
\end{proof}

\subsection{\texorpdfstring{Proof of \cref{lem:input-prices}}{Proof of Lemma 1}}
\label{app:proof-input-prices}

We first prove existence. Fix any measurable $\alloc$. Since $\min_j W_j(0)>0$, the bound in \cref{app:input-choices} gives a box $\mathcal B:=[0,\bar x]^n$ containing all individual demands whenever $w_j\ge W_j(0)$ for every $j$. By continuity of individual demands and dominated convergence, the aggregate input demand $\bm D(\alloc,\prices)$ defined in \cref{sec:model} is continuous in prices. Let $\mathcal K:=\prod_j[W_j(0),W_j(\bar x)]$. At prices in $\mathcal K$, aggregate demand lies in $\mathcal B$, and hence $\prices\mapsto\invsupply(\bm D(\alloc,\prices))$ is a continuous map from $\mathcal K$ to itself. Therefore, by Brouwer's theorem, this map has a fixed point, that is, a price vector $\prices$ such that $\prices=\invsupply(\bm D(\alloc,\prices))$.

Lastly, to show uniqueness, consider any two price vectors $\prices$ and $\prices'$ such that $\prices=\invsupply(\bm D(\alloc,\prices))$ and $\prices'=\invsupply(\bm D(\alloc,\prices'))$, with quantities $\supply=\bm D(\alloc,\prices)$ and $\supply'=\bm D(\alloc,\prices')$. Integrating the law-of-demand inequality (\cref{lem:envelope}), with the same access probabilities $\alloc$ at both prices, we have
\begin{equation}\label{eq:aggregate-law-of-demand}
(\prices-\prices')\cdot
\bigl(\bm D(\alloc,\prices)-\bm D(\alloc,\prices')\bigr)
\le0.
\end{equation}
Since $\prices=\invsupply(\supply)$ and $\prices'=\invsupply(\supply')$, the left-hand side of \eqref{eq:aggregate-law-of-demand} is $\sum_j(W_j(x_j)-W_j(x_j'))(x_j-x_j')$. Each summand is nonnegative, and a summand is strictly positive whenever its two prices differ. It follows that $\prices=\prices'$, as desired. Note that, if population mass differs from one, the argument is unchanged once $\mathcal B$ is replaced by the box multiplied by that mass.\qed

\subsection{\texorpdfstring{Proof of \cref{thm:mechanism}}{Proof of Theorem 1}}
\label{app:proof-mechanism}
\label{app:representation}

For a vector $\supply\in\Rplus$ of input quantities, write $\prices_{\supply}=\invsupply(\supply)$ and $v_{\supply}(\ftype)=v(\ftype,\prices_{\supply})$. At these prices, an access rule $\alloc$ generates aggregate demand $\supply$ if and only if
\[
\int_\Theta \alloc(\theta)\increments(\theta,\prices_{\supply})F(\dd\theta)=\bm k(\supply),
\qquad
\bm k(\supply):=\supply-\int_\Theta\inputs_0^*(\theta,\prices_{\supply})F(\dd\theta).
\]

\begin{lemma}[Existence]\label{lem:optimal-existence}
Under the production assumption (\cref{ass:production}), with continuous and weakly increasing inverse supply, a revenue-maximizing feasible mechanism exists. Moreover, the set of the input prices of the revenue-maximizing feasible mechanisms is compact. In particular, when $n=1$, there is a highest input price among the input prices of these mechanisms.
\end{lemma}

\begin{proof}
Recall the compact box $\mathcal B$ constructed in the proof of \cref{lem:input-prices}. For any $\supply\in\mathcal B$ and any $c\in\Theta$, the posted price $v_{\supply}(c)$ serves the firms with types in $\{\ftype\in\Theta:\ftype\ge c\}$ at the input prices $\prices_{\supply}$ (\cref{app:offers}). Let
\[
\bm a(c,\supply):=\Bigl(\int_{\{\ftype\ge c\}}\increments(\ftype,\prices_{\supply})F(\dd\ftype),\;v_{\supply}(c)\,F(\{\ftype\in\Theta:\ftype\ge c\})\Bigr)\in\RR^{n+1}
\]
denote the moment and revenue pair of this posted price, and let
\[
\mathcal A(\supply):=\{\bm a(c,\supply):c\in\Theta\}\cup\{\bm0\},
\]
where $\bm0$ is the moment and revenue pair of no sale. We claim that $\bm a$ is continuous on $\Theta\times\mathcal B$. Indeed, since either $F$ has a density or $\Theta$ is finite, the function $c\mapsto F(\{\ftype\in\Theta:\ftype\ge c\})$ is continuous on $\Theta$. Moreover, by the maximum theorem, $v_{\supply}(c)$ is continuous in $(c,\supply)$ and $\increments(\ftype,\prices_{\supply})$ is continuous in $\supply$, and $\increments(\ftype,\prices_{\supply})$ is bounded uniformly over $\ftype\in\Theta$ and $\supply\in\mathcal B$ (\cref{app:input-choices}). Therefore, by the dominated convergence theorem, both coordinates of $\bm a$ are continuous. This proves the claim, and thus $\mathcal A$ has a compact graph. Moreover, the same is true of $\mathcal C(\supply):=\operatorname{co}\mathcal A(\supply)$. Indeed, by Carath\'{e}odory's theorem, every point of $\mathcal C(\supply)$ is a mixture of at most $n+2$ points of $\mathcal A(\supply)$. Therefore, its graph is the continuous image of a compact set of tuples and mixture weights.

We now show that a revenue-maximizing feasible mechanism exists. Consider any feasible mechanism $(\alloc,\payment,\prices)$, with quantities $\supply=\bm D(\alloc,\prices)$, so that $\prices=\prices_{\supply}$. By \cref{lem:decomposition}, there exists a probability mixture of posted prices at $\prices_{\supply}$ with the same aggregate input demand and weakly higher revenue. Each posted price $r$ in this mixture either serves no firm, or serves the same firms as the posted price $v_{\supply}(c)$ for some $c\in\Theta$, where $v_{\supply}(c)\ge r$ (\cref{app:offers}). Thus, the moment and revenue pair of each posted price in the mixture has the same moments as some point of $\mathcal A(\supply)$ and weakly lower revenue. Since $\mathcal C(\supply)$ is compact and convex, averaging these points of $\mathcal A(\supply)$ over the posted prices of the mixture yields a pair $(\bm k(\supply),R)\in\mathcal C(\supply)$ such that $R$ is at least the revenue of $(\alloc,\payment,\prices)$. Conversely, any finite convex combination of points of $\mathcal A(\supply)$ with first coordinates $\bm k(\supply)$ defines a mixture of posted prices at $\prices_{\supply}$ that is a feasible mechanism. Together, the seller's problem has the same value as
\begin{equation*}
\max_{\supply\in\mathcal B,R}
\{R:(\bm k(\supply),R)\in\mathcal C(\supply)\}.
\end{equation*}
The feasible set of this problem is compact and contains no sale with its competitive equilibrium. Therefore, the problem has a solution, and a finite representation of the maximizing pair then yields an optimal mechanism.

Lastly, we show that the set of the input prices of the revenue-maximizing feasible mechanisms is compact. Since the feasible set is compact, so is the set of the solutions of this problem, and hence so is the set of the quantities $\supply$ of these solutions. By the two observations above, a vector of input prices is the vector of input prices of a revenue-maximizing feasible mechanism if and only if it equals $\prices_{\supply}$ for the quantities $\supply$ of some solution. Since $\prices_{\supply}$ is continuous in $\supply$, the set of these vectors is compact. This completes the proof.
\end{proof}

\begin{proof}[Proof of \cref{thm:mechanism}]
Fix the quantities $\supply$ of any feasible mechanism, and consider any revenue-maximizing pair $(\bm k(\supply),R^*)\in\mathcal C(\supply)$. By Carath\'{e}odory's theorem, this pair is a convex combination of at most $n+2$ points $(\bm A_i,\Rev_i)\in\mathcal A(\supply)$. If at most $n+1$ of the weights are positive, there is nothing to prove. Otherwise, let $\lambda_i>0$ denote the $n+2$ weights. Since the vectors $(1,\bm A_i)$ belong to $\RR^{n+1}$, they are linearly dependent. Thus, there exists a nonzero vector $(\delta_i)$ such that $\sum_i\delta_i=0$ and $\sum_i\delta_i\bm A_i=\bm0$. For $t$ of either sign and sufficiently close to zero, the weights $\lambda_i+t\delta_i$ are nonnegative and induce the same probability and input moments. We claim that $\sum_i\delta_i\Rev_i=0$. Indeed, otherwise, one sign of $t$ would yield strictly higher revenue, contradicting optimality. As a result, we may vary $t$ until one weight becomes zero without changing revenue, which leaves at most $n+1$ posted prices. If some of them coincide, we combine their weights. This is the moment-set extreme-point argument of \citet{winkler1988}.

By the existence result (\cref{lem:optimal-existence}), an optimal $\supply^*$ exists. Applying the preceding construction at $\supply^*$ preserves revenue and all market-clearing conditions, and hence preserves the input prices at which IC is evaluated. Therefore, the resulting mechanism is globally optimal. This completes the proof.
\end{proof}

\subsection{\texorpdfstring{Proof of \cref{cor:one-input}}{Proof of Corollary 1}}
\label{app:proof-one-input}

By \cref{thm:mechanism}, when $n=1$ an optimum uses at most two prices, where one price may implement no sale.\qed

\subsection{\texorpdfstring{Proof of \cref{prop:benchmark}}{Proof of Proposition 1}}
\label{app:proof-benchmark}

\begin{lemma}[Bounds on total surplus]\label{lem:surplus-bounds}
Let $(q_1,p_1,\prices^1)$ and $(q_2,p_2,\prices^2)$ be two mechanisms that satisfy \eqref{eq:market-clearing}. Then
\[
\int(q_2-q_1)\,v(\theta,\prices^2)F(\dd\theta)\;\le\;\TS(q_2,p_2,\prices^2)-\TS(q_1,p_1,\prices^1)\;\le\;\int(q_2-q_1)\,v(\theta,\prices^1)F(\dd\theta).
\]
\end{lemma}

\begin{proof}
For the aggregate input-cost function $C$ of \cref{sec:model}, let
\[
\widetilde C(\prices)=\sup_{\supply\ge0}
\{\prices\cdot\supply-C(\supply)\}
\]
be its convex conjugate over nonnegative quantities. At an equilibrium price vector $\prices=\invsupply(\supply)$, we have $\prices=\nabla C(\supply)$, and hence the supremum is finite and is attained at $\supply$. Note that the supremum may be infinite at other prices. We first show that, for any mechanism $(q,p,\prices)$ that satisfies \eqref{eq:market-clearing}, total surplus equals
\begin{equation}
\TS(q,p,\prices)=\inf_{\prices'>0}
\left\{\int[(1-q)u_0(\theta,\prices')
+q u_1(\theta,\prices')]F(\dd\theta)+\widetilde C(\prices')\right\}.
\label{eq:surplus-dual}
\end{equation}
Indeed, at any input allocation, output is bounded above by the profits in \eqref{eq:surplus-dual} plus the input bill, by profit maximization. Moreover, by definition of the conjugate, the input bill less resource cost is bounded above by $\widetilde C$. Both inequalities hold with equality in competitive equilibrium. Thus, competitive equilibrium maximizes surplus conditional on access to the technology, including when firms of the same type choose different inputs in the two statuses.

We now prove the two inequalities of the lemma. Let $\mathcal L(q,\prices')$ denote the expression in braces in \eqref{eq:surplus-dual}, so that $\TS(q,p,\prices)=\mathcal L(q,\prices)\le\mathcal L(q,\prices')$ for every $\prices'>0$. At a price vector at which $\widetilde C$ is
finite, $\mathcal L$ is affine in $q$, and, since $v=u_1-u_0$,
\[
\mathcal L(q_2,\prices)-\mathcal L(q_1,\prices)
=\int(q_2-q_1)v(\theta,\prices)F(\dd\theta).
\]
Therefore, evaluating each of the two mechanisms of the lemma at the prices of the other, we have
\begin{align*}
\TS(q_2,p_2,\prices^2)&{}\le\mathcal L(q_2,\prices^1)=\TS(q_1,p_1,\prices^1)+\int(q_2-q_1)v(\theta,\prices^1)F(\dd\theta),\\
\TS(q_1,p_1,\prices^1)&{}\le\mathcal L(q_1,\prices^2)=\TS(q_2,p_2,\prices^2)-\int(q_2-q_1)v(\theta,\prices^2)F(\dd\theta),
\end{align*}
which are the two inequalities of the lemma. Lastly, the second inequality states that $v(\cdot,\prices^1)$ is a supergradient at $q_1$ of total surplus as a function of the access rule, and hence total surplus is concave in the access rule.
\end{proof}

\begin{proof}[Proof of \cref{prop:benchmark}]
Consider any two access rules such that $q_1\le q_2$ almost everywhere, and let $\prices^i=\prices(q_i)$. By \cref{lem:surplus-bounds}, we have
\[
0\le\int_\Theta(q_2-q_1)v(\theta,\prices^2)F(\dd\theta)
\le\TS(q_2)-\TS(q_1)
\le\int_\Theta(q_2-q_1)v(\theta,\prices^1)F(\dd\theta).
\]
Thus, universal access maximizes surplus, and a strict increase in surplus requires the stated condition.

Conversely, suppose that surplus is unchanged. Then the lower bound implies that $v(\theta,\prices^2)=0$ for almost every firm receiving more access to the technology. For each such firm, since $\Psi_1\ge\Psi_0$, the input choice without the technology remains optimal with the technology, and thus, by uniqueness, the two input choices coincide. Therefore, $\bm D(q_1,\prices^2)=\bm D(q_2,\prices^2)$, and hence $\prices^1=\prices^2$ by \cref{lem:input-prices}. As a result, the stated condition fails. This completes the proof.
\end{proof}

\subsection{\texorpdfstring{Proof of \cref{prop:two-costs}}{Proof of Theorem 2}}
\label{app:proof-two-costs}
\label{app:elasticity}

Let $\underline\theta:=\min\Theta$. Recall that $\invsupply'(\inputs)$ denotes the diagonal matrix whose $j$-th diagonal entry is $W_j'(x_j)$, and that, for any access rule $q$ under which a positive share of firms has access to the technology and for $\prices=\prices(q)$,
\[
\bm M(q)=\Bigl[\bm I-\invsupply'(\bm D(q,\prices))\frac{\partial\bm D(q,\prices)}{\partial\prices}\Bigr]^{-1}\invsupply'(\bm D(q,\prices)).
\]
By \cref{sec:model}, $\bm D(q,\cdot)$ is differentiable at $\prices$. The matrix $\bm M(q)$ is well defined, and it is symmetric. Indeed, let $\bm K:=\invsupply'(\bm D(q,\prices))$, whose diagonal entries are nonnegative, and let $\bm P:=-\partial\bm D(q,\prices)/\partial\prices$. At fixed $q$, aggregate profit before transfers is convex in input prices and has gradient $-\bm D(q,\cdot)$ by \cref{lem:envelope}. Indeed, since the input choices are locally bounded uniformly over types, we can differentiate profits under the integral. Since this gradient is differentiable at $\prices$, $\bm P$ is the Hessian there and is symmetric and positive semidefinite. Consider any $\bm z\in\RR^n$ such that $(\bm I+\bm K\bm P)\bm z=\bm0$. Then $\bm z=-\bm K\bm P\bm z$, and hence $\bm z\cdot\bm P\bm z=-(\bm P\bm z)\cdot\bm K(\bm P\bm z)\le0$. Since $\bm P$ is positive semidefinite, it follows that $\bm P\bm z=\bm0$, and thus $\bm z=\bm0$. Therefore, $\bm I+\bm K\bm P$ is invertible. Moreover, $(\bm I+\bm K\bm P)\bm K=\bm K(\bm I+\bm P\bm K)$, and hence $\bm M(q)=(\bm I+\bm K\bm P)^{-1}\bm K=\bm K(\bm I+\bm P\bm K)^{-1}$, which is the transpose of $(\bm I+\bm K\bm P)^{-1}\bm K$. If the supply of no input is perfectly elastic, then $\bm K$ is invertible, its inverse is the diagonal matrix $\bm S'(\prices)$ of the slopes $S_j'(w_j)$, and $\bm M(q)=[\bm S'(\prices)+\bm P]^{-1}$, which is the inverse of the slope of the excess supply of inputs. If the supply of every input is perfectly elastic, then $\bm K$ is zero, and so is $\bm M(q)$.\qed

\begin{lemma}[The shadow cost]\label{lem:price-adjusted}
Let $\mathcal Q$ be a convex set of access rules, and let $R(q,\prices)$ be a function that is concave in $q$ and continuous in $\prices$. Suppose that, for every $q'\in\mathcal Q$, the seller's highest revenue among the feasible mechanisms with the access rule $q'$ is $R(q',\prices(q'))$. Let $q\in\mathcal Q$ be the access rule of a mechanism that maximizes the seller's revenue among the feasible mechanisms with access rules in $\mathcal Q$, and let $\prices:=\prices(q)$. Suppose that a positive share of firms has access to the technology under $q$ and that $R(q,\cdot)$ is differentiable at $\prices$, and let $\bm\lambda:=-\bm M(q)\nabla_{\prices}R(q,\prices)$. Then, for all $q'\in\mathcal Q$,
\begin{equation}\label{eq:price-adjusted}
R(q',\prices)-\bm\lambda\cdot\int_\Theta q'(\theta)\increments(\theta,\prices)F(\dd\theta)\le R(q,\prices)-\bm\lambda\cdot\int_\Theta q(\theta)\increments(\theta,\prices)F(\dd\theta).
\end{equation}
\end{lemma}

In other words, $q$ maximizes the seller's revenue at the input prices $\prices$ net of the cost $\bm\lambda\cdot\increments(\theta,\prices)$ of serving each firm. At these prices, market clearing fixes $D_j(q,\prices)=S_j(w_j)$ for each input $j$ with upward-sloping supply. Since $D_j(q',\prices)-D_j(q,\prices)=\int_\Theta(q'-q)m_j\,\dd F$, \eqref{eq:price-adjusted} makes $\bm\lambda$ a vector of multipliers on these quantity constraints, with $\lambda_j=0$ for inputs in perfectly elastic supply.

\begin{proof}[Proof of \cref{lem:price-adjusted}]
Consider any $q'\in\mathcal Q$. For any $\varepsilon\in[0,1]$, let $q_\varepsilon:=(1-\varepsilon)q+\varepsilon q'$, which belongs to $\mathcal Q$, and let $\prices_\varepsilon:=\prices(q_\varepsilon)$, which is well defined by \cref{lem:input-prices}. The input prices $\prices_\varepsilon$ are the unique solution of $\tilde{\prices}=\invsupply(\bm D(q_\varepsilon,\tilde{\prices}))$, and
\[
\bm D(q_\varepsilon,\tilde{\prices})=\bm D(q,\tilde{\prices})+\varepsilon\int_\Theta[q'(\theta)-q(\theta)]\increments(\theta,\tilde{\prices})F(\dd\theta)
\]
for all $\tilde{\prices}\in\Rpp$. Let $\bm h_\varepsilon=\prices_\varepsilon-\prices$ and $\bm b=\bm D(q',\prices)-\bm D(q,\prices)$. Then $\bm h_\varepsilon\to\bm0$ as $\varepsilon\downarrow0$, since clearing prices are bounded and every limit point clears the market under $q$ by continuity and the display above (\cref{lem:input-prices}). With $\bm K$ and $\bm P$ as above, expanding market clearing at $\prices$ yields
\[
(\bm I+\bm K\bm P)\bm h_\varepsilon
=\varepsilon\bm K\bm b+o(\|\bm h_\varepsilon\|+\varepsilon).
\]
Here, we use differentiability of $\bm D(q,\cdot)$ at $\prices$, and only continuity of the integral multiplied by $\varepsilon$. If an input is unused, we take the right derivative of its inverse supply curve. Multiplying by the inverse matrix, we have $\bm h_\varepsilon=\varepsilon\bm M(q)\bm b+o(\|\bm h_\varepsilon\|+\varepsilon)$. For small $\varepsilon$, the remainder has norm at most $(\|\bm h_\varepsilon\|+\varepsilon)/2$, and hence $\|\bm h_\varepsilon\|=O(\varepsilon)$. Therefore,
\[
\lim_{\varepsilon\downarrow0}\frac{\prices_\varepsilon-\prices}{\varepsilon}=\bm M(q)\int_\Theta[q'(\theta)-q(\theta)]\increments(\theta,\prices)F(\dd\theta).
\]
Now consider any $\varepsilon\in(0,1]$. Since $q$ is optimal, $R(q_\varepsilon,\prices_\varepsilon)\le R(q,\prices)$, and since $R$ is concave in the access rule, $R(q_\varepsilon,\prices_\varepsilon)\ge(1-\varepsilon)R(q,\prices_\varepsilon)+\varepsilon R(q',\prices_\varepsilon)$. Therefore,
\[
0\ge\frac{R(q,\prices_\varepsilon)-R(q,\prices)}{\varepsilon}+R(q',\prices_\varepsilon)-R(q,\prices_\varepsilon).
\]
As a result, since $R(q,\cdot)$ is differentiable at $\prices$, since $R(q,\cdot)$ and $R(q',\cdot)$ are continuous, and since $\bm M(q)$ is symmetric,
\begin{align*}
0&\ge\lim_{\varepsilon\downarrow0}\Bigl[\frac{R(q,\prices_\varepsilon)-R(q,\prices)}{\varepsilon}+R(q',\prices_\varepsilon)-R(q,\prices_\varepsilon)\Bigr]\\
&=\nabla_{\prices}R(q,\prices)\cdot\bm M(q)\int_\Theta[q'(\theta)-q(\theta)]\increments(\theta,\prices)F(\dd\theta)+R(q',\prices)-R(q,\prices)\\
&=R(q',\prices)-R(q,\prices)-\bm\lambda\cdot\int_\Theta[q'(\theta)-q(\theta)]\increments(\theta,\prices)F(\dd\theta),
\end{align*}
which is \eqref{eq:price-adjusted}. This completes the proof.
\end{proof}

\paragraph{The Ironed Virtual Value}
In the remainder of this section, fix any input prices $\prices\in\Rpp$ and any $\bm\lambda\in\RR^n$, and write $v(\theta)$ for $v(\theta,\prices)$ and $\increments(\theta)$ for $\increments(\theta,\prices)$. The function $v$ is strictly increasing, and it is continuous by the maximum theorem, since the production functions are continuous and firms' input choices are bounded (\cref{app:input-choices}). For any $s\in(0,1]$, let $F^{-1}(s):=\min\{\theta\in\Theta:F(\theta)\ge s\}$ denote the type at quantile $s$, let $V(s):=v(F^{-1}(s))$, and let $V(0):=\lim_{s\downarrow0}V(s)$. For all $s\in[0,1]$, let
\[
\Phi_{\bm\lambda}(s):=-(1-s)V(s)+\bm\lambda\cdot\int_s^1\increments(F^{-1}(u))\,\dd u ,
\]
which is the negative of the revenue, net of a cost $\bm\lambda\cdot\increments(\theta)$ of serving each firm of type $\theta$, of a seller that charges the price $V(s)$ to the firms at quantiles above $s$. Let $\bar\Phi_{\bm\lambda}$ denote the largest convex function on $[0,1]$ such that $\bar\Phi_{\bm\lambda}\le\Phi_{\bm\lambda}$. The ironed input-adjusted virtual value $\bar\varphi_{\bm\lambda}(\theta)$ of \cref{sec:rationing} is the left derivative of $\bar\Phi_{\bm\lambda}$ at $F(\theta)$ if $F(\theta)>0$, and the right derivative of $\bar\Phi_{\bm\lambda}$ at $0$ if $F(\theta)=0$ (see \cref{app:special-cases}). These one-sided derivatives exist since $\bar\Phi_{\bm\lambda}$ is convex. When $\bm\lambda=\bm0$, it is the ironed virtual value $\bar\varphi(\theta)$ of \cref{sec:model}. For any $\theta\in\Theta$, let $F(\theta^-):=F(\{\theta'\in\Theta:\theta'<\theta\})$ denote the share of firms with types below $\theta$. For any $s\in[0,1]$, let $\underline\Phi_{\bm\lambda}(s):=\liminf_{u\to s}\Phi_{\bm\lambda}(u)$. Since $V$ is nondecreasing and left-continuous on $(0,1]$, we have $\underline\Phi_{\bm\lambda}(s)=\lim_{u\downarrow s}\Phi_{\bm\lambda}(u)$ for all $s\in[0,1)$, and $\underline\Phi_{\bm\lambda}(1)=\Phi_{\bm\lambda}(1)=0$. Formally, the ironing \emph{binds} between two types $\theta<\theta'$ (see \cref{sec:rationing}) if $\bar\Phi_{\bm\lambda}(s)<\underline\Phi_{\bm\lambda}(s)$ for all $s\in[F(\theta),F(\theta'^-)]$. When $\Theta$ is an interval, this is the case if and only if $\bar\Phi_{\bm\lambda}(s)<\Phi_{\bm\lambda}(s)$ for all $s\in[F(\theta),F(\theta')]$.

We say that a set $A\subseteq\Theta$ is an \emph{upper set} if $\theta'\in A$ for all $\theta\in A$ and all $\theta'\in\Theta$ such that $\theta'>\theta$. For any nonempty upper set $A$, let $\tau_A:=\inf A$, which belongs to $\Theta$ since $\Theta$ is compact. Since $v$ is continuous and strictly increasing, $v(\tau_A)=\inf_{\theta\in A}v(\theta)$, and hence $v(\tau_A)$ is the highest price that every firm with a type in $A$ accepts. Let
\[
n_{\bm\lambda}(A):=F(A)v(\tau_A)-\bm\lambda\cdot\int_A\increments(\theta)F(\dd\theta)
\]
denote the revenue of a seller that serves the firms with types in $A$ at this price, net of a cost $\bm\lambda\cdot\increments(\theta)$ of serving each firm of type $\theta$. The posted price $v(\tau_A)$ serves the firms with types in $\{\theta\in\Theta:\theta\ge\tau_A\}$, which differs from $A$ by at most the type $\tau_A$. Since either $F$ has a density or $\Theta$ is finite, this type has mass zero whenever it does not belong to $A$, and hence $n_{\bm\lambda}(A)$ is the revenue of the posted price $v(\tau_A)$ net of this cost. Let $n_{\bm\lambda}(\emptyset):=0$, and let $\bar n_{\bm\lambda}$ denote the supremum of $n_{\bm\lambda}(A)$ among all upper sets $A$.

\begin{lemma}[The ironed virtual value]\label{lem:ironed}
Fix any $\prices\in\Rpp$ and any $\bm\lambda\in\RR^n$. There exists a set $B\subseteq\Theta$ with $F(B)=0$ such that, for every upper set $A$ with $n_{\bm\lambda}(A)=\bar n_{\bm\lambda}$:
\begin{enumerate}[(i)]
\item $F(\Theta\setminus A)$ minimizes $\bar\Phi_{\bm\lambda}$ on $[0,1]$, the minimum is $-\bar n_{\bm\lambda}$, and $\bar\Phi_{\bm\lambda}(s)=\underline\Phi_{\bm\lambda}(s)$ at $s=F(\Theta\setminus A)$.
\item $\theta\in A$ for all $\theta\in\Theta$ such that $\bar\varphi_{\bm\lambda}(\theta)>0$ and $F(\theta)>0$.
\item $\theta\notin A$ for all $\theta\in\Theta\setminus B$ such that $\bar\varphi_{\bm\lambda}(\theta)<0$.
\end{enumerate}
\end{lemma}

\begin{proof}
For any upper set $A$, let $s_A=F(\Theta\setminus A)$. The preimage of $A$ under the nondecreasing map $F^{-1}$ is an upper interval, possibly empty. The length of this interval is $1-s_A$, since $F^{-1}(U)$ has distribution $F$ for $U$ uniform on $(0,1)$. Therefore,
\begin{equation}\label{eq:upper-set-demand}
\int_A\increments(\theta)F(\dd\theta)=\int_{s_A}^1\increments(F^{-1}(u))\,\dd u .
\end{equation}

For part (i), we first show that
\begin{equation}\label{eq:hull-lower}
\bar\Phi_{\bm\lambda}(s)\ge-\bar n_{\bm\lambda}\qquad (0\le s\le1).
\end{equation}
To this end, for any $0<s<1$, let $t=F^{-1}(s)$. Note that $F(t^-)\le s\le F(t)$. By \eqref{eq:upper-set-demand} and since $F^{-1}$ is constant on $(F(t^-),F(t)]$, the revenue net of the cost from the price $v(t)$, when all the firms with types above $t$ and a mass $F(t)-s$ of the firms of type $t$ pay it, is $-\Phi_{\bm\lambda}(s)$. This net revenue is a weighted average of the net revenue when the firms with types in $\{\theta\ge t\}$ pay the price $v(t)$ and of the net revenue when the firms with types in $\{\theta>t\}$ pay it. Each of these two net revenues is at most $\bar n_{\bm\lambda}$, since charging the highest price for its buyer set can only raise revenue. The endpoints follow by continuity at zero and by no sale at one. Thus, the constant $-\bar n_{\bm\lambda}$ is a convex minorant of $\Phi_{\bm\lambda}$, which yields \eqref{eq:hull-lower}.

Next, if $s_A<1$, then $V(u)\ge v(\tau_A)$ for all $u>s_A$. Therefore, by taking the limit from the right and by \eqref{eq:upper-set-demand}, we have
\[
-\bar n_{\bm\lambda}\le\bar\Phi_{\bm\lambda}(s_A)
\le\underline\Phi_{\bm\lambda}(s_A)
\le -(1-s_A)v(\tau_A)+\bm\lambda\cdot\int_A\increments(\theta)F(\dd\theta)
=-n_{\bm\lambda}(A),
\]
where the second inequality follows from continuity of the convex minorant in the interior and from $\Phi_{\bm\lambda}(0)=\underline\Phi_{\bm\lambda}(0)$ at zero. Meanwhile, if $s_A=1$, then both $\underline\Phi_{\bm\lambda}(1)$ and $n_{\bm\lambda}(A)$ are zero. In either case, all of these bounds hold with equality for a maximizing set, which proves part (i).

For parts (ii) and (iii), fix any maximizing $A$. If $\theta\notin A$, then $F(\theta)\le s_A$. Since $s_A$ minimizes the convex minorant, the left derivative of the convex minorant at $F(\theta)>0$ is nonpositive. This proves part (ii).

Meanwhile, if $\theta\in A$, then $s_A\le F(\theta^-)\le F(\theta)$. When $F(\theta)>s_A$, the left derivative at $F(\theta)$ is nonnegative. When $F(\theta)=0$, the right derivative at zero is nonnegative since $s_A=0$. Thus, for a served type with negative ironed value, it must be that
\[
0<s_A=F(\theta^-)=F(\theta).
\]
In this case, $s_A$ is the smallest minimizer, since its left derivative is negative. Moreover, there is at most one such minimizer $s^\circ$. Let $B$ consist of the nonatomic types with $F(\theta)=s^\circ$, or let $B=\emptyset$ if there is no such minimizer. This set does not depend on $A$ and is null, since $F^{-1}(U)\in B$ requires $U=s^\circ$. This proves part (iii).
\end{proof}

The sign rule in \cref{lem:ironed} applies to optimal posted prices. Indeed, a posted price $r$ at which some firm buys serves the upper set $A=\{\theta\in\Theta:v(\theta)\ge r\}$, where $r\le v(\tau_A)$, and hence it earns at most $n_{\bm\lambda}(A)$ net of the cost. Thus, if a posted price earns $\bar n_{\bm\lambda}$ net of the cost, then the set of the types that it serves maximizes $n_{\bm\lambda}$. By \cref{lem:ironed}, this set satisfies the sign rule and cannot separate types $\theta<\theta'$ between which the ironing binds, since separation would put its cut $s_A$ in $[F(\theta),F(\theta'^-)]$. The same holds for no sale, which serves the empty set.

\begin{lemma}[Revenue of access rules]\label{lem:access-revenue}
Fix any input prices $\prices\in\Rpp$. Every mechanism $(q,p,\prices)$ that satisfies \eqref{eq:IC} has a nondecreasing access rule. For any nondecreasing access rule $q$ and any $u\in[0,1)$, let $A_u:=\{\theta\in\Theta:q(\theta)>u\}$, let $\tau_u:=\inf A_u$ if $A_u$ is nonempty, and let
\begin{equation}\label{eq:access-revenue}
R(q,\prices):=\int_0^1F(A_u)\,v(\tau_u,\prices)\,\dd u,
\end{equation}
where the integrand is zero if $A_u$ is empty. Then:
\begin{enumerate}[(i)]
\item Every mechanism $(q,p,\prices)$ that satisfies \eqref{eq:IC} and \eqref{eq:IR} has revenue of at most $R(q,\prices)$, and for every nondecreasing access rule $q$, there exists a transfer rule $p$ such that $(q,p,\prices)$ satisfies \eqref{eq:IC} and \eqref{eq:IR} and has revenue $R(q,\prices)$.
\item $R((1-\varepsilon)q+\varepsilon q',\prices)\ge(1-\varepsilon)R(q,\prices)+\varepsilon R(q',\prices)$ for all nondecreasing access rules $q$ and $q'$ and all $\varepsilon\in[0,1]$.
\item $R(q,\cdot)$ is continuously differentiable for every nondecreasing access rule $q$, with
\begin{equation}\label{eq:access-revenue-wage}
\nabla_{\prices}R(q,\prices)=-\int_0^1F(A_u)\,\increments(\tau_u,\prices)\,\dd u.
\end{equation}
\end{enumerate}
\end{lemma}

The sets $A_u$ and the types $\tau_u$ do not depend on input prices. For each $u$, the posted price $v(\tau_u,\prices)$ is the highest price that all the firms with types in $A_u$ accept. It serves these firms and, up to a set of types of mass zero, no other firm, and \eqref{eq:access-revenue} is the average revenue of these posted prices. When $\Theta$ is an interval, we have $\int_{A_u}\varphi(\theta,\prices)F(\dd\theta)=F(A_u)v(\tau_u,\prices)$ for all $u$ (see \cref{app:special-cases}), and hence $R(q,\prices)=\int_\Theta q(\theta)\varphi(\theta,\prices)F(\dd\theta)$.

\begin{proof}[Proof of \cref{lem:access-revenue}]
Fix any $\prices$, and let $v(\theta)=v(\theta,\prices)$. Under IC, the access rule $q$ is nondecreasing by \cref{lem:global-ic} and the strict ordering of values.

For part (i), consider any nondecreasing access rule $q$. For any $t\in\RR$, let $G(t):=\sup\{q(\theta'):\theta'\in\Theta,\ v(\theta')\le t\}$, where the supremum of the empty set is zero, and let $\tilde\Sigma(z):=\int_0^zG(t)\,\dd t$ if $z\ge0$ and $\tilde\Sigma(z):=0$ if $z<0$, as in the proof of \cref{lem:decomposition}. We first show that, for all $\theta\in\Theta$,
\begin{equation}\label{eq:layer-transfer}
q(\theta)v(\theta)-\tilde\Sigma(v(\theta))=\int_0^{q(\theta)}v(\tau_u)\,\dd u.
\end{equation}
To this end, fix any $\theta\in\Theta$, and recall that $G(v(\theta))=q(\theta)$. For any $u\ge q(\theta)$, we have $G(t)\le u$ for all $t\le v(\theta)$. For any $u<q(\theta)$, the set $A_u$ contains $\theta$, and $G(t)>u$ if and only if $v(\theta')\le t$ for some $\theta'\in A_u$. Since $v(\tau_u)=\inf_{\theta'\in A_u}v(\theta')$, it follows that $G(t)>u$ for all $t>v(\tau_u)$ and $G(t)\le u$ for all $t<v(\tau_u)$. Therefore, by Tonelli's theorem,
\[
\tilde\Sigma(v(\theta))=\int_0^{v(\theta)}\int_0^1\indicator\{u<G(t)\}\,\dd u\,\dd t=\int_0^{q(\theta)}[v(\theta)-v(\tau_u)]\,\dd u,
\]
which is \eqref{eq:layer-transfer}.

Consider now any mechanism $(q,p,\prices)$ that is IC and IR, and let $\Sigma$ be the convex function from \cref{lem:global-ic}. By \eqref{eq:surplus-lower-bound} and \eqref{eq:layer-transfer}, for all $\theta\in\Theta$,
\[
p(\theta)=q(\theta)v(\theta)-\Sigma(v(\theta))\le q(\theta)v(\theta)-\tilde\Sigma(v(\theta))=\int_0^{q(\theta)}v(\tau_u)\,\dd u.
\]
This bound is attained for all types simultaneously. Indeed, let $\bar p(\theta):=q(\theta)v(\theta)-\tilde\Sigma(v(\theta))$ for all $\theta\in\Theta$. The function $\tilde\Sigma$ is convex, nondecreasing, $1$-Lipschitz and nonnegative, since $G$ is nondecreasing and takes values in $[0,1]$. Moreover, $q(\theta)\in\partial\tilde\Sigma(v(\theta))$ for all $\theta\in\Theta$, since $G(t)\le q(\theta)$ for all $t<v(\theta)$ and $G(t)\ge q(\theta)$ for all $t\ge v(\theta)$. Therefore, by \cref{lem:global-ic}, the mechanism $(q,\bar p,\prices)$ is IC and IR. Lastly, by \eqref{eq:layer-transfer} and Tonelli's theorem, its revenue is
\[
\int_\Theta\int_0^{q(\theta)}v(\tau_u)\,\dd u\,F(\dd\theta)=\int_0^1F(A_u)\,v(\tau_u)\,\dd u=R(q,\prices).
\]

For part (ii), note that mixing two revenue-maximizing mechanisms for $q$ and $q'$ at fixed input prices preserves IC and IR. Therefore, their average revenue with the mixture weights is a lower bound on the maximum revenue for the mixed rule.

For part (iii), note that the sets $A_u$ and the cutoffs $\tau_u$ do not depend on input prices. By \cref{lem:envelope}, $\nabla_{\prices}v=-\increments$, which is a jointly continuous function that is bounded uniformly over types on compact price sets. Therefore, differentiating \eqref{eq:access-revenue} under the integral yields \eqref{eq:access-revenue-wage} and continuity of the derivative.
\end{proof}

\begin{proof}[Proof of \cref{prop:two-costs}]
Consider any monopoly optimum $(q,p,\prices)$. This optimum serves a positive mass of firms, since its revenue is positive. By \cref{lem:access-revenue}, the convex set of nondecreasing rules and the revenue function $R$ satisfy the hypotheses of \cref{lem:price-adjusted}. Thus, for $\bm\lambda=\bm\lambda(q)$, the access rule $q$ maximizes
\begin{equation}\label{eq:net-revenue-bound}
N(q'):=R(q',\prices)-\bm\lambda\cdot\int_\Theta q'(\theta)\increments(\theta,\prices)F(\dd\theta)
=\int_0^1 n_{\bm\lambda}\bigl(A_u(q')\bigr)\,\dd u,
\end{equation}
where $A_u(q')=\{\theta:q'(\theta)>u\}$, and where the equality follows from \eqref{eq:access-revenue} and $q'(\theta)=\int_0^1\indicator\{\theta\in A_u(q')\}\,\dd u$.

We now prove the two sign conclusions. For every upper set $A$, we have $N(\indicator_A)=n_{\bm\lambda}(A)$, and hence $N(q)\ge\bar n_{\bm\lambda}$. Meanwhile, the average in \eqref{eq:net-revenue-bound} is at most $\bar n_{\bm\lambda}$. Together, $A_u(q)$ maximizes $n_{\bm\lambda}$ for almost every $u$. Therefore, applying \cref{lem:ironed}(ii)--(iii) to these sets and integrating their indicators yields the two sign conclusions outside $B\cup\{\theta:F(\theta)=0\}$, which is a null set.

Lastly, we prove the last statement of the theorem. If $q(\theta)<q(\theta')$ for $\theta<\theta'$, take $u$ strictly between these probabilities such that $A_u(q)$ maximizes net revenue. The cut $s=F(\Theta\setminus A_u(q))$ of this set lies in $[F(\theta),F(\theta'^-)]$, and, by \cref{lem:ironed}(i), $\bar\Phi_{\bm\lambda}(s)=\underline\Phi_{\bm\lambda}(s)$. Thus, the ironing cannot bind between the two types. This completes the proof.
\end{proof}

\subsection{\texorpdfstring{Proof of \cref{prop:rationing}}{Proof of Corollary 2}}
\label{app:proof-rationing}

\begin{lemma}[Identical firms]\label{lem:identical-shadow-cost}
Suppose that firms are identical, and let $\theta$ denote their type. Recall from \cref{sec:rationing} that $\hat v(Q)$ denotes the value of technology access $v(\theta,\prices(q))$ under the access rule $q$ with $q(\theta)=Q$. For any $Q\in(0,1]$, let $q$ denote the access rule with $q(\theta)=Q$, and let $\prices:=\prices(q)$. Then $\hat v$ is differentiable at $Q$ if $Q<1$, and it has a left derivative at $Q$ if $Q=1$. In both cases, its derivative $\hat v'(Q)$ satisfies
\[
\bm\lambda(q)\cdot\increments(\theta,\prices)=-Q\,\hat v'(Q).
\]
\end{lemma}

\begin{proof}
Fix any $Q\in(0,1]$, and let $\prices=\prices(q)$ for the rule $q(\theta)=Q$. In the price expansion in the proof of \cref{lem:price-adjusted}, take $q'(\theta)=Q'$. Since this expansion uses only market clearing and positive access to the technology under $q$, it applies at every such $Q$. Moreover, the change in demand at the original prices is $(Q'-Q)\increments(\theta,\prices)$. Therefore, by taking $Q'=0$ for the left derivative and, if $Q<1$, $Q'=1$ for the right derivative, we have
\[
\frac{\dd\prices}{\dd Q}=\bm M(q)\increments(\theta,\prices),
\qquad
\hat v'(Q)=-\increments(\theta,\prices)\cdot\bm M(q)\increments(\theta,\prices),
\]
where the second equality follows from \cref{lem:envelope}. Meanwhile, by \eqref{eq:access-revenue-wage}, $\nabla_{\prices}R(q,\prices)=-Q\increments(\theta,\prices)$. Therefore, $\bm\lambda(q)=Q\bm M(q)\increments(\theta,\prices)$, and the result follows.
\end{proof}

\begin{proof}[Proof of \cref{prop:rationing}]
Consider any share $Q$ of firms with access to the technology. Since firms are identical, IR implies that revenue is at most $Q\hat v(Q)$. Moreover, the seller attains this bound by giving each firm the technology with probability $Q$ and charging each firm $Q\hat v(Q)$. Therefore, $R(Q)=Q\hat v(Q)$.

Next, by \cref{lem:surplus-bounds} applied to two constant access rules $q\equiv Q_1$ and $q\equiv Q_2$ with $Q_1<Q_2$, total surplus increases by at least $(Q_2-Q_1)\hat v(Q_2)$ and by at most $(Q_2-Q_1)\hat v(Q_1)$, and hence $\hat v$ is nonincreasing. Since equilibrium input choices are continuous, $R$ is continuous on $[0,1]$ and has a maximum. Moreover, by \cref{lem:identical-shadow-cost}, $\hat v$ has a left derivative at one, and hence the left derivative of $R$ at one is $\hat v(1)+\hat v'(1)$. Since this derivative is negative, reducing access to the technology slightly yields higher revenue, and thus universal access cannot be optimal.
\end{proof}

\subsection{\texorpdfstring{Proof of \cref{prop:scarcity-suppliers}}{Proof of Proposition 2}}
\label{app:proof-scarcity-suppliers}

Fix any two access rules with $q_1\le q_2$ almost everywhere. For each $r\in\{1,2\}$, let $x_j^r$, $w_j^r$, and $\Ss_j^r$ denote the equilibrium quantity, the price, and the supplier surplus under $q_r$. We show that $\chi_j(x_j^2-x_j^1)\ge0$, $\chi_j(w_j^2-w_j^1)\ge0$, and $\chi_j(\Ss_j^2-\Ss_j^1)\ge0$ for each input $j$, and that $v(\theta,\prices^2)\le v(\theta,\prices^1)$ for every firm. The comparisons for a monopoly optimum are the cases $(q_1,q_2)=(0,q^*)$ and $(q_1,q_2)=(q^*,1)$.

We first show that every signed price weakly increases. At the old prices, the signed change in demand for each input is
\[
\chi_j[D_j(q_2,\prices^1)-x_j^1] =\int_\Theta(q_2-q_1)(\theta)\,\chi_j m_j(\theta,\prices^1)F(\dd\theta)\ge0.
\]
Moreover, at fixed $q_2$ and $w_j$, the cross-price condition implies that $\chi_jD_j$ is nondecreasing in every other signed price $\chi_k w_k$. Define a price vector $\bm p$ by $\chi_jp_j=\min\{\chi_jw_j^1,\chi_jw_j^2\}$ for every $j$. If $\chi_jw_j^2<\chi_jw_j^1$, then $p_j=w_j^2$, and monotonicity of inverse supply implies that $\chi_jx_j^2<\chi_jx_j^1$. Therefore, by comparing demand at $\bm p$ and $\prices^2$, and by the direct shift, we have
\[
\chi_jD_j(q_2,\bm p)\le\chi_jx_j^2 <\chi_jx_j^1\le\chi_jD_j(q_2,\prices^1).
\]
Thus, for each such $j$, the differences $w_j^1-p_j$ and $D_j(q_2,\prices^1)-D_j(q_2,\bm p)$ have the same strict sign. Meanwhile, for every other $j$, we have $w_j^1=p_j$. As a result, if any signed price decreased, then
\[
(\prices^1-\bm p)\cdot [\bm D(q_2,\prices^1)-\bm D(q_2,\bm p)]>0.
\]
This contradicts the law of demand, which holds after averaging \cref{lem:envelope} across firms and access statuses at fixed $q_2$. Therefore, $\chi_jw_j^2\ge\chi_jw_j^1$ for every $j$.

Next, we compare the equilibrium quantities and supplier surplus. By monotonicity of inverse supply, a strict increase in the signed price implies a strict increase in the signed quantity. Meanwhile, if $w_j^1=w_j^2$, then the ordering of the other signed prices and the direct demand shift imply that
\[
\chi_jx_j^2=\chi_j D_j(q_2,\prices^2) \ge\chi_j D_j(q_2,\prices^1)\ge\chi_jx_j^1.
\]
Moreover, supplier surplus $\Ss_j(x)=\int_0^x[W_j(x)-W_j(s)]\,\dd s$ is weakly increasing in quantity, and it is strictly increasing when $W_j$ is strictly increasing, which yields the surplus comparison.

Lastly, we compare the values of technology access. By \cref{lem:envelope} and \cref{def:input-groups}(iii), the derivative of $v(\theta,\prices)$ with respect to the signed price $\chi_jw_j$ is $-\chi_jm_j(\theta,\prices)\le0$ at every $\prices\in\Rpp$. Since every signed price weakly increases, changing one coordinate at a time yields $v(\theta,\prices^2)\le v(\theta,\prices^1)$ for every type $\theta$.\qed
\subsection{\texorpdfstring{Proof of \cref{prop:output-productivity}}{Proof of Proposition 3}}
\label{app:proof-output-productivity}

Consider any monopoly optimum $(q,p,w^*)$. Throughout the proof, we denote by $0$ and $1$ the access rules $\tilde q\equiv0$ and $\tilde q\equiv1$, respectively, so that $w^N=w(0)$ and $w^U=w(1)$.

We first compare the input prices in the three regimes. Since the technology substitutes for the input and the input market clears at $w^*$, we have
\[
D(1,w^*)\le D(q,w^*)=S(w^*)\le D(0,w^*).
\]
Moreover, the input demand under each access rule is nonincreasing in the input price (\cref{lem:envelope}), and supply is strictly increasing. Therefore, $w^U\le w^*\le w^N$.

Next, we claim that, for any access rule $\tilde q$, aggregate output satisfies
\begin{equation}\label{eq:output-identity}
Y(\tilde q)=\int_\Theta u_0(\theta,w)\,F(\dd\theta)+wS(w)+\int_\Theta\tilde q(\theta)\,v(\theta,w)\,F(\dd\theta),
\end{equation}
where $w=w(\tilde q)$. Indeed, for each $t\in\{0,1\}$ and for all $\theta\in\Theta$, we have $\Psi_t(\theta,x_t^*(\theta,w))=u_t(\theta,w)+w\,x_t^*(\theta,w)$ and $u_1(\theta,w)=u_0(\theta,w)+v(\theta,w)$. Since $D(\tilde q,w)=S(w)$, averaging over firms and access statuses yields \eqref{eq:output-identity}.

Lastly, we compare the monopoly optimum with universal access. By \cref{lem:envelope}, the function $u_0(\theta,\cdot)$ has derivative $-x_0^*(\theta,\cdot)$. Since input demands are uniformly bounded on $\Theta\times[w^U,w^N]$, the first term on the right-hand side of \eqref{eq:output-identity} has derivative $-X_0(w)$. Therefore, by the hypothesis on $[w^U,w^*]\subseteq[w^U,w^N]$,
\[
Y^*-Y^U=V^*-V^U+\int_{w^U}^{w^*}\bigl[S(w)+wS'(w)-X_0(w)\bigr]\,\dd w\ge V^*-V^U.\tag*{\qedsymbol}
\]

\subsection{\texorpdfstring{Proof of \cref{prop:floor-complements}}{Proof of Proposition 4}}
\label{app:proof-floor-complements}
\label{app:floors}
\label{app:given-prices}

\begin{lemma}[The elastic-supply optimum]\label{lem:elastic-price}
Suppose that the supply of every input is perfectly elastic at the input prices $\prices$, and let $r^{\rm e}(\prices)$ denote the lowest price that maximizes $r\Pr\{v(\theta,\prices)\ge r\}$. Then the mechanism in which the seller posts the price $r^{\rm e}(\prices)$ and every firm with $v(\theta,\prices)\ge r^{\rm e}(\prices)$ buys is a monopoly optimum. The access rule of this mechanism is $q^{\rm e}(\theta,\prices):=\indicator\{v(\theta,\prices)\ge r^{\rm e}(\prices)\}$. Moreover, every monopoly optimum coincides, for $F$-almost every type, with a probability mixture of posted prices at $\prices$ in which almost every posted price has revenue $\max_{r\ge0}r\Pr\{v(\theta,\prices)\ge r\}$.
\end{lemma}

\begin{proof}
Since the supply of every input is perfectly elastic at $\prices$, we have $\invsupply(\inputs)=\prices$ for all $\inputs$, and hence a mechanism satisfies \eqref{eq:market-clearing} if and only if its input prices are $\prices$. The function $r\mapsto r\Pr\{v(\theta,\prices)\ge r\}$ is upper semicontinuous on $[0,\max_\theta v(\theta,\prices)]$ and equals zero at every higher price. It therefore has a maximum, which we denote by $\bar R$, and a lowest maximizer $r^{\rm e}(\prices)$.

Consider any feasible mechanism $(q,p,\prices)$. By \cref{lem:decomposition}, some probability mixture of posted prices at $\prices$ collects weakly more from every firm than $(q,p,\prices)$. A posted price $r<\infty$ at $\prices$ has revenue $r\Pr\{v(\theta,\prices)\ge r\}\le\bar R$, and no sale has revenue zero. Since the revenue of a probability mixture is the average of the revenues of its posted prices (\cref{app:offers}), the revenue of $(q,p,\prices)$ is at most $\bar R$.

Consider now the mechanism in which the seller posts the price $r^{\rm e}(\prices)$ and every firm with $v(\theta,\prices)\ge r^{\rm e}(\prices)$ buys. This mechanism is incentive compatible and individually rational, it satisfies \eqref{eq:market-clearing}, and its revenue is $\bar R$. Therefore, it is a monopoly optimum.

Lastly, consider any monopoly optimum. By \cref{lem:decomposition}, it coincides, for $F$-almost every type, with a probability mixture of posted prices at $\prices$. Since the revenue of this mixture is $\bar R$, since its revenue is the average of the revenues of its posted prices, and since no posted price has revenue above $\bar R$, almost every posted price in this mixture has revenue $\bar R$. This completes the proof.
\end{proof}

\begin{lemma}[The lowest optimal price]\label{lem:ironed-price}
Fix any $\prices\in\Rpp$, and let $\pi(\theta):=v(\theta,\prices)[1-F(\theta^-)]$ denote the revenue of the posted price $v(\theta,\prices)$ when every firm whose value is at least this price buys. Then $\bar\varphi(\theta,\prices)$ is nondecreasing in $\theta$, and $\theta^{\rm e}(\prices)$ is the lowest type that maximizes $\pi$. Moreover, $v(\theta^{\rm e}(\prices),\prices)$ is the lowest price that maximizes $r\Pr\{v(\theta,\prices)\ge r\}$, and the maximum is $\pi(\theta^{\rm e}(\prices))$. In particular, $r^{\rm e}(\prices)=v(\theta^{\rm e}(\prices),\prices)$, and $q^{\rm e}(\theta,\prices)=\indicator\{\theta\ge\theta^{\rm e}(\prices)\}$ for all $\theta$.
\end{lemma}

\begin{proof}
Throughout the proof, we denote $\bar\varphi(\theta,\prices)$ by $\bar\varphi(\theta)$ and $\theta^{\rm e}(\prices)$ by $\theta^{\rm e}$, and we let $\Phi:=\Phi_{\bm0}$, $\bar\Phi:=\bar\Phi_{\bm0}$ and $\underline\theta:=\min\Theta$. Since $\bar\Phi$ is convex, its left derivative is nondecreasing on $(0,1]$, and its right derivative at $0$ is at most its left derivative at any $s\in(0,1]$. Since $F$ is nondecreasing, $\bar\varphi$ is nondecreasing.

Next, we show that $\pi$ has a lowest maximizer. For any $\theta\in\Theta$ and any sequence $\{\theta_k\}\subseteq\Theta$ such that $\{\theta_k\}\to\theta$, every type that belongs to $\{\theta'\in\Theta:\theta'\ge\theta_k\}$ for infinitely many $k$ belongs to $\{\theta'\in\Theta:\theta'\ge\theta\}$, and hence $\limsup_{k\to\infty}[1-F(\theta_k^-)]\le1-F(\theta^-)$. Since $v$ is continuous and nonnegative, $\pi$ is upper semicontinuous. Therefore, $\pi$ has a maximum on the compact set $\Theta$, and the set of its maximizers is closed. Let $\theta_*$ denote the lowest maximizer of $\pi$, let $\bar\pi:=\pi(\theta_*)$, and let $A_*:=\{\theta\in\Theta:\theta\ge\theta_*\}$. For any nonempty upper set $A$, we have $A\subseteq\{\theta\in\Theta:\theta\ge\tau_A\}$, and hence $n_{\bm0}(A)\le\pi(\tau_A)\le\bar\pi$. Since $n_{\bm0}(A_*)=\bar\pi$, it follows that $\bar n_{\bm0}=\bar\pi=n_{\bm0}(A_*)$. By \cref{lem:ironed} (i), $s_*:=F(\Theta\setminus A_*)=F(\theta_*^-)$ minimizes $\bar\Phi$, and the minimum is $-\bar\pi$.

Suppose first that $\bar\pi=0$. Since $1-F(\underline\theta^-)=1$, we have $v(\underline\theta)=0$, and hence $v(\theta)>0$ for all $\theta>\underline\theta$. Thus, $1-F(\theta^-)=0$ for all $\theta>\underline\theta$, so that $F(\{\underline\theta\})=1$, and $\Theta=\{\underline\theta\}$ since the support of $F$ is $\Theta$. In this case, $\Phi\equiv0$, and hence $\bar\varphi(\underline\theta)=0$ and $\theta^{\rm e}=\underline\theta=\theta_*$. Moreover, every price has revenue zero, and the lowest price is $0=v(\theta^{\rm e})$. The lemma therefore holds in this case.

Suppose now that $\bar\pi>0$. We first show that $\bar\varphi(\theta)<0$ for all $\theta\in\Theta$ such that $\theta<\theta_*$. Consider any such $\theta$, and let $\bar\pi'$ denote the maximum of $\pi$ on $\{\theta'\in\Theta:\theta'\le\theta\}$, which exists since $\pi$ is upper semicontinuous. Since $\theta_*$ is the lowest maximizer of $\pi$, $\delta:=\bar\pi-\bar\pi'>0$. Suppose that $F(\theta)>0$. For any $t\in(0,F(\theta)]$, we have $F^{-1}(t)\le\theta$ and $F(F^{-1}(t)^-)\le t$, and hence
\[
\Phi(t)=-(1-t)v(F^{-1}(t))\ge-\bigl[1-F(F^{-1}(t)^-)\bigr]v(F^{-1}(t))=-\pi(F^{-1}(t))\ge-\bar\pi+\delta.
\]
Since $\Phi(0)=\lim_{t\downarrow0}\Phi(t)$, we also have $\Phi(0)\ge-\bar\pi+\delta$. Let $g(s):=-\bar\pi+\delta\max\{F(\theta)-s,0\}$ for all $s\in[0,1]$. The function $g$ is convex, $g(s)\le-\bar\pi+\delta\le\Phi(s)$ for all $s\in[0,F(\theta)]$, and $g(s)=-\bar\pi\le\Phi(s)$ for all $s\in(F(\theta),1]$ by \eqref{eq:hull-lower}. Therefore, $\bar\Phi\ge g$. If $\bar\Phi(F(\theta))=-\bar\pi$, then
\[
\bar\varphi(\theta)=\lim_{s\uparrow F(\theta)}\frac{\bar\Phi(F(\theta))-\bar\Phi(s)}{F(\theta)-s}\le\lim_{s\uparrow F(\theta)}\frac{-\bar\pi-g(s)}{F(\theta)-s}=-\delta<0.
\]
If $\bar\Phi(F(\theta))>-\bar\pi$, then $F(\theta)<s_*$, since $F(\theta)\le F(\theta_*^-)=s_*$ and $\bar\Phi(s_*)=-\bar\pi$, and since $\bar\Phi$ is convex,
\[
\bar\varphi(\theta)\le\frac{\bar\Phi(s_*)-\bar\Phi(F(\theta))}{s_*-F(\theta)}<0.
\]
Suppose instead that $F(\theta)=0$. Since the support of $F$ is $\Theta$, we have $\theta=\underline\theta$ and $F(\theta')>0$ for all $\theta'\in\Theta$ such that $\theta'>\underline\theta$. Therefore, $\lim_{t\downarrow0}F^{-1}(t)=\underline\theta$, and
\[
\Phi(0)=-\lim_{t\downarrow0}v(F^{-1}(t))=-v(\underline\theta)=-\pi(\underline\theta)\ge-\bar\pi+\delta.
\]
The function that equals $\bar\Phi$ on $(0,1]$ and equals $\Phi(0)$ at $0$ is convex and lies weakly below $\Phi$, and hence $\bar\Phi(0)=\Phi(0)\ge-\bar\pi+\delta$. In particular, $s_*>0$, and since $\bar\Phi$ is convex,
\[
\bar\varphi(\underline\theta)\le\frac{\bar\Phi(s_*)-\bar\Phi(0)}{s_*}\le-\frac{\delta}{s_*}<0.
\]

Next, we show that $\bar\varphi(\theta)\ge0$ for all $\theta\in\Theta$ such that $\theta>\theta_*$. Consider any such $\theta$. Suppose, by way of contradiction, that $F(\theta)\le s_*=F(\theta_*^-)$. Then $F(\{\theta'\in\Theta:\theta_*\le\theta'\le\theta\})=0$, and hence $1-F(\theta^-)=1-F(\theta_*^-)$, which is positive since $\bar\pi>0$. Since $v$ is strictly increasing, $\pi(\theta)=v(\theta)[1-F(\theta_*^-)]>\pi(\theta_*)$, a contradiction. Thus, $F(\theta)>s_*$, and since $s_*$ minimizes the convex function $\bar\Phi$, the left derivative of $\bar\Phi$ at $F(\theta)$ is nonnegative. That is, $\bar\varphi(\theta)\ge0$. By the same argument, $\bar\varphi(\theta_*)\ge0$ if $F(\{\theta_*\})>0$. If $F(\{\theta_*\})=0$, then $\theta_*$ is the limit of a decreasing sequence of types in $\Theta$. Indeed, otherwise either $\theta_*=\max\Theta$, in which case $1-F(\theta_*^-)=0$ and $\bar\pi=0$, or there is a lowest type $\theta'\in\Theta$ above $\theta_*$, in which case $1-F(\theta'^-)=1-F(\theta_*^-)$ and $\pi(\theta')>\pi(\theta_*)$. Both are contradictions. Therefore, $\theta^{\rm e}=\inf\{\theta\in\Theta:\bar\varphi(\theta)\ge0\}=\theta_*$, which is the lowest type that maximizes $\pi$.

Lastly, we show that $v(\theta_*)$ is the lowest price that maximizes $r\Pr\{v(\theta)\ge r\}$. Consider any price $r\ge0$ such that $v(\theta)\ge r$ for some $\theta\in\Theta$, and let $t(r):=\min\{\theta\in\Theta:v(\theta)\ge r\}$. Since $v$ is strictly increasing, $\{\theta\in\Theta:v(\theta)\ge r\}=\{\theta\in\Theta:\theta\ge t(r)\}$, and hence
\[
r\Pr\{v(\theta)\ge r\}=r[1-F(t(r)^-)]\le v(t(r))[1-F(t(r)^-)]=\pi(t(r))\le\bar\pi.
\]
Every other price has revenue zero. Since the price $v(\theta_*)$ has revenue $\pi(\theta_*)=\bar\pi$, the maximum of $r\Pr\{v(\theta)\ge r\}$ is $\bar\pi$. Suppose, by way of contradiction, that some price $r<v(\theta_*)$ has revenue $\bar\pi$. Since $\bar\pi>0$, the two inequalities in the last display hold with equality and $1-F(t(r)^-)>0$. Therefore, $r=v(t(r))$ and $t(r)$ maximizes $\pi$, so that $t(r)\ge\theta_*$ and $r\ge v(\theta_*)$, a contradiction. Thus, $v(\theta^{\rm e})$ is the lowest price that maximizes $r\Pr\{v(\theta)\ge r\}$, and the maximum is $\pi(\theta^{\rm e})$. The remaining claims follow from the definitions of $r^{\rm e}(\prices)$ and $q^{\rm e}(\theta,\prices)$ in \cref{lem:elastic-price}, since $v$ is strictly increasing. This completes the proof.
\end{proof}

Until the end of the proof of \cref{lem:monopoly-wage}, we suppose that $n=1$, with the input demand $D(q,w)$ as in \cref{sec:model}, and ``complements'' and ``substitutes for'' are meant in the strict sense. \cref{lem:floor-unemployment-revenue,lem:monopoly-wage} use only that the inverse supply of the input $W$ is continuous and weakly increasing. Statements that involve the supply of the input $S=W^{-1}$ are for the case in which the supply of the input is not perfectly elastic, as in \cref{sec:minimum-wage}.

The input demand $D(q,w)$ is continuous and nonincreasing in the input price, by the law of demand under each access status (\cref{lem:envelope}). It is nondecreasing in the access rule if the technology complements the input and nonincreasing if the technology substitutes for the input.

Values of technology access are nonnegative since the technology is productive, they are continuous in the type, and $v_w=-m$. The input prices we consider lie in the interior of an interval on which the technology strictly complements the input, or on which it strictly substitutes for the input. Every firm's value of technology access is therefore strictly positive at these input prices. It is strictly decreasing in the input price in the first case and strictly increasing in the second.

By \cref{lem:decomposition}, a mechanism $(q,p,w)$ that is IC and IR earns at most $R^{\rm e}(w)=\max_rr\Pr\{v(\theta,w)\ge r\}$, which is positive. An \emph{optimal price} at $w$ is a maximizing price $r$. Its buyers are the firms with $v(\theta,w)\ge r$, and $x_r(w)=D(\indicator\{v(\cdot,w)\ge r\},w)$ is the quantity of the input that firms demand when exactly these firms have access to the technology. The lowest optimal price is $r^{\rm e}(w)$, with access rule $q^{\rm e}(\theta,w)=\indicator\{v(\theta,w)\ge r^{\rm e}(w)\}$ and the input demand $x^{\rm e}(w)=x_{r^{\rm e}(w)}(w)$. These are the price and the access rule of the elastic-supply optimum that \cref{sec:rationing} selects (\cref{lem:ironed-price}).

\begin{lemma}[Revenue without market clearing] \label{lem:floor-unemployment-revenue}
Suppose the technology complements the input and $W(x_r(w))<w$ for an optimal price $r$ at some input price $w$; if $W$ is strictly increasing, this condition is $x_r(w)<S(w)$. Then some feasible mechanism has an input price below $w$ and earns more than $R^{\rm e}(w)$. In particular, $R^{\rm e}(w)<R^*$.

Suppose instead that the technology substitutes for the input and $W(x_r(w))>w$ for an optimal price $r$ at some input price $w$; if $W$ is strictly increasing, this condition is $x_r(w)>S(w)$. Then $w<w^N$, and some feasible mechanism has an input price in $(w,w^N]$ and earns more than $R^{\rm e}(w)$. The input price is below $w^N$ if $W$ is strictly increasing.
\end{lemma}

\begin{proof}
Let $B=\{\theta:v(\theta,w)\ge r\}$, $c=\min B$, and $s=w(\indicator_B)$. Since $R^{\rm e}(w)>0$, we have $F(B)>0$, and optimality implies that $r=v(c,w)$. We keep this set of buyers fixed. By the law of demand, the function
\[
t\longmapsto W(D(\indicator_B,t))-t
\]
is strictly decreasing, and it vanishes at $s$. If the technology complements the input, the value of this function at $w$ is negative, and hence $s<w$. Meanwhile, if the technology substitutes for the input, the value of this function at $w$ is positive, and hence $s>w$. In the latter case, $s\le w^N$, with strict inequality if $W$ is strictly increasing, since the buyers have positive mass and the technology strictly reduces their input demand at $w^N$.

In both cases, $v(c,s)>v(c,w)$ by \cref{lem:envelope}. Since types retain their ranking, the mechanism that posts the price $v(c,s)$ serves exactly the firms in $B$ at the input price $s$. This mechanism clears the input market and earns $F(B)v(c,s)>R^{\rm e}(w)$.
\end{proof}

\begin{lemma}[The monopoly input price] \label{lem:monopoly-wage}
Let $w^*$ be the input price of a monopoly optimum and $r$ an optimal price at $w^*$. Then $x_r(w^*)\ge S(w^*)$ if the technology complements the input, and $x_r(w^*)\le S(w^*)$ if the technology substitutes for the input. If the optimal price at $w^*$ is unique, equality holds if and only if the monopoly optimum is the elastic-supply optimum at $w^*$ up to $F$-null sets.
\end{lemma}

\begin{proof}
Since a monopoly optimum with the input price $w^*$ is IC and IR, we have $R^*\le R^{\rm e}(w^*)$. Suppose, by way of contradiction, that the claimed inequality between $x_r(w^*)$ and $S(w^*)$ fails. Then, by \cref{lem:floor-unemployment-revenue}, there exists a mechanism that is feasible without a price floor and earns more than $R^{\rm e}(w^*)\ge R^*$, a contradiction.

Suppose now that the optimal price is unique. If $x^{\rm e}(w^*)=S(w^*)$, then the elastic-supply optimum at $w^*$ clears the input market at $w^*$. It is thus feasible without a price floor and earns $R^{\rm e}(w^*)\ge R^*$. Therefore, it is a monopoly optimum, and every monopoly optimum with the input price $w^*$ earns $R^{\rm e}(w^*)$ and coincides with it. Conversely, if a monopoly optimum with the input price $w^*$ is the elastic-supply optimum at $w^*$, then $x^{\rm e}(w^*)$ is its input demand, which is $S(w^*)$.
\end{proof}

In the proofs of \cref{prop:floor-complements,prop:floor-substitutes}, we suppose that $n=1$ and that the supply of the input is not perfectly elastic, and the notation is as above: the input demand $D(q,w)$, optimal prices, and the elastic-supply optimum with its revenue $R^{\rm e}(w)$ and its input demand $x^{\rm e}(w)$. The optimal price is unique at each input price, as \cref{sec:minimum-wage} assumes. By \cref{lem:elastic-price}, a mechanism $(q,p,w)$ that is IC and IR and earns $R^{\rm e}(w)$ is then, up to null sets, the posted price $r^{\rm e}(w)$ at $w$ with every indifferent firm buying.

Under a price floor $\underline w$, the input price is $\underline w$ if $D(q,\underline w)\le S(\underline w)$, with excess supply $S(\underline w)-D(q,\underline w)$, and it is $w(q)>\underline w$ otherwise. A mechanism $(q,p,w)$ is \emph{feasible under the price floor} if $w$ is this input price, $w=\max\{\underline w,w(q)\}$, and the mechanism is IC and IR. An \emph{optimum under the price floor} is a mechanism that maximizes revenue among those that are feasible under the price floor. We say that a mechanism is \emph{feasible without a price floor} if it is feasible in the sense of \cref{sec:model}.

\begin{lemma}[Monotonicity]\label{lem:given-wage-revenue}
$R^{\rm e}$ is strictly decreasing in the input price if the technology complements the input and strictly increasing if the technology substitutes for the input.
\end{lemma}

\begin{proof}
Suppose that the technology complements the input, and consider any input prices $w_1<w_2$. Let $B$ denote the set of firms that accept the price $r_2=r^{\rm e}(w_2)$ at the input price $w_2$. This set is compact and has positive mass. Since the difference $v(\theta,w_1)-v(\theta,w_2)$ is continuous and strictly positive, its minimum $\delta$ over $B$ is positive. At the input price $w_1$, every firm in $B$ accepts the price $r_2+\delta$, and hence
\[
R^{\rm e}(w_1)\ge(r_2+\delta)F(B)>R^{\rm e}(w_2).
\]
The case in which the technology substitutes for the input is symmetric.
\end{proof}

\begin{lemma}[Continuity] \label{lem:given-wage-continuity}
The revenue $R^{\rm e}$ is continuous in the input price. If the optimal posted price is unique at each input price, $r^{\rm e}$ and $x^{\rm e}$ are continuous as well.
\end{lemma}

\begin{proof}
Consider any sequence of input prices such that $w_{k}\to w$, and let $\delta_{k}=\max_\theta|v(\theta,w_{k})-v(\theta,w)|$, which tends to zero since values are continuous on a compact set. A firm that accepts a price $r$ at one of the two input prices accepts the price $r-\delta_{k}$ at the other, and hence $|R^{\rm e}(w_{k})-R^{\rm e}(w)|\le\delta_{k}$, which proves the first claim.

Suppose now that the optimal posted price is unique at each input price. Let $r_{k}=r^{\rm e}(w_{k})$, let $B_{k}$ denote the set of firms that accept the price $r_{k}$ at the input price $w_{k}$, and take a subsequence along which $r_{k}\to\bar r$. Since a firm that belongs to infinitely many of the sets $B_{k}$ has $v(\theta,w)\ge\bar r$, we have $\limsup F(B_{k})\le\Pr\{v(\theta,w)\ge\bar r\}$. Therefore,
\[
\bar r\Pr\{v(\theta,w)\ge\bar r\}\ge\lim r_{k}F(B_{k})=R^{\rm e}(w),
\]
and hence $\bar r$ is optimal at $w$ and equals $r^{\rm e}(w)$ by uniqueness. Thus, $r^{\rm e}$ is continuous, and $F(B_{k})\to F(B)$, where $B$ is the set of firms that accept the price $r^{\rm e}(w)$ at the input price $w$.

Moreover, a firm outside $B$ has $v(\theta,w)<r^{\rm e}(w)$ and is outside $B_{k}$ for all sufficiently large $k$. Therefore, $F(B_{k}\setminus B)\to0$ by the dominated convergence theorem, and thus $F(B\setminus B_{k})\to0$ as well. Since input use is continuous in the input price and bounded, the input demand
\[
\int_\Theta[x_0^*(\theta,w_{k})+\indicator_{B_{k}}(\theta)m(\theta,w_{k})]F(\dd\theta)
\]
converges to $x^{\rm e}(w)$. This completes the proof.
\end{proof}

\begin{lemma}[Two kinds of optima] \label{lem:floor-two-outcomes}
Under a price floor $\underline w$, every optimum of the seller is of one of two kinds.
\begin{enumerate}[(a)]
\item The input market clears at an input price of at least $\underline w$. The optimum is then feasible without the price floor.
\item The input price is $\underline w$, there is excess supply, and the mechanism is an elastic-supply optimum at $\underline w$.
\end{enumerate}
\end{lemma}

\begin{proof}
Consider any optimum $(q,p,w)$ under the price floor, so that $w=\max\{\underline w,w(q)\}$. If $w(q)\ge\underline w$, then $w=w(q)$ and the input market clears at $w$. Since the mechanism is IC and IR, it is feasible without the price floor.

Otherwise, $w=\underline w$ and $D(q,\underline w)<S(\underline w)$. In this case, take any mechanism $(q',p',\underline w)$ that is IC and IR, and consider the mechanism that offers each firm $(q',p')$ with probability $\varepsilon$ and $(q,p)$ otherwise. With the input price $\underline w$, this mechanism is IC and IR, and its input demand $(1-\varepsilon)D(q,\underline w)+\varepsilon D(q',\underline w)$ is below $S(\underline w)$ for all sufficiently small $\varepsilon$. Therefore, it is feasible under the price floor. Since $(q,p,\underline w)$ is optimal, it must be that
\[
\int p\,F(\dd\theta)\ge\int p'\,F(\dd\theta).
\]
Since this inequality holds for every such mechanism, the mechanism $(q,p,\underline w)$ earns $R^{\rm e}(\underline w)$ and is an elastic-supply optimum at $\underline w$.
\end{proof}

\begin{proposition}[Input price and quantity] \label{prop:floor-wage-employment}
Suppose the technology complements the input. Under a price floor $\underline w\le w^*$, the optima are the unregulated optima with input prices of at least $\underline w$. Under a price floor $\underline w>w^*$ the seller earns less than without the price floor, and the outcome depends on the input demand at the elastic-supply optimum.
\begin{enumerate}[(i)]
\item If $x^{\rm e}(\underline w)\le S(\underline w)$, the input price is $\underline w$ and the seller's mechanism is the elastic-supply optimum at $\underline w$. The equilibrium quantity of the input is $x^{\rm e}(\underline w)$, and the excess supply is $S(\underline w)-x^{\rm e}(\underline w)$.
\item If $x^{\rm e}(\underline w)>S(\underline w)$, the input price is at least $\underline w$ and there is no excess supply. The equilibrium quantity of the input is at least $S(\underline w)$, and a positive mass of firms gains access to the technology.
\end{enumerate}
\end{proposition}

\begin{proof}
We first consider a price floor $\underline w\le w^*$. By \cref{lem:floor-two-outcomes}, an optimum under the price floor is either feasible without the price floor, in which case it earns at most $R^*$, or it is the elastic-supply optimum at $\underline w$ with excess supply, in which case it earns less than $R^*$ by \cref{lem:floor-unemployment-revenue}. Meanwhile, an unregulated optimum with the input price $w^*$ is feasible under the price floor and earns $R^*$. Therefore, the optima under the price floor are the unregulated optima with an input price of at least $\underline w$.

We now consider a price floor $\underline w>w^*$. A mechanism that is feasible without the price floor and has an input price of at least $\underline w$ earns less than $R^*$, since $w^*$ is the highest optimal input price. Moreover, the elastic-supply optimum at $\underline w$ with excess supply earns less than $R^*$ by \cref{lem:floor-unemployment-revenue}. Together, by \cref{lem:floor-two-outcomes}, the seller earns less than $R^*$.

For part (i), suppose that $x^{\rm e}(\underline w)\le S(\underline w)$. Under the elastic-supply optimum at $\underline w$, the input price is $\underline w$, and hence this mechanism is feasible under the price floor. Any other mechanism that is feasible under the price floor has an input price $w\ge\underline w$ and earns at most $R^{\rm e}(w)$. If $w>\underline w$, this bound is below $R^{\rm e}(\underline w)$ by \cref{lem:given-wage-revenue}. Meanwhile, if $w=\underline w$, the mechanism earns less than $R^{\rm e}(\underline w)$ unless it is the elastic-supply optimum. Therefore, the elastic-supply optimum at $\underline w$ is the unique optimum, and the equilibrium quantity is $x^{\rm e}(\underline w)$.

For part (ii), suppose that $x^{\rm e}(\underline w)>S(\underline w)$. An optimum of kind (b) in \cref{lem:floor-two-outcomes} would be the elastic-supply optimum at $\underline w$ and would have an input demand below $S(\underline w)$, which is impossible. Therefore, every optimum clears the input market at an input price $w\ge\underline w$, and the equilibrium quantity is $S(w)\ge S(\underline w)>S(w^*)$. Moreover, an optimum exists. Indeed, a mechanism that leaves excess supply at $\underline w$ earns no more than some mechanism that clears the input market at $\underline w$, since mixing it with the elastic-supply optimum so that the input demand equals $S(\underline w)$ yields a mechanism with the input price $\underline w$ that is IC and IR and earns weakly more. The proof of \cref{lem:optimal-existence} then applies to the mechanisms that clear the input market at an input price of at least $\underline w$, which correspond to a closed set of equilibrium quantities.

Thus, under any price floor $\underline w>w^*$ with $x^{\rm e}(\underline w)\ge S(\underline w)$, the input market clears at some input price $w\ge\underline w$. Let $q$ denote the access rule of an optimum at $w$, and let $q^*$ denote the access rule of an unregulated optimum with the input price $w^*$. Since $D(q^*,\cdot)$ is nonincreasing,
\[
D(q,w)=S(w)>S(w^*)=D(q^*,w^*)\ge D(q^*,w),
\]
and hence $\int(q-q^*)m(\theta,w)F(\dd\theta)>0$. Since $m>0$, it follows that $q$ exceeds $q^*$ on a set of positive mass.
\end{proof}

\begin{lemma}[Input demand at $w^U$] \label{lem:floor-endpoints}
Suppose the technology complements the input. $x^{\rm e}(w)<S(w)$ at every input price $w>w^U$. At $w^U$, $x^{\rm e}(w^U)=S(w^U)$ if the elastic-supply optimum serves almost every firm, and $x^{\rm e}(w^U)<S(w^U)$ otherwise.
\end{lemma}

\begin{proof}
Since $m>0$, we have $D(q,w)\le D(1,w)$ for every access rule $q$. Therefore, for any $w>w^U$, the input demand at the elastic-supply optimum is at most $D(1,w)$, and $D(1,w)\le D(1,w^U)=S(w^U)<S(w)$. Meanwhile, at the input price $w^U$,
\[
x^{\rm e}(w^U)=S(w^U)-\int[1-q^{\rm e}(\theta,w^U)]m(\theta,w^U)F(\dd\theta),
\]
which equals $S(w^U)$ if the elastic-supply optimum serves almost every firm, and is smaller than $S(w^U)$ otherwise.
\end{proof}

\begin{proof}[Proof of \cref{prop:floor-complements}]
We first show that the threshold $w^T$ exists and is unique, as stated before the proposition. The function $S$ is continuous and strictly increasing, and the function $x^{\rm e}$ is continuous (\cref{lem:given-wage-continuity}) and nonincreasing. Therefore, $x^{\rm e}-S$ is continuous and strictly decreasing. By \cref{lem:monopoly-wage} and \cref{lem:floor-endpoints}, $x^{\rm e}-S$ is nonnegative at $w^*$ and nonpositive at $w^U$. As a result, it vanishes at a unique input price $w^T\in[w^*,w^U]$, is positive on $[w^*,w^T)$, and is negative above $w^T$. Moreover, by \cref{lem:monopoly-wage}, $x^{\rm e}(w^*)>S(w^*)$ if and only if the unregulated optimum is not the elastic-supply optimum at $w^*$, and $x^{\rm e}(w^*)>S(w^*)$ is equivalent to $w^T>w^*$.

Part (i) is the first statement of \cref{prop:floor-wage-employment}.

For part (ii), consider any price floor $\underline w$ such that $w^*<\underline w\le w^T$. Since $x^{\rm e}(\underline w)\ge S(\underline w)$, \cref{prop:floor-wage-employment} implies that every optimum clears the input market at some input price $w\ge\underline w$, including in the case of equality. Meanwhile, the elastic-supply optimum at $w^T$ clears the input market and remains feasible under the price floor, and, by \cref{lem:given-wage-revenue}, any mechanism with an input price $w>w^T$ earns at most $R^{\rm e}(w)<R^{\rm e}(w^T)$. Therefore, $w\le w^T$, and the equilibrium quantity is $S(w)$.

For part (iii), consider any price floor $\underline w>w^T$. Then $x^{\rm e}(\underline w)<S(\underline w)$, and thus the input price, the seller's mechanism, and the equilibrium quantity $x^{\rm e}(\underline w)$ are as stated, by \cref{prop:floor-wage-employment}(i).

We now compare a price floor with the unregulated optimum. Consider any price floor $\underline w$ such that $w^*<\underline w\le w^T$. By part (ii), the input market clears at an input price $w\ge\underline w>w^*$, and hence the equilibrium quantity is $S(w)>S(w^*)$. When the input market clears at a quantity $x$, supplier surplus is
\[
W(x)x-C(x)=\int_0^x[W(x)-W(s)]\,\dd s,
\]
which is strictly increasing in $x$ since $W$ is strictly increasing. Therefore, supplier surplus is higher than at the unregulated optimum. Moreover, the seller earns less than $R^*$ by \cref{prop:floor-wage-employment}, and the proof of \cref{prop:floor-wage-employment} also shows that a positive mass of firms gains access to the technology whenever the input market clears above $w^*$.

Lastly, we show that no price floor yields a higher equilibrium quantity than the price floor $w^T$, as stated after the proposition. Indeed, under a price floor $\underline w\le w^*$, the equilibrium quantity is at most $S(w^*)\le S(w^T)$. Under a price floor $\underline w$ such that $w^*<\underline w\le w^T$, the equilibrium quantity is at most $S(w^T)$, with equality at $\underline w=w^T$. Under a price floor $\underline w>w^T$, the equilibrium quantity is $x^{\rm e}(\underline w)\le x^{\rm e}(w^T)=S(w^T)$. This completes the proof.
\end{proof}

\subsection{\texorpdfstring{Proof of \cref{prop:floor-welfare}}{Proof of Proposition 5}}
\label{app:proof-floor-welfare}

In this section and in the proof of \cref{prop:floor-substitutes-surplus}, the notation is that of \cref{app:proof-floor-complements}, and $\mathcal W$ is the interval of \cref{sec:minimum-wage}, on which the technology strictly complements the input or strictly substitutes for the input. For any nondecreasing access rule $q$, let $Q(q):=\int_\Theta q(\theta)F(\dd\theta)$ denote the share of firms with access to the technology, let $A_u(q):=\{\theta\in\Theta:q(\theta)>u\}$ for all $u\in[0,1)$, and let $\tau_u(q):=\inf A_u(q)$ if $A_u(q)$ is nonempty. Recall from \cref{lem:access-revenue} that $R(q,w)$ is the highest revenue of a mechanism with the access rule $q$ and the input price $w$ that is IC and IR. We say that a nondecreasing access rule $q$ is \emph{optimal for its share} if there exists $w\in\mathcal W$ such that $R(q,w)\ge R(q',w)$ for every nondecreasing access rule $q'$ with $Q(q')=Q(q)$.

\begin{lemma}[Access rules and shares]\label{lem:common-share}
Suppose that $m(\theta,w)$ does not depend on $\theta$ for all $w\in\mathcal W$. Let $q_1$ and $q_2$ be nondecreasing access rules that are optimal for their shares.
\begin{enumerate}[(i)]
\item Suppose that, for all $w\in\mathcal W$, we have $\bar\varphi(\theta,w)<\bar\varphi(\theta',w)$ for all types $\theta<\theta'$ between which the ironing does not bind at the input price $w$ and $\bm\lambda=\bm0$. If $Q(q_1)=Q(q_2)$, then $q_1=q_2$ almost everywhere. If $Q(q_1)<Q(q_2)$, then $q_1\le q_2$ almost everywhere.
\item Suppose that $q_1\le q_2$ almost everywhere, and for each $i\in\{1,2\}$, let $(q_i,p_i,w_i)$ be a mechanism with $w_i\in\mathcal W$ that is IC and IR and has revenue $R(q_i,w_i)$. Then, for almost every $\theta$,
\[
q_1(\theta)v(\theta,w_1)-p_1(\theta)\le q_2(\theta)v(\theta,w_2)-p_2(\theta).
\]
\end{enumerate}
\end{lemma}

\begin{proof}
Let $m(w)$ denote $m(\theta,w)$, fix any $w_0\in\mathcal W$, and let $M(w):=\int_{w_0}^wm(z)\,\dd z$ for all $w\in\mathcal W$. By \cref{lem:envelope}, $\partial v(\theta,w)/\partial w=-m(w)$ for all $\theta\in\Theta$, and hence, for all $\theta\in\Theta$ and all $w\in\mathcal W$,
\begin{equation}\label{eq:common-shift}
v(\theta,w)=v(\theta,w_0)-M(w).
\end{equation}
For any nondecreasing access rule $q$, we have $q(\theta)=\int_0^1\indicator\{\theta\in A_u(q)\}\,\dd u$ for all $\theta$, and hence $\int_0^1F(A_u(q))\,\dd u=Q(q)$. Therefore, by \eqref{eq:access-revenue} and \eqref{eq:common-shift}, for all $w\in\mathcal W$,
\begin{equation}\label{eq:common-revenue}
R(q,w)=\int_0^1F(A_u(q))\,v(\tau_u(q),w)\,\dd u=R(q,w_0)-M(w)\,Q(q).
\end{equation}
In particular, a nondecreasing access rule $q$ is optimal for its share if and only if $R(q,w)\ge R(q',w)$ for every $w\in\mathcal W$ and every nondecreasing access rule $q'$ with $Q(q')=Q(q)$.

We begin with part (i). For any $Q\in[0,1]$, let $\rho(Q)$ denote the supremum of $R(q,w_0)$ among the nondecreasing access rules $q$ with $Q(q)=Q$. The function $\rho$ is bounded, since values are bounded, and it is concave by \cref{lem:access-revenue} (ii). For any $\kappa\in\RR$ and any nondecreasing access rule $q$, let
\[
N_\kappa(q):=R(q,w_0)-\kappa\,Q(q).
\]
We say that $\kappa$ \emph{supports} $\rho$ at $Q\in[0,1]$ if $\rho(Q')\le\rho(Q)+\kappa(Q'-Q)$ for all $Q'\in[0,1]$. Since $\rho$ is concave, some $\kappa\in\RR$ supports $\rho$ at every $Q\in(0,1)$. Consider any nondecreasing access rule $q$ that is optimal for its share, and any $\kappa$ that supports $\rho$ at $Q(q)$. Then $R(q,w_0)=\rho(Q(q))$, and for any nondecreasing access rule $q'$,
\[
N_\kappa(q')\le\rho(Q(q'))-\kappa\,Q(q')\le\rho(Q(q))-\kappa\,Q(q)=N_\kappa(q).
\]
That is, $q$ maximizes $N_\kappa$ among the nondecreasing access rules.

We now describe the access rules that maximize $N_\kappa$. Fix any $\kappa\in\RR$, and let $\lambda:=\kappa/m(w_0)$, which is well defined since $m(w_0)\ne0$. Then $\lambda\,m(\theta,w_0)=\kappa$ for all $\theta$, and hence $N_\kappa$ is the function $N$ in \eqref{eq:net-revenue-bound} at the input price $w_0$ and the shadow price $\lambda$. Moreover, in the notation of \cref{app:proof-two-costs}, for all $s\in[0,1]$,
\[
\Phi_{\lambda}(s)=\Phi_{0}(s)+\kappa(1-s).
\]
Since the last term is affine in $s$, we have $\bar\Phi_{\lambda}(s)=\bar\Phi_{0}(s)+\kappa(1-s)$ and $\underline\Phi_{\lambda}(s)=\underline\Phi_{0}(s)+\kappa(1-s)$ for all $s\in[0,1]$. Therefore, $\bar\varphi_{\lambda}(\theta)=\bar\varphi(\theta,w_0)-\kappa$ for all $\theta$, and the ironing binds between two types at the shadow price $\lambda$ if and only if it binds between them at the shadow price zero. Consider any nondecreasing access rule $q$ that maximizes $N_\kappa$ among the nondecreasing access rules. The last two paragraphs of the proof of \cref{prop:two-costs} use only that the access rule maximizes $N$ among the nondecreasing access rules. Therefore, they apply to $q$, and for almost every $\theta$,
\begin{equation}\label{eq:common-sign}
q(\theta)=1\ \text{ if }\ \bar\varphi(\theta,w_0)>\kappa,
\qquad\text{and}\qquad
q(\theta)=0\ \text{ if }\ \bar\varphi(\theta,w_0)<\kappa.
\end{equation}
Moreover, $q(\theta)=q(\theta')$ for all types $\theta<\theta'$ between which the ironing binds at the shadow price zero. Let $L_\kappa:=\{\theta\in\Theta:\bar\varphi(\theta,w_0)=\kappa\}$. By the hypothesis of part (i), the ironing binds at the shadow price zero between any two types in $L_\kappa$, and hence $q$ is constant on $L_\kappa$. Let $c_\kappa(q)$ denote this constant, with $c_\kappa(q):=0$ if $L_\kappa$ is empty. Therefore, by \eqref{eq:common-sign},
\begin{equation}\label{eq:common-share}
Q(q)=F\bigl(\{\theta\in\Theta:\bar\varphi(\theta,w_0)>\kappa\}\bigr)+c_\kappa(q)\,F(L_\kappa).
\end{equation}

We can now prove part (i). Let $Q_i:=Q(q_i)$ for each $i\in\{1,2\}$. Suppose first that $Q_1=Q_2$. If $Q_1=0$, then $q_1=q_2=0$ almost everywhere, and if $Q_1=1$, then $q_1=q_2=1$ almost everywhere. If $Q_1\in(0,1)$, consider any $\kappa$ that supports $\rho$ at $Q_1$. Then both $q_1$ and $q_2$ maximize $N_\kappa$. By \eqref{eq:common-sign}, $q_1=q_2$ almost everywhere outside $L_\kappa$, and by \eqref{eq:common-share}, $c_\kappa(q_1)F(L_\kappa)=c_\kappa(q_2)F(L_\kappa)$. Therefore, $q_1=q_2$ almost everywhere.

Suppose now that $Q_1<Q_2$. If $Q_1=0$, then $q_1=0$ almost everywhere, and if $Q_2=1$, then $q_2=1$ almost everywhere. In both cases, $q_1\le q_2$ almost everywhere. Otherwise, $0<Q_1<Q_2<1$. For each $i\in\{1,2\}$, consider any $\kappa_i$ that supports $\rho$ at $Q_i$, so that $q_i$ maximizes $N_{\kappa_i}$. Since $\rho(Q_2)\le\rho(Q_1)+\kappa_1(Q_2-Q_1)$ and $\rho(Q_1)\le\rho(Q_2)+\kappa_2(Q_1-Q_2)$, we have $(\kappa_1-\kappa_2)(Q_2-Q_1)\ge0$, and hence $\kappa_1\ge\kappa_2$. If $\kappa_1>\kappa_2$, then \eqref{eq:common-sign} implies that, for almost every $\theta$, either $\bar\varphi(\theta,w_0)<\kappa_1$ and $q_1(\theta)=0$, or $\bar\varphi(\theta,w_0)>\kappa_2$ and $q_2(\theta)=1$. Meanwhile, if $\kappa_1=\kappa_2$, let $\kappa$ denote their common value. Then $q_1=q_2$ almost everywhere outside $L_\kappa$ by \eqref{eq:common-sign}, and $[c_\kappa(q_2)-c_\kappa(q_1)]F(L_\kappa)=Q_2-Q_1>0$ by \eqref{eq:common-share}, so that $c_\kappa(q_1)<c_\kappa(q_2)$. In both cases, $q_1\le q_2$ almost everywhere. This proves part (i).

For part (ii), let $\tilde q:=\min\{q_1,q_2\}$, which is a nondecreasing access rule such that $\tilde q=q_1$ almost everywhere and $\tilde q\le q_2$ at every type. For all $u\in[0,1)$, we have $A_u(\tilde q)\subseteq A_u(q_1)$ and $F(A_u(\tilde q))=F(A_u(q_1))$, and hence $\tau_u(\tilde q)\ge\tau_u(q_1)$ if $A_u(\tilde q)$ is nonempty. Since $v$ is increasing in the type, \eqref{eq:access-revenue} implies that $R(\tilde q,w_1)\ge R(q_1,w_1)$. Meanwhile, since $Q(\tilde q)=Q(q_1)$ and $q_1$ is optimal for its share, we also have $R(\tilde q,w_1)\le R(q_1,w_1)$, and hence $R(\tilde q,w_1)=R(q_1,w_1)$.

The proof of \cref{lem:access-revenue} (i) shows that $p_1(\theta)\le\int_0^{q_1(\theta)}v(\tau_u(q_1),w_1)\,\dd u$ for all $\theta$. Therefore, for almost every $\theta$,
\begin{equation}\label{eq:transfer-bound-one}
p_1(\theta)\le\int_0^{q_1(\theta)}v(\tau_u(q_1),w_1)\,\dd u\le\int_0^{\tilde q(\theta)}v(\tau_u(\tilde q),w_1)\,\dd u.
\end{equation}
The integral of the left-hand side of \eqref{eq:transfer-bound-one} over types is the revenue of $(q_1,p_1,w_1)$, which is $R(q_1,w_1)$. The integral of the right-hand side of \eqref{eq:transfer-bound-one} over types is $R(\tilde q,w_1)$, by exchanging the order of integration and by \eqref{eq:access-revenue}. Since the two integrals are equal, both inequalities hold with equality for almost every $\theta$. Thus, for almost every $\theta$,
\begin{equation}\label{eq:rent-one}
q_1(\theta)v(\theta,w_1)-p_1(\theta)=\int_0^{\tilde q(\theta)}\bigl[v(\theta,w_1)-v(\tau_u(\tilde q),w_1)\bigr]\dd u.
\end{equation}
Likewise, for all $\theta$,
\begin{equation}\label{eq:transfer-bound-two}
p_2(\theta)\le\int_0^{q_2(\theta)}v(\tau_u(q_2),w_2)\,\dd u,
\end{equation}
and the integrals of the two sides of \eqref{eq:transfer-bound-two} over types both equal $R(q_2,w_2)$. Thus, for almost every $\theta$,
\begin{equation}\label{eq:rent-two}
q_2(\theta)v(\theta,w_2)-p_2(\theta)=\int_0^{q_2(\theta)}\bigl[v(\theta,w_2)-v(\tau_u(q_2),w_2)\bigr]\dd u.
\end{equation}
By \eqref{eq:common-shift}, $v(\theta,w)-v(\theta',w)=v(\theta,w_0)-v(\theta',w_0)$ for all types $\theta$ and $\theta'$ and all $w\in\mathcal W$, and hence the integrands in \eqref{eq:rent-one} and \eqref{eq:rent-two} do not change when $w_1$ and $w_2$ are replaced by $w_0$. Fix any $\theta\in\Theta$. Since $\tilde q\le q_2$, we have $A_u(\tilde q)\subseteq A_u(q_2)$ for all $u$. Therefore, $\tau_u(q_2)\le\tau_u(\tilde q)$ for all $u<\tilde q(\theta)$, and $\tau_u(q_2)\le\theta$ for all $u<q_2(\theta)$. Since $v$ is increasing in the type, we have
\begin{align*}
\int_0^{\tilde q(\theta)}\bigl[v(\theta,w_0)-v(\tau_u(\tilde q),w_0)\bigr]\dd u
&\le\int_0^{\tilde q(\theta)}\bigl[v(\theta,w_0)-v(\tau_u(q_2),w_0)\bigr]\dd u\\
&\le\int_0^{q_2(\theta)}\bigl[v(\theta,w_0)-v(\tau_u(q_2),w_0)\bigr]\dd u.
\end{align*}
Together with \eqref{eq:rent-one} and \eqref{eq:rent-two}, this proves part (ii) and completes the proof.
\end{proof}

\begin{proof}[Proof of \cref{prop:floor-welfare}]
Recall that, by the first hypothesis stated before \cref{prop:floor-welfare}, $m(\theta,w)$ does not depend on $\theta$ for all $w\in\mathcal W$. Let $m(w)$ denote $m(\theta,w)$. For any access rule $q$ and any $w\in\mathcal W$,
\begin{equation}\label{eq:common-demand}
D(q,w)=\int_\Theta x_0^*(\theta,w)F(\dd\theta)+Q(q)\,m(w).
\end{equation}
To show that $x^{\rm e}$ is nonincreasing, fix $w_1<w_2$ in $\mathcal W$ and let $q_i:=q^{\rm e}(\cdot,w_i)$ for $i\in\{1,2\}$. Adding the optimality inequalities $R(q_1,w_1)\ge R(q_2,w_1)$ and $R(q_2,w_2)\ge R(q_1,w_2)$ and using \eqref{eq:common-revenue} gives
\[
[Q(q_1)-Q(q_2)]\int_{w_1}^{w_2}m(z)\,\dd z\ge0.
\]
Since $m>0$ on $\mathcal W$, we have $Q(q_1)\ge Q(q_2)$. Thus, by the law of demand (\cref{lem:envelope}) and \eqref{eq:common-demand},
\[
x^{\rm e}(w_2)=D(q_2,w_2)\le D(q_2,w_1)\le D(q_1,w_1)=x^{\rm e}(w_1).
\]
Therefore, \cref{prop:floor-complements} applies.

Fix any price floor $\underline w\in(w^*,w^T]$, any optimum $(q_f,p_f,w_f)$ under the price floor, and any unregulated optimum $(q^*,p^*,w')$. By \cref{prop:floor-complements} (ii), the input market clears under $(q_f,p_f,w_f)$, and $w_f\ge\underline w>w^*\ge w'$.

We first show that $Q(q_f)>Q(q^*)$. Suppose, by way of contradiction, that $Q(q_f)\le Q(q^*)$. Since $m(w')>0$, \eqref{eq:common-demand} implies that $D(q_f,w')\le D(q^*,w')=S(w')$. Since $D(q_f,\cdot)$ is nonincreasing, $S$ is strictly increasing, and $D(q_f,w_f)=S(w_f)$, we have $w_f\le w'$, a contradiction.

Next, we show that $q_f$ and $q^*$, which are nondecreasing by \cref{lem:access-revenue}, are optimal for their shares. Let $(q,p,w)$ denote either of the two mechanisms $(q_f,p_f,w_f)$ and $(q^*,p^*,w')$, and consider any nondecreasing access rule $q'$ with $Q(q')=Q(q)$. By \eqref{eq:common-demand}, $D(q',w)=D(q,w)=S(w)$. Moreover, by \cref{lem:access-revenue} (i), there exists a transfer rule $p'$ such that $(q',p',w)$ is IC and IR and has revenue $R(q',w)$. This mechanism is feasible without a price floor, and it is feasible under the price floor if $w=w_f$. Since $(q,p,w)$ is an optimum, and since its revenue is at most $R(q,w)$ by \cref{lem:access-revenue} (i), we have $R(q',w)\le R(q,w)$. Thus, $q$ is optimal for its share. Moreover, taking $q'=q$ shows that the revenue of $(q,p,w)$ is $R(q,w)$.

We can now prove parts (i) and (ii). By \cref{fn:strict-ironed}, the hypothesis of \cref{lem:common-share} (i) holds. Since $Q(q^*)<Q(q_f)$, this lemma implies that $q^*\le q_f$ almost everywhere, which is part (i), and hence that $q^*<q_f$ on a set of positive mass. Since the technology strictly complements the input on $\mathcal W$, \cref{lem:envelope} implies that $v(\theta,\cdot)$ is strictly decreasing on $\mathcal W$ for all $\theta$, and hence
\[
v(\theta,w')>v(\theta,w_f)\ge0\qquad\text{for all }\theta\in\Theta.
\]
Since both mechanisms satisfy \eqref{eq:market-clearing}, total surplus is $\TS(q^*)$ at the unregulated optimum and $\TS(q_f)$ under the price floor, and \cref{prop:benchmark} implies that $\TS(q_f)>\TS(q^*)$, which is part (ii).

Lastly, we prove the statements after the proposition on what firms earn. By \cref{lem:common-share} (ii), $q_f(\theta)v(\theta,w_f)-p_f(\theta)\ge q^*(\theta)v(\theta,w')-p^*(\theta)$ for almost every $\theta$. Moreover, by \cref{lem:envelope}, $\partial u_0(\theta,w)/\partial w=-x_0^*(\theta,w)\le0$, and hence $u_0(\theta,w_f)\le u_0(\theta,w')$ for all $\theta$. Suppose now that firms are identical, and let $u_0(w)$ and $x_0^*(w)$ denote the profit and the input use of a firm without access to the technology. Under both mechanisms, the revenue of the mechanism is $R(q,w)=q\,v(w)$, where $q$ is the common probability of access to the technology, and hence every firm keeps none of its value of technology access and earns $u_0(w)$ net of its transfer. If a firm without the technology uses the input at the input price under the price floor, that is, if $x_0^*(w_f)>0$, then, since $x_0^*$ is nonincreasing,
\[
u_0(w')-u_0(w_f)=\int_{w'}^{w_f}x_0^*(z)\,\dd z\ge(w_f-w')\,x_0^*(w_f)>0.
\]
Therefore, every firm earns strictly less net of its transfer under the price floor. This completes the proof.
\end{proof}

\subsection{\texorpdfstring{Proof of \cref{prop:floor-substitutes}}{Proof of Proposition 6}}
\label{app:proof-floor-substitutes}

We first show that an elastic-supply optimum that earns at least the unregulated revenue is feasible under a price floor at its input price. Fix any elastic-supply optimum $(q,p,w)$ at an input price $w\in\mathcal W$ in the range of $W$. If $D(q,w)\ge S(w)$, then $w(q)\ge w$, since $D(q,\cdot)$ is nonincreasing and $S$ is strictly increasing. Therefore, by \cref{lem:access-revenue},
\[
R^*\ge R(q,w(q))\ge R(q,w)=R^{\rm e}(w).
\]
Moreover, since $q$ serves a positive mass and the technology strictly substitutes for the input, $R(q,\cdot)$ is strictly increasing by \eqref{eq:access-revenue-wage}. As a result, the second inequality is strict when $D(q,w)>S(w)$, since $w(q)>w$ in this case. Thus, if $R^{\rm e}(w)\ge R^*$, then every elastic-supply optimum at $w$ is feasible under a price floor of $w$, with excess supply if $R^{\rm e}(w)>R^*$.

We now turn to the threshold $w^\dagger$, whose properties are stated before the proposition. At the input price $w^U$, every access rule demands at least $D(1,w^U)=S(w^U)$, and hence $R^{\rm e}(w^U)\le R^*$. Meanwhile, at the input price $w^*$, dropping market clearing yields $R^{\rm e}(w^*)\ge R^*$, with equality if and only if an unregulated optimum at $w^*$ is an elastic-supply optimum there. Since $R^{\rm e}$ is continuous and strictly increasing (\cref{lem:given-wage-revenue,lem:given-wage-continuity}), the claims about $w^\dagger$ follow.

For parts (i) to (iii), fix any price floor $\underline w$. By \cref{lem:floor-two-outcomes}, an optimum under the price floor either clears the input market at an input price of at least $\underline w$, in which case it is feasible without the price floor and earns at most $R^*$, or it is an elastic-supply optimum at $\underline w$ with excess supply, in which case it earns $R^{\rm e}(\underline w)$. Moreover, every unregulated optimum has an input price $w$ such that $R^{\rm e}(w)\ge R^*$, and hence $w\ge w^\dagger$. Therefore, all unregulated optima are feasible under a price floor $\underline w\le w^\dagger$. Meanwhile, by the first step of the proof, every elastic-supply optimum at $\underline w$ is feasible under a price floor $\underline w\ge w^\dagger$, with excess supply if $\underline w>w^\dagger$. As a result, if $\underline w<w^\dagger$, then $R^{\rm e}(\underline w)<R^*$, and the optima are the unregulated optima. If $\underline w=w^\dagger$, then $R^{\rm e}(\underline w)=R^*$, and the optima are the unregulated optima and the elastic-supply optima at $\underline w$. If $\underline w>w^\dagger$, then $R^{\rm e}(\underline w)>R^*$, and hence the optima are the elastic-supply optima at $\underline w$, the input price is $\underline w$, and the equilibrium quantity is below $S(\underline w)$.

Lastly, we compare a price floor with the unregulated optimum. Suppose that $w^\dagger<\underline w\le w^*$, and let $q$ be any optimal access rule under the price floor. Then the seller earns $R^{\rm e}(\underline w)>R^*$. Moreover, for any unregulated optimum with the access rule $q^*$ and the input price $w^*$,
\[
x:=D(q,\underline w)<S(\underline w)\le S(w^*)=D(q^*,w^*)\le D(q^*,\underline w).
\]
Since $m(\theta,\underline w)<0$, the strict demand comparison requires that $q>q^*$ on a set of positive mass. Meanwhile, supplier surplus is the highest when the $x$ units used come from the suppliers with the lowest costs. Even then, it is strictly below supplier surplus at the unregulated optimum, since
\[
\int_0^x[\underline w-W(s)]\,\dd s
\le\int_0^x[w^*-W(s)]\,\dd s
<\int_0^{S(w^*)}[w^*-W(s)]\,\dd s .\tag*{\qedsymbol}
\]

\subsection{\texorpdfstring{Proof of \cref{prop:floor-substitutes-surplus}}{Proof of Proposition 7}}
\label{app:proof-floor-substitutes-surplus}

The notation is that of \cref{app:proof-floor-welfare}. For any access rule $q$ and any input price $w$, let
\[
Y(q,w):=\int_\Theta\bigl[(1-q(\theta))\Psi_0(\theta,x_0^*(\theta,w))+q(\theta)\Psi_1(\theta,x_1^*(\theta,w))\bigr]F(\dd\theta)
\]
denote the output of firms, and let $T(q,w):=Y(q,w)-C(D(q,w))$. If $D(q,w)\le S(w)$, then $T(q,w)$ is total surplus when firms have access to the technology according to $q$, the input price is $w$, and firms buy the input from the suppliers with the lowest costs, as in \cref{sec:floor-substitutes}. If $D(q,w)=S(w)$, then $T(q,w)=\TS(q)$.

\begin{proof}[Proof of \cref{prop:floor-substitutes-surplus}]
Recall that, by the first hypothesis stated before \cref{prop:floor-welfare}, $m(\theta,w)$ does not depend on $\theta$ for all $w\in\mathcal W$. Let $m(w)$ denote $m(\theta,w)$, so that $D(q,w)$ satisfies \eqref{eq:common-demand} for any access rule $q$ and any $w\in\mathcal W$. Fix any price floor $\underline w\in(w^\dagger,w^*]$ and any unregulated optimum $(q^*,p^*,w^*)$ with the input price $w^*$. By \cref{prop:floor-substitutes} (iii), the input price under the price floor is $\underline w$, and the optimum under the price floor is the elastic-supply optimum at $\underline w$. Let $q_f:=q^{\rm e}(\cdot,\underline w)$ denote its access rule and $p_f$ its transfer rule.

We first show that $q_f$ and $q^*$ are optimal for their shares. Every mechanism with the input price $\underline w$ that is IC and IR earns at most $R^{\rm e}(\underline w)$ (see \cref{app:proof-floor-complements}), and hence, by \cref{lem:access-revenue} (i), $R(q,\underline w)\le R^{\rm e}(\underline w)$ for every nondecreasing access rule $q$. Moreover, the revenue of $(q_f,p_f,\underline w)$ is $R^{\rm e}(\underline w)$, and it is at most $R(q_f,\underline w)$. Therefore, this revenue is $R(q_f,\underline w)$, and $q_f$ is optimal for its share. Consider now any nondecreasing access rule $q$ with $Q(q)=Q(q^*)$. By \eqref{eq:common-demand}, $D(q,w^*)=D(q^*,w^*)=S(w^*)$. Moreover, by \cref{lem:access-revenue} (i), there exists a transfer rule $p$ such that $(q,p,w^*)$ is IC and IR and has revenue $R(q,w^*)$. This mechanism is feasible, and hence $R(q,w^*)\le R^*\le R(q^*,w^*)$. Thus, $q^*$ is optimal for its share, and the revenue of $(q^*,p^*,w^*)$ is $R(q^*,w^*)$.

Next, we show that $q^*\le q_f$ almost everywhere. By \cref{prop:floor-substitutes}, $q_f>q^*$ on a set of positive mass. Moreover, by \cref{fn:strict-ironed}, the hypothesis of \cref{lem:common-share} (i) holds. If $Q(q_f)\le Q(q^*)$, then this lemma would imply that $q_f\le q^*$ almost everywhere, a contradiction. Therefore, $Q(q_f)>Q(q^*)$, and the lemma implies that $q^*\le q_f$ almost everywhere.

\cref{lem:common-share} (ii) implies that $q_f(\theta)v(\theta,\underline w)-p_f(\theta)\ge q^*(\theta)v(\theta,w^*)-p^*(\theta)$ for almost every $\theta$. Moreover, by \cref{lem:envelope}, $\partial u_0(\theta,w)/\partial w=-x_0^*(\theta,w)\le0$ for all $\theta$. Thus $\underline w\le w^*$ implies $u_0(\theta,\underline w)\ge u_0(\theta,w^*)$. Since a firm of type $\theta$ earns $u_0(\theta,w)+q(\theta)v(\theta,w)-p(\theta)$ net of its transfer under a mechanism $(q,p,w)$, this proves parts (i) and (ii).

It remains to prove part (iii). Total surplus is $T(q_f,\underline w)$ under the price floor and $T(q^*,w^*)$ at the unregulated optimum. We first show that $T(q_f,\underline w)\ge T(q_f,w^*)$. For each $t\in\{0,1\}$ and each $\theta$, the input choice $x_t^*(\theta,\underline w)$ maximizes $\Psi_t(\theta,x)-\underline w\,x$ among all $x\ge0$, and hence
\[
\Psi_t(\theta,x_t^*(\theta,\underline w))-\Psi_t(\theta,x_t^*(\theta,w^*))\ge\underline w\,\bigl[x_t^*(\theta,\underline w)-x_t^*(\theta,w^*)\bigr].
\]
Integrating over types under the access rule $q_f$ yields $Y(q_f,\underline w)-Y(q_f,w^*)\ge\underline w\,[D(q_f,\underline w)-D(q_f,w^*)]$. Since $C$ is convex with derivative $W$, we also have $C(D(q_f,\underline w))-C(D(q_f,w^*))\le W(D(q_f,\underline w))\,[D(q_f,\underline w)-D(q_f,w^*)]$. Therefore,
\[
T(q_f,\underline w)-T(q_f,w^*)\ge\bigl[\underline w-W(D(q_f,\underline w))\bigr]\bigl[D(q_f,\underline w)-D(q_f,w^*)\bigr]\ge0,
\]
where the last inequality holds since $D(q_f,\underline w)=x^{\rm e}(\underline w)<S(\underline w)$, so that $W(D(q_f,\underline w))<\underline w$, and since $D(q_f,\cdot)$ is nonincreasing.

We now compare $T(q_f,w^*)$ and $T(q^*,w^*)$. Let $D_f:=D(q_f,w^*)$ and $D^*:=D(q^*,w^*)$, and for all $\theta$, let
\[
\Delta y(\theta):=\Psi_1(\theta,x_1^*(\theta,w^*))-\Psi_0(\theta,x_0^*(\theta,w^*))
\]
denote the change in the output of a firm of type $\theta$ that the technology brings at the input price $w^*$. Then $Y(q_f,w^*)-Y(q^*,w^*)=\int_\Theta[q_f(\theta)-q^*(\theta)]\Delta y(\theta)F(\dd\theta)$, and since $m(w^*)<0$,
\[
D^*-D_f=\int_\Theta[q_f(\theta)-q^*(\theta)]\,|m(w^*)|\,F(\dd\theta)\ge0.
\]
Since $C$ is convex with derivative $W$, we have $C(D^*)-C(D_f)\ge W(D_f)(D^*-D_f)$. Therefore,
\begin{equation}\label{eq:floor-surplus-bound}
T(q_f,w^*)-T(q^*,w^*)\ge\int_\Theta[q_f(\theta)-q^*(\theta)]\bigl[\Delta y(\theta)+|m(w^*)|\,W(D_f)\bigr]F(\dd\theta).
\end{equation}
If $\Delta y(\theta)\ge0$ for all $\theta$, then the right-hand side of \eqref{eq:floor-surplus-bound} is positive, since $q_f\ge q^*$ almost everywhere, $q_f>q^*$ on a set of positive mass, $|m(w^*)|>0$, and $W>0$. Therefore,
\[
T(q_f,\underline w)\ge T(q_f,w^*)>T(q^*,w^*).
\]
This completes the proof.
\end{proof}

\subsection{\texorpdfstring{Common Arguments for \crefrange{prop:progress}{prop:progress-revenue}}{Common Arguments for Propositions 8--10}}
\label{app:progress-common}

As in \cref{sec:improvement}, there is one input and firms are identical. At an input price $w$, a firm without access to the technology uses $x_0^*(w)$ units of the input and earns $u_0(w)$. Recall that $x_0^*$ is continuous and nonincreasing, $S$ is continuous and strictly increasing, and $x_0^*(w^N)=S(w^N)=x^N>0$. At a given level $\alpha$ of the technology, let $Q$ be the share of firms with access and write $Z:=\alpha Q$.

\paragraph{Input-Displacing Improvement}
Fix $\alpha\in(0,x^N]$. A firm with access chooses $x\ge0$ to maximize $b+\Psi_0(x+\alpha)-wx$. Writing $y=x+\alpha$, the firm maximizes $b+\alpha w+\Psi_0(y)-wy$ over $y\ge\alpha$. By concavity, it chooses $y=\max\{x_0^*(w),\alpha\}$. No input price above $w^N$ clears the market, since every firm would use at most $x_0^*(w)\le x^N<S(w)$. For $w\le w^N$, we have $x_0^*(w)\ge x^N\ge\alpha$. Thus a firm with access uses $x_0^*(w)-\alpha$ units of the input and earns $u_0(w)+b+\alpha w$, so $m(w)=-\alpha$ and $v(w)=b+\alpha w$.

The technology therefore replaces $Z$ units of the input in the aggregate. Market clearing requires $x_0^*(w)-Z=S(w)$, or $E(w)=Z$. On $[W(0),w^N]$, $E=x_0^*-S$ is continuous and strictly decreasing, with $E(W(0))=x_0^*(W(0))\ge x^N$ and $E(w^N)=0$. Hence every $Z\in[0,x^N]$ determines a unique input price $w(Z)$, continuous and strictly decreasing in $Z$.

\paragraph{Input-Reinstating Improvement}
Fix $\alpha\in(0,\bar\alpha]$. A firm with access assigns $y\in[0,\alpha]$ units of the input to new tasks and $z=x-y\ge0$ to the original production process. It maximizes
\[
b+(\beta-w)y+\Psi_0(z)-wz.
\]
For $w<\beta$, the firm chooses $y=\alpha$ and $z=x_0^*(w)$. It therefore uses $x_0^*(w)+\alpha$ units of the input and earns $u_0(w)+b+\alpha(\beta-w)$, so $m(w)=\alpha$ and $v(w)=b+\alpha(\beta-w)$.

The new tasks employ $Z$ units of the input, so market clearing requires $x_0^*(w)+Z=S(w)$, or $E_c(w)=Z$. On $[w^N,\beta]$, $E_c=S-x_0^*$ is continuous and strictly increasing, with $E_c(w^N)=0$ and $E_c(\beta)>\bar\alpha$. Hence for every $Z\in[0,\bar\alpha]$ the market clears at an input price $w(Z)<\beta$, continuous and strictly increasing in $Z$. By \cref{lem:input-prices}, no other input price clears the market.

\paragraph{The Seller's Problem}
The seller can choose any $Z\in[0,\alpha]$ by serving a share $Q=Z/\alpha$ of firms. Under universal access, $w^U(\alpha)=w(\alpha)$. In both cases, firms value access at $b+\alpha\rho(Z)$, where
\[
\rho(Z):=\begin{cases}
w(Z)&\text{for an input-displacing improvement},\\
\beta-w(Z)&\text{for an input-reinstating improvement}.
\end{cases}
\]
The gain per unit $\rho$ is positive, continuous and strictly decreasing on $[0,\bar Z]$, where $\bar Z=x^N$ for displacement and $\bar Z=\bar\alpha$ for reinstatement.

Let $G(Z):=Z\rho(Z)$ on $[0,\bar Z]$. For $Z>0$, write $M(Z):=G'(Z)$, taking the left derivative at $\bar Z$. To see that this derivative exists, fix a positive $Z$ and hold the access rule fixed. Near $w(Z)$, aggregate input demand is $x_0^*(w)-Z$ in the first case and $x_0^*(w)+Z$ in the second. By \cref{sec:model}, this demand is differentiable at $w(Z)$, and hence so is $x_0^*$. Since $S'>0$, we have $E'<0$ in the first case and $E_c'>0$ in the second. Thus $\rho$ is differentiable at $Z$ with $\rho'(Z)<0$.

\begin{lemma}[The seller's choice of the quantity $\alpha Q$]\label{lem:progress-common}
Under the assumptions of \cref{sec:improvement}, the following hold for either kind of improvement.
\begin{enumerate}[(i)]
\item The seller's maximum revenue is
\[
R^*(\alpha)=\max_{0\le Z\le\alpha}\left\{G(Z)+\frac b\alpha Z\right\}.
\]
The function $G$ is strictly concave and $M$ is strictly decreasing. The maximizer $Z^*(\alpha)$ is unique, positive and continuous in $\alpha$. The seller serves every firm if and only if $M(\alpha)+b/\alpha\ge0$. There exists a threshold $\underline\alpha\in(0,\bar Z]$ such that this condition holds exactly when $\alpha\le\underline\alpha$.
\item Above $\underline\alpha$, the quantity $Z^*(\alpha)$ and the share $Q^*(\alpha)=Z^*(\alpha)/\alpha$ strictly decrease with $\alpha$.
\item For any share $Q$, total surplus is $bQ+\Lambda(Z)$, where $\Lambda$ is continuous and $\Lambda'(Z)=\rho(Z)>0$ for $Z>0$. At the monopoly optimum, total surplus strictly increases up to $\underline\alpha$ and strictly decreases thereafter.
\end{enumerate}
\end{lemma}

\begin{proof}
For part (i), the highest revenue from serving a share $Q$ of identical firms is $Q[b+\alpha\rho(Z)]$ by the proof of \cref{prop:rationing}. Substituting $Q=Z/\alpha$ gives the objective in part (i).

To prove strict concavity, let $s=\ln Z$ and $\ell(s)=\rho(e^s)$. Then $\ell$ is the inverse of $r\mapsto\ln E(r)$ in the first case and of $r\mapsto\ln E_c(\beta-r)$ in the second, on the respective ranges of $\rho$ for $Z>0$. Both maps are strictly decreasing, and the respective log-concavity assumptions make them concave. Their inverses are therefore strictly decreasing and concave. Hence
\[
M(Z)=\rho(Z)+Z\rho'(Z)=\ell(\ln Z)+\ell'(\ln Z)
\]
is strictly decreasing. Since $G$ is continuous at zero, it is strictly concave on $[0,\bar Z]$.

The maximizer is unique by strict concavity and positive since $G(0)=0<G(Z)$ for $Z>0$. Both $Z^*$ and $R^*$ are continuous by the maximum theorem. The optimum is $Z=\alpha$ if and only if the left derivative of the objective there, $M(\alpha)+b/\alpha$, is nonnegative. By the mean value theorem, $M$ is positive somewhere and hence, since it is strictly decreasing, positive near zero. Thus $M(\alpha)+b/\alpha$ is positive near zero and strictly decreasing in $\alpha$. The levels with universal access form an initial interval. By continuity of $Z^*$, this interval includes its upper endpoint $\underline\alpha$, which may equal $\bar Z$.

For part (ii), above $\underline\alpha$ the optimum is interior, so
\[
M(Z^*(\alpha))=-\frac b\alpha.
\]
Since $b>0$, the right-hand side strictly increases with $\alpha$. Thus $Z^*(\alpha)$ strictly decreases, and so does $Q^*(\alpha)$.

For part (iii), let $\Gamma(w):=u_0(w)+\Ss_1(w)$, where $\Ss_1(w)=\int_{W(0)}^w S(s)\,\dd s$ is supplier surplus. Adding firms' profits before transfers and supplier surplus gives
\[
\TS=bQ+\Lambda(Z),\qquad \Lambda(Z):=G(Z)+\Gamma(w(Z)).
\]
By the envelope theorem, $\Gamma'(w)=S(w)-x_0^*(w)$. At $w(Z)$ this equals $-Z$ in the first case and $Z$ in the second. Thus the derivative of $\Gamma(w(Z))$ with respect to $Z$ is $-Z\rho'(Z)$ in both cases, giving
\[
\Lambda'(Z)=M(Z)-Z\rho'(Z)=\rho(Z)>0.
\]
Under universal access, $Q=1$ and $Z=\alpha$. Above $\underline\alpha$, both $Q$ and $Z$ strictly decrease by part (ii). This proves the claims about total surplus.
\end{proof}

To prove the decompositions in \eqref{eq:progress-decomposition} and \eqref{eq:progress-c-decomposition}, consider any two levels $\alpha<\alpha'$ and shares $Q,Q'$. Write $Z=\alpha Q$, $Z'=\alpha'Q'$ and $\Delta Z=Z'-Z$. By \cref{lem:progress-common} (iii) and the mean value theorem,
\[
\Delta\TS=b\,\Delta Q+\int_Z^{Z'}\rho(z)\,\dd z=b\,\Delta Q+\rho(\xi)\,\Delta Z
\]
for some $\xi$ strictly between $Z$ and $Z'$ if they differ. If $Z=Z'$, take $\xi=Z$. Since $\Delta Z=Q'\Delta\alpha+\alpha\Delta Q$, we have
\begin{equation}\label{eq:progress-common-decomposition}
\Delta\TS=Q'\rho(Z)\,\Delta\alpha+
[\rho(\xi)-\rho(Z)]\,\Delta Z+[b+\alpha\rho(Z)]\,\Delta Q.
\end{equation}
In particular, $\bar w:=w(\xi)$ lies strictly between the two input prices whenever they differ.

\subsection{\texorpdfstring{Proof of \cref{prop:progress}}{Proof of Proposition 8}}
\label{app:proof-progress}
\label{app:progress}

For an input-displacing improvement, $Z=E(w)$ and $\rho(Z)=w$. Thus the objective in \cref{lem:progress-common} (i), expressed in terms of the input price, is
\[
R(w;b/\alpha)=\Bigl(\frac b\alpha+w\Bigr)E(w),\qquad w^U(\alpha)\le w\le w^N.
\]
By part (i) of the lemma, the optimal share $Z^*(\alpha)/\alpha$ and input price $w(Z^*(\alpha))$ are unique, and the seller serves every firm if and only if $\alpha\le\underline\alpha$. In that range $Z^*(\alpha)=\alpha$, so the input price and the equilibrium quantity $S(w)$ strictly decrease with the displacement level, and total surplus strictly increases by part (iii).

Above $\underline\alpha$, $Q^*$, $Z^*$, and total surplus strictly decrease by parts (ii) and (iii) of the lemma. Since $E$ is strictly decreasing in $w$, the input price strictly increases, as do $S(w)$ and supplier surplus $\int_{W(0)}^w S(s)\,\dd s$.

Lastly, in \eqref{eq:progress-common-decomposition} we have $\rho(Z)=w$ and $\rho(\xi)=\bar w$. Thus the change in the input price contributes $(\bar w-w)\Delta Z$, giving \eqref{eq:progress-decomposition} with $Z=\alpha Q$.\qed

\subsection{\texorpdfstring{Proof of \cref{prop:progress-c}}{Proof of Proposition 9}}
\label{app:proof-progress-c}

For an input-reinstating improvement, $Z=E_c(w)$ and $\rho(Z)=\beta-w$. Thus the objective in \cref{lem:progress-common} (i), expressed in terms of the input price, is
\[
R_c(w;b/\alpha)=\Bigl(\frac b\alpha+\beta-w\Bigr)E_c(w),\qquad w^N\le w\le w^U(\alpha).
\]
By part (i) of the lemma, the optimal share and input price are unique, and the seller serves every firm up to $\underline\alpha$. In that range, $E_c(w)=\alpha$, so the input price and the equilibrium quantity strictly increase with the reinstatement level. Total surplus strictly increases by part (iii).

Above $\underline\alpha$, $Q^*$, $Z^*$, and total surplus strictly decrease by parts (ii) and (iii) of the lemma. Here $E_c$ is strictly increasing, so the fall in $Z$ lowers the input price, the equilibrium quantity $S(w)$ and supplier surplus $\int_{W(0)}^w S(s)\,\dd s$.

Finally, substituting $\rho(Z)=\beta-w$ and $\rho(\xi)=\beta-\bar w$ into \eqref{eq:progress-common-decomposition} gives \eqref{eq:progress-c-decomposition}, since the change in the input price now contributes $(w-\bar w)\Delta Z$.\qed

\subsection{\texorpdfstring{Proof of \cref{prop:progress-revenue}}{Proof of Proposition 10}}
\label{app:proof-progress-revenue}

For either kind of improvement, let $\alpha^R$ be the maximizer of $G(Z)=Z\rho(Z)$ on $[0,\bar Z]$. It is unique by strict concavity (\cref{lem:progress-common} (i)) and positive since $G(0)=0<G(Z)$ for $Z>0$. At every level $\alpha\le\alpha^R$, both $G(Z)$ and $(b/\alpha)Z$ are strictly increasing on $[0,\alpha]$. Hence the seller chooses $Z=\alpha$, so $\alpha^R\le\underline\alpha$.

Throughout the range of universal access,
\[
R^*(\alpha)=b+G(\alpha),\qquad 0<\alpha\le\underline\alpha.
\]
Strict concavity of $G$ implies that revenue strictly increases up to $\alpha^R$.

Now fix any $\alpha^R\le\alpha_1<\alpha_2\le\bar Z$ and let $Z_2=Z^*(\alpha_2)$. If $Z_2\le\alpha_1$, the seller can choose the same quantity $Z_2$ at $\alpha_1$ by serving a larger share of firms. Since $b>0$ and $Z_2>0$,
\[
R^*(\alpha_2)=G(Z_2)+\frac b{\alpha_2}Z_2
<G(Z_2)+\frac b{\alpha_1}Z_2\le R^*(\alpha_1).
\]

If $Z_2>\alpha_1$, then $G(Z_2)<G(\alpha_1)$ by strict concavity of $G$ and $\alpha^R\le\alpha_1<Z_2$. Since $Z_2\le\alpha_2$ and the seller can serve every firm at $\alpha_1$,
\[
R^*(\alpha_2)=G(Z_2)+\frac b{\alpha_2}Z_2
\le G(Z_2)+b<G(\alpha_1)+b\le R^*(\alpha_1).
\]
Thus revenue strictly decreases on $[\alpha^R,\bar Z]$.\qed

\subsection{\texorpdfstring{Proof of \cref{prop:entry}}{Proof of Proposition 11}}
\label{app:proof-entry}

\begin{lemma}[Transfers for two types]
\label{lem:two-type-payments}
At given input prices $\prices$, let the two types $\theta_L$ and $\theta_H$ have masses $n_L,n_H>0$ and values $0\le v(\theta_L,\prices)\le v(\theta_H,\prices)$. For an access rule with $q(\theta_L)\le q(\theta_H)$, the largest IC and IR revenue is attained by the transfers
\begin{align}
p(\theta_L)&=q(\theta_L)v(\theta_L,\prices),\label{eq:two-type-low}\\
p(\theta_H)&=p(\theta_L)+[q(\theta_H)-q(\theta_L)]v(\theta_H,\prices).\notag
\end{align}
If the values are strictly ordered, every IC access rule satisfies $q(\theta_L)\le q(\theta_H)$.
\end{lemma}

\begin{proof}
IR for low-value firms bounds $p(\theta_L)$ by the right-hand side of \eqref{eq:two-type-low}, and IC for high-value firms bounds $p(\theta_H)-p(\theta_L)$ by $[q(\theta_H)-q(\theta_L)]v(\theta_H,\prices)$. The displayed transfers attain both bounds. Moreover, they are IC and IR, since high-value firms earn the nonnegative surplus $q(\theta_L)[v(\theta_H,\prices)-v(\theta_L,\prices)]$, and low-value firms earn zero and would pay at least their value for the additional probability of access to the technology if they reported $\theta_H$. Lastly, adding the two IC inequalities yields the ordering claim.
\end{proof}

\begin{proof}[Proof of \cref{prop:entry}]
We first show that the seller gives high-value firms access to the technology first in both economies. Let $Q=n_L q(\theta_L)+n_H q(\theta_H)$, where $n_L$ is replaced by $n_L'$ after entry. As the mass of firms varies, we weight each type's input demand and payment by its mass in computing $D$ and $R$. Let $\Delta v(w)=v(\theta_H,w)-v(\theta_L,w)$. By \cref{lem:two-type-payments}, at a given input price $w$, we have
\begin{align*}
R(q,w)&=(n_L+n_H)q(\theta_L)v(\theta_L,w)
+n_H[q(\theta_H)-q(\theta_L)]v(\theta_H,w)\\
&=Qv(\theta_H,w)-(n_L+n_H)q(\theta_L)\Delta v(w).
\end{align*}
By the second equality, at fixed $Q$, shifting access to the technology from low-value to high-value firms strictly raises revenue at the prevailing price. Meanwhile, the shift weakly lowers input demand, and hence the price, if the technology complements the input, and weakly raises both if the technology substitutes for it. In either case, by \cref{lem:envelope}, both values weakly increase, and thus, by the first equality, the price change cannot reduce revenue. Therefore, high-value firms have access to the technology first. Moreover, at any ordered rule with positive access to the technology, the first equality implies that $\lambda(q)$ has the sign of $m(\theta,w(q))$ for both types. As a result, the shadow cost is weakly smaller for high-value firms, and hence their input-adjusted virtual value is strictly higher and there is no ironing.

Next, we show that revenue is concave in $Q$ after entry. Consider any rule $q$ that gives high-value firms access to the technology first. Then
\[
R(q,w(q))=Qv(\theta_H,w(q))-b(Q)\Delta v(w(q)),\qquad
b(Q)=\left(1+\frac{n_H}{n_L'}\right)\max\{Q-n_H,0\}.
\]
As $Q$ increases, $w(q)$ increases if the technology complements the input and decreases if the technology substitutes for it. Since $\Delta v'(w)=m(\theta_L,w)-m(\theta_H,w)$, the difference $\Delta v(w(q))$ is nondecreasing in $Q$ in either case.

Fix any $Q_0\in(0,n_L'+n_H]$, let $q_0$ be the corresponding rule, and let $\alpha=b(Q_0)/Q_0\in[0,1]$. Since $b(Q)/Q$ is nondecreasing for $Q>0$, the product
$[b(Q)-\alpha Q][\Delta v(w(q))-\Delta v(w(q_0))]$ is nonnegative. Therefore,
\begin{align}
R(q,w(q))\le{}&(1-\alpha)Qv(\theta_H,w(q))+\alpha Qv(\theta_L,w(q))\notag\\
&-[b(Q)-\alpha Q]\Delta v(w(q_0)).\label{eq:entry-revenue-bound}
\end{align}
Moreover, the right-hand side of \eqref{eq:entry-revenue-bound} is concave in $Q$ by hypothesis and the convexity of $b$, and equality holds at $Q_0$ and at zero. As a result, revenue is the pointwise infimum of these concave upper bounds, and hence it is concave.

Lastly, we compare the mass of low-value firms with access to the technology before and after entry. If $q^*(\theta_L)=0$, the mass of low-value firms with access to the technology cannot decrease. Otherwise, $q^*(\theta_H)=1$, and the initial mass $Q^*=n_H+n_Lq^*(\theta_L)$ lies strictly between $n_H$ and $n_H+n_L'$, even if $q^*(\theta_L)=1$. After entry, the rule at $Q^*$ is $\hat q$. For any $Q>n_H$, a marginal increase in $Q$ gives the technology to low-value firms. Therefore, at a fixed price, marginal revenue is $\varphi(\theta_L,w)$ by the two-type formula in \cref{sec:model}. Moreover, expanding \eqref{eq:market-clearing} as in the proof of \cref{lem:price-adjusted} yields
\[
\frac{\dd w(q)}{\dd Q}=\frac{m(\theta_L,w(q))}{S'(w(q))-D_w(q,w(q))}.
\]
Thus, by the definition of the shadow price in \cref{sec:rationing},
\begin{align*}
\frac{\dd}{\dd Q} R(q,w(q))
&=\varphi(\theta_L,w(q))+R_w(q,w(q))\frac{\dd w(q)}{\dd Q}\\
&=\varphi_{\lambda(q)}(\theta_L,w(q)).
\end{align*}
By concavity, every maximizer lies below $Q^*$ if and only if this derivative at $\hat q$ is negative, and $Q^*$ itself is optimal if this derivative is zero. Moreover, since $Q^*>n_H$, the mass $\max\{Q-n_H,0\}$ of low-value firms with access to the technology decreases if and only if $Q$ decreases. This completes the proof.
\end{proof}

\paragraph{Sufficient Conditions for Concavity}
Under the conditions in \cref{fn:entry-concavity}, consider any rule $q$ that gives high-value firms access to the technology first after entry. As $Q$ increases, the type gaining access to the technology is $\theta_H$ below $n_H$ and $\theta_L$ above $n_H$. Denote this type by $\theta'$, and evaluate the following derivatives at $w=w(q)$. By \cref{lem:envelope} and market clearing,
\[
\frac{\dd}{\dd Q}v(\theta,w(q))
=-\frac{m(\theta,w)m(\theta',w)}{S'(w)-D_w(q,w)}.
\]
At a fixed price, $D_w$ is nondecreasing in $Q$, since $m(\theta',w)$ is nondecreasing in $w$. Meanwhile, at a fixed rule, $S'-D_w$ is nonincreasing in the input price if the technology complements the input and nondecreasing if the technology substitutes for it, by the curvature assumptions and $S=W^{-1}$. Thus, the positive denominator weakly decreases as $Q$ increases. Moreover, for either type, $|m(\theta,w(q))|$ weakly increases, and the switch from $\theta_H$ to $\theta_L$ at $n_H$ weakly increases the numerator. Therefore, $v(\theta,w(q))$ is nonincreasing and concave in $Q$, and hence $Qv(\theta,w(q))$ is concave as well.\qed

\paragraph{Input Demand Without the Technology}
Suppose that $q^*(\theta_L)>0$. Holding fixed the mass of each type with access to the technology, entry adds $(n_L'-n_L)x_0^*(\theta_L,w)$ to aggregate input demand at each $w$. If $x_0^*(\theta_L,w^*)=0$, the market still clears at $w^*$. Moreover, the added demand, which is a difference of two aggregate demands, is differentiable there by \cref{sec:model}, and its derivative is zero at this minimum. Thus, $S'-D_w$ at the clearing price is unchanged.

At the initial mass $Q^*$ with access to the technology, differentiating the revenue formula in the proof of \cref{prop:entry} at $w^*$ yields
\[
-R_w(q^*,w^*)=Q^*m(\theta_H,w^*)+(n_L+n_H)q^*(\theta_L)
  [m(\theta_L,w^*)-m(\theta_H,w^*)].
\]
The two terms have the same weak sign. After entry, the coefficient of the difference decreases from $(n_L+n_H)q^*(\theta_L)$ to $(n_L'+n_H)\hat q(\theta_L)$, since $n_L'\hat q(\theta_L)=n_Lq^*(\theta_L)$ and $\hat q(\theta_L)<q^*(\theta_L)$. Therefore, $|R_w|$ and the shadow cost weakly decrease. Meanwhile, the virtual value strictly increases, since $n_H/n_L'<n_H/n_L$. Before entry, marginal revenue is nonnegative by optimality, using the left derivative at full access to the technology. Thus, marginal revenue at $Q^*$ is strictly positive after entry, and hence every monopoly optimum gives access to a strictly larger mass of low-value firms.\qed

\section{Additional Results}
\label{app:additional}

\subsection{\texorpdfstring{The Ironed Virtual Value with a Density and with Finitely Many Types}{The Ironed Virtual Value with a Density and with Finitely Many Types}}
\label{app:special-cases}

Fix any $\prices\in\Rpp$ and any $\bm\lambda\in\RR^n$, and let the notation be that of \cref{app:proof-two-costs}. Suppose that $\Theta$ is an interval, in which case $F$ has a continuous and positive density $f$ and $v$ is continuously differentiable (\cref{sec:model}). Then $F^{-1}$ is continuously differentiable on $(0,1)$ with derivative $1/f(F^{-1}(s))$, and hence, for all $\theta$ in the interior of $\Theta$, the derivative of $\Phi_{\bm\lambda}$ at $s=F(\theta)$ is
\[
v(\theta)-\frac{1-F(\theta)}{f(\theta)}\,v'(\theta)-\bm\lambda\cdot\increments(\theta)=\varphi_{\bm\lambda}(\theta,\prices).
\]
Thus, $\Phi_{\bm\lambda}(s)-\Phi_{\bm\lambda}(0)=\int_0^s\varphi_{\bm\lambda}(F^{-1}(u),\prices)\,\dd u$ for all $s\in[0,1]$, and $\bar\varphi_{\bm\lambda}$ is the ironed version of $\varphi_{\bm\lambda}$ in the sense of \citet{myerson1981}. For $\bm\lambda=\bm0$ and $s=F(\theta)$, this identity and $\Phi(1)=0$ imply that $v(\theta)[1-F(\theta)]=\int_{\{\theta'\ge\theta\}}\varphi(\theta',\prices)F(\dd\theta')$ for all $\theta\in\Theta$. If $\varphi_{\bm\lambda}(\theta,\prices)$ is nondecreasing in $\theta$, then $\Phi_{\bm\lambda}$ is convex, and hence $\bar\Phi_{\bm\lambda}=\Phi_{\bm\lambda}$ and $\bar\varphi_{\bm\lambda}=\varphi_{\bm\lambda}$.

Suppose instead that $\Theta=\{\theta_1,\dots,\theta_K\}$ with $\theta_1<\dots<\theta_K$. Let $F_0:=0$, and for each $k\in\{1,\dots,K\}$, let $F_k:=F(\theta_k)$ and $f_k:=F_k-F_{k-1}$, which is positive since the support of $F$ is $\Theta$. For each $k$, we have $F^{-1}(s)=\theta_k$ for all $s\in(F_{k-1},F_k]$, and hence $\Phi_{\bm\lambda}$ is affine on $(F_{k-1},F_k]$ with slope $v(\theta_k)-\bm\lambda\cdot\increments(\theta_k)$. Let $L$ denote the continuous function on $[0,1]$ that is affine on each interval $[F_{k-1},F_k]$ and satisfies $L(1)=0$ and $L(F_k)=\lim_{s\downarrow F_k}\Phi_{\bm\lambda}(s)$ for all $k\in\{0,\dots,K-1\}$. A direct computation shows that the slope of $L$ on $[F_{k-1},F_k]$ is
\[
\frac{L(F_k)-L(F_{k-1})}{f_k}=v(\theta_k)-\frac{1-F_k}{f_k}\,[v(\theta_{k+1})-v(\theta_k)]-\bm\lambda\cdot\increments(\theta_k),
\]
where the second term is zero if $k=K$. This slope is the input-adjusted virtual value $\varphi_{\bm\lambda}(\theta_k,\prices)$ of \cref{sec:rationing}, and hence $L(s)-L(0)=\int_0^s\varphi_{\bm\lambda}(F^{-1}(u),\prices)\,\dd u$ for all $s\in[0,1]$. Since this slope is at most the slope of $\Phi_{\bm\lambda}$ on $(F_{k-1},F_k]$, and since $L$ and $\Phi_{\bm\lambda}$ have the same limit at $F_{k-1}$ from above, we have $L\le\Phi_{\bm\lambda}$. Conversely, every convex function $g$ on $[0,1]$ such that $g\le\Phi_{\bm\lambda}$ satisfies $g(F_k)\le L(F_k)$ for all $k\in\{0,\dots,K\}$, since $g$ is continuous on $(0,1)$, and hence $g\le L$. Therefore, $\bar\Phi_{\bm\lambda}$ is the largest convex function on $[0,1]$ that lies weakly below $L$, and $\bar\varphi_{\bm\lambda}(\theta_k)$ is its slope on $(F_{k-1},F_k)$. As in the first case, $\bar\varphi_{\bm\lambda}$ is thus the ironed version of $\varphi_{\bm\lambda}$. In particular, with a single type, $\bar\varphi_{\bm\lambda}(\theta_1)=v(\theta_1)-\bm\lambda\cdot\increments(\theta_1)$.\qed

\subsection{\texorpdfstring{The Bound on the Number of Posted Prices Is Attained}{The Bound on the Number of Posted Prices Is Attained}}
\label{app:tight-bound}

\cref{thm:mechanism} bounds the number of posted prices by one more than the number of inputs. For every number of inputs, there is an economy in which no monopoly optimum is a mixture of fewer posted prices.

\begin{lemma}[Number of posted prices]
\label{lem:offer-count}
Suppose that at the input prices of a monopoly optimum there are
$T$ types with distinct values $0<v_1<\dots<v_T$, each of positive mass,
and the optimal access probabilities are $q_1\le\dots\le q_T$. Let
$q_0:=0$. Every mixture of posted prices that implements these
probabilities with the largest revenue puts weight $q_k-q_{k-1}$ on the
price $v_k$ for each $k\le T$ and weight $1-q_T$ on prices above $v_T$, at which no firm buys. Thus, the smallest number of posted prices with
positive weight is
\[
\#\{k\le T:\;q_k>q_{k-1}\}+\indicator\{q_T<1\}.
\]
\end{lemma}

\begin{proof}
At the largest revenue from these probabilities, a firm of type $k$ pays $\sum_{l\le k}(q_l-q_{l-1})v_l$ (\cref{lem:access-revenue}). A posted price that is not one of the values either serves the same firms as the next value above it at a lower price, or serves no firm. Therefore, a revenue-maximal mixture puts weight only on the prices $v_1,\dots,v_T$ and on prices above $v_T$. Let $h_l$ denote the weight on $v_l$. Since a firm of type $k$ buys exactly at the prices $v_1,\dots,v_k$, we have $q_k=\sum_{l\le k}h_l$ for all $k\le T$, and hence $h_k=q_k-q_{k-1}$. The remaining weight $1-q_T$ is on prices above $v_T$, and all of it can be put on no sale. This completes the proof.
\end{proof}

Fix $n\ge1$. There are $n$ inputs and $n+1$ types of firms. Type $k\le n$ has mass $2^{-k}$, and type $n+1$ has mass $2^{-n}$. Without access to the technology firms buy no inputs. With the technology, on an open set that contains every attainable price vector, a firm of type $k\le n$ buys one unit of input $k$ and no other input, and a firm of type $n+1$ buys no inputs. Inverse supply of input $k$ is $W_k(x_k)=W_k(0)+2^{2k-1}x_k$. At the prices without the technology, the value of technology access is $3\cdot2^{k-1}$ for type $k\le n$ and $2^{n+1}$ for type $n+1$.

\begin{proposition}[The bound is attained]
\label{prop:tight-bound}
In this economy every monopoly optimum has the same access rule: a firm of type $k$ receives access to the technology with probability $k/(n+1)$, for $k=1,\dots,n+1$. Every mixture of posted prices that is a monopoly optimum puts positive weight on at least $n+1$ posted prices. One such mixture puts weight $1/(n+1)$ on each of the prices $2^{k-1}\bigl(3-\tfrac{k}{n+1}\bigr)$, $k\le n$, and $2^{n+1}$.
\end{proposition}

\begin{proof}
Under an access rule $q=(q_1,\dots,q_{n+1})$, a mass $2^{-k}q_k$ of firms buys input $k\le n$, and its price increases by $2^{2k-1}\cdot2^{-k}q_k=2^{k-1}q_k$. Since a firm of type $k$ buys one unit of this input, the envelope identity (\cref{lem:envelope}) implies that the values of technology access are
\begin{equation*}
v_k=2^{k-1}(3-q_k)\quad\text{for }k\le n,\qquad v_{n+1}=2^{n+1}.
\end{equation*}
Thus, for every $q$ and every $k\le n$, we have $2^k\le v_k\le3\cdot2^{k-1}<2^{k+1}$. As a result, values are positive and ordered, $v_1<\dots<v_{n+1}$, at all attainable prices, and the implementable access rules are those with $q_1\le\dots\le q_{n+1}$ (\cref{lem:global-ic}). Moreover, since the types $k$ and above have mass $2^{1-k}$, the largest revenue from such a rule is, with $q_0=0$,
\begin{equation*}
R(q)=\sum_{k=1}^{n+1}(q_k-q_{k-1})\,2^{1-k}v_k=\sum_{k=1}^{n}(q_k-q_{k-1})(3-q_k)+2(q_{n+1}-q_n).
\end{equation*}
Since revenue increases in $q_{n+1}$, we have $q_{n+1}=1$ at every optimum. Let $\lambda_k=q_k-q_{k-1}$ for $k=1,\ldots,n+1$. These weights are nonnegative and sum to one. Since $2q_k\lambda_k=q_k^2-q_{k-1}^2+\lambda_k^2$, summing yields
\[
R=3-\sum_{k=1}^{n+1}q_k\lambda_k
=\frac52-\frac12\sum_{k=1}^{n+1}\lambda_k^2.
\]
The sum of squares is minimized uniquely when all weights equal $1/(n+1)$. Therefore, every optimum has $q_k=k/(n+1)$ and revenue $2+n/(2n+2)$. Lastly, by \cref{lem:offer-count}, a revenue-maximizing mixture must put weight $1/(n+1)$ on each of the $n+1$ distinct values $v_k^*=2^{k-1}(3-k/(n+1))$ for $k\le n$ and $v_{n+1}^*=2^{n+1}$. Posting these prices with these weights implements the optimum.
\end{proof}

With one input the optimum mixes the prices $5/2$ and $4$ with equal weights; with two inputs it mixes $8/3$, $14/3$, and $8$. For explicit primitives, put $d_k=2^{k-1}$ and $W_k(0)=d_k/8$ for $k\le n$. Let $\Psi_0=0$ for all types. With $y_k=\min\{x_k,1\}$ set
\[
\Psi_1(k,\inputs)=\frac{d_k}{8}(14+12y_k-y_k^2)\quad(k\le n),
\qquad \Psi_1(n+1,\inputs)=2^{n+1}.
\]
These functions satisfy \cref{ass:production}. Each active input has a strictly concave segment up to its cap and yields no further output beyond it, and hence the optimal bundle is unique at all positive prices. Only type $k$ can use input $k$, and it uses at most one unit. Hence $w_k\le9d_k/8$, below the left marginal product $10d_k/8$ at the cap. Demand is therefore constant on an open neighborhood of all attainable prices. At \emph{any} positive prices, the value of type $k\le n$ lies between $14d_k/8$ and $25d_k/8$. These intervals are strictly ordered since $25<2\cdot14$, and the last lies below $2^{n+1}$.

\subsection{\texorpdfstring{Menu Implementation}{Menu Implementation}}
\label{app:menu}

\begin{remark}[Menu implementation]\label{rem:menu}
The mixture is outcome-equivalent to a menu of access probabilities and
expected transfers. Order its finite prices as $r_1<\dots<r_J$ and set
\[
Q_j:=\sum_{k\le j}\lambda_k,\qquad
P_j:=\sum_{k\le j}\lambda_k r_k,\qquad r_{J+1}:=\infty.
\]
Offer tiers $\{(Q_j,P_j)\}_{j=1}^J$ in addition to
nonparticipation. A firm with a value in $[r_j,r_{j+1})$ selects tier $j$, and a firm with a value below $r_1$ does not participate. Therefore,
at most $n+1$ tiers with increasing access probabilities and transfers
suffice. Input choices follow realized access to the technology, as
required by the timing in \cref{sec:model}.
\end{remark}

\begin{proof}
To construct the menu, let $r_1<\dots<r_J$ be the finite prices, with weights $\lambda_k$, and set $r_{J+1}:=\infty$. A firm with a value $v\in[r_j,r_{j+1})$ purchases exactly at the prices $r_1,\ldots,r_j$. Therefore, its access probability and transfer are $Q_j=\sum_{k\le j}\lambda_k$ and $P_j=\sum_{k\le j}\lambda_kr_k$. Meanwhile, tier $j$ in the menu $\{(Q_j,P_j)\}_j$ yields the surplus $\sum_{k\le j}\lambda_k(v-r_k)$, and the outside option $(0,0)$ yields zero. Thus, a tier maximizes this surplus if and only if it includes every price below $v$ and no price above $v$, and hence tier $j$ is optimal for a firm with a value $v\in[r_j,r_{j+1})$. If $v=r_j$, then the firm is indifferent between tiers $j-1$ and $j$, where tier zero is nonparticipation, and it selects tier $j$, just as it buys at the posted price $r_j$.
\end{proof}

\subsection{\texorpdfstring{Additively Separable Technologies}{Additively Separable Technologies}}
\label{app:separable}

\begin{definition}[Additively separable technology]\label{def:separable}
We say that technology is \emph{additively separable across competitive
inputs} if
\begin{equation*}
\Psi_t(\theta,\inputs)
=a_t(\theta)+\sum_{j=1}^{n}\psi_{tj}(\theta,x_j),
\qquad \psi_{tj}(\theta,0)=0.
\end{equation*}
For $\bm\chi\in\{-1,+1\}^{n}$, we say that it has \emph{sign vector}
$\bm\chi$ if, for every $j$ and $\theta$,
\begin{equation*}
x_j\longmapsto \chi_j[\psi_{1j}(\theta,x_j)-\psi_{0j}(\theta,x_j)]
\quad\text{is weakly increasing.}
\end{equation*}
\end{definition}

Each component in this decomposition can depend on type and on access to the technology.
The restriction separates the competitively purchased inputs from one
another. When $\chi_j=+1$, the technology and input $j$ have increasing differences;
when $\chi_j=-1$, they have decreasing differences. Neither condition depends
on the additive output level $a_t$. With one competitive input, separability imposes
no restriction, and the sign depends only on whether
$\Psi_1(\theta,x)-\Psi_0(\theta,x)$ increases or decreases with
the input. With several inputs, separability rules out a reversal
of this input-demand comparison through adjustment in other inputs.

\begin{lemma}[Signed input demands]\label{lem:signed-demand}
Under the production assumption (\cref{ass:production}), if technology
is additively separable with signs $\bm\chi$, then
$\chi_jm_j\ge0$ for every $j$.
\end{lemma}

\begin{proof}
Additive separability allows the firm to choose each coordinate separately. In particular, its choice of input $j$ maximizes $\psi_{tj}(\theta,x_j)-w_jx_j$. This problem has a unique solution, since otherwise one could change coordinate $j$ and obtain a second maximizer of the full problem. Let $x_0,x_1$ denote the choices in the two statuses, and let $B_j=\psi_{1j}-\psi_{0j}$. By optimality, we have $B_j(x_1)\ge B_j(x_0)$. Suppose first that $\chi_j=+1$. We claim that $x_1\ge x_0$. Indeed, suppose, by way of contradiction, that $x_1<x_0$. Then monotonicity of $B_j$ implies that $B_j(x_1)\le B_j(x_0)$, and hence both optimality inequalities hold with equality, which contradicts uniqueness. Likewise, when $\chi_j=-1$, monotonicity and uniqueness rule out $x_1>x_0$.
\end{proof}

\subsection{\texorpdfstring{Exclusion under Perfectly Elastic Supply}{Exclusion under Perfectly Elastic Supply}}
\label{app:exclusion-alone}

\begin{proposition}[Exclusion]\label{prop:exclusion-alone}
Suppose that the supply of every input is perfectly elastic at the input prices $\prices$. Then, for every monopoly optimum $(q,p,\prices)$ and for $F$-almost every $\theta$,
\[
q(\theta)=1\ \text{ if }\ \bar\varphi(\theta,\prices)>0,
\qquad\text{and}\qquad
q(\theta)=0\ \text{ if }\ \bar\varphi(\theta,\prices)<0.
\]
\end{proposition}

\begin{proof}
Since the supply of every input is perfectly elastic, we have $\invsupply'=\bm0$, and hence $\bm\lambda(q)=\bm0$. The result then follows from \cref{prop:two-costs}.
\end{proof}

\subsection{\texorpdfstring{Less Access to the Technology Than with Perfectly Elastic Supply}{Less Access to the Technology Than with Perfectly Elastic Supply}}
\label{app:less-access}

We use the weak definitions of complements and substitutes in \cref{sec:rationing}. Recall that $r^{\rm e}(\prices)$ and $q^{\rm e}(\theta,\prices)$ denote the price and the access rule of \cref{lem:elastic-price}. For a monopoly optimum $(q^*,p^*,\prices^*)$, we write $q^{\rm e}(\theta):=q^{\rm e}(\theta,\prices^*)$. We say that \emph{wider access to the technology lowers values} if $v(\theta,\prices(q_2))\le v(\theta,\prices(q_1))$ for every $\theta$ whenever $q_1\le q_2$ almost everywhere.

\begin{proposition}[Comparison with elastic supply]
\label{prop:exclusion}
At every monopoly optimum,
\[
q^*(\theta)\le q^{\rm e}(\theta)
\qquad\text{for }F\text{-almost every }\theta,
\]
in each of the following cases.
\begin{enumerate}[(i)]
\item There is one input ($n=1$), and the technology
complements the input or substitutes for the input.
\item Wider access to the technology lowers values.
\end{enumerate}
\end{proposition}

Under \cref{def:input-groups}, wider access to the technology weakly lowers values since it makes the inputs that the technology complements weakly more expensive and the inputs that it substitutes for weakly cheaper (see the proof of \cref{prop:scarcity-suppliers} in \cref{app:proof-scarcity-suppliers}).

\begin{proof}[Proof of \cref{prop:exclusion}]
Let $v^*(\theta)=v(\theta,\prices^*)$. Since revenue $r\Pr\{v^*(\theta)\ge r\}$ is upper semicontinuous on $[0,\max v^*]$, the set of maximizing prices is compact, and hence a lowest maximizing price, $r^{\rm e}$, exists. By \cref{lem:decomposition}, the monopoly optimum $(q^*,p^*,\prices^*)$ coincides, for $F$-almost every type, with a probability mixture of posted prices at $\prices^*$ that is a monopoly optimum, and we may therefore suppose that $(q^*,p^*,\prices^*)$ is this mixture. It suffices to show that this mixture puts no weight on prices below $r^{\rm e}$, since almost every firm with a value below $r^{\rm e}$ then receives no access to the technology, which is the claim.

For part (i), we verify the conditions of part (ii). Take any access rules such that $q_1\le q_2$ almost everywhere, and let $w_i=w(q_i)$. If the technology complements the input, then $D(q_2,w_1)\ge D(q_1,w_1)$, and hence $w_2\ge w_1$, since $W(D(q_2,w))-w$ strictly decreases in $w$. If the technology substitutes for the input, then both comparisons reverse. Moreover, every intermediate input price $w$ is attainable, since $W(D(q_i,w))-w$ has opposite weak signs for the two rules and varies continuously as we mix them. Thus, $v_w=-m$ implies that $v(\theta,w_2)\le v(\theta,w_1)$ in either case. Therefore, part (ii) applies.

For part (ii), suppose, by way of contradiction, that the mixture puts positive weight on prices below $r^{\rm e}$. With probability $\varepsilon>0$, replace each such posted price by the posted price $r^{\rm e}$. Each replacement strictly increases revenue at $\prices^*$, since $r^{\rm e}$ is the lowest maximizer of $r\Pr\{v^*(\theta)\ge r\}$. Moreover, every firm that buys at the price $r^{\rm e}$ also buys at every lower price. Therefore, if $q'$ denotes the access rule when all such posted prices are replaced, then the revised mixture has the access rule $q_\varepsilon=(1-\varepsilon)q^*+\varepsilon q'\le q^*$ at the original prices.

At the input prices $\prices'=\prices(q_\varepsilon)$, every firm's value is weakly higher. We now show that $q_\varepsilon$ is the access rule of a probability mixture of posted prices at these input prices, in which each posted price is adjusted so that it serves the same firms. To this end, consider any posted price $r$ in the revised mixture. If no type has $v^*(\theta)\ge r$, then use no sale. Otherwise, let $c$ denote the lowest type such that $v^*(c)\ge r$, which exists by continuity of $v^*$ on the compact type space. At $\prices^*$, the posted price $r$ serves the firms with types of at least $c$ (\cref{app:offers}). Post the price $v(c,\prices')$ in its place, which is at least $v^*(c)\ge r$. Since values are strictly increasing in the type at all input prices (\cref{sec:model}), this posted price serves the firms with types of at least $c$ at $\prices'$. Since the new price is nondecreasing in $r$, this repricing is measurable.

The resulting mixture is IC and IR at $\prices'$ and implements $q_\varepsilon$, and hence input markets clear there. Moreover, it earns at least the revised mixture's revenue at $\prices^*$, which exceeds the revenue of the original optimum, a contradiction. Therefore, the mixture puts no weight on prices below $r^{\rm e}$, as desired.
\end{proof}

\subsection{\texorpdfstring{Firms with a Common Demand Change}{Firms with a Common Demand Change}}
\label{app:common-demand}

\paragraph{Scarcity When Neither Motive Alone Suffices}
We compare the seller with three other sellers: (i) a seller that faces perfectly elastic supply of every input, which has no motive to ration; (ii) a seller that observes each firm's type, which has no motive to exclude; and (iii) a seller that must post a single price. For each of these sellers, we characterize when universal access is optimal.

We make this comparison in an economy in which the technology changes every firm's input demands by the same amount at any given input prices. By the envelope theorem (\cref{lem:envelope}), firms' values of technology access then differ by amounts that do not depend on input prices. Specifically, suppose that $\theta$ is uniformly distributed on $[0,1]$ and that, on an open set that contains every attainable price vector,
\[
v(\theta,\prices)=\mu+\sigma h(\theta)+\beta(\prices),
\]
where $h(0)=0$, $h$ is strictly increasing and continuously differentiable, $\sigma>0$, and $\beta$ is continuously differentiable. We call this the \emph{common-input-effect economy}. For instance, \cref{ex:tiers} is such an economy. In a common-input-effect economy, input prices depend on the access rule $q$ only through the share of firms with access to the technology $Q:=\int_0^1q(\theta)\,\dd\theta$. We denote by $\hat\beta(Q):=\beta(\prices(q))$ the value of $\beta$ under an access rule $q$ with share $Q$. Throughout the appendices, we write $z$ for the type $\theta$ of a firm in this economy, so that $z_p$ is the type $\theta_p$ of \cref{prop:combined}.

Three quantities determine whether universal access is optimal. The first is the highest price at which almost every firm buys under universal access, $r^U:=\operatorname*{ess\,inf}_{\theta}v(\theta,\prices^U)$, where $\prices^U$ denotes the input prices under universal access. In this economy, $r^U=\mu+\hat\beta(1)$. The second is $\nu:=-\hat\beta'(1)$, taken as a left derivative, which is the amount by which every firm's value increases per unit of access to the technology withdrawn from universal access. We refer to $\nu$ as the \emph{price effect}, and it plays the role of $-\hat v'(1)$ in \cref{prop:rationing}. The third is $\sigma\kappa$, where
\[
\kappa:=\max_{\theta\in[0,1]}\frac{(1-\theta)h(\theta)}{\theta},
\]
and the ratio is read as $h'(0)$ at $\theta=0$. With perfectly elastic supply, a posted price that only the firms with types above $\theta$ accept collects $\sigma h(\theta)$ more from each of the $1-\theta$ firms that still buy, and it loses the transfers of the $\theta$ firms that are excluded. Exclusion is therefore profitable when the transfer lost on each excluded firm is less than $\sigma(1-\theta)h(\theta)/\theta$. We refer to $\sigma\kappa$, the largest value of this ratio, as the \emph{screening gain}.

\begin{proposition}[Optimality of universal access]
\label{prop:combined}
In the common-input-effect economy, suppose $Q\hat\beta(Q)$ is concave.
Universal access is optimal for
\begin{enumerate}[(i)]
\item a seller that faces perfectly elastic supply of every input at the input prices $\prices^U$, if and only if $r^U\ge\sigma\kappa$;
\item a seller that observes each firm's type, if and only if $r^U\ge\nu$;
\item a seller that must post a single price for certain access to the technology, if and only if $r^U\ge\tilde r$, for a threshold $\tilde r$ with $\max\{\nu,\sigma\kappa\}\le\tilde r\le\nu+\sigma\kappa$;
\item the seller, if and only if $r^U\ge\nu+\sigma\kappa$.
\end{enumerate}
If $Q\hat\beta(Q)$ is strictly concave and $\kappa$ is attained only at some $\theta_p\in(0,1)$, then $\tilde r<\nu+\sigma\kappa$, and whenever $\tilde r<r^U<\nu+\sigma\kappa$ the monopoly optimum gives, up to null sets, the firms with $\theta<\theta_p$ access to the technology with a common probability in $(0,1)$ and the firms with $\theta>\theta_p$ certain access to the technology.
\end{proposition}

Parts (i), (ii) and (iv) of \cref{prop:combined} show how exclusion and rationing add up. Starting from universal access, withdrawing a unit of access to the technology costs a seller the transfer $r^U$. For a seller that faces perfectly elastic supply, the gain from doing so is the screening gain $\sigma\kappa$. For a seller that observes each firm's type, the gain is the price effect $\nu$. The seller obtains both gains from the same unit of access to the technology, and it therefore withholds the technology whenever $r^U<\nu+\sigma\kappa$.\footnote{This direction requires only that $\hat\beta(Q)$ be differentiable at universal access. Concavity of $Q\hat\beta(Q)$, under which revenue would be concave in the share of firms with the technology if firms were identical, makes the comparisons at universal access global. It holds, for example, when $n=1$, the technology changes every firm's input use by an amount that does not vary with the input price, and the supply of the input and the input demand without access to the technology are linear in the input price.} In particular, when $\max\{\nu,\sigma\kappa\}<r^U<\nu+\sigma\kappa$, neither a seller that faces perfectly elastic supply nor a seller that observes each firm's type withholds the technology, whereas the seller does. In other words, the seller may create artificial scarcity even when neither motive alone would lead it to do so.

\paragraph{Rationing Firms with Different Values}
Part (iii) and the last statement of \cref{prop:combined} show that the seller may ration firms with different values with the same probability. A seller that must post a single price can withhold access to the technology only by excluding every firm with a type below a cutoff. With a mixture of two posted prices, the seller can instead give all firms with $\theta<\theta_p$ the technology with the same probability, even though these firms have different values. When $\tilde r<r^U<\nu+\sigma\kappa$, a seller that must post a single price serves every firm, whereas the seller does not. In this case, randomization is the only reason that some firms do not have full access to the technology. In contrast, a seller that observes each firm's type would never ration firms with different values in this economy, since it would serve the firms with the highest values first.

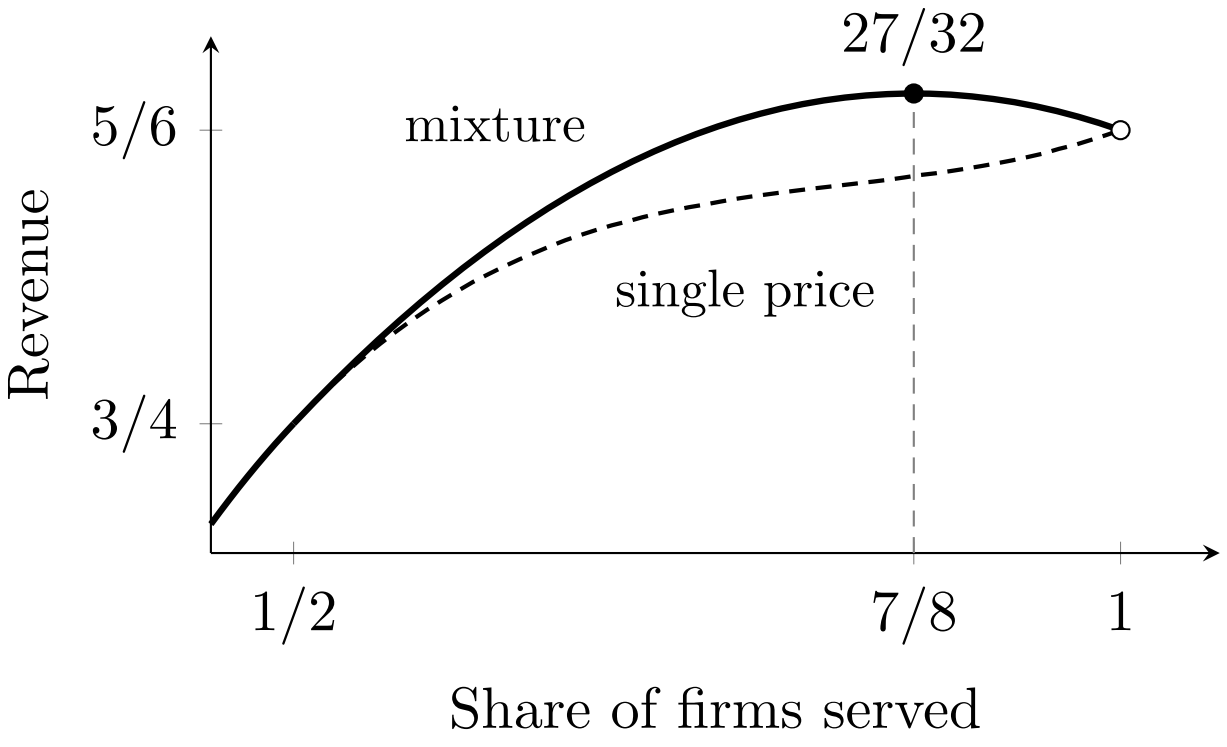
\begin{figure}[htbp]
\centering
\begin{tikzpicture}
\begin{axis}[
width=.5\textwidth,height=5cm,
xmin=.45,xmax=1.06,ymin=.7133,ymax=.86,
xlabel={Share of firms served},ylabel={Revenue},
xtick={.5,.875,1},xticklabels={$1/2$,$7/8$,$1$},
ytick={.75,.83333},yticklabels={$3/4$,$5/6$},
axis lines=left,tick label style={font=\small},label style={font=\small},
xticklabel style={text height=1.6ex},
clip=false]
\addplot[black,thick,densely dashed,domain=.45:1,samples=60] {17*x/6-10*x^2/3+4*x^3/3};
\addplot[black,very thick,domain=.45:.5,samples=10] {17*x/6-10*x^2/3+4*x^3/3};
\addplot[black,very thick,domain=.5:1,samples=40] {7*x/6-2*x^2/3+1/3};
\addplot[gray,densely dashed] coordinates {(.875,.7133)(.875,.84375)};
\addplot[only marks,mark=*,mark size=1.7pt] coordinates {(.875,.84375)};
\addplot[only marks,mark=*,mark size=1.7pt,mark options={fill=white}] coordinates {(1,.83333)};
\node[font=\small,anchor=south] at (axis cs:.875,.8453) {$27/32$};
\node[font=\footnotesize,anchor=south east] at (axis cs:.69,.824) {mixture};
\node[font=\footnotesize,anchor=north east] at (axis cs:.865,.8) {single price};
\end{axis}
\end{tikzpicture}
\caption{Revenue against the share of firms with access to the technology in \cref{ex:tiers}.}
\label{fig:tiers-revenue}
\fignote{The dashed line is the revenue of a seller that must post a single price, and the solid line is the revenue of the seller. The two lines coincide up to one half. The open dot marks the optimum with a single price, and the filled dot marks the monopoly optimum.}
\end{figure}

\cref{ex:tiers} illustrates this case. There, $r^U=5/6$, $\nu=2/3$, $\sigma\kappa=1/3$ and $\theta_p=1/2$, and the four thresholds in \cref{prop:combined} are $1/3$, $2/3$, $3/4$ and $1$. Since $3/4<r^U<1$, only the seller withholds access to the technology. Its revenue is $27/32$ instead of $5/6$, whereas total surplus is lower by $71/576$. \cref{fig:tiers-revenue} plots the revenue of the seller and the revenue of a seller that must post a single price against the share of firms with the technology.

\paragraph{Revenue and Surplus}
Let $\prices(Q)$ be the equilibrium price vector when the share $Q$ of firms has access to the technology, and write
\[
B(Q)=Q\hat\beta(Q),\qquad r(Q)=Qh(1-Q),\qquad J(Q)=\int_{1-Q}^1h(z)\,\dd z.
\]
Let $\widehat r$ be the least concave majorant of $r$ on $[0,1]$.

\begin{lemma}[Revenue and surplus] \label{lem:common-effects}
In the common-input-effect economy, equilibrium input prices depend on the access rule only through the share $Q$ of firms with access to the technology. Maximal revenue from serving the share $Q$ under unrestricted incentive-compatible mechanisms, under a single price for certain access to the technology, and under full information is, respectively,
\begin{align}
R_{IC}(Q)&=\mu Q+B(Q)+\sigma\widehat r(Q),\label{eq:ce-ic}\\ R_{SP}(Q)&=\mu Q+B(Q)+\sigma r(Q),\label{eq:ce-sp}\\ R_{FI}(Q)&=\mu Q+B(Q)+\sigma J(Q).\label{eq:ce-fi}
\end{align}
There is a concave function $\mathcal T$, which does not depend on $\mu$ or $\sigma$, with $\mathcal T'(Q)=\hat\beta(Q)$ such that total surplus under every mechanism $(q,p,\prices)$ that satisfies \eqref{eq:market-clearing} and serves the share $Q$ of firms is
\begin{equation*}
\TS(q,p,\prices)=\mathcal T(Q)+\mu Q+\sigma\int_0^1h(z)q(z)\,\dd z.
\end{equation*}
In particular, $\hat\beta(Q)$ is nonincreasing.
\end{lemma}

\begin{proof}
We first show that equilibrium input prices depend on the access rule only through the share of firms with access to the technology. By the envelope identity, $\increments(z,\prices)=-\nabla\beta(\prices)$ for every firm. Therefore, aggregate demand is $\int_0^1\inputs_0^*(z;\prices)\,\dd z-Q\nabla\beta(\prices)$, and hence equilibrium prices depend on the access rule only through $Q$.

Next, we derive the three revenues. Fix the input prices $\prices(Q)$, and take any nondecreasing access rule $q$ with mean $Q$. For any $0<u<1$, let $x_u$ denote the mass of the upper set $A_u=\{z:q(z)>u\}$. Then $\int_0^1x_u\,\dd u=Q$. Moreover, when $x_u>0$, the highest price accepted by all firms in $A_u$ is $\mu+\hat\beta(Q)+\sigma h(1-x_u)$. Therefore, by \cref{lem:access-revenue}, the highest revenue from $q$ is
\[
[\mu+\hat\beta(Q)]Q+\sigma\int_0^1 r(x_u)\,\dd u
\le \mu Q+B(Q)+\sigma\widehat r(Q),
\]
where the inequality follows from concavity of $\widehat r$ and $\widehat r\ge r$. Meanwhile, since the graph of $r$ is compact and $\widehat r$ is the upper boundary of its convex hull, $(Q,\widehat r(Q))$ is a convex combination of at most two points on the graph. Mixing the corresponding cutoffs with those weights serves a share $Q$ and attains the bound at the same input prices, which proves \eqref{eq:ce-ic}. Moreover, serving the firms above $1-Q$ at the value of type $1-Q$, which we call the \emph{cutoff of mass $Q$}, yields \eqref{eq:ce-sp}. Lastly, under full information, the seller serves the firms with the highest values first and collects their values, which yields \eqref{eq:ce-fi}.

We now turn to total surplus. Substituting the value of technology access in the dual representation \eqref{eq:surplus-dual} at the equilibrium prices $\prices(Q)$ yields
\[
\TS(q,p,\prices(Q))=\int_0^1u_0(z;\prices(Q))\,\dd z+Q\hat\beta(Q)+\widetilde C(\prices(Q))+\mu Q+\sigma\int_0^1h(z)q(z)\,\dd z.
\]
Let $\mathcal T(Q)$ denote the sum of the first three terms. This sum depends on the access rule only through $Q$, and it does not involve $\mu$ or $\sigma$. Take any $Q_2>Q_1$ and the uniform access rules $q\equiv Q_1$ and $q\equiv Q_2$. Applying \cref{lem:surplus-bounds} to these two access rules and cancelling $(\mu+\sigma\int_0^1h)(Q_2-Q_1)$, we have
\[
(Q_2-Q_1)\hat\beta(Q_2)\le\mathcal T(Q_2)-\mathcal T(Q_1) \le(Q_2-Q_1)\hat\beta(Q_1).
\]
Therefore, $\hat\beta(Q)$ is nonincreasing and $\mathcal T$ is concave. Moreover, since equilibrium prices are continuous in $Q$, so is $\hat\beta(Q)$, and hence $\mathcal T'(Q)=\hat\beta(Q)$. This completes the proof.
\end{proof}

\begin{proof}[Proof of \cref{prop:combined}, parts (i), (ii) and (iv)]
Along constant access rules $q\equiv Q$, the price expansion in the proof of \cref{lem:price-adjusted} at $Q=1$ implies that $\prices(Q)$ has a finite left derivative at one. Since $\beta$ is continuously differentiable, $\hat\beta(Q)=\beta(\prices(Q))$ also has a finite left derivative there. Therefore, since $\nu=-\hat\beta'(1^-)$ and $r^U=\mu+\hat\beta(1)$, we have
\[
\mu+B'(1^-)=\mu+\hat\beta(1)-\nu=r^U-\nu.
\]

Next, we compute the left derivative of the majorant at universal access. By the definition of $\kappa$, for every $Q\in[0,1]$,
\begin{equation}\label{eq:majorant-bound}
r(Q)=Qh(1-Q)\le\kappa(1-Q).
\end{equation}
Since the right-hand side of \eqref{eq:majorant-bound} is concave, we have $\widehat r(Q)\le\kappa(1-Q)$, and in particular $\widehat r(1)=0$. Moreover, since $\widehat r$ is concave and vanishes at one, the ratio $\widehat r(Q)/(1-Q)$ is nondecreasing in $Q$. This ratio is at most $\kappa$, and since $\widehat r\ge r$, its supremum is at least the supremum of $r(Q)/(1-Q)$, which is $\kappa$. Therefore, $\widehat r(Q)/(1-Q)\to\kappa$ as $Q\to1$, that is, the left derivative of $\widehat r$ at one is $-\kappa$.

For part (iv), by \cref{lem:common-effects}, the seller's maximal revenue from serving the share $Q$ of firms is $R_{IC}(Q)=\mu Q+B(Q)+\sigma\widehat r(Q)$, which is a concave function. Therefore, universal access is optimal if and only if the left derivative of this function at one is nonnegative, that is, $r^U-\nu-\sigma\kappa\ge0$. Moreover, if $B$ is only differentiable at one, then a negative derivative still implies that every optimal mechanism restricts access to the technology.

For part (ii), with observable values, the maximal revenue from serving the share $Q$ of firms is $R_{FI}(Q)=\mu Q+B(Q)+\sigma J(Q)$. Since $J'(Q)=h(1-Q)$ is decreasing, $J$ is concave with $J'(1)=h(0)=0$, and hence $R_{FI}$ is concave with left derivative $r^U-\nu$ at one, which yields part (ii).

For part (i), a seller that takes the input prices of universal access as given faces the values $r^U+\sigma h(z)$. By \cref{lem:decomposition}, this seller can use a mixture of posted prices, and at given prices, its revenue is linear in the weights of the mixture. Therefore, a single posted price is optimal. A price accepted by the firms above $z$ earns $(1-z)[r^U+\sigma h(z)]$, and serving every firm earns $r^U$. As a result, universal access is optimal if and only if $zr^U\ge\sigma(1-z)h(z)$ for every $z\in(0,1]$, that is, $r^U\ge\sigma\kappa$. Moreover, since $\hat\beta(Q)$ is nonincreasing, the lowest value at the prices induced by any share $Q$ of firms with access to the technology is $\mu+\hat\beta(Q)\ge r^U$. Thus, the same condition makes universal access optimal when the supply of every input is perfectly elastic at any attainable prices.
\end{proof}

\begin{proof}[Proof of \cref{prop:combined}, part (iii) and the last statement]
The notation is that of the preceding proof. We first characterize when universal access is optimal for a seller that must post a single price. A single price for certain access to the technology serves the firms above a cutoff, and its revenue from serving the share $Q$ of firms is $R_{SP}(Q)=\mu Q+B(Q)+\sigma r(Q)$, with $R_{SP}(1)=r^U$. Since $\mu=r^U-\hat\beta(1)$, the inequality $R_{SP}(1)\ge R_{SP}(Q)$ is equivalent to $r^U(1-Q)\ge Q[\hat\beta(Q)-\hat\beta(1)]+\sigma r(Q)$. Therefore, universal access is optimal if and only if $r^U\ge\tilde r$, where
\[
\tilde r:=\sup_{0\le Q<1}\Bigl\{\frac{Q[\hat\beta(Q)-\hat\beta(1)]}{1-Q} +\sigma\frac{r(Q)}{1-Q}\Bigr\}.
\]

Next, we bound this threshold from above and from below. For any $z\in(0,1]$, let $P(z):=(1-z)[\hat\beta(1-z)-\hat\beta(1)]/z$ and $H(z):=(1-z)h(z)/z$, and let $P(0):=\nu$ and $H(0):=h'(0)$ be their limits as $z\to0$. With $z=1-Q$, the two ratios in braces are $P(z)$ and $\sigma H(z)$. By concavity of $B$, we have $B(Q)\le B(1)-B'(1^-)(1-Q)$, which is $Q[\hat\beta(Q)-\hat\beta(1)]\le\nu(1-Q)$. Moreover, $r(Q)\le\kappa(1-Q)$ by \eqref{eq:majorant-bound}. Therefore, $\tilde r\le\nu+\sigma\kappa$. As $Q\to1$, the first ratio converges to $\nu$ and the second converges to $\sigma h'(0)\ge0$, and hence $\tilde r\ge\nu$. Moreover, the expression in braces extends continuously to $z=0$ with the value $\nu+\sigma h'(0)=P(0)+\sigma H(0)$, and thus $\tilde r=\max_{0\le z\le1}[P(z)+\sigma H(z)]$. Lastly, since $\hat\beta(Q)$ is nonincreasing, both ratios are nonnegative. Meanwhile, the second ratio equals $\sigma\kappa$ at $Q=1-z$ for a maximizer $z>0$ of $(1-z)h(z)/z$, and it converges to $\sigma\kappa$ as $Q\to1$ if the maximum is attained at $z=0$. Therefore, $\tilde r\ge\sigma\kappa$.

We now turn to the last statement of the proposition. Suppose that $B$ is strictly concave. Then $Q[\hat\beta(Q)-\hat\beta(1)]<\nu(1-Q)$ for every $Q<1$, that is, $P(z)<\nu$ for every $z>0$. Moreover, $H(z)\le\kappa$ for every $z$. If $\kappa>h'(0)=H(0)$, then $P(z)+\sigma H(z)<\nu+\sigma\kappa$ at every $z\in[0,1]$, and hence $\tilde r<\nu+\sigma\kappa$, since the maximum is attained. Meanwhile, if $\kappa=h'(0)$, then the value at $z=0$ is $\nu+\sigma\kappa$, and thus $\tilde r=\nu+\sigma\kappa$. Suppose in addition that $\kappa>h'(0)$ is attained at a single point $z_p$. Then $z_p\in(0,1)$, since $H(0)<\kappa$ and $H(1)=0<\kappa$. Let $Q_p=1-z_p$, so that $r(Q)<\kappa(1-Q)$ unless $Q\in\{Q_p,1\}$.

Lastly, suppose that $\tilde r<r^U<\nu+\sigma\kappa$. By \cref{prop:combined}(iv), the seller's optimal share of firms with access to the technology, $Q^*$, is below one, and it is unique since $R_{IC}$ is strictly concave. Since $r^U>\tilde r$, we have $R_{SP}(1)>R_{SP}(Q_p)$. Moreover, $R_{SP}(1)=R_{IC}(1)$, and $R_{SP}(Q_p)=R_{IC}(Q_p)$ since $r(Q_p)=\kappa(1-Q_p)\ge\widehat r(Q_p)\ge r(Q_p)$. Thus, $R_{IC}(1)>R_{IC}(Q_p)$, and hence $Q^*\in(Q_p,1)$ by concavity.

A revenue-maximizing access rule that serves the share $Q^*$ of firms is a mixture of cutoffs with mean mass $Q^*$ that attains $\widehat r(Q^*)$. On $[Q_p,1]$, the majorant is $\kappa(1-Q)$, and $r(Q)<\kappa(1-Q)$ except at $Q_p$ and at one. Therefore, the mixture puts weight only on the cutoffs of mass $Q_p$ and one. The firms above $z_p$ are served under both cutoffs and receive certain access to the technology. Meanwhile, the firms below $z_p$ are served only under the second cutoff, whose weight is $(Q^*-Q_p)/z_p=1-\delta^*/z_p$, with $\delta^*=1-Q^*\in(0,z_p)$. Moreover, on $[Q_p,1]$, we have $R_{IC}(Q)=\mu Q+B(Q)+\sigma\kappa(1-Q)$, which equals $r^U+\delta\,[P(\delta)+\sigma\kappa-r^U]$ at $\delta=1-Q$ since $\mu=r^U-\hat\beta(1)$. This function of $\delta$ is strictly concave on $[0,1]$, and $\delta^*$ maximizes it on $[0,z_p]$ and is interior. Therefore, $\delta^*$ is its unique maximizer. This completes the proof.
\end{proof}

\subsection{\texorpdfstring{Input Demand at the Elastic-Supply Optimum}{Input Demand at the Elastic-Supply Optimum}}
\label{app:clearing-wage}

We use the notation of \cref{app:proof-floor-complements}. The proof of \cref{lem:floor-slope} does not use the uniqueness of the optimal posted price.

\paragraph{The Slope of Input Demand at a Given Price}
When the input price increases, $x^{\rm e}$ changes for two reasons. Each firm uses less of the input at a higher input price, whatever its access status. This price effect lowers the input demand. The seller also changes its customers, and this customer effect can go either way. An increase in the input price changes the value of technology access of firm $\theta$ by the fraction $|m(\theta,w)|/v(\theta,w)$ of its value, downward if the technology complements the input and upward if it substitutes for the input. Suppose firms with higher values have the smaller fraction. If the technology complements the input, values then spread out as the input price increases, excluding low-value firms in order to charge the others more becomes more profitable, and the seller drops firms. If the technology substitutes for the input, values are compressed, exclusion becomes less profitable, and the seller adds firms, each of which uses less of the input with access to the technology than without it. In both cases the customer effect lowers the input demand, as the price effect does. The lemma states the condition in terms of the \emph{value of technology access per unit of the input}, $v(\theta,w)/|m(\theta,w)|$.

\begin{lemma}[Downward-sloping input demand] \label{lem:floor-slope}
Suppose that for all types $\theta'>\theta$ in $\Theta$ and all input prices $w\in\mathcal W$,
\begin{equation}
v(\theta',w)>v(\theta,w) \qquad\text{and}\qquad \frac{v(\theta',w)}{|m(\theta',w)|}\ge\frac{v(\theta,w)}{|m(\theta,w)|}. \label{eq:floor-slope-condition}
\end{equation}
Then for all input prices $w_1<w_2$ in $\mathcal W$, $x^{\rm e}(w_2)\le x^{\rm e}(w_1)$. The elastic-supply optimum serves weakly fewer firms at the higher input price if the technology complements the input, $q^{\rm e}(\theta,w_2)\le q^{\rm e}(\theta,w_1)$ for every $\theta\in\Theta$, and weakly more if the technology substitutes for the input.
\end{lemma}

The first inequality in \eqref{eq:floor-slope-condition} orders firms by their value of technology access, in the same way at every input price. Since $\partial v/\partial w=-m$, the second is equivalent to the ratio $v(\theta',w)/v(\theta,w)$ being nondecreasing in the input price if the technology complements the input and nonincreasing if it substitutes for the input: an increase in the input price changes the value of a higher type by a weakly smaller percentage. The condition holds when all firms have the same change in input demand, $m(\theta,w)=m(w)$. More generally, it holds when $v(\theta,w)=h(\theta)+g(\theta)f(w)$ with $g>0$ and $f$ strictly monotone, values increase in $\theta$, and $h(\theta)/g(\theta)$ is nondecreasing in $\theta$. In this form a firm of type $\theta$ runs $g(\theta)$ units of a common technology that uses or saves the input, and $h(\theta)$ is a gain from the technology that needs no inputs. If $h\equiv0$, the seller's customers do not change with the input price. With a common value of technology access, the seller serves every firm at every input price, and $x^{\rm e}$ decreases with the input price by the price effect alone.

\begin{proof}[Proof of \cref{lem:floor-slope}]
Take any $w_1<w_2$ in $\mathcal W$, and let $q_i=q^{\rm e}(\cdot,w_i)$. Since values are strictly increasing in the type, the firms that accept a price are the types at or above a cutoff. Let $c_i$ be the lowest type served at $w_i$, and let $G(c)$ be the mass of types at or above $c$. The elastic-supply optimum at $w_i$ charges $v(c_i,w_i)$ and earns $v(c_i,w_i)G(c_i)$. Since serving the types at or above $c_j$ at the price $v(c_j,w_i)$ is also feasible at $w_i$, we have
\begin{equation}
v(c_1,w_1)G(c_1)\ge v(c_2,w_1)G(c_2),\qquad v(c_2,w_2)G(c_2)\ge v(c_1,w_2)G(c_1). \label{eq:floor-cutoff-rp}
\end{equation}
Moreover, since $\partial v/\partial w=-m$, the derivative of $\log v(\theta',w)-\log v(\theta,w)$ with respect to the input price is $m(\theta,w)/v(\theta,w)-m(\theta',w)/v(\theta',w)$. By the second inequality in \eqref{eq:floor-slope-condition}, this derivative is nonnegative for $\theta'>\theta$ if the technology complements the input, and it is nonpositive if the technology substitutes for the input. Therefore, the ratio $v(\theta',w)/v(\theta,w)$ is nondecreasing in the input price in the first case and nonincreasing in the second.

We first compare the cutoffs when the technology complements the input. Suppose, by way of contradiction, that $c_2<c_1$. Multiplying the two inequalities in \eqref{eq:floor-cutoff-rp} yields $v(c_1,w_1)/v(c_2,w_1)\ge v(c_1,w_2)/v(c_2,w_2)$. Since this ratio is nondecreasing in the input price, both inequalities hold with equality. Then the price $v(c_2,w_1)$, which is below $r^{\rm e}(w_1)=v(c_1,w_1)$, also maximizes revenue at $w_1$, which contradicts the fact that $r^{\rm e}(w_1)$ is the lowest such price (\cref{lem:elastic-price}). Therefore, $c_2\ge c_1$ and $q_2\le q_1$.

Meanwhile, when the technology substitutes for the input, suppose, by way of contradiction, that $c_2>c_1$. Multiplying the two inequalities yields $v(c_2,w_2)/v(c_1,w_2)\ge v(c_2,w_1)/v(c_1,w_1)$. Since this ratio is nonincreasing in the input price, both inequalities again hold with equality. Then the price $v(c_1,w_2)$, which is below $r^{\rm e}(w_2)=v(c_2,w_2)$, also maximizes revenue at $w_2$, which contradicts the fact that $r^{\rm e}(w_2)$ is the lowest such price. Therefore, $c_2\le c_1$ and $q_2\ge q_1$.

Lastly, we compare the input demands at the two input prices. Note that
\[
x^{\rm e}(w_2)-x^{\rm e}(w_1) =[D(q_2,w_2)-D(q_2,w_1)]+[D(q_2,w_1)-D(q_1,w_1)].
\]
The first term, the price effect, is nonpositive by the law of demand. The second term, the customer effect, equals $\int(q_2-q_1)m(\theta,w_1)F(\dd\theta)\le0$, since $q_2\le q_1$ and $m>0$ if the technology complements the input, and $q_2\ge q_1$ and $m<0$ if it substitutes for the input. Therefore, the input demand at the elastic-supply optimum is weakly lower at the higher input price, as desired.
\end{proof}

\subsection{\texorpdfstring{Technological Improvement with Heterogeneous Firms}{Technological Improvement with Heterogeneous Firms}}
\label{app:improvement-differ}

Consider the two kinds of improvement of \cref{sec:improvement}, and let firms be heterogeneous, so that the seller has a motive to exclude as well as a motive to ration. Suppose that a firm of type $\theta$ has the fixed benefit $b(\theta)\ge0$, where $b$ is continuous and strictly increasing, and that the level $\alpha$ is the same for all firms. The technology is otherwise as in \cref{sec:improvement-substitutes} or as in \cref{sec:improvement-complements}, and it thus changes every firm's input demand by the same amount. For any upper set $A\subseteq\Theta$ of types with $F(A)>0$, let $b_A:=\inf_{\theta\in A}b(\theta)$, and let $H$ denote the smallest concave function on $[0,1]$ such that $H(0)=0$ and $H(F(A))\ge F(A)b_A$ for every such $A$. Then $H(Q)$ is the highest revenue of a seller that sells the fixed benefit alone to a share $Q$ of firms. Let $\psi$ denote the left derivative of $H$, so that $\psi(Q)$ is the ironed virtual value of the fixed benefit of the lowest type that the seller serves when it serves the share $Q$ of firms with the highest types. With identical firms, $\psi(Q)=b$ for all $Q$. If several access rules are optimal for the seller at a given level, we select the one with the highest total surplus.

\begin{proposition}[Improvement with heterogeneous firms]\label{prop:progress-differ}
Consider an input-displacing improvement or an input-reinstating improvement, and suppose that firms differ in the fixed benefit. At every level, the share $Q$ of firms with access to the technology and the input price at a monopoly optimum are unique.
\begin{enumerate}[(i)]
\item If $Q\psi(Q)$ is strictly increasing in $Q$ on $(0,1)$, then there exists a level $\underline\alpha>0$ such that the seller serves every firm if $\alpha\le\underline\alpha$ and serves a share $Q<1$ of firms otherwise. As the level increases above $\underline\alpha$, the share $Q$, the quantity $\alpha Q$, the seller's revenue and total surplus strictly decrease, and no firm's access probability increases.
\item If $Q\psi(Q)$ is strictly decreasing in $Q$ on $(1/e,1)$, then the quantity $\alpha Q$ strictly increases with the level at every level.
\end{enumerate}
\end{proposition}

The quantity $\alpha Q$ is the quantity of the input that the technology replaces, or that the new tasks employ. In part (i), it decreases with the level once the seller no longer serves every firm, as in \cref{prop:progress,prop:progress-c}. An input-displacing improvement then raises the input price and the equilibrium quantity, and an input-reinstating improvement lowers them. In part (ii), it increases with the level, and both improvements move the input price and the equilibrium quantity in the same direction as in a competitive market for the technology. If the fixed benefit is uniformly distributed on $[\underline b,\bar b]$, part (i) applies when $\underline b\ge3\bar b/4$, and part (ii) applies when $\underline b\le(1-e/4)\bar b$.

For any nondecreasing access rule $q$, let $Q:=\int_\Theta q(\theta)\,F(\dd\theta)$ and $Z:=\alpha Q$. Since the fixed benefit does not affect input choices, the input price $w(Z)$ and the gain per unit $\rho(Z)$ are the same as in \cref{app:progress-common}. A firm of type $\theta$ thus values access at $b(\theta)+\alpha\rho(Z)$. We use $G(Z)=Z\rho(Z)$ and $M(Z)=G'(Z)$ as in that subsection.

\begin{lemma}[Revenue and total surplus]\label{lem:differ-reduction}
\begin{enumerate}[(i)]
\item For any nondecreasing access rule $q$, the highest revenue of a mechanism with the access rule $q$ that satisfies \eqref{eq:IC}, \eqref{eq:IR} and \eqref{eq:market-clearing} is
\[
Z\rho(Z)+\int_0^1F(A_u)\,b(\tau_u)\,\dd u,
\]
where $A_u$ and $\tau_u$ are as in \cref{lem:access-revenue}, and the integrand is zero if $A_u$ is empty.
\item Total surplus under such a mechanism is $\int_\Theta q(\theta)b(\theta)\,F(\dd\theta)+\Lambda(Z)$, where $\Lambda$ is continuous and $\Lambda'(Z)=\rho(Z)>0$ for all $Z>0$.
\end{enumerate}
\end{lemma}

\begin{proof}
For part (i), by \cref{lem:access-revenue} (i), this revenue is $R(q,w(Z))$. Since $\int_0^1F(A_u)\,\dd u=Q$, \eqref{eq:access-revenue} implies that
\[
R(q,w(Z))=\int_0^1F(A_u)\,[b(\tau_u)+\alpha\rho(Z)]\,\dd u=Z\rho(Z)+\int_0^1F(A_u)\,b(\tau_u)\,\dd u.
\]

For part (ii), note that total surplus is the sum of the seller's revenue, firms' profits net of their transfers, and supplier surplus. A firm of type $\theta$ earns $u_0(w)+q(\theta)[b(\theta)+\alpha\rho(Z)]$ before its transfer. Therefore, total surplus at the input price $w(Z)$ is
\[
\int_\Theta q(\theta)b(\theta)\,F(\dd\theta)+Z\rho(Z)+\Gamma(w(Z)),
\]
where $\Gamma=u_0+\Ss_1$. The last two terms are exactly $\Lambda(Z)$ in the proof of \cref{lem:progress-common} (iii), so $\Lambda'(Z)=\rho(Z)>0$ for $Z>0$.
\end{proof}

\begin{proof}[Proof of \cref{prop:progress-differ}]
We first show that the share of firms with access to the technology and the input price at a monopoly optimum are unique at every level. Since $b$ is continuous, we have $b(\tau_u)=b_{A_u}$ for every nonempty $A_u$. Moreover, since $H$ is concave with $H(F(A))\ge F(A)b_A$ for every upper set $A$, Jensen's inequality and $\int_0^1F(A_u)\,\dd u=Q$ imply that, for every nondecreasing access rule $q$ with share $Q$,
\[
\int_0^1F(A_u)\,b(\tau_u)\,\dd u\le\int_0^1H(F(A_u))\,\dd u\le H(Q).
\]
Equality holds for a mixture of at most two upper sets $A$ with $H(F(A))=F(A)b_A$, where the empty set counts as such a set. Therefore, by \cref{lem:differ-reduction} (i), the seller chooses $Z\in[0,\alpha]$ to maximize
\begin{equation}\label{eq:differ-problem}
Z\rho(Z)+H(Z/\alpha).
\end{equation}
Since $G$ is strictly concave by \cref{lem:progress-common} (i) and $H$ is concave, the objective \eqref{eq:differ-problem} is strictly concave in $Z$. Thus, the optimal $Z$, the share $Q=Z/\alpha$ and the input price $w(Z)$ are unique, and they are continuous in the level by the maximum theorem. Moreover, the optimal $Z$ is positive. Indeed, $Z\rho(Z)>0$ for all $Z>0$, so that $M(Z)>0$ for all sufficiently small $Z$, and $H$ is nonnegative with $H(0)=0$.

Among the access rules that are optimal at the share $Q$, the one with the highest total surplus mixes the two sets closest to $Q$ among the upper sets $A$ with $H(F(A))=F(A)b_A$, since $\int_Ab\,\dd F$ is concave in $F(A)$ across upper sets. Under this rule, the access probability of every type is nondecreasing in $Q$.

Consider any levels $\alpha_1<\alpha_2$. For each $i\in\{1,2\}$, let $Z_i$ and $Q_i=Z_i/\alpha_i$ be optimal at $\alpha_i$, and let $s_i:=-\alpha_iM(Z_i)$. Since \eqref{eq:differ-problem} is concave, the first-order condition at $Z_i$ is
\begin{equation}\label{eq:differ-foc}
\psi(Q_i^+)\le s_i\le\psi(Q_i)\ \text{ if }Q_i<1,\qquad\text{and}\qquad s_i\le\psi(1)\ \text{ if }Q_i=1,
\end{equation}
where $\psi(Q^+)$ denotes the limit of $\psi$ from the right at $Q$. Since $\psi$ is nonincreasing, \eqref{eq:differ-foc} implies that $s_i\ge s_j$ whenever $Q_i<Q_j$.

For part (i), suppose that $Q\psi(Q)$ is strictly increasing on $(0,1)$. We claim that $\psi>0$ on $(0,1)$. Indeed, if $\psi(Q_0)\le0$ for some $Q_0\in(0,1)$, then, since $\psi$ is nonincreasing, $Q'\psi(Q')\le Q'\psi(Q)\le Q\psi(Q)$ for all $Q_0\le Q<Q'<1$, a contradiction. Moreover, $\psi$ is continuous on $(0,1)$, since $\psi$ is nonincreasing and a jump of $\psi$ would be a downward jump of $Q\psi(Q)$.

By \eqref{eq:differ-foc}, the seller serves every firm at the level $\alpha$ if and only if $\psi(1)+\alpha M(\alpha)\ge0$. Note that $\psi(1)\ge0$, that $M$ is strictly decreasing and positive near zero, and that $\alpha M(\alpha)$ is strictly decreasing in $\alpha$ wherever $M(\alpha)<0$. Therefore, since the optimal share is continuous in the level, there exists a level $\underline\alpha>0$ such that the seller serves every firm if and only if $\alpha\le\underline\alpha$.

Suppose now that $\underline\alpha<\alpha_1<\alpha_2$, so that $Q_1,Q_2\in(0,1)$ and $s_i=\psi(Q_i)>0$ for each $i\in\{1,2\}$. Suppose, by way of contradiction, that $Z_2\ge Z_1$. Then $M(Z_2)\le M(Z_1)<0$, and hence
\[
s_2\ge\frac{\alpha_2}{\alpha_1}s_1
\qquad\text{and}\qquad
s_2Q_2=-M(Z_2)Z_2\ge-M(Z_1)Z_2=\frac{Z_2}{Z_1}s_1Q_1.
\]
The first inequality implies that $s_2>s_1$, and hence $Q_2<Q_1$. The second inequality implies that $\psi(Q_2)Q_2\ge\psi(Q_1)Q_1$, which contradicts that $Q\psi(Q)$ is strictly increasing. Thus, $Z_2<Z_1$, and therefore $Q_2<Q_1$. As a result, no firm's access probability increases, and total surplus strictly decreases by \cref{lem:differ-reduction} (ii). Moreover, since $\psi>0$, the function $H$ is strictly increasing, and hence the seller's revenue satisfies
\[
Z_2\rho(Z_2)+H(Z_2/\alpha_2)<Z_2\rho(Z_2)+H(Z_2/\alpha_1)\le Z_1\rho(Z_1)+H(Z_1/\alpha_1).
\]

For part (ii), suppose that $Q\psi(Q)$ is strictly decreasing on $(1/e,1)$. We first show that $Q>1/e$ whenever $M(Z)\le0$ at the optimal $Z=\alpha Q$. Indeed, $M(Z)\le0$ means that $-Z\rho'(Z)\ge\rho(Z)$. Since $\rho(Z)=\ell(\ln Z)$ with $\ell$ concave by the proof of \cref{lem:progress-common} (i), and since $\rho(\alpha)>0$, we have
\[
0<\rho(\alpha)\le\rho(Z)+Z\rho'(Z)\ln(\alpha/Z)\le\rho(Z)\,[1-\ln(1/Q)],
\]
and hence $Q>1/e$.

Suppose now, by way of contradiction, that $Z_2\le Z_1$. Then $Q_2<Q_1$, $s_2\ge s_1$, and $M(Z_2)\ge M(Z_1)$, that is, $s_2/\alpha_2\le s_1/\alpha_1$. If $s_1<0$, then $s_2\le(\alpha_2/\alpha_1)s_1<s_1$, a contradiction. If $s_1\ge0$, then $s_2\ge s_1\ge0$, so that $M(Z_i)\le0$ and $Q_i>1/e$ for each $i\in\{1,2\}$. Moreover,
\[
s_2Q_2=-M(Z_2)Z_2\le-M(Z_1)Z_2=\frac{Z_2}{Z_1}s_1Q_1\le s_1Q_1.
\]
However, since $Q\psi(Q)$ is strictly decreasing on $(1/e,1)$ and $1/e<Q_2<Q_1$, \eqref{eq:differ-foc} implies that $s_2Q_2\ge\psi(Q_2^+)Q_2>\psi(Q_1)Q_1\ge s_1Q_1$, a contradiction. Thus, $Z_2>Z_1$, as desired.

Lastly, we consider the uniform distribution. Suppose that the fixed benefit is uniformly distributed on $[\underline b,\bar b]$, and let $\Delta:=\bar b-\underline b$. The lowest fixed benefit among the share $Q$ of firms with the highest types is $\bar b-\Delta Q$. Therefore, $H(Q)=\bar bQ-\Delta Q^2$, $\psi(Q)=\bar b-2\Delta Q$, and $Q\psi(Q)=\bar bQ-2\Delta Q^2$. This function is strictly increasing on $(0,1)$ if $\Delta\le\bar b/4$, and it is strictly decreasing on $(1/e,1)$ if $\Delta\ge e\bar b/4$. This completes the proof.
\end{proof}

\subsection{\texorpdfstring{Technological Improvement: The Threshold for Rationing}{Technological Improvement: The Threshold for Rationing}}
\label{app:progress-threshold}

By \cref{lem:progress-common} (i), the seller rations if and only if $M(\alpha)+b/\alpha<0$. We express this condition in terms of the elasticity of excess demand or excess supply at the input price $w=w^U(\alpha)$ under universal access.

For an input-displacing improvement, $E(w)=\alpha$ and $\rho'(\alpha)=1/E'(w)<0$. The condition becomes
\[
w+\frac{\alpha}{E'(w)}+\frac b\alpha<0
\quad\Longleftrightarrow\quad
-\frac{wE'(w)}{E(w)}<\frac{\alpha w}{b+\alpha w}.
\]

For an input-reinstating improvement, $E_c(w)=\alpha$ and $\rho'(\alpha)=-1/E_c'(w)<0$. The condition becomes
\[
\beta-w-\frac{\alpha}{E_c'(w)}+\frac b\alpha<0
\quad\Longleftrightarrow\quad
\frac{wE_c'(w)}{E_c(w)}<\frac{\alpha w}{b+\alpha(\beta-w)}.
\]
These are the two conditions in \cref{sec:improvement}.

If $b=0$, the seller maximizes $G(Z)$ over $[0,\alpha]$. Let $\alpha^R$ denote the unique maximizer of $G$ on $[0,\bar Z]$ as in \cref{app:proof-progress-revenue}. By strict concavity, $Z^*(\alpha)=\min\{\alpha,\alpha^R\}$ for either kind of improvement. Up to $\alpha^R$, every firm has access and the input price is $w^U(\alpha)$. Above $\alpha^R$, the seller rations and the share of firms with access is $\alpha^R/\alpha$. In this range, the quantity $\alpha Q=\alpha^R$, the input price $w(\alpha^R)$, the equilibrium quantity $S(w(\alpha^R))$, the seller's revenue $G(\alpha^R)$ and total surplus $\Lambda(\alpha^R)$ are independent of $\alpha$.\qed

\clearpage
\addcontentsline{toc}{part}{Online Appendix}
\begin{center}
{\LARGE\bfseries Online Appendix}
\end{center}
\setcounter{section}{0}
\renewcommand{\thesection}{OA.\arabic{section}}
\renewcommand{\theHsection}{online.\arabic{section}}
\renewcommand{\theHsubsection}{\theHsection.\arabic{subsection}}
\renewcommand{\theHsubsubsection}{\theHsubsection.\arabic{subsubsection}}
\crefalias{appendix}{onlineappendix}
\crefalias{subappendix}{onlineappendix}
\crefalias{subsubappendix}{onlineappendix}

\section{Examples and Extensions: Scarcity}
\label{app:oa-mechanism-scarcity}

\subsection{\texorpdfstring{Identical Firms and the Linear Input Market}{Identical Firms and the Linear Input Market}}
\label{app:identical-firms}

\begin{lemma}[Revenue by input price]
\label{lem:residual}
Suppose that $n=1$, that the supply of the input is not perfectly elastic, that firms are identical,
and that the technology strictly complements the input or strictly substitutes for the input. For
each input price $w$ between $w^N$ and $w^U$ there is exactly one share of firms with access to the technology at which the input market clears at $w$,
\[
Q^S(w)=\frac{S(w)-x_0^*(w)}{m(w)}\in[0,1],
\]
and the seller's largest revenue among feasible mechanisms with the input price $w$
is $R(w)=|S(w)-x_0^*(w)|\cdot v(w)/|m(w)|$.
\end{lemma}

\begin{proof}
When a share $Q$ of firms has access to the technology, the input demand at the input price $w$ is $x_0^*(w)+Q\,m(w)$, and hence the input market clears at $w$ if and only if $Q=Q^S(w)$. Moreover, the equilibrium input price $w(Q)$ is unique and continuous in $Q$, and two shares cannot lead to the same input price since $m(w)\ne0$. Therefore, $Q\mapsto w(Q)$ is a bijection from $[0,1]$ onto the input prices between $w^N$ and $w^U$. Lastly, by the proof of \cref{prop:rationing}, the largest revenue from serving a share $Q$ is $Q\,v(w(Q))$, and $Q^S(w)v(w)=|S(w)-x_0^*(w)|\,v(w)/|m(w)|$.
\end{proof}

In the input market of \cref{ex:tiers}, which we call the \emph{linear input market}, a firm without access to the technology produces $\Psi_0(x)=5\hat x-2\hat x^2$, where $\hat x=\min\{x,5/4\}$, and the inverse supply of the input is $W(x)=(1+4x)/5$. At an input price $w\le5$ the firm uses $x_0^*(w)=(5-w)/4$ units of the input and produces $\Psi_0(x_0^*(w))=(25-w^2)/8$. The supply of the input is $S(w)=(5w-1)/4$ for $w\ge1/5$, and the cost of supplying $x$ units of the input is $C(x)=\int_0^xW(z)\,\dd z=x/5+2x^2/5$. When no firm has access to the technology the input market clears at the input price one, and every firm uses one unit of the input and produces three units of output. A technology that replaces $\alpha\in(0,1]$ units of the input and adds $b\ge0$ to output gives a firm with the technology the production function $\Psi_1(x)=b+\Psi_0(x+\alpha)$. It is continuous, concave and nondecreasing, it is at least $\Psi_0$ at every quantity of the input, and it gives a unique input choice at every positive input price, and hence \cref{ass:production} holds. At every input price $w\le1$ a firm with access to the technology uses $x_0^*(w)-\alpha\ge0$ units of the input, produces $b$ more than a firm without the technology, and earns $b+\alpha w$ more. When a share $Q$ of firms has the technology, the input market clears where $x_0^*(w)-\alpha Q=S(w)$, that is, at the input price $w=1-2\alpha Q/3$, with the equilibrium quantity $1-5\alpha Q/6$.

\subsection{\texorpdfstring{\cref{ex:tiers}: A Technology That Substitutes for the Input, with Heterogeneous Firms}{Example 1: A Technology That Substitutes for the Input, with Heterogeneous Firms}}
\label{app:tiers-example}

The technology replaces one unit of the input and adds $1/2+4z^2/3$ to the output of firm $z$. Therefore, by \cref{app:identical-firms}, firm $z$ values the technology at $1/2+4z^2/3+w$, and when the share $Q$ of firms has access to the technology, the input price is $1-2Q/3$ and the equilibrium quantity of the input is $1-5Q/6$. This is the common-input-effect economy with $\mu=5/6$, $\hat\beta(Q)=2(1-Q)/3$, $\sigma=4/3$, and $h(z)=z^2$. Thus, $r^U=5/6$ and $\nu=2/3$. Moreover, $B(Q)=2Q(1-Q)/3$ is strictly concave, and $(1-z)h(z)/z=(1-z)z$ has the unique maximizer $z_p=1/2$, with $\kappa=1/4$. The expression in braces that defines $\tilde r$ is $2Q/3+4Q(1-Q)/3$, with maximum $3/4$ at $Q=3/4$. On $[1/2,1]$, we have $R_{IC}(Q)=(5/6)Q+2Q(1-Q)/3+(1-Q)/3$, which is maximized at $Q^*=7/8$, where it equals $27/32$. The firms below the median receive access to the technology with probability $(Q^*-1/2)/(1/2)=3/4$. At the input price $5/12$, the lowest value of technology access is $11/12$ and that of the median firm is $5/4$, and hence the basic tier costs $(3/4)(11/12)=11/16$ in expectation and the premium tier costs $11/16+(1/4)(5/4)=1$.
At the input price $1/3$, the lowest value of technology access is $5/6$ and that of the median firm is $7/6$, and hence the same access rule would earn only $(3/4)(5/6)+(1/2)(1/4)(7/6)=37/48$. Relative to universal access, the input price is $5/12$ instead of $1/3$ and the equilibrium quantity is $13/48$ instead of $1/6$. A mass $1/8$ of firms below the median does without what the technology adds, $(1/4)\int_0^{1/2}(1/2+4z^2/3)\,\dd z=11/144$. Meanwhile, the output $(25-w^2)/8$ that every firm produces is lower by $1/128$, and the additional units of the input cost $C(13/48)-C(1/6)=5/128$. Therefore, total surplus decreases by $71/576$.\qed

\subsection{\texorpdfstring{\cref{ex:automation}: A Technology That Substitutes for the Input}{Example 2: A Technology That Substitutes for the Input}}
\label{app:ex-automation}

In \cref{ex:automation}, we have $\alpha=1$ and $b=0$, and hence the value of technology access is the input price, $1-2Q/3$. By the proof of \cref{prop:rationing}, revenue is $R(Q)=Q(1-2Q/3)$, which is strictly concave and the highest at $Q^*=3/4$. At the optimum, both the input price and the price of technology access are $1/2$. The equilibrium quantity of the input is $3/8$, and revenue is $3/8$. In a competitive market for the technology, the input price is $1/3$ and the equilibrium quantity is $1/6$. Meanwhile, a seller that served every firm would charge $1/3$ and earn $1/3$.\qed

\subsection{\texorpdfstring{\cref{ex:complement}: A Technology That Complements the Input}{Example 3: A Technology That Complements the Input}}
\label{app:ex-complement}

\begin{example}[Quadratic production, Pareto supply]\label{ex:quadratic}
As in \cref{ex:complement}, firms are identical and the production functions are
\begin{equation}
\Psi_0(x)=0,\qquad
\Psi_1(x)=
\begin{cases}
x-x^2/2,&0\le x\le1,\\
1/2,&x\ge1.
\end{cases}
\label{eq:quadratic-production}
\end{equation}
A firm without the technology uses no input and earns zero. At any input price $w>0$, a firm with the technology maximizes $x-x^2/2-wx$ over $[0,1]$, since using more than one unit cannot raise output. Its input demand and profit are therefore
\begin{equation}
x(w)=(1-w)_+,\qquad \util(w)=\frac{(1-w)_+^2}{2}.
\label{eq:quadratic-firm}
\end{equation}

For input prices up to one, suppose there is a mass $\bar x$ of suppliers, each of whom
supplies one unit if the input price exceeds her reservation price.
Reservation prices have a Pareto distribution with shape one and scale
$\pareto/\bar x$. In particular, at any $\wager\ge\pareto/\bar x$,
the share of suppliers who supply their unit is
$1-\pareto/(\bar x\wager)$. Supply and inverse supply are thus
\begin{equation*}
S(\wager)=\bar x-\frac{\pareto}{\wager}\quad(\pareto/\bar x\le\wager\le1),
\qquad
\wage(x)=\frac{\pareto}{\bar x-x}\quad(0\le x\le\bar x-\pareto),
\end{equation*}
where $0<\pareto<\bar x$.\footnote{For inverse supply to be defined, continuously differentiable and strictly increasing on all of $\RR_+$, extend $\wage$ beyond
$x=\bar x-\pareto$, at which $\wage=1$, by its tangent of slope
$1/\pareto$. Under this extension,
$S(\wager)=\bar x-2\pareto+\pareto\wager$ for $\wager\ge1$.
At any $\wager\ge1$ supply is positive and no firm demands the input, so every market-clearing price is below one. The extension therefore leaves the supplier interpretation intact at all market-clearing prices.} The smallest reservation price is
$\pareto/\bar x$. On the Pareto region, $S$ is concave, with
$S'(\wager)=\pareto/\wager^2$: attracting more units of the input requires an
increasing increment of the input price. Its elasticity,
$\elas_S(\wager)=\pareto/(\bar x\wager-\pareto)$, is decreasing in
$\wager$.
\end{example}

The quadratic function \eqref{eq:quadratic-production} is bounded, concave,
and has a unique optimal quantity of the input at every positive input price.
It therefore satisfies the production assumption (\cref{ass:production}).

\begin{corollary}[Optimum with identical firms]
\label{cor:identical-optimum}
In the economy of \cref{ex:quadratic} with $0<\pareto<\bar x\le1$, the unique optimal outcome is
\begin{equation}
Q^*=\bar x,\qquad
\wager^*=\sqrt{\pareto/\bar x},\qquad
 x^*=\bar x-\sqrt{\pareto\bar x},\qquad
R^*=\tfrac12\bigl(\sqrt{\bar x}-\sqrt{\pareto}\bigr)^2.
\label{eq:example-optimum}
\end{equation}
Every firm is left without access to the technology with probability $1-\bar x$ if $\bar x<1$;
access to the technology is universal if $\bar x=1$.
\end{corollary}

The optimum is implemented by the price
$\util(w^*)=(1-w^*)^2/2$ offered with probability $\bar x$.

\begin{proof}[Proof of \cref{cor:identical-optimum}]
By \eqref{eq:quadratic-firm}, a firm with access to the technology uses $x(w)=1-w$ units of the input and earns $\util(w)=(1-w)^2/2$, and a firm without the technology uses none of the input. Therefore, by \cref{lem:residual}, the input market clears at the input price $w$ when the share $Q^S(w)=S(w)/(1-w)$ of firms has the technology, and the seller's largest revenue at that input price is $R(w)=S(w)\util(w)/x(w)=(\bar x-\pareto/w)(1-w)/2$. The derivative of this revenue, $(\pareto/w^2-\bar x)/2$, is positive below $w^*=\sqrt{\pareto/\bar x}$ and negative above. Moreover, $Q^S(w^*)=(\bar x-\sqrt{\pareto\bar x})/(1-\sqrt{\pareto/\bar x})=\bar x$. Since $Q^S(w)$ increases, this input price is feasible
exactly when $\bar x\le1$, with universal access at equality.
Substitution then yields \eqref{eq:example-optimum} and
$S'(w^*)=\pareto/(w^*)^2=\bar x$.
\end{proof}

At an input price $\pareto/\bar x\le w<1$, each firm with access produces $\Psi_1(1-w)=(1-w^2)/2$. Suppose that firms buy $x=Q(1-w)\le S(w)$ units of the input from the suppliers with the lowest costs. Integrating inverse supply over $[0,x]$ gives the cost $C(x)$. Subtracting this cost from aggregate output and from payments to suppliers gives total surplus and supplier surplus, respectively. Thus
\[
C(x)=\pareto\log\frac{\bar x}{\bar x-x},\qquad
\TS=\frac{Q(1-w^2)}2-C(x),\qquad
\Ss_1=wx-C(x).
\]

With $\bar x=1/2$ and $\pareto=1/32$, \eqref{eq:example-optimum} yields
the monopoly outcome of \cref{ex:complement}, that is, a share $1/2$ of firms with access to the technology, the input price $1/4$,
the equilibrium quantity $3/8$, and the revenue $9/64$. Under universal access, the input price
solves $1-w=1/2-1/(32w)$, and hence $w^U=(2+\sqrt6)/8\approx0.556$, the equilibrium quantity
is $1-w^U\approx0.444$, and each firm's value of technology access is $(1-w^U)^2/2\approx0.098$. This value is the revenue of a seller that serves every firm, and it is each firm's profit in a competitive market for the technology, in which firms pay nothing for access to the technology. Without the technology, no firm produces, the equilibrium quantity of the input is zero, the input price is $\wage(0)=\pareto/\bar x=1/16$, and the seller's revenue, firm profit, and supplier surplus are zero.\qed

\section{Examples and Extensions: Implications}
\label{app:oa-implications}

\subsection{Production in the Example on Output}
\label{app:labor-saving-output}
The example of \cref{sec:output-productivity} is set in the linear input market, with $x_0^*(w)=(5-w)/4$, $\Psi_0(x_0^*(w))=(25-w^2)/8$ and $C(x)=x/5+2x^2/5$ as in \cref{app:identical-firms}.

In \cref{ex:labor-saving-output}, the technology can replace up to half a unit of the input, at a cost in output. If it replaces $y$ units of the input, then output is lower by $k(y)=(2y+y^2)/5$, which is $1/4$ at $y=1/2$. A firm with access to the technology chooses how much of this work to use, and hence its production function is
\[
\Psi_1(x)=\max_{0\le y\le1/2}\bigl\{\Psi_0(x+y)-k(y)\bigr\}.
\]
Since the expression in braces is concave in $(x,y)$ and nondecreasing in $x$, the function $\Psi_1$ is continuous, concave and nondecreasing. This function is at least $\Psi_0$ at every quantity of the input, since the firm can use the old process, $y=0$. Moreover, the input choice is unique at every positive input price, since $\Psi_0$ is strictly concave where it increases and $k$ is strictly convex.

We now compute the outcomes of the example. Each unit of the input that the technology replaces saves the input price and costs $k'(y)\le3/5$ in output. Therefore, at every input price in $[3/5,3]$, a firm with access to the technology sets $y=1/2$, uses $x_0^*(w)-1/2$ units of the input, produces $1/4$ less than a firm without the technology, and earns $w/2-1/4$ more. As a result, for every share $Q$ of firms with the technology, the input market clears at the input price $w=1-Q/3$, which lies in $[2/3,1]$, with the equilibrium quantity $1-5Q/12$. Revenue $Q(1/4-Q/6)$ is maximized at $Q=3/4$, where it is $3/32$, and total output is $(25-w^2)/8-Q/4$. At $Q=0,3/4,1$, output is $3$, $367/128$ and $203/72$, the equilibrium quantity of the input is $1$, $11/16$ and $7/12$, and total surplus is $12/5$, $813/320$ and $77/30$, respectively. Moreover, the supply of the input is $S(w)=(5w-1)/4$, and hence $S(w)+wS'(w)=(10w-1)/4$, which is at least $x_0^*(w)=(5-w)/4$ if and only if $w\ge6/11$.

Next, we consider price floors. The elastic-supply optimum serves every firm at the price $w/2-1/4$, which equals $3/32$ at the input price $w^\dagger=11/16$. By \cref{prop:floor-substitutes}, a price floor below $11/16$ leaves the unregulated optimum unchanged. For any $11/16<\underline w\le3/4$, the seller serves every firm at the price floor, and the equilibrium quantity is $x_0^*(\underline w)-1/2=(3-\underline w)/4<S(\underline w)$. At $\underline w=11/16$, this outcome and the unregulated optimum both earn $3/32$. When firms buy the input from the suppliers with the lowest costs, as in \cref{sec:floor-substitutes}, supplier surplus for $11/16<\underline w\le3/4$ is
\[
\underline w(3-\underline w)/4-C((3-\underline w)/4)=(3-\underline w)(11\underline w-5)/40,
\]
and total surplus is
\[
(25-\underline w^2)/8-1/4-C((3-\underline w)/4)=(50+4\underline w-3\underline w^2)/20.
\]
At the unregulated optimum, supplier surplus is $121/640$ and total surplus is $813/320$. Under the price floor $7/10$, firms buy $23/40$ units of the input and total surplus is $2.5665$, against $77/30$ in a competitive market for the technology.

Lastly, at the input price $w^*=3/4$ and under universal access, firms demand $9/16$ units of the input, whose marginal cost is $W(9/16)=13/20$. Since $-1/4+(1/2)(13/20)=3/40>0$, the weaker condition in \cref{fn:output-not-lower} holds.\qed

\subsection{Price Floors}
\label{app:floor-paths}

In this section, we suppose that $n=1$, and the notation is that of \cref{app:proof-floor-complements}. Except in \cref{app:floor-above}, we suppose that the technology complements the input.

\subsubsection{The Input Price at the Price Floor}
Suppose the technology complements the input. The input prices that can arise without a
price floor are those between $w^N$ and $w^U$. For such an input price $w$, let
$R(w)$ be the seller's highest revenue, without a price floor, among feasible mechanisms with the input price $w$. Without a price floor the seller chooses the input price $w^*$ that maximizes $R$. We say that \emph{revenue decreases above $w^*$}
if $R$ is strictly decreasing on $[w^*,w^U]$.

\begin{proposition}[A binding price floor]
\label{prop:floor-wage-exact}
Suppose the technology complements the input and revenue decreases above $w^*$. Under
a price floor $\underline w>w^*$, the input price is $\underline w$ and the equilibrium quantity
is $\min\{S(\underline w),x^{\rm e}(\underline w)\}$.
\end{proposition}

\begin{proof}
In case (i) of \cref{prop:floor-wage-employment}, the input price is $\underline w$ and the equilibrium quantity is $x^{\rm e}(\underline w)\le S(\underline w)$. Meanwhile, in case (ii), $x^{\rm e}(\underline w)>S(\underline w)$ implies that $\underline w<w^U$ by \cref{lem:floor-endpoints}, and hence $\underline w$ can arise without a price floor. Moreover, every optimum clears the input market at an input price $w\in[\underline w,w^U]$ and earns at most $R(w)$. Since a mechanism that attains $R(\underline w)$ is feasible under the price floor, and since $R(w)<R(\underline w)$ for all $w>\underline w$, the input price is $\underline w$, and the equilibrium quantity is $S(\underline w)<x^{\rm e}(\underline w)$.
\end{proof}

The condition is used only in case (ii) of
\cref{prop:floor-wage-employment}. There the input market clears at some
input price of at least $\underline w$, and the seller picks the input price in that
range with the highest revenue. Without the condition, the seller can
respond to a price floor by serving so many more firms that the input price increases
above the price floor. Take the firms of \cref{ex:complement}, and let
the inverse supply of the input be $0.2+4x$ up to $x=0.15$ and increase at the slope
$2/3$ beyond, so that the supply of the input is more elastic above the input price
$0.8$. Without a price floor the seller serves a quarter of the firms at the
input price $0.6$. Revenue $R(w)$ decreases from there up to the input price $0.8$ and
then increases up to $w^U=0.82$. A price floor of $0.7$ gives the input price $0.7$.
Under a price floor of $0.78$ the seller serves every firm: the input price is
$0.82$ and the equilibrium quantity is $0.18$, although only $0.145$ units of the input are
supplied at $0.78$. The kink in this inverse supply curve can be smoothed on an arbitrarily small interval around $x=0.15$ without changing these outcomes.

To verify these numbers, note that firms have a common value, use $1-w$ units of the input with access to the technology, and cannot produce without it. Therefore, $R(w)=S(w)(1-w)/2$ on $[W(0),w^U]$ (\cref{lem:residual}). The supply of the input is $S(w)=(w-0.2)/4$ for $w\le0.8$ and $S(w)=0.15+1.5(w-0.8)$ above, and $S(w^U)=1-w^U$ implies that $w^U=0.82$. On the first branch, $R(w)=(w-0.2)(1-w)/8$, which peaks at $w^*=0.6$ with $R^*=0.02$ and decreases to $0.015$ at $0.8$. On the second branch, $R(w)=(1.5w-1.05)(1-w)/2$, which is increasing up to $w^U$, and $R(w^U)=0.0162$. Moreover, the elastic-supply optimum serves every firm, and hence $x^{\rm e}(w)=1-w>S(w)$ for all $w<w^U$. Thus, case (ii) of \cref{prop:floor-wage-employment} applies, that is, under a price floor $\underline w$, the seller chooses the input price in $[\underline w,w^U]$ with the highest revenue. Since $R(0.7)=0.01875>0.0162>R(0.78)=0.01595$, the input price is $0.7$ under a price floor of $0.7$ and $0.82$ under a price floor of $0.78$.\qed

\subsubsection{Price Floors with Heterogeneous Values}
In \cref{ex:floor-differing}, types are uniform on $[0,1]$ and the value of technology access is $\util(w)+\theta/4$, where $\util(w)=(1-w)_+^2/2$ as in \cref{ex:complement}. At a given input price $w$, the seller can serve a share $Q$ of firms by posting the value of type $1-Q$. This gives revenue
\[
\rho(Q,w)=Q\util(w)+\frac{Q(1-Q)}4.
\]
By \cref{lem:decomposition}, it suffices to consider mixtures of posted prices. Since $\rho(\cdot,w)$ is strictly concave, no mixture serving the same share on average can earn more, and every optimum serves the firms above the cutoff $1-Q$ up to a set of measure zero.

As in \cref{ex:complement}, the share that clears the input market is $Q^S(w)=S(w)/(1-w)$ on $[w^N,w^U]$, where $S(w)=1/2-1/(32w)$. This share is strictly increasing in $w$. Write $w(Q)$ for its inverse. Without a price floor, the first term of $\rho(Q,w(Q))$ is revenue in \cref{ex:complement}. By the proof of \cref{cor:identical-optimum}, it increases strictly up to $Q=1/2$ and decreases strictly thereafter. The second term does the same. Thus $Q^*=1/2$, $w^*=1/4$, and revenue decreases above $w^*$.

Maximizing $\rho(Q,w)$ at a given $w$ gives the elastic-supply optimum
\[
Q^{\rm e}(w)=\min\{1,1/2+2\util(w)\},\qquad
x^{\rm e}(w)=(1-w)_+Q^{\rm e}(w).
\]
Since $Q^{\rm e}$ is nonincreasing, so is $x^{\rm e}$. The increasing $Q^S$ crosses $Q^{\rm e}$ only once, at $w^T\approx0.457<w^U$, where both shares are approximately $0.795$. By \cref{prop:floor-complements,prop:floor-wage-exact}, the input price is $\widehat w=\max\{w^*,\underline w\}$. The equilibrium quantity in \cref{ex:floor-differing} is therefore
\[
x^*(\underline w)=(1-\widehat w)_+Q^*(\underline w),\qquad
Q^*(\underline w)=
\begin{cases}
1/2,&\underline w\le w^*,\\
Q^S(\underline w),&w^*<\underline w\le w^T,\\
Q^{\rm e}(\underline w),&\underline w>w^T.
\end{cases}
\]
Thus no price floor leads to universal access. At $\underline w=1/2$, the seller serves a share $3/4$ and the equilibrium quantity is $(3/4)(1/2)=3/8$, the same as without a price floor. Supply is $7/16$. Finally, aggregate firm profit net of transfers is $\int_{1-Q}^1(\theta-1+Q)/4\,\dd\theta=Q^2/8$. It therefore increases relative to the unregulated optimum under every price floor in $(w^*,w^T]$.\qed

\subsubsection{Identical Firms: The Path of Price Floors}
\label{app:floor-example}
In panel (c) of \cref{fig:floor}, the solid curve gives the equilibrium quantity of the input in \cref{ex:complement}.

\begin{corollary}[Path of price floors]
Consider the economy of \cref{ex:quadratic} with $0<\pareto<\bar x<1$.
Set $\widehat w=\max\{\sqrt{\pareto/\bar x},\underline w\}$. For $0<\underline w<1$,
\begin{equation}
x^*(\underline w)=\min\left\{\bar x-\frac{\pareto}{\widehat w},
1-\widehat w\right\},\qquad
Q^*(\underline w)=\frac{x^*(\underline w)}{1-\widehat w}.
\label{eq:floor-solution}
\end{equation}
The thresholds are $\wager^*=\sqrt{\pareto/\bar x}$ and the
positive root $\wager^U$ of $w^2+(\bar x-1)w-\pareto=0$.
The equilibrium quantity of the input is constant below $w^*$, increases at rate $\pareto/\underline w^2$
between $w^*$ and $w^U$, and decreases at rate one above $w^U$.
\end{corollary}

\begin{proof}
By \cref{cor:identical-optimum} and its proof, $w^*=\sqrt{\pareto/\bar x}<w^U$ and revenue decreases above $w^*$. For $w<1$, the elastic-supply optimum serves every firm, so $x^{\rm e}(w)=1-w$ and $w^T=w^U$. By \cref{prop:floor-complements}, a price floor at or below $w^*$ leaves the optimum unchanged. Above $w^*$, \cref{prop:floor-wage-exact} gives the input price $\underline w$ and the equilibrium quantity $\min\{S(\underline w),1-\underline w\}$. Since each firm with access to the technology uses $1-\widehat w$ units of the input, this proves \eqref{eq:floor-solution}. The equation for $w^U$ follows from $S(w^U)=1-w^U$, and the slopes follow by differentiating each branch.
\end{proof}

For an explicit comparison, let $\bar x=1/2$ and $\pareto=1/32$.
Without a binding price floor, $\wager^*=1/4$, $Q^*=1/2$, and
$x^*=3/8$. A price floor $\underline w=1/2<\wager^U\approx0.556$ raises the share of firms with access to the technology
to $7/8$ and the equilibrium quantity of the input to $7/16$. Thus, although each firm with the technology
reduces its quantity of the input from $3/4$ to $1/2$, the equilibrium quantity increases
by $1/16$. Using the surplus formulas in \cref{app:ex-complement}, we see that the increase in access recovers most of the surplus lost under monopoly. Total surplus increases from $0.191$ to $0.263$, compared
with $0.277$ under universal access at $\underline w=\wager^U$. Supplier surplus,
$\wager x-C(x)$, is $0.050$, $0.154$, and $0.179$,
respectively. The seller's revenue, $Q(1-\wager)^2/2$, is $9/64$ without a price floor and $7/64$ under the price floor $1/2$.
\cref{fig:floor} shows the full adjustment.

\subsubsection{A Price Floor Above the Unregulated Input Price}
\label{app:floor-above}
Suppose that the technology substitutes for the input and $\underline w>w^*$. The floor raises the input price to $\underline w$ and the seller's revenue to $R^{\rm e}(\underline w)>R^{\rm e}(w^\dagger)=R^*$ (\cref{rem:floor-above}). Whether firms use less of the input depends on whom the seller serves.

\begin{lemma}[Access and input use]
\label{cor:floor-substitutes-above}
If $v(\theta,w)/|m(\theta,w)|$ is nondecreasing in $\theta$ for all $w\in\mathcal W$, then, relative to the unregulated optimum, almost every firm has at least as much access and the equilibrium quantity of the input is weakly lower.
\end{lemma}

\begin{proof}
By \cref{prop:floor-substitutes} (iii), the seller chooses the elastic-supply optimum at $\underline w$. Since $v$ is strictly increasing in $\theta$, \eqref{eq:floor-slope-condition} holds. For any unregulated optimum $(q^*,p^*,w')$, we have $w'\le w^*<\underline w$. Thus \cref{prop:exclusion} (i) and \cref{lem:floor-slope,lem:monopoly-wage} give, for almost every $\theta$,
\[
q^*(\theta)\le q^{\rm e}(\theta,w')\le q^{\rm e}(\theta,\underline w)
\qquad\text{and}\qquad
x^{\rm e}(\underline w)\le x^{\rm e}(w')\le S(w'). \qedhere
\]
\end{proof}

When the technology saves every firm the same amount of the input, as in \cref{prop:floor-substitutes-surplus}, the condition holds. Since reallocating access at a fixed share leaves demand unchanged by \eqref{eq:common-demand}, both access rules are optimal for their shares and earn $R(q,w)$ at their respective prices (\cref{lem:access-revenue}). By \cref{lem:common-share} (ii), the value of access net of the transfer, $qv-p$, weakly increases for almost every firm. Above $w^*$, however, this gain can be offset by a fall in profit without access, since $\partial u_0/\partial w=-x_0^*\le0$.

To see why the condition matters, note that $\partial\log v/\partial w=|m|/v$ by \cref{lem:envelope}. If the value per unit saved is lower for high types, a higher input price raises their willingness to pay by a larger percentage. The seller may then exclude low types, who use more of the input when they lose access.

\begin{example}[Exclusion raises employment]
\label{ex:floor-substitutes-above}
Let labor supply be $S(w)=1.52+40(w-0.43)$. The two types $\theta_L<\theta_H$ have equal mass. Output is $\Psi_0(x)=3\hat x-\hat x^2/2$ without access, where $\hat x=\min\{x,3\}$, and $h_k+\Psi_0(x+g_k)$ with access for type $\theta_k$, where $(h_L,g_L)=(1,1/10)$ and $(h_H,g_H)=(6/5,2)$. These functions satisfy \cref{ass:production}. They are bounded, continuous, concave and nondecreasing, strictly concave where they increase, and access raises output at every $x$.

At wages $0<w\le1$, a firm hires $3-w$ workers without access. Access saves $g_k$ workers and is worth $h_k+g_kw$ to type $\theta_k$. The value per worker saved is $10+w$ for the low type and only $3/5+w$ for the high type. At a given wage the seller earns $1+w/10$ by serving everyone and $3/5+w$ by serving only high types. Exclusion is more profitable precisely when $w>4/9$.\footnote{The two posted prices tie at $w=4/9$. The example relaxes the uniqueness assumption of \cref{sec:minimum-wage} at this intermediate wage. \cref{prop:floor-substitutes} holds without that assumption.}

Without a floor, access probabilities $0\le q_L\le q_H\le1$ imply labor demand $3-w-q_L/20-q_H$, so the market clears at $w=(18.68-q_L/20-q_H)/41\in[0.43,0.456]$. By \cref{lem:access-revenue}, the highest revenue for this rule is
\[
q_L\Bigl(\frac25-\frac{9w}{10}\Bigr)+q_H\Bigl(\frac35+w\Bigr).
\]
Its derivative with respect to $q_H$ is $3/5+w-(q_H-9q_L/10)/41>0$, and at $q_H=1$ its derivative with respect to $q_L$ is $(8.76+1.8\,q_L)/820>0$. Thus the seller serves everyone, $w^*=0.43$, and employment is $1.52$. Since $0.43<4/9$, $R^*=R^{\rm e}(0.43)=1.043$ and $w^\dagger=w^*$.

At a minimum wage of $0.45>4/9$, the seller serves only high types and earns $1.05$ by \cref{prop:floor-substitutes} (iii). Holding access fixed, the wage increase reduces employment by $0.02$. Exclusion leads half the firms to hire $1/10$ more workers each at the new wage. Employment therefore rises to $1.52-0.02+0.05=1.55$, below the labor supply of $2.32$.
\end{example}

\subsection{Technological Improvement}

\subsubsection{\texorpdfstring{The Economy of \cref{ex:automation} at Different Displacement Levels}{The Economy of Example 2 at Different Displacement Levels}}

The notation is that of \cref{app:progress}. In the linear input market, $x_0^*(w)=(5-w)/4$ and $S(w)=(5w-1)/4$ (\cref{app:identical-firms}), and hence $w^N=1$, $x^N=1$, $E(w)=3(1-w)/2$ on $[1/5,1]$, and $w^U(\alpha)=1-2\alpha/3$. With $b=1/10$, the function $R(w;b/\alpha)=[1/(10\alpha)+w]\,3(1-w)/2$ is maximized on $[1/3,1]$ at $\hat w=\max\{1/3,1/2-1/(20\alpha)\}$. The seller rations if and only if $\hat w>1-2\alpha/3$, that is, $40\alpha^2-30\alpha-3>0$, or $\alpha>\underline\alpha=(15+\sqrt{345})/40$. For any such $\alpha$,
\[
\alpha Q=\frac34+\frac3{40\alpha},\qquad
w=\frac12-\frac1{20\alpha},\qquad
 x=\frac38-\frac1{16\alpha},\qquad
R=\frac38\Bigl(1+\frac1{10\alpha}\Bigr)^2,
\]
and total surplus is $(25-w^2)/8+Q/10-x/5-2x^2/5$, since every firm produces $(25-w^2)/8$ and each customer produces $1/10$ more. At $\alpha=17/20$, these are $Q=285/289$, $w=15/34$, $x=41/136$, $R=1083/2312$, and total surplus approximately $3.103$. At $\alpha=1$, they are $Q=33/40$, $w=9/20$, $x=5/16$, $R=363/800$, and total surplus $4929/1600$. Meanwhile, under universal access, $w=1-2\alpha/3$, $x=1-5\alpha/6$, and total surplus is $129/40-w^2/8-x/5-2x^2/5$. Moreover, the seller's revenue under universal access is $1/10+\alpha(1-2\alpha/3)$, which is the highest at the displacement level $\alpha^R=3/4$, where it is $19/40$.\qed

\subsection{Entry}
\label{app:entry}

\paragraph{A Technology That Complements the Input}
Consider \cref{ex:entry-complements}, with $W(x)=1/4+x$. Both types have the outside technology $\Psi_0(x)=4\hat x-\hat x^2$, where $\hat x=\min\{x,1\}$. Its marginal product is at least two up to one unit of the input and zero beyond, and hence, at every input price below two, a firm without access to the technology uses one unit of the input and produces three units of output. Let $n_H=1/4$, and let the mass of low-value firms $n_L$ increase from $1/2$ to $3/4$. With the technology, a low-value firm has a technology that needs half a unit of the input more, and a high-value firm produces $1/2$ more, that is,
\[
\Psi_1^L(x)=
\begin{cases}
\frac{65}{16}x-x^2,&0\le x\le1,\\[2pt]
\frac{49}{16}+\frac{31}{16}(x-1)-\frac18(x-1)^2,&1\le x\le\frac32,\\[2pt]
4,&x\ge\frac32,
\end{cases}
\qquad
\Psi_1^H(x)=\frac12+\Psi_1^L(x).
\]
The marginal product of $\Psi_1^L$ is $29/16$ just below one and a half units of the input and zero above, and hence, at every input price below $29/16$, a firm with access to the technology uses one and a half units of the input. A low-value firm then produces four units of output and values the technology at $1-w/2$. These technologies satisfy the production assumption (\cref{ass:production}). Indeed, they are continuous, bounded, concave, and weakly increasing, the technology is productive at every input quantity, and the profit-maximizing input is unique at every strictly positive input price.

Every feasible access rule has an equilibrium quantity of the input between $n_L+1/4\ge3/4$ and $\frac32(n_L+1/4)\le\frac32$, and hence $1\le w\le7/4$. At these input prices, every firm uses exactly one unit of the input without access to the technology and one and a half with the technology. The constant demands hold throughout the feasible equilibrium region, not only at the optimum. Therefore, market clearing and the values of technology access are
\[
x=n_L+\frac14+\frac Q2,\qquad
v(\theta_L,w)=\frac34-\frac{n_L}2-\frac Q4,\qquad v(\theta_H,w)=v(\theta_L,w)+\frac12.
\]
In particular, $v(\theta_H,w)>v(\theta_L,w)\ge1/8$ at every attainable input price.

For each type, $Qv(\theta,w(q))$ is strictly concave in $Q$. Since both values have derivative $-1/2$ with respect to $w$, \cref{lem:two-type-payments} implies that $R_w(q,w)=-Q/2$. For any $Q>0$, the shadow price is $Q/2$, since $D_w(q,w)=0$ and $S'(w)=1$. Therefore, the shadow cost of serving either type is $Q/4$, independent of $n_L$. When high-value firms have access to the technology first and $1/4<Q<n_L+1/4$, marginal revenue is
\[
\varphi_{\lambda(q)}(\theta_L,w(q))
=v(\theta_L,w(q))-\frac1{8n_L}-\frac Q4
=\frac34-\frac{n_L}2-\frac1{8n_L}-\frac Q2.
\]
Setting marginal revenue equal to zero yields
\[
Q^*=\frac32-n_L-\frac1{4n_L},\qquad
q^*(\theta_L)=\frac{Q^*-1/4}{n_L},\qquad q^*(\theta_H)=1.
\]
For $n_L=1/2$ and $n_L=3/4$, we obtain $Q^*=1/2$ and $Q^*=5/12$, respectively. In both cases, $1/4<Q^*<n_L+1/4$, so the stationary point is feasible. It is the unique optimum because revenue is concave (see \cref{app:proof-entry}) and marginal revenue decreases strictly on this interval. Subtracting $1/4$ gives the masses $1/4$ and $1/6$ of low-value firms with access to the technology. Their access probabilities are $1/2$ and $2/9$, respectively.

At a fixed $Q>0$, entry raises the input price by $n_L'-n_L$. Since the shadow cost is $Q/4$, the change in both the virtual value and the input-adjusted virtual value of a low-value firm is
\[
\frac1{8n_L}-\frac1{8n_L'}-\frac{n_L'-n_L}{2}.
\]
When $n_L$ increases from $1/2$ to $3/4$, the input price at the initial mass served rises by $1/4$. The saving in rent is $1/12$ and the loss in the value of technology access is $1/8$, so the input-adjusted virtual value falls by $1/24$.\qed

\paragraph{A Technology That Substitutes for the Input}
In \cref{ex:entry-substitutes}, let $W(x)=4/(15-x)$ for $0\le x\le14$ and extend $W$ linearly with slope $4$ above $14$. Let $k_L=1$, $k_H=4/5$, and $z_i=\min\{x/k_i,1\}$. The production functions are
\[
\Psi_0(\theta_i,x)=\frac{k_i}2(9z_i-z_i^2),\qquad
\Psi_1(\theta_L,x)=4,\qquad
\Psi_1(\theta_H,x)=\frac{21}{5}.
\]
These functions satisfy \cref{ass:production}. The demand without access to the technology of a firm of type $\theta_i$ never exceeds $k_i$. Therefore, for every mass $n_L\in[11,13]$ of low-value firms, the input price is at most $W(13+4/5)=10/3$. The marginal product of the input without the technology just below $k_i$ is $7/2>10/3$, and hence a firm uses $k_i$ without the technology and zero with the technology throughout a neighborhood of the attainable input prices. This yields $m(\theta_L,w)=-1$, $m(\theta_H,w)=-4/5$, and the values in \cref{ex:entry-substitutes}. The ranking holds at all positive input prices, since $v(\theta_H,w)=1+4v(\theta_L,w)/5$ and $v(\theta_L,w)\le4$.

When $q$ gives high-value firms access to the technology first, the input price is
\[
w(q)=
\begin{cases}
4/(15-n_L-4/5+4Q/5), & Q\le1,\\
4/(14-n_L+Q), & Q\ge1.
\end{cases}
\]
On each branch, $Qw(q)$ has the form $4Q/(b+cQ)$ with $b,c>0$, and hence it is strictly concave. At $Q=1$, the slope decreases, since the denominator is continuous and its slope increases from $4/5$ to $1$. Thus, $Qv(\theta,w(q))$ is strictly concave in $Q$ for both types.

When all high-value firms and a mass $a=Q-1$ of low-value firms have access to the technology, the equilibrium quantity of the input is $n_L-a$. The virtual value of a low-value firm and the shadow cost of serving it are, respectively,
\[
w-\frac{1-w/5}{n_L}\qquad\text{and}\qquad
\left[\frac45+\left(1+\frac1{5n_L}\right)a\right]W'(n_L-a),
\qquad w=W(n_L-a).
\]
Indeed, input demands are constant near the clearing input price, and, by \cref{lem:two-type-payments}, the expression in brackets is the derivative of revenue with respect to the input price. Panel (a) of \cref{fig:entry-adjusted} plots the two expressions at $a=8$. For $0<a<n_L$, their difference is marginal revenue by the proof of \cref{prop:entry}. Substituting for $w$ and $W'$ yields
\[
\varphi_{\lambda(q)}(\theta_L,w(q))
=\frac1{n_L}\left[\frac{4[3+n_L(14-n_L)]}{(15-n_L+a)^2}-1\right].
\]
Panel (b) plots this difference for $n_L=11$ and $n_L=13$. This difference vanishes at
\begin{equation}\label{eq:entry-substitutes-root}
a=n_L-15+2\sqrt{3+n_L(14-n_L)}.
\end{equation}
The right-hand side of \eqref{eq:entry-substitutes-root} is concave in $n_L$ with derivative $-1/3$ at $n_L=11$, and hence it decreases from $8$ to $6$ as $n_L$ increases from $11$ to $13$. Therefore, the mass plotted in panel (c) is feasible throughout and, by concavity of revenue, optimal. At $a=8$ after entry, the difference is $-9/325$. At the new optimum, the input price is $1/2$, and the virtual value and the shadow cost both equal $28/65$.\qed

\end{document}